\documentclass{article} %
\usepackage{iclr2027_conference,times}
\usepackage[T1]{fontenc}

\usepackage{amsmath,amsfonts,bm}

\def\eqref#1{equation~\ref{#1}}

\def\1{\bm{1}}

\DeclareMathAlphabet{\mathsfit}{\encodingdefault}{\sfdefault}{m}{sl}
\SetMathAlphabet{\mathsfit}{bold}{\encodingdefault}{\sfdefault}{bx}{n}

\newcommand{\R}{\mathbb{R}}

\renewcommand{\eqref}[1]{(\ref{#1})}

\usepackage{amsmath,amssymb,amsthm,mathtools}
\usepackage{booktabs}
\usepackage{multirow}
\usepackage{graphicx}
\usepackage{xcolor}
\usepackage{tikz}
\usetikzlibrary{arrows.meta,positioning,calc,shapes.geometric,fit,backgrounds}
\usepackage{pgfplots}
\pgfplotsset{compat=1.17}
\usepackage{float}
\floatstyle{ruled}
\newfloat{algorithm}{tbp}{loa}
\floatname{algorithm}{Algorithm}
\usepackage{enumitem}
\usepackage{microtype}
\usepackage{wrapfig}
\usepackage{xr-hyper}
\usepackage{hyperref}
\usepackage{url}

\hypersetup{pdfauthor={Abbasali Koochakzadeh and Joseph G. Makin},colorlinks=true,filecolor=blue!60!black,linkcolor=blue!60!black,citecolor=blue!60!black,urlcolor=blue!60!black}

\theoremstyle{plain}
\newtheorem{theorem}{Theorem}
\newtheorem{lemma}{Lemma}
\newtheorem{proposition}{Proposition}
\newtheorem{corollary}{Corollary}
\theoremstyle{definition}
\newtheorem{assumption}{Assumption}

\theoremstyle{remark}

\newcommand{\err}{\operatorname{err}_{D,T}}
\newcommand{\Ex}{\mathbb{E}}
\newcommand{\Prob}{\mathbb{P}}
\newcommand{\nuenc}{\nu_{\mathrm{enc}}}
\newcommand{\psilo}{\psi_{\mathrm{lo}}}
\newcommand{\psihi}{\psi_{\mathrm{hi}}}
\newcommand{\haz}{s}

\newcommand{\clip}{\operatorname{clip}}
\newcommand{\kl}{\operatorname{kl}}
\newcommand{\Lip}{\operatorname{Lip}}
\newcommand{\fstar}{f_\star}
\newcommand{\uE}{u_{E}}
\newcommand{\qE}{q_E}
\newcommand{\muE}{\mu_E}
\newcommand{\Hhat}{\widehat{H}}
\newcommand{\Vhat}{\widehat{V}}
\newcommand{\Fhat}{\widehat{F}}
\newcommand{\hhat}{\widehat{h}}
\newcommand{\dd}{\,\mathrm{d}}
\newcommand{\ind}{\mathbf{1}}

\newcommand{\PASS}{\emph{pass}}
\newcommand{\tr}{\operatorname{tr}}
\definecolor{slate}{RGB}{52,73,102}
\definecolor{slatelight}{RGB}{226,232,240}
\definecolor{accentorange}{RGB}{217,119,6}
\definecolor{accentblue}{RGB}{37,99,235}
\definecolor{softgrey}{RGB}{120,128,140}

\def\RedesignedFigures{1}
\def\NewFigures{1}

\newif\ifredesigned
\ifdefined\RedesignedFigures\redesignedtrue\fi
\newif\ifnewfigures
\ifdefined\NewFigures\newfigurestrue\fi
\newcommand{\revcolor}{}
\newcommand{\rev}[1]{{#1}}

\theoremstyle{plain}
\newtheorem{rprop}{Proposition}
\newtheorem{rcor}{Corollary}
\newcommand{\revtable}{}
\newcommand{\atr}{a_{\mathrm{tr}}}
\newcommand{\revfigure}{}
\definecolor{accentred}{RGB}{185,28,28}

\newif\ifkeeptableone
\keeptableonefalse

\newcommand{\papertitleplain}{Sharp Sample Complexity for Lyapunov-Based Control of Unknown Systems}
\title{Sharp Sample Complexity for Lyapunov-Based Control of Unknown Systems}
\hypersetup{pdftitle={\papertitleplain}}

\author{Abbasali Koochakzadeh \& Joseph G. Makin\\
Elmore Family School of Electrical and Computer Engineering\\
Purdue University, West Lafayette, IN 47907, USA\\
\texttt{\{akoochak,jgmakin\}@purdue.edu}}

\iclrfinalcopy
\begin{document}

\maketitle

\begin{abstract}
We study how many offline expert demonstrations are needed to certify a learned controller along its own trajectories. For control-affine systems with unknown drift and known input map, we jointly learn a Lyapunov certificate and drift predictor from one fixed batch of $N$ independent expert episodes containing exact state, action and derivative records. A soft control-Lyapunov quadratic program synthesizes constrained feedback. A one-sided warning measures expert decrease deficits and harmful directional model errors. Given a supplied encounter-coverage lower bound $\nu_{\mathrm{enc}}>0$, we establish finite-sample confidence bounds on the probability that the deployed system under the learned feedback violates the prescribed decrease condition over a fixed horizon. For a fixed certificate library and a fixed affine predictor class, the bound scales as $1/(\nu_{\mathrm{enc}}N)$ at zero effective warning slack. On a constructed realizable family, our algorithm attains matching minimax expected-risk dependence on sample size, predictor coefficient count and coverage within the prescribed synthesis architecture. The same family has a nonvanishing minimax uniform drift-estimation error. We also prove that positive coverage cannot generally be inferred from expert data, even with complete trajectories, and give explicit structural and logging conditions that supply it. For a radial oscillator, these conditions give a $14\%$ risk bound from $32$ expert episodes at $95\%$ confidence. With a training margin and designed expert logging at $N=1024$, our method has no detected decrease violations in approximately $200{,}000$ simulated pendulum and cart-pole deployments. Full-vector identification followed by the same quadratic program violates decrease on $46\%$ to $100\%$ of starts in these matched experiments. The comparison illustrates the benefit of targeting model errors that threaten Lyapunov decrease.
\end{abstract}

\section{Introduction}
\label{sec:intro}

We study how to replace an expert controller on an unknown plant using a fixed batch of demonstrations. We learn a Lyapunov certificate $V$ and a predictor $F$ of the drift, the part of the dynamics independent of the input. A control Lyapunov function quadratic program (CLF-QP) converts the pair into feedback under actuator limits. The \emph{deployment risk} is the probability, over a fresh start, that $V$ falls short of its prescribed decrease rate at any time in a fixed horizon on the true plant.

Trajectory-based certificate learning bounds the probability that a certificate fails on an unseen trajectory \citep{boffi2021learning,zhang2022adversarially}. Here the demonstrations determine the controller as well as the certificate. A change in feedback can take the plant to states the expert never visited. Before the replacement controller runs, what can the expert records tell us about decrease at those states?

The derivative of $V$ depends on drift through its component along $\nabla V$. Underestimating that component can hide a decrease violation. We use a \emph{warning} that combines this harmful error with any shortfall in the expert's decrease margin. The recorded expert action and state derivative determine both terms. The warning loss ignores tangential and favorably signed drift errors and allows a margin for small harmful errors.

The remaining question is how often the expert records reveal warnings the replacement would encounter. Offline learning uses coverage conditions, such as concentrability, to relate recorded evidence to what a learned policy encounters \citep{munos2008finite,chen2019information,rashidinejad2021bridging}. For each pair the learner may return, \emph{encounter coverage} gives a lower bound $\nuenc$ on how much of its deployed warning score the expert records capture on average. The same batch gives an upper confidence bound on the fitted pair's mean logged warning loss. Algorithm~\ref{alg:main} divides this bound by $\nuenc$ to report deployment risk. The sample complexity is the number of independent expert episodes sufficient to certify a target risk at a stated confidence.

\begin{figure}[!b]
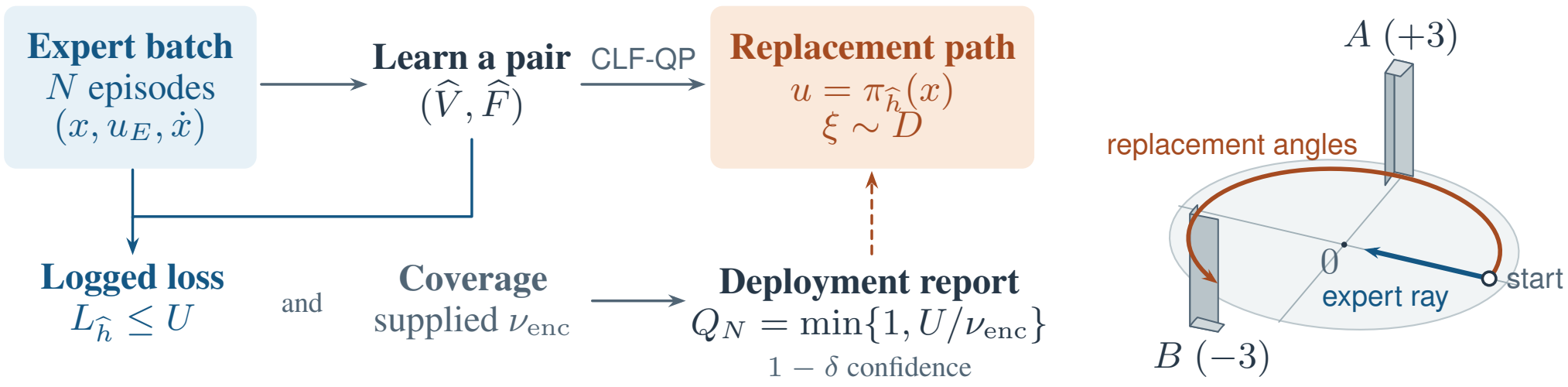

\begin{minipage}[b]{.655\linewidth}
\centering
\begin{tikzpicture}[x=1cm,y=1cm,>={Stealth[length=1.5mm,width=1.08mm]},
  font=\footnotesize,line cap=round,line join=round,
  tag/.style={font=\scriptsize\sffamily,inner sep=1pt},
  line/.style={line width=.65pt,draw=cfmuted,->}]
\input{figures/concept_palette}
\path[use as bounding box] (0,0) rectangle (8.87,3.26);
\fill[cfbluefill,rounded corners=3pt] (.02,1.85) rectangle (2.18,3.24);
\node[text=cfblue,align=center] at (1.10,2.53)
 {\textbf{Expert batch}\\$N$ episodes\\[-1pt]$(x,u_E,\dot x)$};
\node[text=cfink,align=center] (pair) at (4.02,2.57)
 {\textbf{Learn a pair}\\$(\widehat V,\widehat F)$};
\fill[cforangefill,rounded corners=3pt] (6.06,1.85) rectangle (8.83,3.24);
\node[text=cforange,align=center] at (7.45,2.53)
 {\textbf{Replacement path}\\$u=\pi_{\widehat h}(x)$\\[-1pt]$\xi\sim D$};
\draw[line] (2.22,2.57) -- (3.13,2.57);
\draw[line] (4.96,2.57) -- (6.02,2.57)
 node[midway,above=2pt,tag,text=cfmuted] {CLF-QP};
\draw[cfblue,line width=.65pt] (1.12,1.84) -- (1.12,1.43);
\draw[cfblue,->,line width=.65pt] (4.02,2.10) -- (4.02,1.44)
 -- (1.12,1.44) -- (1.12,1.11);
\node[text=cfblue,align=center,inner sep=1pt] at (1.12,.71)
 {\textbf{Logged loss}\\$L_{\widehat h}\le U$};
\node[text=cfmuted,align=center,inner sep=1pt] at (4.03,.71)
 {\textbf{Coverage}\\supplied $\nu_{\rm enc}$};
\node[text=cfmuted,font=\scriptsize,inner sep=0pt] at (2.57,.71) {and};
\draw[line] (5.05,.72) -- (5.85,.72);
\node[text=cfink,align=center,inner sep=1pt] at (7.42,.68)
 {\textbf{Deployment report}\\$Q_N=\min\{1,U/\nu_{\rm enc}\}$};
\node[text=cfmuted,font=\scriptsize,inner sep=0pt] at (7.42,.15) {$1-\delta$ confidence};
\draw[cforange,->,dash pattern=on 2pt off 1.7pt,line width=.65pt]
 (7.44,1.12) -- (7.44,1.83);
\end{tikzpicture}%
\\[1pt]
{\footnotesize (a) One batch: learning, feedback and report}
\end{minipage}\hfill
\begin{minipage}[b]{.335\linewidth}
\centering
\begin{tikzpicture}[x=1cm,y=1cm,>={Stealth[length=1.35mm,width=1mm]},
 font=\footnotesize,line cap=round,line join=round]
\input{figures/concept_palette}
\path[use as bounding box] (-2.12,-1.20) rectangle (2.14,2.06);
\begin{scope}[x={(1.24cm,-.29cm)},y={(.49cm,.58cm)},z={(0cm,.32cm)}]
  \def\sectorpatch#1#2#3#4{%
    plot[variable=\a,domain={#1-#2}:{#1+#2},samples=6]
       ({#4*cos(\a)},{#4*sin(\a)},#3)
    -- plot[variable=\a,domain={#1+#2}:{#1-#2},samples=6]
       ({.85*cos(\a)},{.85*sin(\a)},#3) -- cycle}
  \def\sectorside#1#2#3#4{%
    plot[variable=\a,domain={#1-#2}:{#1+#2},samples=6]
       ({#4*cos(\a)},{#4*sin(\a)},0)
    -- plot[variable=\a,domain={#1+#2}:{#1-#2},samples=6]
       ({#4*cos(\a)},{#4*sin(\a)},#3) -- cycle}
  \fill[cffog] plot[variable=\a,domain=0:360,samples=81]
      ({1.12*cos(\a)},{1.12*sin(\a)},0) -- cycle;
  \draw[cfline!70,line width=.40pt] plot[variable=\a,domain=0:360,samples=81]
      ({1.12*cos(\a)},{1.12*sin(\a)},0) -- cycle;
  \draw[cfline,line width=.35pt] (-1.14,0,0)--(1.20,0,0);
  \draw[cfline,line width=.35pt] (0,-1.14,0)--(0,1.12,0);
  \filldraw[draw=cfmuted,fill=cfline!65,line width=.38pt] \sectorside{180}{3.58}{-3}{1.04};
  \filldraw[draw=cfmuted,fill=cfline!75,line width=.38pt]
    ({1.04*cos(183.58)},{1.04*sin(183.58)},0)
    -- ({.85*cos(183.58)},{.85*sin(183.58)},0)
    -- ({.85*cos(183.58)},{.85*sin(183.58)},-3)
    -- ({1.04*cos(183.58)},{1.04*sin(183.58)},-3) -- cycle;
  \filldraw[draw=cfmuted,fill=cfline!50,line width=.38pt] \sectorpatch{180}{3.58}{-3}{1.04};
  \filldraw[draw=cfmuted,fill=cfline!65,line width=.38pt] \sectorside{90}{3.58}{3}{1.04};
  \filldraw[draw=cfmuted,fill=cfline!85,line width=.38pt]
    ({1.04*cos(93.58)},{1.04*sin(93.58)},0)
    -- ({.85*cos(93.58)},{.85*sin(93.58)},0)
    -- ({.85*cos(93.58)},{.85*sin(93.58)},3)
    -- ({1.04*cos(93.58)},{1.04*sin(93.58)},3) -- cycle;
  \filldraw[draw=cfmuted,fill=cfline!40,line width=.38pt] \sectorpatch{90}{3.58}{3}{1.04};
  \draw[cfblue,line width=1.2pt,->] (1,0,0)--(.1353,0,0);
  \fill[cfink] (0,0,0) circle[radius=.025cm];
  \node[cfmuted,anchor=north east,inner sep=1pt] at (0,0,0) {$0$};
  \draw[cforange,line width=1.05pt,->]
    plot[variable=\a,domain=0:237.29578,samples=64]
     ({cos(\a)},{sin(\a)},0);
  \filldraw[draw=cfink,fill=white,line width=.68pt] (1,0,0) circle[radius=.058cm];
  \node[anchor=south,cfink,inner sep=2pt] at (0,1,3) {$A\;(+3)$};
  \node[anchor=north,cfink,inner sep=1.8pt] at (-.91,0,-3.15) {$B\;(-3)$};
  \node[cfblue,anchor=north east,inner sep=1pt,font=\scriptsize\sffamily]
    at (.81,-.13,0) {expert ray};
  \node[cforange,anchor=east,inner sep=1pt,font=\scriptsize\sffamily]
    at (-.37,1.26,0) {replacement angles};
  \node[cfmuted,anchor=west,xshift=3pt,inner sep=1pt,font=\scriptsize\sffamily] at (1,0,0) {start};
\end{scope}
\end{tikzpicture}%
\\[1pt]
{\footnotesize \rev{(b) Why coverage is an input}}
\end{minipage}
\caption{Learning and reporting from expert episodes. (a) The fitted pair defines the replacement feedback. The batch gives the upper bound $U$ on its mean logged warning loss. This bound and the supplied coverage coefficient $\nuenc$ give the deployment report $Q_N$. The dashed link depicts this guarantee. (b) \ifredesigned The expert keeps its initial angle. The orange arc shows the angles swept by the replacement. Height gives the radial drift difference $x^\top(f_1-f_0)/\|x\|^2$, zero on the expert rays, $+3$ on plateau $A$ and $-3$ on plateau $B$\else The expert moves toward the origin along the logged rays. The replacement rotates through sectors $A$ and $B$, where two plants can differ despite identical expert records\fi\ (Proposition~\ref{prop:nonid-traj}).}
\label{fig:pipeline}
\end{figure}

\paragraph{Contributions.}
Comparing the CLF-QP action with the expert's action shows that every decrease violation triggers a warning above a known threshold (Lemma~\ref{lem:detect}). This gives a violation bound at logged states (Proposition~\ref{prop:logged}). Theorem~\ref{thm:bridge} transfers the logged warning bound to deployment using $\nuenc$. Propositions~\ref{prop:nonid} and~\ref{prop:nonid-traj} identify settings in which this coefficient requires information beyond passive records.

To compute the logged warning bound on the training batch, we consider parametric classes, smooth reproducing-kernel Hilbert space (RKHS) classes and a convex program with one constraint per episode (Theorems~\ref{thm:stat} and~\ref{thm:scenario}, Proposition~\ref{prop:rkhs}). We also account for numerical optimization error and give conditions for meeting a target deployment risk (Lemma~\ref{lem:optgap}, Theorem~\ref{thm:useful}). Propositions~\ref{prop:noise} and~\ref{prop:noise-sym} extend the bound to bounded and to sign-symmetric derivative error. With a logged-state density bound and a regular decrease residual, a certificate sublevel set satisfying the stated containment conditions is forward invariant. On that set the certificate decreases outside a ball of radius $O(U^{1/n})$, where $U$ bounds the population warning loss and $n$ is the state dimension (Propositions~\ref{prop:source-geometry} and~\ref{prop:radius}).

To test the episode rate, we construct a realizable family. Theorem~\ref{thm:lower} gives a lower bound for every learner using the prescribed synthesis rule. Algorithm~\ref{alg:main} attains the same order of worst-case expected deployment risk in the number of episodes, predictor coefficients and inverse coverage (Proposition~\ref{prop:alg1}). On this family, the worst-case expected uniform drift-estimation error stays bounded away from zero.

A valid logged warning bound gives a sound report under regularity, containment and coverage. Sufficient conditions for a small report also require an in-class certificate with an expert decrease margin at the records and a predictor accurate in the harmful direction (Assumption~\ref{ass:witness} and Section~\ref{sec:theory}).

\section{Related work}
\label{sec:related}

\paragraph{Trajectory certificates and replacement control.}
\citet{boffi2021learning} bound the probability that a learned certificate fails on a fresh trajectory of the same system. Their geometric conditions also imply regional stability. \citet{zhang2022adversarially} treat perturbed dynamics under incremental stability. With a known Lipschitz bound, \citet{tacchi2025robustly} use fixed state--derivative data to certify a region of attraction for compatible vector fields. Here the expert and its replacement induce different vector fields on the same plant. The question is what the expert's trajectories can certify about the replacement's.

\paragraph{Learning feedback and certificates.}
Joint synthesis methods use queryable demonstrators \citep{ravanbakhsh2019learning}, learner--falsifier loops \citep{chang2019neural}, or verification of state or output feedback \citep{dai2021lyapunov,yang2024lyapunov,dawson2022robust}. For known discrete-time dynamics, \citet{ledesma2026structured} enlarge a verified region of attraction with a fixed neural controller and certificate. With unknown dynamics, \citet{wang2024scenario} use sampled trajectories to synthesize feedback for switched linear systems under arbitrary switching. For polynomial plants, \citet{huang2026density} use bounded-noise data to find a common feedback. A density function proves that, for each compatible plant, almost every initial state converges to the origin.

Offline methods also learn models with Lyapunov terminal costs \citep{mittal2020neural}, contraction policies \citep{rezazadeh2022contraction}, or models, controllers and certificates jointly \citep{min2023inherent}. Spatial model-error bounds support verification on the true plant \citep{zhou2022neural}. Other methods target the model accuracy that feedback design requires \citep{singh2021stabilizable,dean2020sample,taylor2021towards}. On a simulated Segway, \citet{taylor2019episodic} learn the model error in a CLF constraint through successive control episodes. We estimate its harmful component and the expert's decrease deficit from one fixed batch.

\paragraph{Demonstrations and deployment shift.}
DAgger queries the expert at learner-induced states \citep{ross2011reduction}. With fixed demonstrations, \citet[Theorem~4.3]{tu2022stability} bound cumulative action error on trajectories of a stability-constrained clone. Under contraction their expected imitation loss scales as $\sqrt{q/m}$ for $q$ policy parameters and $m$ expert trajectories. TaSIL uses incremental input-to-state stability to control trajectory deviations \citep{pfrommer2022tasil}. \citet{xie2026output} learn an output-feedback surrogate and a Lyapunov candidate from expert trajectories, then assess practical stability on fresh closed-loop reactor simulations. Our bound uses encounter coverage to control the probability of a decrease violation on a replacement trajectory.

\paragraph{Coverage and statistical tools.}
Concentrability and policy coverage govern offline transfer \citep{munos2008finite,chen2019information,rashidinejad2021bridging}. Restricted coverage coefficients test the Bellman or model errors relevant to a function class \citep{xie2021bellman,uehara2022pessimistic}. Our coefficient compares the mean maximum warning along replacement trajectories with the mean logged warning loss. Time regularity can relate this maximum to an occupation average (Appendix~\ref{app:bridge-occ}). Proposition~\ref{prop:nonid} explains why expert records alone can leave the coefficient undetermined. Low-loss bounds \citep{srebro2010smoothness} and convex scenario theory \citep{calafiore2006scenario,campi2008exact} control the logged loss. Our independent samples are episodes from one expert on one plant. PAC-Bayes control also considers sampling across environments \citep{majumdar2021pacbayes,ren2021generalization}.

\section{Learning framework}
\label{sec:setup}

\subsection{Expert records and the deployment event}
Consider $\dot x=\fstar(x)+g(x)u$ with state $x\in\R^n$, input $u\in\R^{m_u}$, unknown drift $\fstar$ and known input map $g$. A fixed expert feedback $\uE$ generates a batch $S=(E_1,\ldots,E_N)$ of $N$ independent episodes from the same logging law. In the common-reset setting, their initial states satisfy $\xi_i\sim D$. Each episode contains finitely many exact records $(x_{ij},u_{ij},\dot x_{ij})$. A fixed recording rule chooses them using only that episode's trajectory. The learner reconstructs $y_{ij}=\dot x_{ij}-g(x_{ij})u_{ij}=\fstar(x_{ij})$ at these states. It receives no additional plant queries or off-record expert actions. Records within an episode may be dependent. We count one episode as one sample.

Each candidate $h=(V,F)\in\mathcal V\times\mathcal F$ consists of a certificate and a drift predictor. The synthesis rule assigns it feedback $\pi_h$. Write $\hhat=(\Vhat,\Fhat)$ for the fitted pair. Write $\phi_t^h(\xi)$ for the trajectory of $\dot x=\fstar(x)+g(x)\pi_h(x)$ from $\xi$. Even for a known plant, this trajectory coincides with the expert's from the same start exactly when $g(x)(\pi_h(x)-\uE(x))=0$ along the expert path, by uniqueness of solutions. With the same reset law, this condition also gives the same trajectory law. For a prescribed decay rate $\lambda>0$, the \emph{decrease residual} is
\[
R_h(x)=\nabla V(x)^\top[\fstar(x)+g(x)\pi_h(x)]+\lambda V(x).
\]
A positive residual means the replacement feedback falls short of the prescribed rate at $x$. Over a fixed horizon $T>0$, the learning target is
\begin{equation}
\label{eq:err}
\err(h)=\Prob_{\xi\sim D}\!\left\{\exists t\in[0,T]:R_h(\phi_t^h(\xi))>0\right\}.
\end{equation}
Each start contributes one outcome to \eqref{eq:err}. A transient violation counts even if the trajectory later settles. We call this probability the \emph{deployment risk} of the pair. The learner returns a number $Q_N$ as its deployment-risk \emph{report}. The report is \emph{sound} at level $\delta$ if the true risk of the fitted pair is at most $Q_N$ with probability at least $1-\delta$ over the training batch.

We specify the plant, expert and learning classes on a ball around the equilibrium. Vector norms are Euclidean, matrix norms are induced unless marked $\|\cdot\|_F$ (Frobenius), and $B_R=\{x:\|x\|<R\}$.

\begin{assumption}[Plant and expert]
\label{ass:reg}
On a ball $\Omega=B_R$ containing $\operatorname{supp}(D)\subseteq B_{R_0}$, the drift $\fstar$ and expert field $F_E=\fstar+g\uE$ are Lipschitz and vanish at the origin; $g$ is bounded and Lipschitz. For fixed positive caps $U_j,C_j$, the expert satisfies $|\uE{}_{,j}(x)|\le\min\{U_j,C_j\|x\|\}$.
\end{assumption}

\begin{assumption}[Certificate and predictor classes]
\label{ass:classes}
The classes are fixed before sampling and have uniform regularity bounds.
Each $V\in\mathcal V$ has a Lipschitz Hessian, $V(0)=0$, $\nabla V(0)=0$, and $\alpha\|x\|^2\le V(x)\le\bar\alpha\|x\|^2$ for fixed $0<\alpha\le\bar\alpha$.
Each $F\in\mathcal F$ has a bounded, Lipschitz derivative and satisfies $F(0)=0$.
\end{assumption}
\rev{A certificate, a predictor or a pair is \emph{admissible} if it belongs to these classes.} The uniform lower bound on $V$ excludes certificates that shrink to zero. The origin conditions make normalized directional errors well behaved near the equilibrium. The uniform derivative bounds used in the proofs are collected in Appendix~\ref{app:notation}.

We treat bounded Lipschitz-parametric classes, including smooth neural classes with enforced positivity and origin constraints (Proposition~\ref{prop:neural-class}), and smooth RKHS balls (Appendix~\ref{app:rkhs}). A finite certificate library with affine predictors gives the convex training problem in Section~\ref{sec:theory}.

\subsection{Feedback synthesis}
With $r=\|x\|>0$ and $\mathcal U(x)=\{u:|u_j|\le\min(U_j,C_jr)\}$, $\pi_h(x)$ is the $u$ component of the optimizer of
\begin{equation}
\label{eq:qp}
\begin{aligned}
\underset{u\in\mathcal U(x),\ t\ge0}{\operatorname{minimize}}\quad &\frac{\|u\|^2}{2r^2}+\frac{\rho t^2}{2}\\
\text{subject to}\quad &\frac{\nabla V(x)^\top(F(x)+g(x)u)+\lambda V(x)}{r^2}+m\le t .
\end{aligned}
\end{equation}
Set $\pi_h(0)=0$. This normalized soft CLF-QP \citep{ames2014rapidly} seeks modeled decrease with margin $m>0$ under the actuator caps. The weight $\rho>0$ penalizes slack. \rev{Slack $t$ keeps the program feasible for every pair. To certify decrease on the true plant, we will compare this action with the expert's. A pair is \emph{selectable} if the learner can return it. For coverage, declare an \emph{eligible} class before sampling whose deployment paths exist in $\Omega$ through $T$ (Assumption~\ref{ass:ec}). This class may consist of the possible outputs.}

\begin{assumption}[QP design and containment]
\label{ass:design}
Write $C=\|(C_1,\ldots,C_{m_u})\|$ and choose $C/\sqrt\rho<m$. All expert and selectable replacement trajectories from $\operatorname{supp}(D)$ remain in the interior of $\Omega$ on $[0,T]$.
\end{assumption}
The design inequality keeps the warning threshold $\theta$ defined below above $3m/4$. The containment requirement may be established by a uniform growth bound or a sharper system-specific bound. For example, $R_0e^{(L_f+GC)T}<R$ suffices, with $L_f$ a Lipschitz constant of $\fstar$ and $G$ a bound on $\|g\|$. Under these assumptions the QP has a unique optimizer and induces a Lipschitz feedback with a well-defined flow (Lemma~\ref{lem:qp-wellposed}).

\subsection{A directional warning}
\label{sec:method}
The QP uses the fitted drift $F$. To see how this affects decrease on the true plant, decompose the normalized residual at $x\ne0$ as
\[
\frac{R_h(x)}{\|x\|^2}
=
\underbrace{\frac{\nabla V(x)^\top[F(x)+g(x)\pi_h(x)]+\lambda V(x)}{\|x\|^2}}_{\text{predicted decrease residual}}
+
\underbrace{\frac{\nabla V(x)^\top(\fstar(x)-F(x))}{\|x\|^2}}_{d_h(x)}.
\]
The common input term cancels. Thus $d_h(x)>0$ means that the QP underestimates the true residual. The expert score $\qE(V,x)=(\nabla V(x)^\top F_E(x)+\lambda V(x))/\|x\|^2$ measures decrease under the expert at that same state. Write $[z]_+=\max\{z,0\}$. The warning adds the expert's shortfall from the margin $m$ to the harmful model error.
\begin{equation}
\label{eq:hazard}
\haz_h(x)=b_V(x)+[d_h(x)]_+,\qquad b_V(x)=[\qE(V,x)+m]_+ .
\end{equation}
Set all scores to zero at the origin. A record gives both $F_E(x)=\dot x$ and $\fstar(x)=y$, so it determines the warning in \eqref{eq:hazard} for any candidate pair.

Since the expert action satisfies the QP's input constraints, Lemma~\ref{lem:detect} can use it to bound the optimal slack $t^\star$. For $\theta=m-C^2/(4\rho m)>0$, the comparison gives $t^\star+d_h(x)\le m$ whenever $\haz_h(x)\le\theta$. The QP constraint then implies $R_h(x)\le0$. Thus every decrease violation has a warning above $\theta$. Appendix~\ref{app:qp} derives the threshold.

\paragraph{A bounded loss.}
Write $\clip(z,\ell,u)=\min\{u,\max\{\ell,z\}\}$ for clipping to an interval $[\ell,u]$. Choose thresholds $0\le a<b<\theta$ before sampling. Convenient defaults are $a=\theta/4$ and $b=\theta/2$. The following ramps map warnings to scores in $[0,1]$:
\[
\psilo(s)=\clip\!\left(\frac{s-a}{b-a},0,1\right)^2,
\qquad
\psihi(s)=\clip\!\left(\frac{s-b}{\theta-b},0,1\right)^2.
\]
We use the lower ramp $\psilo$ on logged states and the upper ramp $\psihi$ on deployment trajectories. The logged score reaches one at $b$. The deployment score reaches one at $\theta$, so every decrease violation receives the maximum score. To detect a violation at any record in an expert episode, we use its largest recorded score, $H_h(E)=\max_j\psilo(\haz_h(x_j))$. \rev{The population and empirical \emph{warning losses} of the pair $h$} are $L_h=\Ex_E H_h(E)$ and $\Hhat_h=N^{-1}\sum_{i=1}^N H_h(E_i)$. \rev{We call the law of logged episodes the \emph{source} and an upper bound on $L_h$ a \emph{source-loss bound}.}
Empty episodes have loss zero. The square root of the episode loss is a maximum of clipped linear ramps. Its Lipschitz dependence on the warnings enters the parametric bound in Theorem~\ref{thm:stat}. Figure~\ref{fig:warning} shows the thresholds.

\rev{\paragraph{Logged-state certification.}
A record determines the true residual of any feedback $\pi$ at its recorded state:
$R^\pi_V(x)=\nabla V(x)^\top[\dot x+g(x)(\pi(x)-\uE(x))]+\lambda V(x)$. For the learned feedback, $R^{\pi_h}_V=R_h$.
\begin{rprop}[Logged-state guarantees]
\label{prop:logged}
Let $E$ denote a fresh episode of the logging law, with records $x_j$.

\textup{(a)} Under Assumptions~\ref{ass:reg}--\ref{ass:design}, every admissible pair satisfies $\Prob_E\{\exists j:R_h(x_j)>0\}\le L_h$.

\textup{(b)} For a fixed $(V,\pi)$, draw $M$ independent episodes from the logging law, independently of the data used to choose the pair. Let $k$ count episodes containing a record with $R^\pi_V>0$. With probability at least $1-\delta$ over these episodes, $\Prob_E\{\exists j:R^\pi_V(x_j)>0\}\le\bar p(k,M,\delta)$, the one-sided Clopper--Pearson bound; $\bar p(0,M,\delta)\le\log(1/\delta)/M$.
\end{rprop}
A same-batch bound on $L_h$, such as Theorem~\ref{thm:scenario}, makes part (a) a statistical guarantee for the fitted pair. Part (b) also applies to a fixed cloned policy: zero events in $512$ held-out episodes give an upper bound of approximately $0.0058$ at $\delta=0.05$. Both bounds concern recorded states in a fresh expert episode (Appendix~\ref{app:rev-logged}).}

\subsection{Encounter coverage}
For a fixed pair whose deployment trajectories remain in $\Omega$ through $T$, let $S_h(\xi)=\sup_{t\in[0,T]}\psihi(\haz_h(\phi_t^h(\xi)))$ \rev{be its \emph{path score} from the initial state $\xi$}. The episode loss takes a maximum over expert records. The path score takes a maximum over the replacement trajectory. Assumption~\ref{ass:ec} relates their means.
\begin{assumption}[Encounter coverage]
\label{ass:ec}
For every pair in the eligible class, the supplied coverage lower bound $\nuenc\in(0,1]$ satisfies
\begin{equation}
\label{eq:ec}
\Ex_{\xi\sim D} S_h(\xi)\ \le\ \frac{L_h}{\nuenc} .
\end{equation}
\end{assumption}
Thus expert logs must carry at least a $\nuenc$ fraction of the mean deployed path score. If expert and deployment resets have different laws, $L_h$ uses the logging law and the path score uses the deployment law (Appendix~\ref{app:reset-excitation}). Regularity and containment must hold for the respective laws. Can the expert records themselves certify this comparison?

\begin{rprop}[Coverage from passive data]
\label{prop:nonid}
For every $w\in(0,\tfrac12)$ there are two problem instances with the same classes, QP and initial law, both satisfying Assumptions~\ref{ass:reg}--\ref{ass:design} and~\ref{ass:witness}. Their batches have the same distribution for every $N$. For the output $\hhat(S)$ of any possibly randomized learner in the declared classes, the following statements hold.
(a) Call a coefficient estimate $\widehat\nu(S)\in[0,1]$ computed from the batch valid if $\widehat\nu(S)=0$ or $\Ex_{\xi\sim D}S_{\hhat(S)}(\xi)\le L_{\hhat(S)}/\widehat\nu(S)$. If it is valid with probability at least $1-\delta$ in each instance, then $\Prob\{\widehat\nu(S)>0\}\le2\delta$.
(b) If a report $Q(S)\in[0,1]$ satisfies $\Prob\{\err(\hhat(S))>Q(S)\}\le\delta$ in each instance, then $\Prob\{Q(S)<w\}\le2\delta$.
\end{rprop}
Appendix~\ref{app:rev-nonid} proves this result for terminal records. Proposition~\ref{prop:nonid-traj} shows why even complete expert trajectories can leave the risk undetermined. The two plants agree at every state visited by the expert. The replacement feedback reaches sectors where their drifts differ (Figure~\ref{fig:pipeline}b). Each plant admits a pair that meets the required decrease, but any fixed pair in the prescribed architecture violates it in at least one plant. For any learner in these classes, the worst-case expected deployment risk is at least $1/2$ for every $N$.

\paragraph{Sources of coverage.}
In Appendix~\ref{app:lower}, the known relative probability $\eta$ of informative resets gives $\nuenc=\eta/(1+\eta)$ before fitting (Lemma~\ref{lem:lb-admissible}). Appendix~\ref{app:reset-excitation} relates coverage to reset excitation. Appendix~\ref{app:bridge} gives conditions using trajectory occupation or simultaneous logged-loss bounds. For a selected pair, a model-based proof that a warning sublevel set is forward invariant can establish coverage one (Proposition~\ref{prop:warning-barrier-transfer}).

A separate option is to test the replacement directly. Fix the pair and test $M$ independent starts from $D$ through $T$. With zero violations the one-sided upper bound is $1-\delta^{1/M}$. At $95\%$ confidence, $59$ is the smallest $M$ giving a bound below $5\%$. This calculation presumes the test detects the event in \eqref{eq:err}.

\section{Generalization guarantees}
\label{sec:theory}

How can an upper bound computed from expert episodes certify a controller that has never been deployed? Theorem~\ref{thm:bridge} separates the statistical input, an upper bound on logged warning loss, from the coverage input that transfers it to new trajectories. Fix a failure probability $\delta\in(0,1)$.

\begin{theorem}[Deployment risk]
\label{thm:bridge}
Under Assumptions~\ref{ass:reg}--\ref{ass:ec}, every eligible, selectable $h$ satisfies $\err(h)\le\min\{1,L_h/\nuenc\}$. Suppose that, with probability at least $1-\delta$ over the training batch, the source-loss bounds $L_h\le U_h$ hold simultaneously for the candidates among which the learner selects on that batch. Then any eligible pair $\hhat$ selected from those candidates has the sound report $Q_N=\min\{1,U_{\hhat}/\nuenc\}$ with $\Prob_{\mathrm{batch}}\{\err(\hhat)>Q_N\}\le\delta$.
On this confidence event, initial states with $D$-probability at least $1-Q_N$ satisfy $\Vhat(\phi_t^{\hhat}(\xi))\le e^{-\lambda t}\Vhat(\xi)$ throughout $[0,T]$.
\end{theorem}

A decrease violation gives a path score of one. The coverage assumption then relates the mean path score to the logged warning loss. Thus on the training confidence event,
\[
\err(\hhat)
\;\le\; \Ex_{\xi\sim D} S_{\hhat}(\xi)
\;\le\; \frac{L_{\hhat}}{\nuenc}
\;\le\; \frac{U_{\hhat}}{\nuenc}.
\]
On these starts the quadratic bounds on $\Vhat$ give $\|\phi_t^{\hhat}(\xi)\|\le\sqrt{\bar\alpha/\alpha}\,e^{-\lambda t/2}\|\xi\|$ throughout $[0,T]$. Thus the report bounds the fraction of starts on which the certificate can fail to guarantee this decay. The confidence level concerns repeated training batches. Simultaneous source bounds permit selection and reporting from the same batch.

For example, suppose the procedure gives a $95\%$ source upper bound $U_{\hhat}=0.02$ and the logging design guarantees $\nuenc=0.5$. Then $Q_N=0.04$. At $95\%$ confidence, at least $96\%$ of fresh starts satisfy the prescribed decrease throughout the horizon. A deployment tolerance $\epsilon$ is certified when $U_{\hhat}\le \epsilon\nuenc$. The probability of certifying that tolerance on a batch whose fitted pair exceeds it is at most $\delta$.

\paragraph{Parametric and kernel classes.}
To supply the source bound, first consider a parametric class. Set $r_{h_\vartheta}=\sqrt{H_{h_\vartheta}}$, where $\|\vartheta\|\le R_H$ in $\R^q$. Suppose $\sup_E|r_{h_\vartheta}(E)-r_{h_{\vartheta'}}(E)|\le A_H\|\vartheta-\vartheta'\|$ and set $B=2A_HR_H$. Deployment reports below use Theorem~\ref{thm:bridge}.

\begin{theorem}[Parametric learning]
\label{thm:stat}
Under this Lipschitz condition on the root loss, define $\Gamma_N=[8+4q\log(1+B\sqrt N)+4\log(1/\delta)]/N$. With probability at least $1-\delta$, simultaneously over the parametric class,
\begin{equation}
\label{eq:parametric}
L_h\le U_h:=\min\!\left\{1,\left(\sqrt{\Hhat_h}+\sqrt{\Gamma_N}\right)^2\right\}.
\end{equation}

For the corresponding deployment report, assume the fit's empirical loss is within $\tau$ of the class minimum. Fix a comparator of population loss $\ell$. Write $\ell_\tau=\ell+\tau$ and $\mathcal C_N=1+q\log(1+B\sqrt N)+\log(1/(\delta\beta))$ for $\beta\in(0,1)$. With probability at least $1-\delta-\beta$, the report is sound and
\begin{equation}
\label{eq:parametric-comparator}
Q_N\le \min\!\left\{1,\,
\frac{\ell_\tau+8(\ell_\tau\mathcal C_N/N)^{1/2}+16\,\mathcal C_N/N}{\nuenc}\right\}.
\end{equation}
\end{theorem}

With a zero-loss comparator and exact fitting, the report has order $\widetilde O(q/(\nuenc N))$. Appendix~\ref{app:stat} gives the binomial relative-entropy inversion and the approximation-sensitive proof. For smooth RKHS balls, Proposition~\ref{prop:rkhs} gives a bound that tightens with empirical loss. At zero empirical loss it has order $\widetilde O((C_r^2+\log(1/\delta))/(\nuenc N))$, where $C_r$ depends on the norm and feature bounds and a uniform bound on records per episode. Table~\ref{tab:classes} compares all four classes, including the finite-rank and smooth parametric cases.

\paragraph{When useful reports are possible.}
When can the comparator loss be zero? The warning has two terms. The following condition eliminates the expert's decrease deficit on the logged states.
\begin{assumption}[Expert decrease witness]
\label{ass:witness}
There exists $V_\star\in\mathcal V$ such that $\qE(V_\star,x)\le-m$ at every nonzero recorded state of a population episode, almost surely.
\end{assumption}
Theorem~\ref{thm:bridge} gives a sound report even without this witness. Under Assumption~\ref{ass:witness}, only the directional model error remains. An admissible predictor $F_c$ with $d_{(V_\star,F_c)}\le a$ on those states almost surely gives zero comparator loss, even with large full-vector error. A witness inequality that holds throughout the expert's region gives a regional exponential Lyapunov condition.

\paragraph{Fitting a finite certificate library.}
Suppose $\mathcal V=\{V_1,\ldots,V_K\}$ is a fixed certificate library and $F_W$ is affine in $p$ coefficients $W$, constrained by $\|W\|\le R_F$ with $R_F>0$. Fix both the basis and the library before sampling. Coverage must hold for every possible output. For each $k$, $G_k(W;E)=\max_j\haz_{(V_k,F_W)}(x_j)$ is convex in $W$ (zero for an empty episode). For each candidate solve the two objectives in lexicographic order,
\begin{equation}
\label{eq:scenario}
\underset{\|W\|\le R_F,\ \sigma\ge0}{\operatorname{lex\,min}}\ (\sigma,\|W\|^2)
\quad\text{subject to}\quad G_k(W;E_i)\le a+\sigma,\quad i=1,\ldots,N .
\end{equation}
First minimize the training slack $\sigma$, then select the unique minimum-norm predictor at that slack. The deployment QP in \eqref{eq:qp} uses its own slack $t$. Write $b_{k,ij}=b_{V_k}(x_{ij})$ and $d_{k,ij}(W)=d_{(V_k,F_W)}(x_{ij})$. Each record constraint is equivalent to two affine inequalities: $b_{k,ij}\le a+\sigma$ and $d_{k,ij}(W)\le a+\sigma-b_{k,ij}$. The first bounds the expert deficit and the second the directional drift error. Sufficient slack ensures feasibility.

\begin{samepage}
\begin{theorem}[Scenario bound]
\label{thm:scenario}
Let $(W_k,\sigma_k)$ be the exact solutions of \eqref{eq:scenario}. For $N>p$, define the one-sided binomial tail cutoff $q_N\in(0,1)$ by
\begin{equation}
\label{eq:binomial}
\sum_{j=0}^{p}\binom Nj q_N^j(1-q_N)^{N-j}=\delta/K,
\qquad c_k=\clip\!\left(\frac{\sigma_k}{b-a},0,1\right)^2 .
\end{equation}
For $N\le p$, set $q_N=1$. With probability at least $1-\delta$, all $K$ fitted pairs satisfy $L_{(V_k,F_{W_k})}\le U_k:=c_k+(1-c_k)q_N$. Selecting $k$ to minimize $U_k$ is valid on the same event. With zero selected slack, the resulting report obeys $Q_N=\min\{1,q_N/\nuenc\}=O((p+\log(K/\delta))/(\nuenc N))$.
\end{theorem}
\end{samepage}

The scenario program has $p$ coefficients and one slack. The statistical cost of selecting among $K$ certificates grows as $\log K$, while the full fit solves $K$ programs. Appendix~\ref{app:stat} applies the scenario theorem of \citet{campi2008exact} and treats numerical optimization error. Nonconvex joint training can instead use Theorem~\ref{thm:stat}.

\rev{\paragraph{Training onset.}
Fix a training onset $\atr\in[0,a]$ before sampling and impose $G_k(W;E_i)\le\atr+\sigma$. Theorem~\ref{thm:scenario} then uses the same $q_N$, with effective slack $[\sigma_k-(a-\atr)]_+$ in $c_k$ (Proposition~\ref{prop:onset}). The difference $a-\atr$ is the training margin. Our default is $\atr=0$. Section~\ref{sec:exp} compares the onsets.}

\begin{algorithm}[t]
\caption{One-batch certificate learning, feedback synthesis, and reporting}
\label{alg:main}
\footnotesize
\textit{Inputs:} Expert episodes $S$, fixed $\{V_k\}_{k=1}^K$ and $\{F_W:\|W\|\le R_F\}$, known $g$, QP design~\eqref{eq:qp}, $0\le a<b<\theta$, \rev{a training onset $\atr\in[0,a]$ (default $0$),} and $\delta,\epsilon\in(0,1)$.\par
\textit{Coverage input for Step 4:} A lower bound $\nuenc\in(0,1]$ satisfying Assumption~\ref{ass:ec} for all selectable pairs. Use \emph{unavailable} if no such bound is established.
\begin{enumerate}[leftmargin=1.5em,itemsep=0pt,topsep=1.5pt,parsep=0pt]
\item \textbf{Fit.} Reconstruct $y_{ij}=\dot x_{ij}-g(x_{ij})u_{ij}$. For each $k$, solve the two-stage program~\eqref{eq:scenario}\rev{, with $\atr$ in place of $a$ in its constraints,} exactly to obtain $(\sigma_k,W_k)$.
\item \textbf{Bound.} Compute $q_N$ by \eqref{eq:binomial} if $N>p$, or set $q_N=1$. For every $k$, set $c_k=\clip(\rev{(\sigma_k+\atr-a)}/(b-a),0,1)^2$ and $U_k=q_N+(1-q_N)c_k$.
\item \textbf{Select.} Choose $k_\star$ by lexicographic order on $(\sigma_k,\|W_k\|^2,k)$. Set $\hhat=(V_{k_\star},F_{W_{k_\star}})$, $U=U_{k_\star}$, and synthesize $\pi_{\hhat}$ by \eqref{eq:qp}, with $\pi_{\hhat}(0)=0$.
\item \textbf{Report deployment risk.} Set $Q_N=\min\{1,U/\nuenc\}$ when the coverage input is a lower bound. Set $Q_N=1$ when it is unavailable. Set $\PASS=\ind\{Q_N\le\epsilon\}$.
\end{enumerate}
\textit{Return on every batch:} $(\hhat,\pi_{\hhat},U,Q_N,\PASS)$. Numerical fits use the correction or conservative report \rev{of Appendix~\ref{app:stat}}.
\end{algorithm}

\paragraph{Episode budget.}
\rev{The $K$ programs can be solved independently. Appendix~\ref{app:optgap} gives a screening rule and the correction \eqref{eq:numerical-scenario-report} for a numerical predictor (Lemma~\ref{lem:optgap}).}
A fixed comparator with $G_k(W;E)\le a$ almost surely ensures zero effective slack. In that case $N\ge2[p+\log(K/\delta)]/(\epsilon\nuenc)$ suffices for the exact fit to report $Q_N\le\epsilon$ almost surely. Thus halving the target risk doubles this sufficient episode budget at fixed confidence and coverage. With positive effective slack, the source bound includes $c_k$. Appendix~\ref{app:pass} gives the exact passing criterion and the parametric counterpart (Theorem~\ref{thm:useful}).

\paragraph{State dimension.}
The same logged loss bound $U$ also controls where decrease can fail. Proposition~\ref{prop:radius} uses a lower bound on logged-state density, a residual regularity bound and a contained certificate sublevel set. On the certified set, $\Vhat$ decreases outside a ball of radius $r_{\mathrm{bad}}=O(U^{1/n})$ when the geometric constants are fixed. The exponent comes from the volume of an $n$-dimensional ball. Dimension can also enter the risk bound through the predictor size, library or coverage. For example, the reset design of Appendix~\ref{app:reset-excitation} depends on the logging probability of a ball. At zero effective slack and fixed constants, halving the sufficient radius multiplies the episode budget by $2^n$, fourfold in dimension two and $256$-fold in dimension eight (Figure~\ref{fig:ball}). Appendix~\ref{app:rev-radius} gives the constants and the conditions for invariance.

\paragraph{Sharp sample and coverage dependence.}
\rev{Can a different learner improve the episode rate within the same synthesis architecture? The next family has a stable expert and a realizable drift class, yet infrequent informative episodes limit every learner.}

\begin{theorem}[Minimax rate]
\label{thm:lower}
For every fixed $T>0$, $d\ge1$, and $\nu_0\in(0,1/2]$, there is a realizable family $\mathfrak P$ in dimension $n\ge2d+1$ satisfying the preceding system assumptions and uniform coverage at least $\nu_0$. It uses one terminal action-and-derivative record per episode and the declared $d$-parameter predictor class with the QP \eqref{eq:qp}. For $N+1>d/\nu_0$, universal constants $c_1,c_2>0$ satisfy
\begin{equation}
\label{eq:minimax}
c_1\frac{d}{\nu_0(N+1)}\ \le\
\inf_{\mathcal A}\sup_{P\in\mathfrak P}\Ex_{S,\mathcal A}\,\err(\mathcal A(S))
\ \le\ c_2\frac{d}{\nu_0(N+1)} .
\end{equation}
The infimum ranges over randomized learners returning pairs in these classes through the prescribed QP. The same family retains a constant lower bound on the worst-case expected uniform drift-estimation error.
\end{theorem}

In the construction, rare informative records reveal drift choices that affect deployment. Appendix~\ref{app:lower} gives the information available to the learner and the admissible outputs. It also gives a lower bound on the sample size needed for a sound report to pass a tolerance. The architecture matters. Under unrestricted feedback, $u=-3x$ stabilizes all members of the family. The match concerns the dependence of expected risk on sample size, predictor coefficients and coverage. This expected-risk comparison does not match the library penalty $\log K$ or the confidence term in Theorem~\ref{thm:scenario}.

On this family, Algorithm~\ref{alg:main} with the single certificate $V_1$ achieves expected risk at most $d/[\nu_0(N+1)]$ (Proposition~\ref{prop:alg1}). The same proposition gives the $1-\delta$ confidence report $Q_N=\min\{1,q_N/\nu_0\}$ using the coverage proved in Lemma~\ref{lem:lb-admissible}. For instance, $d=4$, $\nu_0=1/2$ and $N=1000$ give $Q_N\approx0.0183$ at $95\%$ confidence (Figure~\ref{fig:rate}).

\section{Experiments}
\label{sec:exp}

On pendulum and cart-pole, model-based learners receive the input map and kinematic equations and fit the unknown accelerations from expert records. We compare the controllers on the simulated plants. A deployment has a detected decrease violation if $R_h(x)/\|x\|^2>10^{-8}$ at any nonzero state on the test grid. Appendix~\ref{app:rev-discussion} adds a six-state quadrotor.

\paragraph{Directional error and deployment.}
In the \emph{paired controller comparison}, all methods use the same training batches and test starts. The scenario fit (OURS-scenario) uses Algorithm~\ref{alg:main} at training onset $\atr=a$. MSE-ID+QP fits the same predictor class by squared error and uses the same certificate library and QP. At $N=1024$, OURS-scenario has larger full-vector errors but smaller harmful directional errors on both plants (Appendix~\ref{app:aws-campaign}). It has zero detections in $384$ starts per plant, compared with $48.18\%$ on pendulum and $30.47\%$ on cart-pole for MSE-ID+QP. A larger test of the cart-pole fits detects $10$, $35$ and $21$ violations per $4096$ starts (Appendix~\ref{app:rev-saved}). Ridge cloning also gives zero detections on the paired tests with linear experts and uses less effort and settles faster on cart-pole. On the quadrotor, cloning has none and Algorithm~\ref{alg:main} has $3$ in $49{,}152$ at best.

At $N=128$ on cart-pole, OURS-scenario has $144/384$ detections, compared with $21/384$ for OURS-ERM. This empirical risk minimizer averages the squared maximum warning over episodes. A zero scenario slack still allows warnings up to the training onset, whereas a zero mean of squared warnings forces every training warning to vanish. At zero objective it agrees with Algorithm~\ref{alg:main} at $\atr=0$ under the same tie rule (Appendix~\ref{app:rev-onset}).

\paragraph{Logging and expert comparison.}
We next vary the expert and its reset distribution while holding the deployment law fixed. Designed logging places more mass near the origin on pendulum and expands the cart-pole reset ellipsoid. Two nonlinear pendulum experts use feedback linearization (FL) to assign slow or fast poles. The two behavior cloners, ridge regression (BC-ridge) and a multilayer perceptron (BC-MLP), use certificates selected on each batch from the same library.

\begin{table}[t]
\revtable
\caption{Logging and expert comparison. Each cell uses $12$ training batches. The left columns count detected decrease violations for Algorithm~\ref{alg:main} in $12{,}288$ tests at $N=128$ and $49{,}152$ at $N=1024$. The right columns give baseline violation percentages. Cloners use diagnostic certificates. $\dagger$ marks detections at radius below $10^{-14}$.}
\label{tab:p1-main}
\centering\footnotesize
\setlength{\tabcolsep}{3pt}
\begin{tabular}{@{}l l r r r r r r r@{}}
\toprule
&&\multicolumn{2}{c}{$N=128$}&\multicolumn{2}{c}{$N=1024$}&\multicolumn{3}{c}{$N=1024$, \% of starts}\\
\cmidrule(lr){3-4}\cmidrule(lr){5-6}\cmidrule(l){7-9}
Benchmark&Logged resets&$\atr=a$&$\atr=0$&$\atr=a$&$\atr=0$&MSE-ID+QP&BC-ridge&BC-MLP\\
\midrule
Pendulum & uniform & $361$ & $143$ & $0$ & $0$ & $48.1$ & $0$ & $19.0^{\dagger}$\\
 & near origin & $0$ & $0$ & $0$ & $0$ & $46.0$ & $0$ & $7.5^{\dagger}$\\
Cart-pole & uniform & $896$ & $345$ & $658$ & $377$ & $46.1$ & $0$ & $0$\\
 & enlarged & $3{,}431$ & $377$ & $69$ & $0$ & $98.3$ & $0$ & $0$\\
Pendulum, slow FL & uniform & $10{,}240$ & $5{,}133$ & $27$ & $0$ & $100$ & $100$ & $8.4$\\
 & near origin & $0$ & $0$ & $0$ & $0$ & $100$ & $100$ & $10.5$\\
Pendulum, fast FL & uniform & $2{,}260$ & $2{,}103$ & $15$ & $0$ & $93.7$ & $0$ & $0$\\
 & near origin & $0$ & $0$ & $0$ & $0$ & $100$ & $0$ & $0$\\
\bottomrule
\end{tabular}

\end{table}

At $N=1024$ with designed logging and $\atr=0$, Algorithm~\ref{alg:main} has zero detections in $196{,}608$ deployments (Table~\ref{tab:p1-main}). With the slow nonlinear expert, both cloners settle within the target ball (scaled state norm at most $0.05$ at the horizon) on every start. Under uniform logging, ridge and neural cloning violate the prescribed decrease on $100\%$ and $8.4\%$ of starts, respectively. \ifredesigned Figure~\ref{fig:slow-expert-outcomes}\ifnewfigures(a)\fi\ shows how often each controller meets both criteria on the same start.\fi\ Algorithm~\ref{alg:main} meets both criteria on every tested start under either law at $\atr=0$. MSE-ID+QP misses the settling criterion on $43.4\%$ of uniform-logging starts and $13.6\%$ with near-origin logging (Appendix~\ref{app:rev-discussion}). Under uniform cart-pole logging at $N=1024$, lowering the training onset reduces the pooled detection rate from $1.34\%$ to $0.77\%$, with fewer detections in six batches and more in six. The independent replication also shows a lower pooled rate. At $N=128$ the ordering changes between studies (Figure~\ref{fig:onsetLogging}).

\ifredesigned
\begin{figure}[htbp]
\centering
\ifnewfigures
\begin{tikzpicture}[x=1cm,y=1cm,font=\fontsize{8}{9}\selectfont,every node/.style={inner sep=0pt,text height=1.45ex,text depth=.3ex}]
\node[anchor=west,font=\scriptsize] at (0,0.42) {(a)};
\filldraw[fill=slate,draw=slate,line width=.3pt] (0.46,0.34) rectangle (0.68,0.50);
\node[anchor=west,font=\scriptsize] at (0.73,0.42) {both criteria met};
\filldraw[fill=slate!42,draw=slate,line width=.3pt] (3.05,0.34) rectangle (3.27,0.50);
\node[anchor=west,font=\scriptsize] at (3.32,0.42) {settles only};
\filldraw[fill=white,draw=slate,line width=.3pt] (4.99,0.34) rectangle (5.21,0.50);
\node[anchor=west,font=\scriptsize] at (5.26,0.42) {neither};
\node[anchor=west] at (0,-0.000) {Algorithm~\ref{alg:main} ($\atr=0$)};
\filldraw[fill=slate,draw=slate,line width=.3pt] (3.020,-0.120) rectangle (6.280,0.120);
\node[text=white,font=\scriptsize] at (4.650,-0.000) {100};
\node[anchor=west] at (0,-0.310) {BC-MLP};
\filldraw[fill=slate,draw=slate,line width=.3pt] (3.020,-0.430) rectangle (6.005,-0.190);
\node[text=white,font=\scriptsize] at (4.512,-0.310) {91.6};
\filldraw[fill=slate!42,draw=slate,line width=.3pt] (6.005,-0.430) rectangle (6.280,-0.190);
\node[anchor=west,font=\scriptsize] at (6.330,-0.310) {8.4};
\node[anchor=west] at (0,-0.620) {BC-ridge};
\filldraw[fill=slate!42,draw=slate,line width=.3pt] (3.020,-0.740) rectangle (6.280,-0.500);
\node[text=black,font=\scriptsize] at (4.650,-0.620) {100};
\node[anchor=west] at (0,-0.930) {MSE-ID+QP};
\filldraw[fill=slate!42,draw=slate,line width=.3pt] (3.020,-1.050) rectangle (4.865,-0.810);
\node[text=black,font=\scriptsize] at (3.943,-0.930) {56.6};
\filldraw[fill=white,draw=slate,line width=.3pt] (4.865,-1.050) rectangle (6.280,-0.810);
\node[text=black,font=\scriptsize] at (5.573,-0.930) {43.4};
\draw[slate,line width=.35pt] (3.020,-1.140) -- (6.280,-1.140);
\draw[slate,line width=.35pt] (3.020,-1.140) -- (3.020,-1.190);
\node[font=\scriptsize,anchor=north] at (3.020,-1.220) {0};
\draw[slate,line width=.35pt] (4.650,-1.140) -- (4.650,-1.190);
\node[font=\scriptsize,anchor=north] at (4.650,-1.220) {50};
\draw[slate,line width=.35pt] (6.280,-1.140) -- (6.280,-1.190);
\node[font=\scriptsize,anchor=north] at (6.280,-1.220) {100\%};
\node[anchor=north west,font=\scriptsize] at (0,-1.220) {share of starts};
\node[anchor=west,font=\scriptsize] at (6.98,0.42) {(b)};
\filldraw[fill=white,draw=slate,line width=.45pt] (7.530,0.420) circle (0.078);
\node[anchor=west,font=\scriptsize] at (7.68,0.42) {no detection};
\filldraw[fill=white,draw=slate,line width=.45pt] (9.410,0.420) circle (0.078); \fill[slate] (9.410,0.420) circle (0.033);
\node[anchor=west,font=\scriptsize] at (9.56,0.42) {under $1\%$ of starts};
\filldraw[fill=slate,draw=slate,line width=.45pt] (11.930,0.420) circle (0.078);
\node[anchor=west,font=\scriptsize] at (12.08,0.42) {$1\%$ or more};
\node[anchor=west] at (6.98,-0.000) {pendulum, zero-mean};
\draw[softgrey!55,line width=.3pt] (9.921,-0.000) -- (13.559,-0.000);
\filldraw[fill=white,draw=accentorange,line width=.45pt] (9.921,-0.000) circle (0.078);
\filldraw[fill=white,draw=accentorange,line width=.45pt] (10.162,-0.000) circle (0.078);
\filldraw[fill=white,draw=accentorange,line width=.45pt] (11.134,-0.000) circle (0.078);
\filldraw[fill=white,draw=accentorange,line width=.45pt] (11.740,-0.000) circle (0.078);
\filldraw[fill=white,draw=accentorange,line width=.45pt] (12.029,-0.000) circle (0.078);
\filldraw[fill=white,draw=accentorange,line width=.45pt] (12.346,-0.000) circle (0.078);
\filldraw[fill=white,draw=accentorange,line width=.45pt] (12.636,-0.000) circle (0.078);
\filldraw[fill=white,draw=accentorange,line width=.45pt] (12.953,-0.000) circle (0.078);
\filldraw[fill=accentorange,draw=accentorange,line width=.45pt] (13.242,-0.000) circle (0.078);
\filldraw[fill=accentorange,draw=accentorange,line width=.45pt] (13.559,-0.000) circle (0.078);
\node[anchor=west] at (6.98,-0.310) {pendulum, reflected};
\draw[softgrey!55,line width=.3pt] (9.921,-0.310) -- (13.559,-0.310);
\filldraw[fill=white,draw=accentred,line width=.45pt] (9.921,-0.310) circle (0.078);
\filldraw[fill=white,draw=accentred,line width=.45pt] (10.162,-0.310) circle (0.078);
\filldraw[fill=white,draw=accentred,line width=.45pt] (11.134,-0.310) circle (0.078);
\filldraw[fill=white,draw=accentred,line width=.45pt] (11.740,-0.310) circle (0.078);
\filldraw[fill=white,draw=accentred,line width=.45pt] (12.029,-0.310) circle (0.078);
\filldraw[fill=white,draw=accentred,line width=.45pt] (12.346,-0.310) circle (0.078);
\filldraw[fill=accentred,draw=accentred,line width=.45pt] (12.636,-0.310) circle (0.078);
\filldraw[fill=accentred,draw=accentred,line width=.45pt] (12.953,-0.310) circle (0.078);
\filldraw[fill=accentred,draw=accentred,line width=.45pt] (13.242,-0.310) circle (0.078);
\filldraw[fill=accentred,draw=accentred,line width=.45pt] (13.559,-0.310) circle (0.078);
\node[anchor=west] at (6.98,-0.620) {cart-pole, zero-mean};
\draw[softgrey!55,line width=.3pt] (10.917,-0.620) -- (13.632,-0.620);
\filldraw[fill=white,draw=accentorange,line width=.45pt] (10.917,-0.620) circle (0.078);
\filldraw[fill=white,draw=accentorange,line width=.45pt] (11.159,-0.620) circle (0.078);
\filldraw[fill=white,draw=accentorange,line width=.45pt] (11.524,-0.620) circle (0.078);
\filldraw[fill=white,draw=accentorange,line width=.45pt] (12.130,-0.620) circle (0.078);
\filldraw[fill=white,draw=accentorange,line width=.45pt] (12.419,-0.620) circle (0.078);
\filldraw[fill=white,draw=accentorange,line width=.45pt] (12.737,-0.620) circle (0.078);
\filldraw[fill=white,draw=accentorange,line width=.45pt] (13.026,-0.620) circle (0.078);
\filldraw[fill=accentorange,draw=accentorange,line width=.45pt] (13.343,-0.620) circle (0.078);
\filldraw[fill=accentorange,draw=accentorange,line width=.45pt] (13.632,-0.620) circle (0.078);
\node[anchor=west] at (6.98,-0.930) {cart-pole, reflected};
\draw[softgrey!55,line width=.3pt] (10.917,-0.930) -- (13.026,-0.930);
\filldraw[fill=white,draw=accentred,line width=.45pt] (10.917,-0.930) circle (0.078);
\filldraw[fill=white,draw=accentred,line width=.45pt] (11.159,-0.930) circle (0.078);
\filldraw[fill=white,draw=accentred,line width=.45pt] (11.524,-0.930) circle (0.078);
\filldraw[fill=white,draw=accentred,line width=.45pt] (12.130,-0.930) circle (0.078); \fill[accentred] (12.130,-0.930) circle (0.033);
\filldraw[fill=white,draw=accentred,line width=.45pt] (12.419,-0.930) circle (0.078); \fill[accentred] (12.419,-0.930) circle (0.033);
\filldraw[fill=white,draw=accentred,line width=.45pt] (12.737,-0.930) circle (0.078); \fill[accentred] (12.737,-0.930) circle (0.033);
\filldraw[fill=accentred,draw=accentred,line width=.45pt] (13.026,-0.930) circle (0.078);
\draw[slate,line width=.35pt] (9.860,-1.140) -- (13.680,-1.140);
\draw[slate,line width=.35pt] (9.860,-1.140) -- (9.860,-1.190);
\node[font=\scriptsize,anchor=north] at (9.860,-1.220) {$0.0001\%$};
\draw[slate,line width=.35pt] (11.073,-1.140) -- (11.073,-1.190);
\node[font=\scriptsize,anchor=north] at (11.073,-1.220) {$0.01\%$};
\draw[slate,line width=.35pt] (12.285,-1.140) -- (12.285,-1.190);
\node[font=\scriptsize,anchor=north] at (12.285,-1.220) {$1\%$};
\draw[slate,line width=.35pt] (13.498,-1.140) -- (13.498,-1.190);
\node[font=\scriptsize,anchor=north] at (13.498,-1.220) {$100\%$};
\node[anchor=north west,font=\scriptsize] at (6.98,-1.220) {noise-to-signal ratio};
\end{tikzpicture}
\caption{Slow nonlinear pendulum expert under uniform logging (a) and derivative error (b), at $N=1024$. (a)~Outcome of the same $49{,}152$ starts ($12$ batches) per controller. (b)~Tested error sizes, marked by the share of starts on which Algorithm~\ref{alg:main} ($\atr=0$) has a detected violation.}
\else
\begin{tikzpicture}[x=1cm,y=1cm,font=\footnotesize,every node/.style={inner sep=0pt}]
\node at (4.82,0.65) {\textbf{Inside target at $T$}};
\draw[softgrey,line width=.35pt] (2.96,.48) -- (6.68,.48);
\node at (8.94,0.65) {\textbf{Outside target at $T$}};
\draw[softgrey,line width=.35pt] (7.08,.48) -- (10.80,.48);
\node at (3.87,.30) {No violation};
\node at (5.77,.30) {Violation};
\node at (7.99,.30) {No violation};
\node at (9.89,.30) {Violation};
\node[anchor=west] at (0,-0.06) {Algorithm~\ref{alg:main} ($\atr=0$)};
\fill[slate!100] (2.96,-0.223) rectangle (4.78,0.103);
\node[text=white] at (3.87,-0.06) {\textbf{49,152}};
\node[text=softgrey!85!black] at (5.77,-0.06) {0};
\node[text=softgrey!85!black] at (7.99,-0.06) {0};
\node[text=softgrey!85!black] at (9.89,-0.06) {0};
\node[anchor=west] at (0,-0.42) {BC-ridge};
\node[text=softgrey!85!black] at (3.87,-0.42) {0};
\fill[slate!100] (4.86,-0.583) rectangle (6.68,-0.257);
\node[text=white] at (5.77,-0.42) {\textbf{49,152}};
\node[text=softgrey!85!black] at (7.99,-0.42) {0};
\node[text=softgrey!85!black] at (9.89,-0.42) {0};
\node[anchor=west] at (0,-0.78) {BC-MLP};
\fill[slate!92] (2.96,-0.943) rectangle (4.78,-0.617);
\node[text=white] at (3.87,-0.78) {\textbf{45,000}};
\fill[slate!8] (4.86,-0.943) rectangle (6.68,-0.617);
\node[text=black] at (5.77,-0.78) {\textbf{4,152}};
\node[text=softgrey!85!black] at (7.99,-0.78) {0};
\node[text=softgrey!85!black] at (9.89,-0.78) {0};
\node[anchor=west] at (0,-1.14) {MSE-ID+QP};
\node[text=softgrey!85!black] at (3.87,-1.14) {0};
\fill[slate!57] (4.86,-1.303) rectangle (6.68,-0.977);
\node[text=black] at (5.77,-1.14) {\textbf{27,818}};
\node[text=softgrey!85!black] at (7.99,-1.14) {0};
\fill[slate!43] (8.98,-1.303) rectangle (10.80,-0.977);
\node[text=black] at (9.89,-1.14) {\textbf{21,334}};
\end{tikzpicture}
\caption{Slow nonlinear pendulum expert under uniform logging. Each row partitions the same $49{,}152$ starts ($12$ batches, $N=1024$) by the endpoint and by whether a decrease violation was detected along the path. Darker cells contain more starts.}
\fi
\label{fig:slow-expert-outcomes}
\end{figure}
\fi

\paragraph{Sensitivity to derivative noise.}
The \emph{derivative-noise study} perturbs the acceleration labels, keeping states, actions and kinematic rows exact. With zero-mean errors at median noise-to-signal ratios of $12.6\%$ on pendulum and $16.6\%$ on cart-pole, Algorithm~\ref{alg:main} at $\atr=0$ has zero detections in $49{,}152$ tests per plant at $N=1024$, against $100\%$ and $96.6\%$ of starts for MSE-ID+QP. Its detections begin at $37.8\%$ and $55.5\%$, after positive slack has set the source bound to one, or one to two decades earlier with zero slack when errors are reflected to hide warnings (\ifnewfigures Figure~\ref{fig:slow-expert-outcomes}(b), \fi Appendix~\ref{app:rev-discussion}).

\paragraph{What can be certified?}
On cart-pole with uniform logging, $N=1024$ and $\atr=a$, the fitted controller violates decrease at a logged state in $0.01\%$ of fresh expert episodes and on $1.34\%$ of its own test trajectories (Figure~\ref{fig:gap}). With passive data alone, both plants give $Q_N=1$. Using the pendulum equations after fitting, an optimizer check and verified coverage $\nuenc=1$ give a $95\%$ deployment bound below $2.874\%$ for each of three frozen fits under the benchmark's independent finite-precision reset law. A separate interval proof gives all-time decay at rate $3.2$ on the reset disk. For three cart-pole fits on independently reconstructed batches, the bound on mean logged warning loss is $0.04550$ per fit. For the enlarged cart-pole logging law, the verified expert decrease margin is $0.011$, and an interval proof gives all-time decrease for each of the $12$ zero-onset fits (Appendices~\ref{app:aws-physical} and~\ref{app:q1-audit}). Tables~\ref{tab:assumption-status} and~\ref{tab:constants} list the assumptions and inputs.

\paragraph{Coverage from terminal expert records.}
Can we obtain a bound before evaluating the learned controller on the plant? In a radial oscillator with unknown drift coefficients, the terminal expert radius is no larger than any radius on the replacement path from the same start. The warning is nonincreasing in radius away from zero. The terminal expert record therefore bounds the largest warning on that path (Appendix~\ref{app:oscillator}, Figure~\ref{fig:oscillatorCoverage}). Sampling an expert start from the deployment law with probability $\eta>0$ gives $\nuenc=\eta$. Two $N=32$ batches give the same controller and $95\%$ source bound $U=0.13985$. With $\eta=1$ the deployment report is $0.13985$. With outer-annulus logging ($\eta=0$) it is $1$. The nominal risk is $4\%$ in both cases, and the $32$ test starts miss the violating disk.

The \emph{reset-frequency study} instead logs the initial state and estimates the probability of an inner reset. At $N=1024$, estimating a reset probability of $0.25$ raises the median report over $100$ batches from $2.37\%$ to $2.65\%$. At probability $0.025$, it rises from $23.7\%$ to $39.3\%$ (Appendices~\ref{app:reset-experiment} and~\ref{app:rev-discussion}).

\section{Discussion}
\label{sec:conclusion}

The report bounds the probability of a decrease violation along a replacement trajectory on the true plant. The main guarantees use exact action and derivative records and continuous feedback. Appendices~\ref{app:rev-noise} and~\ref{app:rev-discussion} treat bounded and sign-symmetric derivative error with exact states and actions, and bounded input-map error. The derivative-noise experiments locate the first detections under zero-mean and reflected errors (Figure~\ref{fig:noiseSweep}). State error changes where the warning is evaluated. Process disturbances affect both the residual and the path. A guarantee in either setting must bound the resulting warnings along the implemented trajectories. Sampled feedback also requires control of state motion between updates.

\label{countedtextend}
\paragraph{AI use statement.}
Generative AI assisted with writing, literature review, mathematical review, experimental implementation, and preparation of figures. The authors take responsibility for all claims and results.

\label{mainbodyend}

\nocite{ames2014rapidly,boffi2021learning,calafiore2006scenario,campi2008exact,chang2019neural,chen2019information,clopper1934use,dai2021lyapunov,dawson2022robust,dean2020sample,majumdar2021pacbayes,maurer2016vector,min2023inherent,mittal2020neural,munos2008finite,pfrommer2022tasil,rashidinejad2021bridging,ravanbakhsh2019learning,ren2021generalization,rezazadeh2022contraction,ross2011reduction,singh2021stabilizable,srebro2010smoothness,taylor2019episodic,taylor2021towards,tu2022stability,uehara2022pessimistic,xie2021bellman,yang2024lyapunov,zhang2022adversarially,zhou2022neural}
\bibliography{refs}
\bibliographystyle{iclr2027_conference}

\clearpage
\appendix
\raggedbottom
\linespread{1.12}\selectfont
\setlength{\parskip}{7pt plus 1pt minus 1pt}
\setlength{\abovedisplayskip}{10pt plus 2pt minus 2pt}
\setlength{\belowdisplayskip}{10pt plus 2pt minus 2pt}
\setlength{\abovedisplayshortskip}{6pt plus 2pt minus 1pt}
\setlength{\belowdisplayshortskip}{8pt plus 2pt minus 1pt}
\setlength{\jot}{5pt}
\allowdisplaybreaks[1]
\clubpenalty=3500
\widowpenalty=3500
\displaywidowpenalty=2500
\setlist[enumerate]{topsep=5pt plus 1pt,itemsep=3pt plus 1pt,parsep=1pt}
\renewcommand{\arraystretch}{1.17}
\setlength{\textfloatsep}{16pt plus 3pt minus 3pt}
\setlength{\intextsep}{14pt plus 3pt minus 3pt}
\setcounter{topnumber}{3}
\setcounter{bottomnumber}{2}
\setcounter{totalnumber}{5}
\renewcommand{\floatpagefraction}{0.75}
\lhead{Supplementary material}

\makeatletter
\renewcommand{\paragraph}{\@startsection{paragraph}{4}{\z@}%
  {-9pt plus -2pt minus -1pt}{3pt plus 1pt}{\normalsize\bfseries\raggedright}}
\makeatother

\newcommand{\suppentry}[3]{%
  \noindent\hyperref[#1]{\textbf{#2}}\dotfill\pageref{#1}\par\nobreak
  #3\par
}

\pdfbookmark[0]{Supplementary contents}{supplement.contents}
\section*{Supplementary contents}

\suppentry{app:notation}{A \quad Notation and conventions}
  {Symbols, record weighting and the two probability levels.}
\suppentry{app:qp}{B \quad Controller comparison}
  {Feedback well-posedness, the expert-action comparison and violation detection.}
\suppentry{app:bridge}{C \quad From warnings to deployment risk}
  {Encounter coverage, designed resets and spatial consequences.}
\suppentry{app:stat}{D \quad Statistical guarantees}
  {Same-batch loss bounds, passing conditions and numerical optimization error.}
\suppentry{app:rkhs}{E \quad RKHS classes}
  {Normalized kernel features and the population loss bound.}
\suppentry{app:lower}{F \quad Minimax lower bound}
  {The control family, its sampling rate and the confidence lower bound.}
\suppentry{app:exp}{G \quad Experimental details and additional results}
  {Protocols, evaluation checks and the radial oscillator example.}
\suppentry{app:revision}{H \quad Proofs and benchmark analysis}
  {Identifiability, the lower-bound-family fit, perturbations and assumptions.}

\paragraph{Worked coverage and verification results.}
\hyperref[app:reset-excitation]{Coverage from designed resets}\dotfill\pageref{app:reset-excitation}\par
\hyperref[app:oscillator]{Known coverage in the radial oscillator}\dotfill\pageref{app:oscillator}\par
\hyperref[app:aws-physical]{Interval verification on pendulum}\dotfill\pageref{app:aws-physical}\par
\hyperref[app:q1-audit]{Analytic checks of the benchmark assumptions}\dotfill\pageref{app:q1-audit}\par

\section{Notation and conventions}
\label{app:notation}

\begin{table}[!htbp]
\caption{Main notation.}
\label{tab:notation}
\centering
\begin{tabular}{@{}p{0.27\linewidth}p{0.68\linewidth}@{}}
\toprule
Symbol & Meaning\\
\midrule
$\fstar,\ g,\ \uE,\ F_E$ & Unknown drift, known input map, expert feedback, and expert field $F_E=\fstar+g\uE$\\
$D,\ E_i,\ y_{ij}$ & Initial-state law, expert episode, and exact drift label $y_{ij}=\dot x_{ij}-g(x_{ij})\uE(x_{ij})$\\
$h=(V,F),\ \pi_h,\ \phi_t^h$ & Certificate--predictor pair, its QP controller, and its deployed flow\\
$\lambda,\ m,\ \rho$ & Requested decay rate, modeled decrease margin, and QP slack penalty\\
$C_j,U_j,\ C$ & Proportional and absolute input caps; $C=\|(C_j)_j\|$\\
$e_{\mathrm{qp}},\ \theta$ & QP comparison scale $C/(2\sqrt\rho)$ and detection level $m-e_{\mathrm{qp}}^2/m$\\
\addlinespace[3pt]
$R_h,\ \err(h)$ & True decrease residual and deployment violation risk\\
$\qE,\ d_h,\ b_V,\ \haz_h$ & Expert score, directional drift error, expert deficit, and warning\\
$a<b<\theta,\ \psilo,\ \psihi$ & Warning thresholds and the lower and upper squared ramps\\
$H_h,\ L_h,\ \Hhat_h$ & Episode warning loss, its population mean, and its empirical mean\\
$S_h,\ \nuenc$ & Path score (largest upper-ramp value along a deployed trajectory) and a valid encounter-coverage lower bound\\
\addlinespace[3pt]
$q,\ R_H,\ A_H,\ B$ & Joint parameter dimension, radius, root-loss modulus, and $B=2A_HR_H$\\
$\Gamma_N,\mathcal C_N$ & Statistical complexity terms in the parametric report\\
$M,\beta,\tau$ & Whole-pair library size, comparator failure probability, and empirical optimization tolerance\\
$K,\ p,\ W,\ R_F$ & Certificate-library size, drift coefficient dimension, coefficients, and coefficient radius\\
$\sigma_k,\ c_k,\ q_N$ & Fitted scenario slack, its loss level, and binomial-tail inversion\\
$Q_N,\ \delta,\ \epsilon$ & Report (upper bound on the deployment risk), confidence failure probability, and requested risk tolerance\\
\addlinespace[3pt]
$\alpha,\bar\alpha,H,L_F$ & Positivity and regularity bounds for the learned classes\\
$L_f,L_g,L_E,G$ & Regularity bounds for the plant, input map, and expert field\\
$R,R_0,A$ & Modeling radius, reset radius, and growth bound $A=L_f+GC$\\
\bottomrule
\end{tabular}
\end{table}

The statewise controller comparison uses normalized scores, so we specify their values at the equilibrium. The statistical results average losses across episodes, so we also specify how records within an episode contribute to its loss.

We write $DF$ for the Jacobian of $F$, $D^2V$ for the Hessian of $V$, and $\Lip$ for a Lipschitz constant on the stated domain. The notation $\|\cdot\|_F$ denotes the Frobenius norm, $\tr$ the matrix trace, and $P\succeq0$ positive semidefiniteness. For scalars, $a\wedge b=\min\{a,b\}$; $\ind\{A\}$ is the indicator of the event $A$.

\paragraph{Regularity bounds.}
For explicit estimates, we use the following constants on $\Omega$:
\begin{align*}
\Lip(\fstar)&\le L_f,
&\Lip(F_E)&\le L_E,
&\sup_{x\in\Omega}\|g(x)\|&\le G,
&\Lip(g)&\le L_g,\\
\sup_{V\in\mathcal V,\,x\in\Omega}\|D^2V(x)\|&\le H,
&\sup_{F\in\mathcal F}\Lip(F)&\le L_F.
\end{align*}
The Lipschitz constants of $D^2V$ and $DF$ are also uniformly bounded over their respective classes. Finiteness of these derivative bounds establishes feedback regularity. The displayed growth and score bounds use only the class constants $H$ and $L_F$. All vector norms are Euclidean; matrix norms are induced operator norms unless the Frobenius subscript $F$ is displayed. The bound $A=L_f+GC$ controls the growth of both expert and replacement trajectories. A common compact subset of $\Omega$ containing the trajectories up to $T$ supplies the containment required by Assumption~\ref{ass:design}.

\paragraph{The equilibrium.}
The normalized scores $\qE$, $d_h$, $b_V$ and $\haz_h$ are defined to be zero at $x=0$. The controller also satisfies $\pi_h(0)=0$. Since $\fstar(0)=0$, the true residual at the origin is zero. This convention therefore changes no violation event. Lemma~\ref{lem:qp-wellposed} shows that a trajectory starting away from the origin stays nonzero over the horizon, so its normalized scores are well defined throughout.

\paragraph{Episodes and record weights.}
The main loss is the maximum over the records in one episode. A second useful choice, used for the RKHS analysis in Appendix~\ref{app:rkhs}, is
$H_h(E)=\sum_jw_j(E)\psilo(\haz_h(x_j))$, where $w_j(E)\ge0$ and $\sum_jw_j(E)=1$ for a nonempty episode.
The weights follow a fixed rule that uses only the episode, independently of the candidate and of other episodes. Under either rule each episode contributes one loss in $[0,1]$. Thus $N$ counts independent episodes, even when all records within an episode are correlated. An empty episode has loss zero. Its probability mass can be assigned to a dummy record of loss zero, or omitted to give a subprobability measure on real records.

The symbol $\muE$ denotes the law obtained by drawing an episode and then choosing a record with these weights. For the weighted loss,
$\Ex_{\muE}\psilo(\haz_h)=L_h$; for the episode maximum, $\Ex_{\muE}\psilo(\haz_h)\le L_h$. The concentration and covering arguments apply to either loss after its complexity is checked. Encounter coverage must hold for the loss used in the report. An average can assign less weight to a warning that appears at a single recorded state.

\paragraph{The two probability levels.}
The probability $\Prob_{\xi\sim D}$ concerns a fresh deployment initial condition. The outer probability $\Prob_S$ concerns the training batch $S=(E_1,\ldots,E_N)$. For a fixed pair $h$, the risk $\err(h)$ is a number. For a learned pair $\hhat(S)$, the risk becomes a random variable through the batch. A simultaneous population-loss bound permits this same-batch selection without conditioning the confidence statement on \PASS.

\paragraph{Passing and spatial guarantees.}
The symbols $U_h$ and $U$ denote a source-loss upper bound and its selected value. The event $\PASS$ means $Q_N\le\epsilon$; $t_N$ is the empirical-loss threshold for the main parametric report, and $\ell$ is a fixed comparator's population loss.

In the spatial result, $Y$ is the covered state region, $c_\mu$ its logging-density lower bound, and $L_R$ a Lipschitz bound for the residual. The neighborhood radius $\varrho_U$ yields the residual allowance $\Delta_U=L_R\varrho_U$. The resulting exceptional radius around the equilibrium is denoted $r_{\mathrm{bad}}$ in the main text and $r_{\mathrm{src}}(U)$ in Proposition~\ref{prop:source-geometry}. The separate radius $r_{\mathrm{bad}}(Q)$ in Proposition~\ref{prop:risk-geometry} is derived from deployment risk and finite-horizon flow sensitivity.

\section{Controller comparison}
\label{app:qp}

Under Assumptions~\ref{ass:reg}--\ref{ass:design}, the QP defines a unique feedback law. Comparing its action with the feasible expert action then gives a threshold that every true decrease violation must cross.

The use of a quadratic program to enforce certificate decrease follows the CLF-QP construction of \citet{ames2014rapidly}. The argument below treats the specific normalized soft constraint and state-dependent input caps in \eqref{eq:qp}; its expert-comparison inequality is proved directly for this program.

For $x\neq0$, set $r=\|x\|$ and introduce the normalized input $v=u/r$. The QP in \eqref{eq:qp} is equivalently
\begin{equation}
\label{eq:qp-normalized}
\begin{aligned}
\min_{v,t}\quad &\frac12\|v\|^2+\frac\rho2t^2\\
\text{subject to}\quad&A_u(x)^\top v+h_F(x)\le t,\qquad t\ge0,\\
&|v_j|\le c_j(r),\qquad j=1,\ldots,m_u,
\end{aligned}
\end{equation}
where
\begin{align*}
A_u(x)&=\frac{g(x)^\top\nabla V(x)}r,
&c_j(r)&=\min\{C_j,U_j/r\},\\
h_F(x)&=\frac{\nabla V(x)^\top F(x)+\lambda V(x)}{r^2}+m.
\end{align*}
The optimal physical input is $\pi_h(x)=rv^\star(x)$. The first lemma gives the scalar equation for the optimal slack and shows that the physical feedback remains Lipschitz at the origin.

\begin{lemma}[Well-posed feedback]
\label{lem:qp-wellposed}
For every admissible $h$, the following statements hold.
\begin{enumerate}
\item The QP has a unique optimum at each $x\neq0$. When $h_F\le0$, this optimum is $(v^\star,t^\star)=(0,0)$. Otherwise,
\[
t^\star=\vartheta/\rho,
\qquad
v_j^\star=-\clip\bigl(\vartheta A_{u,j},-c_j,c_j\bigr),
\]
where $\vartheta>0$ is the unique solution of
\begin{equation}
\label{eq:root}
\frac\vartheta\rho+
\sum_j A_{u,j}\clip\bigl(\vartheta A_{u,j},-c_j,c_j\bigr)=h_F.
\end{equation}
\item The controller $\pi_h$, extended by $\pi_h(0)=0$, is Lipschitz on the modeling ball and satisfies
$|\pi_{h,j}(x)|\le\min\{U_j,C_j\|x\|\}$.
\item For selectable $h$, the deployed and expert trajectories from $\xi\in\operatorname{supp}(D)$ exist uniquely throughout $[0,T]$, stay inside the modeling ball, and satisfy
$e^{-At}\|\xi\|\le\|\phi_t^h(\xi)\|\le e^{At}\|\xi\|$, with $A=L_f+GC$.
The same inequalities hold for the expert flow.
\end{enumerate}
\end{lemma}

\begin{proof}
\emph{Existence and the scalar root.}
The feasible set of \eqref{eq:qp-normalized} is closed, convex and nonempty: choose $v=0$ and a sufficiently large $t$. Its objective is coercive and strictly convex, so an optimum exists and is unique. If $h_F\le0$, the feasible point $(0,0)$ attains the minimum objective value zero.

Suppose $h_F>0$. Let $\vartheta$ be the multiplier of the CLF constraint. The KKT conditions give $\vartheta=\rho t^\star$ and
\[
v^\star\in\arg\min_{|v_j|\le c_j}
\left\{\frac12\|v\|^2+\vartheta A_u^\top v\right\}.
\]
Indeed, $\vartheta=0$ would force $v^\star=t^\star=0$, which is infeasible, so both $\vartheta$ and $t^\star$ are positive. Coordinatewise minimization gives the clipped formula for $v^\star$, and the active CLF constraint gives \eqref{eq:root}. Each clipped term on its left is nondecreasing in $\vartheta$. The linear term increases at rate $1/\rho$. The left side is continuous, is zero at zero, and tends to infinity. This proves uniqueness of the root and the bound $0<\vartheta\le\rho h_F$.

\emph{Regularity at and away from the origin.}
Write $x=r\omega$, where $\|\omega\|=1$. The origin conditions on $V$ and $F$ yield
\begin{align*}
\frac{\nabla V(r\omega)}r
&=\int_0^1 D^2V(sr\omega)\omega\,\dd s,\\
\frac{F(r\omega)}r
&=\int_0^1 DF(sr\omega)\omega\,\dd s,\\
\frac{V(r\omega)}{r^2}
&=\int_0^1(1-s)\omega^\top D^2V(sr\omega)\omega\,\dd s.
\end{align*}
The assumed Lipschitz derivatives make these expressions bounded and Lipschitz in $(r,\omega)$, including $r=0$. The same holds for $A_u$ and $h_F$. The cap $c_j$ extends continuously by $c_j(0)=C_j$ and is Lipschitz in $r$, with constant at most $C_j^2/U_j$.

The two cases for the sign of $h_F$ can be combined by replacing the right side in \eqref{eq:root} with $[h_F]_+$ and allowing $\vartheta=0$. The left side is strongly increasing in $\vartheta$, uniformly at rate $1/\rho$. Comparing two such scalar equations, and using the Lipschitz clip map and boundedness of $\vartheta$, shows that their roots are Lipschitz in the QP coefficients $(A_u,h_F,c)$. Hence $v^\star(r,\omega)$ is Lipschitz in polar coordinates, including across $h_F=0$, and $\|v^\star\|\le C$.

To translate this into Cartesian regularity, let $x=r\omega$, $y=s\omega'$ and $r\ge s>0$. If $L_r,L_\omega$ are polar Lipschitz constants, then
\begin{align*}
\|\pi_h(x)-\pi_h(y)\|
&\le(C+RL_r)|r-s|+sL_\omega\|\omega-\omega'\|\\
&\le(C+RL_r+2L_\omega)\|x-y\|.
\end{align*}
The estimate $\|\pi_h(x)\|\le C\|x\|$ covers $y=0$. The coordinate caps follow directly from $|v_j^\star|\le c_j(r)$.

\emph{Existence and containment of trajectories.}
The deployed field is locally Lipschitz and, inside the modeling ball, satisfies
\[
\|\fstar(x)+g(x)\pi_h(x)\|\le (L_f+GC)\|x\|=A\|x\|.
\]
Before any exit, Gr\"onwall's inequality gives
\[
\|x(t)\|\le e^{At}\|\xi\|\le R_0e^{AT}.
\]
This proves containment whenever the sufficient condition $R_0e^{AT}<R$ is used. If Assumption~\ref{ass:design} instead supplies another class-uniform containment argument, that argument gives the same conclusion. In either case the local solution remains in a compact subset of the domain and extends through $T$. The differential inequality $\frac{\mathrm d}{\mathrm dt}\|x(t)\|\ge-A\|x(t)\|$ gives the lower bound. In particular, a nonzero trajectory never reaches the origin in finite time. The expert field has the same growth bound because its input satisfies the same caps, and its assumed Lipschitz regularity gives the corresponding conclusions.
\end{proof}

Both controllers use the same input box. The expert action therefore bounds the optimal slack at each state, even where the learner has no expert record.

\begin{lemma}[Expert comparison]
\label{lem:kkt}
Fix $x\neq0$. For every box-feasible normalized input $v_E$,
\begin{equation}
\label{eq:kkt-general}
t^\star\bigl(t^\star-h_F-A_u^\top v_E\bigr)
\le\frac{\|v_E\|^2}{4\rho}.
\end{equation}
In particular, for $v_E=\uE(x)/\|x\|$ and $e_{\mathrm{qp}}=C/(2\sqrt\rho)$,
\begin{equation}
\label{eq:kkt2}
\begin{aligned}
t^\star\bigl(t^\star-b_V(x)+d_h(x)\bigr)
&\le t^\star\bigl(t^\star-\qE(V,x)-m+d_h(x)\bigr)\\
&\le e_{\mathrm{qp}}^2.
\end{aligned}
\end{equation}
\end{lemma}

\begin{proof}
When $t^\star=0$, the left side is zero. Otherwise the CLF constraint is active and optimality on the box gives
$(v^\star+\rho t^\star A_u)^\top(v_E-v^\star)\ge0$.
Consequently,
\begin{align*}
\rho t^\star A_u^\top(v^\star-v_E)
&\le v^{\star\top}v_E-\|v^\star\|^2\\
&=\frac14\|v_E\|^2-
\left\|v^\star-\frac12v_E\right\|^2
\le\frac14\|v_E\|^2.
\end{align*}
Substituting $A_u^\top v^\star=t^\star-h_F$ proves \eqref{eq:kkt-general}.

For the expert action, feasibility follows from Assumption~\ref{ass:reg}. The identity $F_E=\fstar+g\uE$ gives
\[
h_F+A_u^\top\frac{\uE(x)}r
=\frac{\nabla V^\top(F+g\uE)+\lambda V}{r^2}+m
=\qE(V,x)+m-d_h(x).
\]
Finally, $\|\uE(x)/r\|\le C$ and $\qE+m\le b_V$ imply \eqref{eq:kkt2}.
\end{proof}

This inequality bounds the QP slack using the expert decrease deficit and a \emph{signed} drift error. Retaining the sign lets the following result count only errors that can hide a decrease violation.

\begin{lemma}[Violation detection]
\label{lem:detect}
For every admissible pair $h$ and every nonzero state $x$ in the modeling domain,
\[
R_h(x)>0\quad\Longrightarrow\quad
\haz_h(x)>\theta,
\qquad
\theta=m-\frac{e_{\mathrm{qp}}^2}{m}>0.
\]
\end{lemma}

\begin{proof}
The true normalized residual satisfies
\begin{equation}
\label{eq:residual-slack}
\frac{R_h(x)}{r^2}
=h_F-m+d_h+A_u^\top v^\star
\le t^\star+d_h-m.
\end{equation}
Suppose $R_h(x)>0$. Then $t^\star+d_h>m$. If, contrary to the claim, $b_V+[d_h]_+\le\theta<m$, then $b_V<m$ and $d_h<m$. Hence
\[
t^\star>m-d_h>0,\qquad
t^\star-b_V+d_h>m-b_V>0.
\]
Apply Lemma~\ref{lem:kkt} to obtain
\begin{align*}
e_{\mathrm{qp}}^2
&\ge t^\star(t^\star-b_V+d_h)\\
&>(m-d_h)(m-b_V)\\
&\ge(m-[d_h]_+)(m-b_V)\\
&=m^2-m\bigl(b_V+[d_h]_+\bigr)+b_V[d_h]_+\\
&\ge m^2-m\theta=e_{\mathrm{qp}}^2,
\end{align*}
which is impossible. The QP design condition $C/\sqrt\rho<m$ gives $e_{\mathrm{qp}}<m/2$, and therefore $\theta>3m/4>0$.
\end{proof}

This threshold applies to the true plant residual at a single state. At a logged state, the record determines both terms of $\haz_h$. Away from the logs, the expert action enters only the proof and the population quantities in the coverage premise.

\paragraph{Sharpness of the comparison threshold.}
A scalar example attains the boundary of the comparison. Take a scalar cap $C$, let $A_u=C/(2\rho m)$, $h_F=m+e_{\mathrm{qp}}^2/m$, $d_h=0$, and use $v_E=-C$. Then the normalized QP has $v^\star=-C/2$ and $t^\star=m$. The residual is zero and $b_V=\theta$. Increasing $h_F$ by $\varepsilon>0$ makes $t^\star>m$ while the input remains unsaturated for sufficiently small $\varepsilon$. Thus the residual becomes positive and $\haz_h=\theta+\varepsilon\downarrow\theta$. This is a statement about the scalar QP comparison, distinct from the control-learning lower bound in Appendix~\ref{app:lower}.

\paragraph{Warning variation along a trajectory.}
The deployment guarantee uses a path supremum directly. For the occupation-measure comparison in Appendix~\ref{app:bridge-occ}, it is useful to have an explicit bound on how quickly the warning score can change.

\begin{lemma}[Warning variation in time]
\label{lem:temporal}
For an eligible, selectable pair and a deployed trajectory from $\xi\in\operatorname{supp}(D)\setminus\{0\}$, the map $t\mapsto\haz_h(\phi_t^h(\xi))$ is Lipschitz on $[0,T]$ with valid constant
\[
K_s=AH\bigl[4L_E+2\lambda+4(L_f+L_F)\bigr].
\]
\end{lemma}

\begin{proof}
Consider a Lipschitz vector field $B$ with $B(0)=0$ and $\Lip(B)\le L$, and put
$n(t)=\nabla V(x(t))^\top B(x(t))+\lambda V(x(t))$.
The derivative bounds imply
$\|\nabla V(x)\|\le H\|x\|$, $|V(x)|\le H\|x\|^2/2$, and $\|B(x)\|\le L\|x\|$.
Together with $\|\dot x\|\le A\|x\|$, these give, almost everywhere,
$|n(t)|\le H(L+\lambda/2)r^2$ and $|\dot n(t)|\le AH(2L+\lambda)r^2$.
The Lipschitz composition $B(x(t))$ is absolutely continuous, so these derivative estimates remain valid without a differentiability assumption on $B$ at every point. Since $|\dot r|\le Ar$ and $r(t)>0$, the quotient rule yields
\[
\left|\frac{\mathrm d}{\mathrm dt}\frac{n(t)}{r(t)^2}\right|
\le AH(4L+2\lambda)
\quad\text{almost everywhere}.
\]
Apply the quotient estimate first with $B=F_E$ and $L=L_E$ to bound $\qE$. Apply the same estimate again with $B=\fstar-F$, $L=L_f+L_F$, and $\lambda=0$ to bound $d_h$. Positive parts preserve Lipschitz constants, so their sum has constant $K_s$.
\end{proof}

Appendix~\ref{app:bridge-occ} uses this bound to convert time spent near a warning into an encounter coefficient. The direct transfer in Theorem~\ref{thm:bridge} uses the supplied encounter coefficient alone.

\section{From warnings to deployment risk}
\label{app:bridge}

The controller comparison in Appendix~\ref{app:qp} identifies a warning at every state where the true decrease condition fails. Encounter coverage relates the expert records to the warnings that deployment may encounter. We first transfer a source-loss bound to deployment. We then give conditions on occupied or logged states that supply coverage, and derive spatial guarantees when the sampling law gives mass to neighborhoods.

\subsection{Risk transfer}

On any trajectory with a decrease violation, the upper warning ramp reaches one. Averaging over initial states bounds the probability of a violation by the mean path score. Encounter coverage then bounds this mean by the logged loss divided by the coverage coefficient. The source-loss confidence event covers every candidate available for selection on the realized batch.

\begin{proof}[Proof of Theorem~\ref{thm:bridge}]
Fix an eligible, selectable pair $h$ and an initial condition $\xi\in\operatorname{supp}(D)$. At $\xi=0$, the trajectory remains at the origin and its residual is zero. For $\xi\neq0$, Lemma~\ref{lem:qp-wellposed} ensures that $\phi_t^h(\xi)\neq0$ throughout $[0,T]$. If the decrease condition is violated at some time $\tau$, Lemma~\ref{lem:detect} gives
\[
R_h\bigl(\phi_\tau^h(\xi)\bigr)>0
\quad\Longrightarrow\quad
\haz_h\bigl(\phi_\tau^h(\xi)\bigr)>\theta
\quad\Longrightarrow\quad
S_h(\xi)=1.
\]
Therefore
\[
\ind\bigl\{\exists t\in[0,T]:R_h(\phi_t^h(\xi))>0\bigr\}
\le S_h(\xi).
\]
Taking expectations over the fresh initial condition and applying Assumption~\ref{ass:ec} yields
\begin{equation}
\label{eq:bridge-proof}
\err(h)\le\Ex_{\xi\sim D}S_h(\xi)
\le\frac{L_h}{\nuenc}.
\end{equation}
Combining this with $\err(h)\le1$ proves the deterministic population statement.

Let $\mathcal G$ be the event that $L_h\le U_h$ holds for every candidate available for selection on the realized batch. In the scenario specialization these candidates are the $K$ fitted pairs. A bound uniform over a fixed class also supplies this event.
By hypothesis, $\Prob_S(\mathcal G)\ge1-\delta$. On this event the same bound holds for the selected pair $\hhat$, even though the pair depends on all the episodes. Since the pair is eligible for encounter coverage,
\[
\err(\hhat)
\le\min\left\{1,\frac{L_{\hhat}}{\nuenc}\right\}
\le\min\left\{1,\frac{U_{\hhat}}{\nuenc}\right\}
=Q_N.
\]
Thus $\{\err(\hhat)>Q_N\}\subseteq\mathcal G^c$, whose probability is at most $\delta$.
\end{proof}

The theorem controls an event defined over an entire trajectory. On trajectories outside that event, the usual Lyapunov decay estimate applies for the entire horizon. The next corollary makes this interpretation explicit.

\begin{figure}[!htbp]
\centering
\input{figures/warning}
\caption{Two severity levels connect the observable learning loss to the deployment event. Expert records are scored at a lower threshold; replacement trajectories are scored at a higher threshold that reaches one whenever decrease fails. The population comparison is a separately justified coverage assumption; low training loss alone does not establish it. Here $S_h$, the path score, is the largest upper-ramp value along a deployed trajectory. All curves are schematic.}
\label{fig:warning}
\end{figure}

\begin{corollary}[Certificate decay]
\label{cor:decay}
Fix an admissible pair $h$ and an initial condition whose trajectory exists in $\Omega$ through $T$. If this initial condition lies outside the violation event in \eqref{eq:err}, then
\begin{equation}
\label{eq:path-decay}
V\bigl(\phi_t^h(\xi)\bigr)\le e^{-\lambda t}V(\xi),
\qquad
\|\phi_t^h(\xi)\|\le
\sqrt{\frac{\bar\alpha}{\alpha}}\,e^{-\lambda t/2}\|\xi\|,
\qquad 0\le t\le T.
\end{equation}
On the confidence event of Theorem~\ref{thm:bridge}, these inequalities hold for the learned pair on a set of initial conditions with $D$-probability at least $1-Q_N$.
\end{corollary}

\begin{proof}
Outside the violation event,
\[
\frac{\mathrm d}{\mathrm dt}V\bigl(\phi_t^h(\xi)\bigr)
\le-\lambda V\bigl(\phi_t^h(\xi)\bigr)
\quad\text{for all }t\in[0,T].
\]
Multiplication by $e^{\lambda t}$ and integration give the first inequality in \eqref{eq:path-decay}. The class positivity bounds then give
\[
\alpha\|\phi_t^h(\xi)\|^2
\le V\bigl(\phi_t^h(\xi)\bigr)
\le e^{-\lambda t}V(\xi)
\le\bar\alpha e^{-\lambda t}\|\xi\|^2.
\]
Taking square roots proves the second inequality. The probability statement follows from $\err(\hhat)\le Q_N$ on the theorem's confidence event.
\end{proof}

The corollary gives the mass of starts from which the certificate decays. The next three constructions connect this probability to observable expert records through an invariant warning set, a designed reset distribution, or the time that deployment spends near a warning.

\subsection{Transfer from verified warning sublevels}
\label{app:warning-barrier}

A reset record can account for an entire replacement trajectory if a low warning at reset keeps that trajectory in a low-warning region. The following test makes this precise for the true replacement field. When applied to a fitted benchmark controller, the test uses model equations that the learner did not receive.

\begin{proposition}[Coverage from an invariant set]
\label{prop:warning-barrier-transfer}
Use the episode-maximum loss and fix an admissible pair $h$. Suppose each expert episode starting at $\xi\sim D$ includes $\xi$ among its records. Let $Y\subset\Omega$ contain $X=\operatorname{supp}(D)$, and assume unique replacement trajectories exist through $T$ for all starts in $X$. For $c\ge b$, put
\[
K_c=\{x\in Y:\haz_h(x)\le c\},
\]
using the origin convention $\haz_h(0)=0$.
\begin{enumerate}[leftmargin=1.5em,itemsep=2pt,topsep=2pt]
\item If $K_b$ is forward invariant through $T$, then
\[
S_h(\xi)\le\psilo(\haz_h(\xi))\quad(\xi\in X),
\qquad \Ex_D S_h\le L_h.
\]
Thus this pair satisfies encounter coverage with coefficient one.
\item More generally, if $b\le c\le\theta$ and $K_c$ is forward invariant through $T$, then
\[
\ind\{\exists t\in[0,T]:R_h(\phi_t^h(\xi))>0\}
\le\ind\{\haz_h(\xi)>c\}
\le\psilo(\haz_h(\xi)),
\qquad \err(h)\le L_h.
\]
For $c>b$, this direct risk transfer does not assert $\Ex_D S_h\le L_h$.
\end{enumerate}
\end{proposition}

\begin{proof}
For the first assertion, if $\haz_h(\xi)\le b$, invariance keeps the warning at most $b$, so the upper ramp vanishes along the entire path and $S_h(\xi)=0$. If $\haz_h(\xi)>b$, the lower ramp at the reset is one, whereas $S_h\le1$. These cases include equality at $b$ and prove the first pointwise inequality. 

For the second assertion, a reset warning at most $c$ remains at most $c\le\theta$. The strict detector implication $R_h>0\Rightarrow\haz_h>\theta$ then rules out every decrease violation, including at warning value exactly $\theta$. Otherwise $\haz_h(\xi)>c\ge b$ makes the lower ramp one. Finally, recording the reset gives $H_h(E)\ge\psilo(\haz_h(\xi))$ pointwise. Taking expectations proves both population statements.
\end{proof}

If the first test holds for every member of a predeclared eligible class, the test establishes that class's uniform coverage premise with $\nuenc=1$. A separate test after fitting need only establish one of these conclusions for the actual output, provided the output's source report remains valid after selection. Precisely, suppose $L_h\le U_h$ holds simultaneously, on an event $\mathcal G$ of training probability at least $1-\delta$, for every output selectable by the implemented fitting and verification procedure. Let a deterministic verifier accept only when one of the two conclusions of Proposition~\ref{prop:warning-barrier-transfer} is valid. Define $Q=\min\{1,U_{\hhat}\}$ on acceptance and $Q=1$ otherwise. On $\mathcal G$, an accepted output has $\err(\hhat)\le L_{\hhat}\le Q$; a rejected output satisfies the trivial bound. Hence
\[
\Prob_S\{\err(\hhat)>Q\}\le\delta.
\]
A deterministic proof uses no additional confidence allocation, even when its subdivisions or the final selection depend on the batch. The verifier must cover the entire boundary, including points between sampled states. In the benchmarks it uses the plant equations after fitting. Algorithm~\ref{alg:main} uses the supplied expert records and coverage input.

\paragraph{Unnormalized defining functions.}
The warning need not be differentiated. Define
\[
A(x)=\nabla V(x)^\top F_E(x)+\lambda V(x)+m\|x\|^2,
\qquad D_h(x)=\nabla V(x)^\top(\fstar(x)-F(x)),
\]
and
\[
B_{1,c}=A-c\|x\|^2,\qquad
B_{2,c}=D_h-c\|x\|^2,\qquad
B_{3,c}=A+D_h-c\|x\|^2.
\]
For $c>0$, the identity $[u]_++[v]_+=\max\{0,u,v,u+v\}$ gives
\[
\haz_h(x)\le c
\quad\Longleftrightarrow\quad
B_{1,c}(x)\le0,\quad B_{2,c}(x)\le0,\quad B_{3,c}(x)\le0.
\]
This equivalence extends to zero because $A(0)=D_h(0)=0$. All three inequalities are needed; using only $B_{3,c}$ permits cancellation between positive and negative terms.

\paragraph{Checking the boundary.}
Suppose $Y=\{x:J_\ell(x)\le0,\ 1\le\ell\le s\}$ is compactly contained in $\Omega$, and the true replacement field is locally Lipschitz with an equilibrium at zero. Include the $J_\ell$ and all three $B_{i,c}$ as defining inequalities. At every nonzero point of their joint sublevel where a defining function is active, a strictly negative derivative along the replacement field suffices for forward invariance. The defining functions may be $C^1$; for locally Lipschitz functions one may instead certify a strictly negative Clarke upper directional derivative, covering every adjacent saturation branch.

Indeed, a trajectory from a nonzero boundary start immediately makes all active defining inequalities strict, while inactive inequalities remain strict by continuity. At a later first contact from the interior, strict negativity of an active constraint's derivative contradicts its arrival at zero from below. The same conclusion follows from the upper semicontinuity of the Clarke derivative in the nonsmooth case. The equilibrium is invariant by uniqueness; a nonzero solution of a locally Lipschitz field cannot reach it in finite time. Compact containment gives continuation for all positive times. Strictness matters for a degenerate defining function. For $B(x)=x^2$ and $\dot x=1$, the derivative at the only boundary point $x=0$ is zero, yet the solution leaves $\{B\le0\}=\{0\}$ immediately.

If all trajectories from $X$ exist for all time, all-time invariance extends the proposition to the infinite horizon. One can also count finite-time nonexistence or domain exit as a failure. Every start in the compact invariant set is then protected, and every start outside it has unit reset loss. Bounds over the entire boundary, including directional limits near the origin, can certify these conclusions deterministically.

\subsection{Encounter coverage from designed resets}
\label{app:reset-excitation}

\citet[Section~3.1]{boffi2021learning} draw independent initial states to assess a certificate on fresh trajectories of a fixed flow. Here the expert and replacement controller can visit different states. We choose a reset distribution that assigns known mass near potential deployment warnings. Each expert episode begins with an independent draw from this distribution and records the state, expert action and state derivative at time zero.

\paragraph{Coverage from probe resets.}
Use the episode-maximum loss, or a record-weighted loss that puts all its weight on the reset. Choose $D=(1-\gamma)D_0+\gamma D_1$, where $D_0$ is a baseline reset law and $D_1$ probes a region that replacement trajectories can visit. Draw an independent mixture component and reset for each episode. Under the common-reset convention of Section~\ref{sec:setup}, this mixture also defines the deployment initial law. With a fixed deployment law and different expert resets, use the mixture only for the logging law and use the fixed law in the deployment expectation. In that case, the source loss $L_h$ averages over the expert reset law, and the path score averages over the deployment law.

Let $W$ contain every state at which a deployed trajectory of an eligible pair has $\haz_h>b$ by time $T$. For some $r>0$, suppose $D_1(B(y,r))\ge q_r>0$ for all $y\in W$, where $B(y,r)$ is an open Euclidean ball. Suppose also that every eligible pair, at every state $y$ with warning $\haz_h(y)>b$, satisfies
\[
\haz_h(z)\ge\haz_h(y)-K_xr
\quad\text{for $D_1$-almost every }z\in B(y,r),
\qquad K_xr<b-a.
\]
These are uniform bounds on reset mass and local warning variation. For example, if $D_1$ is uniform on a ball of radius $R_1$ and $W$ lies at least $r$ inside its boundary, then $q_r=(r/R_1)^n$.

On neighborhoods at distance at least $s_0>0$ from the origin, the proof of Lemma~\ref{lem:temporal}, applied along line segments, gives
\[
K_x=\frac{H[4L_E+2\lambda+4(L_f+L_F)]}{s_0}.
\]
The normalized score requires a separate bound if such neighborhoods meet the origin.

For $\gamma>0$, a valid coefficient in Assumption~\ref{ass:ec} is
\[
\nuenc=\gamma q_r\psilo(b-K_xr).
\]
To see this, fix an eligible pair. If its expected path score is positive, some deployment path reaches a state $y$ with warning above $b$. The expert reset falls in $B(y,r)$ with probability at least $\gamma q_r$. The warning recorded at that reset then contributes at least $\psilo(b-K_xr)$ to the episode loss. Thus $L_h\ge\nuenc\ge\nuenc\Ex_D S_h$. Coverage also holds when the mean path score is zero. A declared mixture probability gives the coefficient directly once the two uniform bounds have been established.

\paragraph{Estimating the probe probability.}
When the mixture probability is unknown, a measured feature of the resets can lower-bound it. For a fixed feature map $\Phi$ of the reset state, define the reset excitation level by
\[
\nu_{\mathrm{exc}}=\lambda_{\min}(\Ex G(\xi)),
\qquad G(\xi)=\Phi(\xi)^\top\Phi(\xi).
\]
Suppose there is a known unit feature direction $v$ with $v^\top \Ex_{D_0}Gv\le c_0$ and $v^\top \Ex_{D_1}Gv\le c_1$ for $0\le c_0<c_1$. The minimum eigenvalue obeys
\[
\nu_{\mathrm{exc}}\le v^\top \Ex_D Gv\le c_0+\gamma(c_1-c_0).
\]
Given a lower bound $\underline\nu_{\mathrm{exc}}$ on the reset excitation level, the following value is a valid encounter coefficient whenever it is positive:
\[
q_r\psilo(b-K_xr)\,
\clip\!\left(\frac{\underline\nu_{\mathrm{exc}}-c_0}{c_1-c_0},0,1\right).
\]
For raw state features $\Phi(\xi)=\xi^\top$, a baseline law on a hyperplane through zero and uniform probes on a centered ball of radius $R_1$ give $\nu_{\mathrm{exc}}=\gamma R_1^2/(n+2)$ exactly. Indeed, the baseline second moment has a zero eigenvalue and the probe second moment is $R_1^2 I/(n+2)$.

If $0\preceq G(\xi)\preceq B_G I$ for a known $B_G$, then independent resets give the lower confidence bound
\[
\underline\nu_{\mathrm{exc}}
=\left[\lambda_{\min}\!\left(N^{-1}\sum_{i=1}^N G(\xi_i)\right)
-B_G\sqrt{\frac{\log(1/\delta_{\mathrm{exc}})}{2N}}\right]_+.
\]
With probability at least $1-\delta_{\mathrm{exc}}$, this is at most $\nu_{\mathrm{exc}}$. Indeed, in any fixed unit eigendirection for the smallest population eigenvalue, the $N$ reset quadratic forms are independent, lie in $[0,B_G]$, and have mean $\nu_{\mathrm{exc}}$. Hoeffding's upper-tail inequality bounds their sample average, which is at least the smallest empirical eigenvalue. Combine this estimate with the same-batch loss guarantee for the selected pair by adding their confidence errors. The deterministic design supplies $q_r$ and $K_x$.

\paragraph{Excitation in arbitrary logs.}
The preceding argument needs a relation between probes and states visited by the replacement. Full feature excitation alone can coexist with zero encounter coverage. For example, let $D$ reset uniformly to $\{-1,1\}$ and record only the reset. Set
\[
\varphi(x)=x(1-2x^2),\qquad
F_\beta(x)=-x+\beta\varphi(x),\qquad
\beta\in[0,3/4],\qquad
\fstar=F_{3/4}.
\]
The expert uses $u_E=-3\varphi/4$ with $g=1$, so $F_E(x)=-x$. On $\Omega=(-21/20,21/20)$, take $U_1=C_1=1$, $\lambda=1$, $m=1/2$, and $\rho=16$.

The expert satisfies both input caps. For every class member the QP chooses zero input at $\lvert x\rvert=1$, so $[-1,1]$ is invariant under each replacement. For $h=(x^2,F_0)$, the logged warning is zero at both resets, where $\varphi^2=1$.

This pair deploys zero control and has residual
\[
R_h(x)=(1/2-3x^2)x^2.
\]
Its trajectories satisfy $\lvert x(t)\rvert\le e^{-t/4}$ and enter $0<\lvert x\rvert<1/\sqrt6$ by $T=5$. Lemma~\ref{lem:detect} gives path score one, so this eligible pair has zero encounter coverage at $\nu_{\mathrm{exc}}=1$.

\subsection{Occupation coverage}
\label{app:bridge-occ}

An occupation law samples a state at a uniformly chosen time along a deployed trajectory. It measures how long a path spends in a region; encounter coverage measures whether the path reaches a region with a high warning. Temporal regularity relates the two. The lower and upper ramps use different thresholds so that even a small upper-ramp value requires appreciable lower-ramp mass.

The occupation premise below tests only losses generated by the declared class. This use of function-class-restricted transfer has precedents in Bellman-residual coverage \citep[Definition~1]{xie2021bellman} and model-error coverage \citep[Definition~1]{uehara2022pessimistic}. Those coefficients compare distributional averages; the two-ramp argument supplies the additional step from an average along a trajectory to its largest warning.

\begin{proposition}[Peak and average warning]
\label{prop:tworamp}
Fix $0\le a<b<\theta$ and $T>0$. Let $w:[0,T]\to[0,\infty)$ be $K_s$-Lipschitz, and write $\Delta=b-a$ and $B_\theta=\theta-b$. For $K_s>0$, define
\begin{equation}
\label{eq:Jlo}
J_{\mathrm{lo}}=
\frac1T\left[
\min\left\{T,\frac{B_\theta}{K_s}\right\}
+\frac{\Delta^3-
\bigl[\Delta-(K_sT-B_\theta)_+\bigr]_+^3}{3K_s\Delta^2}
\right].
\end{equation}
For $K_s=0$, set $J_{\mathrm{lo}}=1$. Then
\begin{equation}
\label{eq:tworamp}
\sup_{0\le t\le T}\psihi(w(t))
\le\frac{1}{J_{\mathrm{lo}}}
\frac1T\int_0^T\psilo(w(t))\,\dd t.
\end{equation}
When $K_sT\ge\theta-a$, the constant simplifies to
\[
J_{\mathrm{lo}}=
\frac{\theta-b+(b-a)/3}{K_sT}.
\]
The factor $1/J_{\mathrm{lo}}$ is sharp over the stated class of scalar paths.
\end{proposition}

\begin{proof}
If $K_s=0$, the path is constant and $\psihi\le\psilo$, proving the result. Suppose $K_s>0$, and let $P=\max_tw(t)$. If $P\le b$, the upper-ramp maximum is zero. It remains to consider $P>b$, attained at a time $\tau$.

\emph{The least occupation for a fixed peak.}
By Lipschitz continuity and nonnegativity,
$w(t)\ge[P-K_s|t-\tau|]_+$.
Since the lower ramp is nondecreasing,
\[
\int_0^T\psilo(w(t))\,\dd t
\ge\int_0^T\psilo\bigl([P-K_s|t-\tau|]_+\bigr)\,\dd t.
\]
Define
$\Phi(s)=\int_0^s\psilo([P-K_sv]_+)\,\dd v$.
Its integrand is nonincreasing, so $\Phi$ is concave. The integral of the tent centered at $\tau$ equals $\Phi(\tau)+\Phi(T-\tau)$, a concave function of $\tau$. It is minimized at an endpoint. Thus
\begin{equation}
\label{eq:tent-integral}
\int_0^T\psilo(w(t))\,\dd t\ge I(P),
\qquad
I(P)=\int_0^T\psilo\bigl([P-K_st]_+\bigr)\,\dd t.
\end{equation}

\emph{Comparing peaks below and above $\theta$.}
The function $I$ is nondecreasing. Write $u=P-b>0$. When $u<K_sT$, the endpoint tent stays above $b$ for time $u/K_s$, giving $I(P)\ge u/K_s$. A change of variables also gives, almost everywhere,
\[
0\le I'(P)=
\frac{1-\psilo([P-K_sT]_+)}{K_s}
\le\frac1{K_s}.
\]
When $u\ge K_sT$, $I(P)=T$ and $I'(P)=0$. In both cases, $uI'(P)\le I(P)$, and therefore
\[
\frac{\mathrm d}{\mathrm dP}\frac{(P-b)^2}{I(P)}
=
\frac{(P-b)\bigl[2I(P)-(P-b)I'(P)\bigr]}{I(P)^2}
\ge0.
\]
For $b<P<\theta$, use $\psihi(P)=(P-b)^2/B_\theta^2$ to conclude
\[
\frac{\psihi(P)}{I(P)}
\le\frac{\psihi(\theta)}{I(\theta)}
=\frac1{I(\theta)}.
\]
For $P\ge\theta$, the same inequality follows from $\psihi(P)=1$ and $I(P)\ge I(\theta)$. Combining these cases with \eqref{eq:tent-integral} gives
\[
\sup_t\psihi(w(t))
\le\frac1{I(\theta)}\int_0^T\psilo(w(t))\,\dd t.
\]

\emph{Evaluating the constant.}
The endpoint tent of height $\theta$ first spends $\min\{T,B_\theta/K_s\}$ time on the lower ramp's plateau. If time remains, it descends through the quadratic ramp. Integration over these two parts gives exactly $I(\theta)=TJ_{\mathrm{lo}}$ with \eqref{eq:Jlo}. If $K_sT\ge\theta-a$, the descent is complete and the quadratic part contributes $\Delta/(3K_s)$, giving the simplified expression.

Finally, $w(t)=[\theta-K_st]_+$ attains upper-ramp maximum one and lower-ramp integral $TJ_{\mathrm{lo}}$. Equality holds in \eqref{eq:tworamp} for this path, proving the stated sharpness.
\end{proof}

The endpoint tent gives the sharp constant for the class of scalar Lipschitz paths. Applied to a control system, the inequality supplies a sufficient encounter coefficient whenever its occupation law satisfies the following coverage condition.

\begin{corollary}[Coverage from occupation]
\label{cor:occ}
Let $\mu_{h,T}$ be the law of $\phi_t^h(\xi)$ for $\xi\sim D$ and an independent uniform time $t\in[0,T]$. Suppose, for every eligible $h$,
\begin{equation}
\label{eq:occupation-assumption}
\Ex_{\mu_{h,T}}\psilo(\haz_h)
\le\frac1{\nu_{\mathrm{occ}}}
\Ex_{\muE}\psilo(\haz_h),
\qquad \nu_{\mathrm{occ}}\in(0,1].
\end{equation}
If $K_s$ is a common temporal Lipschitz bound, encounter coverage holds with the valid choice
\[
\nuenc=\nu_{\mathrm{occ}}J_{\mathrm{lo}}.
\]
Equivalently, the largest valid encounter coefficient is at least this value. For $a=\theta/4$, $b=\theta/2$ and $K_sT\ge\theta-a$,
$1/J_{\mathrm{lo}}=12K_sT/(7\theta)$.
\end{corollary}

\begin{proof}
Apply Proposition~\ref{prop:tworamp} to each nonzero deployed trajectory; the origin contributes zero. Then take expectations over the initial condition and use \eqref{eq:occupation-assumption}:
\begin{align*}
\Ex_\xi S_h(\xi)
&\le\frac1{J_{\mathrm{lo}}}\Ex_{\mu_{h,T}}\psilo(\haz_h)\\
&\le\frac1{\nu_{\mathrm{occ}}J_{\mathrm{lo}}}
\Ex_{\muE}\psilo(\haz_h)\\
&\le\frac{L_h}{\nu_{\mathrm{occ}}J_{\mathrm{lo}}}.
\end{align*}
The last step bounds a weighted record average by the episode maximum. It is an equality when $H_h$ is the weighted-average episode loss with the same record law. The stated value of $1/J_{\mathrm{lo}}$ follows by substituting the specified thresholds into Proposition~\ref{prop:tworamp}.
\end{proof}

The factor $J_{\mathrm{lo}}$ accounts for the shortest time a Lipschitz path can spend near a warning peak. A different logging rule or a more restricted controller class may give a larger coefficient. Appendix~\ref{app:lower} shows why the logging rule matters even for an exponentially stable expert with independent resets.

\subsection{Low-loss localization}

Coverage can be easier to establish for pairs with small population loss. A simultaneous source-loss bound identifies when the selected pair belongs to such a set. The next result uses the same confidence event for selection and transfer.

\begin{proposition}[Coverage on low-loss pairs]
\label{prop:local}
Fix $r_0>0$ before sampling and suppose encounter coverage holds for
$\mathcal H(r_0)=\{h\text{ admissible}:L_h\le r_0\}$.
Let $U_h$ be a simultaneous upper confidence bound for $L_h$ over the full selectable class. Then
\[
Q_N=
\begin{cases}
\min\{1,U_{\hhat}/\nuenc\},&U_{\hhat}\le r_0,\\
1,&U_{\hhat}>r_0
\end{cases}
\]
is sound at the same confidence level. More generally, suppose coverage holds with coefficient $\nu_j$ on $\mathcal H(r_j)$ for each member of a fixed countable family $(r_j,\nu_j)$. The report
\[
Q_N=\min\left\{1,
\inf_{j:U_{\hhat}\le r_j}\frac{U_{\hhat}}{\nu_j}
\right\}
\]
is sound without additional confidence allocation, with the infimum of an empty set interpreted as $+\infty$.
\end{proposition}

\begin{proof}
On the simultaneous confidence event, any index satisfying $U_{\hhat}\le r_j$ also satisfies
$L_{\hhat}\le U_{\hhat}\le r_j$.
Thus $\hhat\in\mathcal H(r_j)$, and the corresponding coverage premise and \eqref{eq:bridge-proof} give
$\err(\hhat)\le U_{\hhat}/\nu_j$.
This holds for every qualifying index on the same event. Taking their infimum and using $\err\le1$ proves the claim. The coverage conditions are deterministic population premises, so they require no statistical union bound. Countability ensures measurability of the reported infimum.
\end{proof}

After fitting, the method computes the loss bound and uses the supplied coefficient for a low-loss set that contains the fitted pair. For a finite-library report, using the loss-bound function defined in the next appendix, eligibility and \PASS\ require only $U(\Hhat_{\hhat},c)\le\min\{r_0,\epsilon\nuenc\}$.

\subsection{Geometric consequences and a shrinking exceptional ball}
\label{app:geometry}

A small probability of certificate failure can also yield a spatial statement when neighborhoods have known probability mass. We give two distinct consequences. The first starts from a valid deployed-trajectory risk bound and gives a finite-horizon envelope. The second starts from the logged warning loss and uses spatial coverage to certify an invariant sublevel set. Both arguments retain near-origin failures in the strict risk \eqref{eq:err}.

The initial-state neighborhood argument follows the principle of \citet[Section~5, Theorem~5.1]{boffi2021learning}. Their result uses incremental stability of the observed flow. Our first statement instead uses a finite-horizon sensitivity bound for the \emph{replacement} flow, which may grow with the horizon. The spatial-loss variant below uses density of logged states on a region and verifies that deployment stays in that region through a Lyapunov sublevel condition.

\paragraph{State neighborhoods and flow sensitivity.}
Write $\overline B(x,r)$ for a closed Euclidean ball and $v_n=\operatorname{vol}_n(\overline B(0,1))$ for its $n$-dimensional volume. For a compact set $Y\subset\Omega$ and $r>0$, let
$Y^{\ominus r}=\{x\in Y:\overline B(x,r)\subseteq Y\}$
be its trimmed interior; this set may be empty. Fix an admissible pair $h$ and write $F_{\mathrm{cl},h}=\fstar+g\pi_h$ for its true deployed field. If $L_\pi$ is a valid Lipschitz bound for its feedback on $\Omega=B_R$, valid bounds are
\begin{align}
L_{\mathrm{cl}}&=L_f+G L_\pi+L_g C R,\label{eq:geometry-Lcl}\\
L_R&=H R(A+L_{\mathrm{cl}}+\lambda),
\qquad A=L_f+GC.\label{eq:geometry-LR}
\end{align}
Here $L_R$ bounds the Lipschitz constant of the unnormalized residual $R_h$, not the modeling radius $R$. Indeed, $\|F_{\mathrm{cl},h}(x)\|\le A\|x\|$, $\|\nabla V(x)\|\le H\|x\|$, and $\nabla V$ is $H$-Lipschitz. Expanding the two-point difference of $\nabla V^\top F_{\mathrm{cl},h}+\lambda V$ on the convex ball proves \eqref{eq:geometry-LR}. Likewise, expanding $g(x)\pi_h(x)-g(y)\pi_h(y)$ proves \eqref{eq:geometry-Lcl}. For trajectories remaining in $\Omega$ through $T$, Gr\"onwall's inequality therefore gives a valid sensitivity constant $G_T=e^{L_{\mathrm{cl}}T}$ in
\begin{equation}
\label{eq:geometry-sensitivity}
\|\phi_t^h(\xi)-\phi_t^h(\xi')\|
\le G_T\|\xi-\xi'\|,\qquad 0\le t\le T.
\end{equation}
Sharper proved bounds can replace these constants. No contraction of the learned flow is assumed.

\begin{proposition}[A radius from deployment risk]
\label{prop:risk-geometry}
Suppose $D$ is uniform on a compact set $X$ of positive $n$-dimensional volume. Assume all deployed trajectories of $h$ from $X$ exist in $\Omega$ through $T$ and satisfy the sensitivity bound \eqref{eq:geometry-sensitivity}. Let $R_h$ be $L_R$-Lipschitz on their domain. If $\err(h)\le Q$ with $0<Q<1$, fix $\kappa>0$ and $\eta_g\in(0,1)$, and define
\begin{align}
\varrho_Q&=\left(\frac{(1+\kappa)Q\operatorname{vol}_n(X)}{v_n}\right)^{1/n},
&\Delta_Q&=L_R G_T\varrho_Q,\label{eq:geometry-risk-radius}\\
r_{\mathrm{bad}}(Q)&=\sqrt{\frac{\Delta_Q}{\eta_g\lambda\alpha}}.\label{eq:geometry-bad-radius}
\end{align}
For every $\xi\in X^{\ominus\varrho_Q}$ and $0\le t\le T$,
\begin{align}
R_h(\phi_t^h(\xi))&\le\Delta_Q,\label{eq:geometry-residual}\\
V(\phi_t^h(\xi))&\le e^{-\lambda t}V(\xi)
+\frac{\Delta_Q}{\lambda}(1-e^{-\lambda t}).\label{eq:geometry-envelope}
\end{align}
Along these trajectories,
\begin{equation}
\label{eq:geometry-outside}
\frac{\mathrm d}{\mathrm dt}V(\phi_t^h(\xi))
\le-(1-\eta_g)\lambda V(\phi_t^h(\xi))
\quad\text{whenever }\|\phi_t^h(\xi)\|\ge r_{\mathrm{bad}}(Q).
\end{equation}
For $Q=0$, exact certificate decay holds for every $\xi\in\operatorname{supp}(D)$ through $T$, and the exceptional radius is zero. The bound $Q=1$ yields no geometric conclusion of this type.
\end{proposition}

\begin{proof}
Let $\mathcal B_h=\{\xi\in X:\exists t\in[0,T],\ R_h(\phi_t^h(\xi))>0\}$ be the bad initial set. It is measurable by continuity of the residual and the flow; the time maximum may equivalently be taken over a fixed countable dense subset of $[0,T]$. The volume of the bad initial set is at most $Q\operatorname{vol}_n(X)$.

For $0<Q<1$ and $\xi\in X^{\ominus\varrho_Q}$, the ball $\overline B(\xi,\varrho_Q)$ has volume $(1+\kappa)Q\operatorname{vol}_n(X)$, strictly larger than the volume of $\mathcal B_h$. It therefore contains $\xi'\notin\mathcal B_h$. This \emph{same} initial condition obeys $R_h(\phi_t^h(\xi'))\le0$ for every $t\in[0,T]$. Sensitivity and residual regularity give
\[
R_h(\phi_t^h(\xi))
\le R_h(\phi_t^h(\xi'))+L_R\|\phi_t^h(\xi)-\phi_t^h(\xi')\|
\le L_R G_T\varrho_Q=\Delta_Q.
\]
Integration of $\dot V+\lambda V\le\Delta_Q$ proves \eqref{eq:geometry-envelope}. If $\|x\|\ge r_{\mathrm{bad}}(Q)$, then $\Delta_Q\le\eta_g\lambda\alpha\|x\|^2\le\eta_g\lambda V(x)$, proving \eqref{eq:geometry-outside}.

When $Q=0$, a positive residual at some time from a point of $\operatorname{supp}(D)$ would, by continuity in the initial condition, remain positive at that time on a neighborhood of positive $D$-mass. This contradicts zero risk. Thus every supported initial condition has nonpositive residual throughout the horizon, and Corollary~\ref{cor:decay} applies. The support qualification excludes isolated zero-volume appendages of a set chosen to represent the uniform law. When $Q=1$, a ball cannot be forced to contain a good initial condition by its probability mass; the argument supplies no nonempty certified set.
\end{proof}

The radius $\varrho_Q$ trims the \emph{initial} set, whereas $r_{\mathrm{bad}}(Q)$ describes a neighborhood of the equilibrium in the \emph{state} space. The latter is derived from the error bound, with all observations and violations retained. With fixed geometry and regularity constants, $r_{\mathrm{bad}}(Q)=O(Q^{1/(2n)})$. Inserting any valid learned-pair report $Q_N<1$ preserves its confidence, because the proposition is a deterministic implication on the same event. If $Q_N=\widetilde O(p/(\nuenc N))$, this yields $r_{\mathrm{bad}}=\widetilde O((p/(\nuenc N))^{1/(2n)})$. A shrinking guaranteed radius requires a vanishing risk bound, controlled sensitivity constants and a nonempty trimmed set. The guarantee extends through $T$.

For a nonuniform initial law, the same proof applies on
\[
\{\xi\in\operatorname{supp}(D):D(\overline B(\xi,r))>Q\},
\]
with $\Delta=L_R G_T r$. A known lower bound on the probability mass near each initial state can therefore replace uniformity. Such initial-state geometry is separate from the logged-to-deployed coverage premise used to obtain $Q$.

\subsection{Spatial logging yields an invariant practical-stability region}
\label{app:source-geometry}

A lower density bound on logged states gives a second way to find a nearby state with nonpositive residual. This argument begins with the source loss and does not require an encounter coefficient. Let $\muE$ be the fixed weighted record law of Appendix~\ref{app:notation}. For an episode-maximum loss, this record law may be chosen solely for the proof. In particular, if every episode includes its reset state, assigning all record weight to that state gives $\muE=D$ and still satisfies $\Ex_{\muE}\psilo(\haz_h)\le L_h$.

For the chosen $\muE$, the bound $\Ex_{\muE}\psilo(\haz_h)\le L_h$ controls the mass of states with positive residual. Suppose the logged-state law has density at least $c_\mu>0$ on a compact region $Y\subset\Omega$, and $R_{\hhat}$ is $L_R$-Lipschitz there. For $0<U<1$ with $L_{\hhat}\le U$, fix $\kappa>0$, $\eta_g\in(0,1)$, and let $v_n$ be the volume of the unit ball. Define
\begin{equation}
\label{eq:geometry-main}
\varrho_U=\left(\frac{(1+\kappa)U}{c_\mu v_n}\right)^{1/n},\qquad
\Delta_U=L_R\varrho_U,\qquad
r_{\mathrm{bad}}=\sqrt{\frac{\Delta_U}{\eta_g\lambda\alpha}}.
\end{equation}
At every state whose radius-$\varrho_U$ ball lies in $Y$, the residual is at most $\Delta_U$: otherwise that whole ball would carry warning loss one and mass greater than $U$. If a compact full sublevel $K_c=\{x\in\Omega:\Vhat(x)\le c\}$ lies in this trimmed region and $c>\Delta_U/\lambda$, it is forward invariant, and for every $\xi\in K_c$ and $t\ge0$,
\begin{equation}
\label{eq:practical-main}
\Vhat(\phi_t^{\hhat}(\xi))\le e^{-\lambda t}\Vhat(\xi)+\frac{\Delta_U}{\lambda}(1-e^{-\lambda t}).
\end{equation}
Outside the radius-$r_{\mathrm{bad}}$ ball, $\dot{\Vhat}\le-(1-\eta_g)\lambda\Vhat$. With fixed constants, $r_{\mathrm{bad}}=O(U^{1/(2n)})$ and hence $\widetilde O((p/N)^{1/(2n)})$ at a realizable scenario source-loss rate. This gives practical stability on the certified sublevel. The sharper estimate in Proposition~\ref{prop:radius} uses a two-point bound on the same residual that retains the distance to the equilibrium. Proposition~\ref{prop:source-geometry} proves the statement and handles $U=0$; Proposition~\ref{prop:risk-geometry} gives the complementary finite-horizon radius $O(Q_N^{1/(2n)})$ from a valid deployment-risk bound and flow sensitivity.

\begin{proposition}[An invariant sublevel from logs]
\label{prop:source-geometry}
Suppose the standing dynamics, class, and QP conditions hold, so that $R_h>0$ implies $\psilo(\haz_h)=1$ pointwise. Let $Y\subset\Omega$ be compact and suppose there is a known $c_\mu>0$ such that
\begin{equation}
\label{eq:source-density}
\muE(A)\ge c_\mu\operatorname{vol}_n(A)
\quad\text{for every measurable }A\subseteq Y.
\end{equation}
Let $R_h$ be $L_R$-Lipschitz on $Y$, and suppose $L_h\le U$ with $0<U<1$. Fix $\kappa>0$ and define
\begin{equation}
\label{eq:source-geometry-radius}
\varrho_U=\left(\frac{(1+\kappa)U}{c_\mu v_n}\right)^{1/n},
\qquad
\Delta_U=L_R\varrho_U.
\end{equation}
Then $R_h(x)\le\Delta_U$ at every $x\in Y^{\ominus\varrho_U}$.

If there is a level $c>\Delta_U/\lambda$ for which the full sublevel set
\begin{equation}
\label{eq:source-sublevel}
K_c=\{x\in\Omega:V(x)\le c\}
\end{equation}
is compact and contained in $Y^{\ominus\varrho_U}$, then $K_c$ is forward invariant. Every solution from $K_c$ exists for all $t\ge0$ and satisfies
\begin{equation}
\label{eq:source-global-envelope}
V(\phi_t^h(\xi))\le e^{-\lambda t}V(\xi)
+\frac{\Delta_U}{\lambda}(1-e^{-\lambda t}),
\qquad \xi\in K_c,\quad t\ge0.
\end{equation}
For each $\eta_g\in(0,1)$, certificate decrease at rate $(1-\eta_g)\lambda$ holds on $K_c$ outside the ball of radius
\begin{equation}
\label{eq:source-bad-radius}
r_{\mathrm{src}}(U)=\sqrt{\frac{L_R}{\eta_g\lambda\alpha}}
\left(\frac{(1+\kappa)U}{c_\mu v_n}\right)^{1/(2n)}.
\end{equation}
When $U=0$, $R_h\le0$ on $\operatorname{supp}(\muE)\cap\Omega$. Any compact positive sublevel $K_c\subset\operatorname{supp}(\muE)\cap\Omega$ is then forward invariant with exact exponential certificate decay. For $U=1$, this construction yields no informative certificate.
\end{proposition}

\begin{proof}
The detector and the record-law inequality imply the spatial failure-mass bound
\begin{equation}
\label{eq:source-spatial-mass}
\muE\{x\in\Omega:R_h(x)>0\}
\le\Ex_{\muE}\psilo(\haz_h)
\le L_h\le U.
\end{equation}
For $x\in Y^{\ominus\varrho_U}$, the ball $\overline B(x,\varrho_U)$ lies in $Y$ and, by \eqref{eq:source-density}, has mass at least $(1+\kappa)U>U$. If $R_h(x)>L_R\varrho_U$, Lipschitz continuity would make $R_h$ strictly positive throughout this ball, contradicting \eqref{eq:source-spatial-mass}. Thus $R_h(x)\le\Delta_U$. This argument requires no measurable choice of a neighboring state.

On the boundary of $K_c$ inside $\Omega$, continuity of $V$ gives $V=c$, and consequently
$\dot V=R_h-\lambda V\le\Delta_U-\lambda c<0$.
The vector field is locally Lipschitz, so solutions are unique and $V$ along each solution is continuously differentiable. A solution starting on this boundary immediately enters its interior. A solution starting inside cannot first cross the level $c$ from below, because its derivative at that crossing would have to be nonnegative, contradicting the strict boundary inequality. Thus $K_c$ is forward invariant for as long as the solution exists. Compactness of $K_c$ in the open domain $\Omega$ then permits continuation for all positive times. No differentiability of the QP's active-set map or separate regular-value assumption on $c$ is needed.

The residual bound now holds along the entire solution. Integrating $\dot V+\lambda V\le\Delta_U$ proves \eqref{eq:source-global-envelope}. The inequality $\Delta_U\le\eta_g\lambda\alpha\|x\|^2\le\eta_g\lambda V(x)$ outside \eqref{eq:source-bad-radius} proves the reduced-rate decrease statement. In particular,
\[
\limsup_{t\to\infty}\|\phi_t^h(\xi)\|
\le\sqrt{\frac{\Delta_U}{\lambda\alpha}}.
\]

If $U=0$, \eqref{eq:source-spatial-mass} and continuity of $R_h$ imply $R_h\le0$ at every point of the real-state support of $\muE$ in $\Omega$. At a positive sublevel boundary the derivative is then at most $-\lambda c<0$, so the same invariance and continuation argument applies with $\Delta_U=0$. For $U=1$, a probability measure or subprobability record law cannot put mass strictly larger than $U$ on a ball, and the geometric argument gives no certificate.
\end{proof}

\paragraph{Containment under ball logging.}
If $Y=\overline B(0,R_{\log})$ with $R_{\log}<R$ and $\varrho_U<R_{\log}$, the class lower bound $V(x)\ge\alpha\|x\|^2$ gives a simple sufficient condition:
\begin{equation}
\label{eq:source-ball-level}
\frac{\Delta_U}{\lambda}<c
\le\alpha(R_{\log}-\varrho_U)^2.
\end{equation}
It places $K_c$ inside $\overline B(0,R_{\log}-\varrho_U)=Y^{\ominus\varrho_U}$ and inside a compact subset of $\Omega$. The interval is nonempty precisely when its displayed strict lower endpoint is below its upper endpoint. Tighter sublevel containment checks may use the fitted $V$ itself. For uniform reset logging on this ball, $c_\mu=1/(v_nR_{\log}^n)$ is known from the sampling rule. Uniformity of resets alone does not verify encounter coverage; here it is used for the different spatial inequality \eqref{eq:source-spatial-mass}.

A simultaneous source-loss bound allows $U=U_{\hhat}$ and the sublevel to be chosen after fitting without a new confidence penalty. The regularity and density bounds must remain valid, and the containment check must be proved or certified. With fixed constants and $U_{\hhat}\to0$, the exceptional radius is $O(U_{\hhat}^{1/(2n)})$; a realizable source-loss rate $\widetilde O(p/N)$ yields $\widetilde O((p/N)^{1/(2n)})$. The radius can have a nonzero approximation floor. The conclusion is all-time \emph{practical} stability on the certified sublevel; for $U>0$ it permits a positive limiting radius. A numerical application requires certification of \eqref{eq:source-ball-level}, or a sharper containment condition, in addition to the source-loss bound.

\section{Statistical guarantees}
\label{app:stat}

To apply the deployment guarantee, we need an upper confidence bound on the mean warning loss of a fresh expert episode. The fitting procedure determines which bound applies. We consider a fixed list of pairs, a continuously parameterized class and a convex fit for each member of a certificate library. We then ask when the resulting report meets the requested tolerance and how to account for numerical optimization error.

Throughout, the episodes $E_1,\ldots,E_N$ are independent and identically distributed, $H_h(E)\in[0,1]$, $L_h=\Ex H_h(E)$, and $\Hhat_h=N^{-1}\sum_iH_h(E_i)$. The results apply both to the episode maximum and to the weighted loss defined in Appendix~\ref{app:notation}. Dependence between records in an episode is unrestricted.

\subsection{A finite library}

For $q,p\in[0,1]$ and $c\ge0$, define binary relative entropy and its two upper inversions by
\begin{align}
\kl(q\|p)&=q\log\frac qp+(1-q)\log\frac{1-q}{1-p},\label{eq:binary-kl}\\
U(q,c)&=\sup\{p\in[q,1]:\kl(q\|p)\le c\},\label{eq:kl-upper}\\
V_+(\ell,c)&=\sup\{q\in[\ell,1]:\kl(q\|\ell)\le c\}.
\label{eq:kl-empirical-upper}
\end{align}
The usual endpoint conventions apply: $0\log0=0$, $\kl(0\|0)=\kl(1\|1)=0$, and $\kl(q\|0)=+\infty$ for $q>0$ (similarly at the opposite endpoint). In particular, $U(0,c)=1-e^{-c}$ and $V_+(0,c)=0$. The first inversion bounds a population mean using its empirical mean. The second controls the empirical loss of a fixed comparator.

\begin{lemma}[Bounded-loss tails]
\label{lem:kl}
Let $Y_1,\ldots,Y_N$ be i.i.d.\ random variables in $[0,1]$, with mean $\ell$ and average $\bar Y$. Then
\begin{align*}
\Prob\{\bar Y\le q\}&\le e^{-N\kl(q\|\ell)} &&(q<\ell),\\
\Prob\{\bar Y\ge q\}&\le e^{-N\kl(q\|\ell)} &&(q>\ell).
\end{align*}
Consequently, for every $c>0$, $\Prob\{\ell>U(\bar Y,c)\}\le e^{-Nc}$.
\end{lemma}
\begin{proof}
For any real $t$, convexity of the exponential gives $e^{ty}\le1-y+ye^t$ on $[0,1]$. Taking expectations and using independence yields
$\Ex e^{t\sum_iY_i}\le(1-\ell+\ell e^t)^N$.
For $t<0$, the exponential Markov inequality therefore bounds the lower tail by
$\Prob\{\bar Y\le q\}\le\exp(N[\log(1-\ell+\ell e^t)-tq])$.
For $0<q<\ell<1$, minimizing the right side uses $e^t=q(1-\ell)/(\ell(1-q))$ and gives $e^{-N\kl(q\|\ell)}$. Choosing $t>0$ proves the upper tail. The endpoint cases follow by limits or directly from boundedness.

For fixed $\ell$, the event $\ell>U(\bar Y,c)$ requires $\bar Y<\ell$ and $\kl(\bar Y\|\ell)>c$. The map $q\mapsto\kl(q\|\ell)$ decreases on $[0,\ell]$, so this is a lower-tail event with a deterministic boundary. If that boundary exists, the preceding tail bound gives probability at most $e^{-Nc}$; otherwise the event is empty. The exponential parameter is thus optimized at a fixed mean, without a data-dependent choice in the probability bound.
\end{proof}

This elementary lemma already permits selection using the same data: one first makes the confidence event simultaneous over the library and then selects within that event.

\begin{theorem}[Finite class of fixed pairs]
\label{thm:finite}
Let $\mathcal H_0$ contain $M$ fixed certificate--predictor pairs, chosen before sampling. With probability at least $1-\delta$,
\[
L_h\le U\!\left(\Hhat_h,\frac{\log(M/\delta)}{N}\right)
\qquad\text{for every }h\in\mathcal H_0.
\]
Hence every same-batch selection from $\mathcal H_0$ has the sound deployment report obtained by dividing this upper bound by $\nuenc$ and capping at one, whenever the encounter-coverage premise holds over the selectable pairs.
\end{theorem}
\begin{proof}
Apply Lemma~\ref{lem:kl} to each pair with $c=\log(M/\delta)/N$. Each failure event has probability at most $\delta/M$, so their union has probability at most $\delta$. On the complementary event the bound holds at the selected pair, and Theorem~\ref{thm:bridge} gives the deployment statement.
\end{proof}

Here $M$ counts complete pairs fixed before sampling. When only the $K$ certificates are fixed and a predictor is fitted for each, the scenario argument below accounts for the extra selection. For a countable library one may instead assign fixed weights $p_h>0$ with $\sum_hp_h\le1$ and use $c_h=\log(1/(\delta p_h))/N$; the same weighted union bound applies. Predetermined model branches or thresholds can be included in this way.

To relate a report to approximation quality, fix a comparator $h_c$ with $L_{h_c}=\ell$ and suppose $\Hhat_{\hhat}\le\Hhat_{h_c}+\tau$. Set $c=\log(M/\delta)/N$ and $c_\beta=\log(1/\beta)/N$. Lemma~\ref{lem:kl} gives, with probability at least $1-\beta$,
\begin{equation}
Q_N\le\min\!\left\{1,\frac{U(\min\{1,V_+(\ell,c_\beta)+\tau\},c)}{\nuenc}\right\}.
\label{eq:nested-report}
\end{equation}
This is a bound on the value of the reported quantity. Its simultaneous interpretation with deployment soundness has confidence at least $1-\delta-\beta$.

For a more familiar rate, the elementary entropy bounds imply
$U(q,c)\le q+\sqrt{2qc}+2c$ and $V_+(\ell,c)\le\ell+\sqrt{2\ell c}+2c$.
For example, $\kl(q\|p)\ge(p-q)^2/(2p)$ for $p\ge q$ follows by integrating $\partial_p\kl(q\|p)=(p-q)/(p(1-p))$. The analogous inequality $\kl(q\|\ell)\ge(q-\ell)^2/(2q)$ for $q\ge\ell$ follows by integrating its second derivative. Solving the resulting quadratic inequalities proves these bounds. With $\ell_\tau=\ell+\tau$ and $C_0=\log(M/\delta)+\log(1/\beta)$, substitution into \eqref{eq:nested-report} gives
\begin{equation}
Q_N\le\min\!\left\{1,\frac{\ell_\tau+2\sqrt{\ell_\tau C_0/N}+3C_0/N}{\nuenc}\right\}.
\label{eq:finite-optimistic}
\end{equation}
The exact nested report is preferable when numerical constants matter. The rate separates the contributions of approximation, optimization, and sample size.

\subsection{Continuous classes}

For a continuously parameterized class, we approximate every candidate by a member of a finite cover. We cover the square root of the episode loss, $r_h(E)=\sqrt{H_h(E)}$, because the square root of the warning ramp is Lipschitz.

\begin{proof}[Proof of Theorem~\ref{thm:stat}]
Let $h_j$ be a fixed center with $\sup_E|r_h(E)-r_{h_j}(E)|\le\eta$. Minkowski's inequality for the population and empirical $L^2$ norms gives
\begin{equation}
\sqrt{L_h}\le\sqrt{L_{h_j}}+\eta,
\qquad
\sqrt{\Hhat_{h_j}}\le\sqrt{\Hhat_h}+\eta.
\label{eq:root-triangles}
\end{equation}
Apply Theorem~\ref{thm:finite} to the $K_\eta$ fixed centers, with $c_\eta=\log(K_\eta/\delta)/N$. On its simultaneous event, monotonicity of $U$ and \eqref{eq:root-triangles} give
\begin{align}
L_h&\le J_\eta(\Hhat_h,c_\eta),\label{eq:root-report}\\
J_\eta(q,c)&=\min\!\left\{1,\left[\eta+\sqrt{U\!\left(\min\{1,(\sqrt q+\eta)^2\},c\right)}\right]^2\right\}.
\label{eq:J-definition}
\end{align}
Every pair has a center on this one event, so the result is simultaneous over the continuous class. The centers need only define bounded measurable losses; admissibility and encounter coverage are required of the returned pair.

Suppose next that $r_h$ is uniformly $A_H$-Lipschitz in a parameter from a Euclidean ball of radius $R_H$ in $\mathbb R^q$. A parameter net at resolution $\eta/A_H$ gives
$K_\eta\le(1+2A_HR_H/\eta)^q$.
Additional fixed model branches multiply this covering number. To avoid losing the root correction, use both terms in \eqref{eq:root-triangles}: since $\sqrt{U(q,c)}\le\sqrt q+\sqrt{2c}$,
\begin{equation}
J_\eta(q,c)\le\min\{1,(\sqrt q+2\eta+\sqrt{2c})^2\}.
\label{eq:root-readable}
\end{equation}
Choose $\eta=N^{-1/2}$ and put $B=2A_HR_H$. Since $(2\eta+\sqrt{2c_\eta})^2\le8\eta^2+4c_\eta$, the preceding bound implies the main-text report
\[
L_h\le\min\{1,(\sqrt{\Hhat_h}+\sqrt{\Gamma_N})^2\},
\qquad
\Gamma_N=
\frac{8+4q\log(1+B\sqrt N)+4\log(1/\delta)}{N}.
\]
For a fixed comparator of loss $\ell$, put $c_\beta=\log(1/\beta)/N$ and $\ell_\tau=\ell+\tau$. On the comparator's upper-tail event,
\[
\Hhat_{\hhat}\le V_+(\ell,c_\beta)+\tau
\le \ell_\tau+\sqrt{2\ell_\tau c_\beta}+2c_\beta
\le(\sqrt{\ell_\tau}+\sqrt{2c_\beta})^2.
\]
Substitution into the main-text report therefore gives
\begin{align}
Q_N&\le\frac{(\sqrt{\ell_\tau}+\sqrt{2c_\beta}+\sqrt{\Gamma_N})^2}{\nuenc}\wedge1\nonumber\\
&\le\frac1{\nuenc}\left[\ell_\tau+
8\sqrt{\frac{\ell_\tau\mathcal C_N}{N}}+
\frac{16\mathcal C_N}{N}\right]\wedge1,
\label{eq:parametric-explicit}
\end{align}
where $\mathcal C_N=1+q\log(1+B\sqrt N)+\log(1/(\delta\beta))$. Indeed,
$(\sqrt{2c_\beta}+\sqrt{\Gamma_N})^2\le4c_\beta+2\Gamma_N\le16\mathcal C_N/N$.
The report is sound with confidence $1-\delta$; the comparator bound on its value holds with confidence $1-\beta$. Combining the events gives confidence $1-\delta-\beta$. This proves the approximation-sensitive rate in the theorem.
\end{proof}

The root cover needs resolution $N^{-1/2}$ in parameter space. Its low-loss rate is of order $q\log N/N$, while the square-root term records the cost of nonzero comparator loss. The next lemma checks the required modulus for the losses and features used here.

\begin{lemma}[Root-loss modulus]
\label{lem:modulus}
For either the maximum or weighted-average episode loss,
\[
\sup_E|r_h(E)-r_{h'}(E)|\le\frac{\sup_{x\ne0}|\haz_h(x)-\haz_{h'}(x)|}{b-a}.
\]
For a fixed quadratic certificate $V(x)=x^\top Px$, $P\succeq0$, and $F_W(x)=W\phi(x)$ with $\|\phi(x)\|\le\kappa_\phi\|x\|$,
\[
\sup_{x\ne0}|\haz_{P,W}(x)-\haz_{P,W'}(x)|
\le2\|P\|_{\mathrm{op}}\kappa_\phi\|W-W'\|_F
\le2\tr(P)\kappa_\phi\|W-W'\|_F.
\]
\end{lemma}
\begin{proof}
Write $\ell_0(s)=\clip((s-a)/(b-a),0,1)$. For a maximum loss, $r_h(E)=\max_j\ell_0(\haz_h(x_j))$; the maximum is nonexpansive in the supremum norm, and $\ell_0$ is $1/(b-a)$-Lipschitz. For a weighted loss, $r_h(E)$ is the Euclidean norm of the vector with coordinates $\sqrt{w_j}\ell_0(\haz_h(x_j))$. The reverse triangle inequality and $\sum_jw_j=1$ give the same bound.

With $P$ fixed, the expert-margin term cancels in the warning difference. The positive part is nonexpansive, while $\nabla V(x)=2Px$ and
\[
\frac{|\nabla V(x)^\top(W-W')\phi(x)|}{\|x\|^2}
\le2\|P\|_{\mathrm{op}}\kappa_\phi\|W-W'\|_F.
\]
Finally, $\|P\|_{\mathrm{op}}\le\tr(P)$ for $P\succeq0$.
\end{proof}

For the pendulum dictionary with two linear features and nine unit-bandwidth anchored Gaussian features, $\kappa_\phi=\sqrt{1+e^{-1}}$. The two linear features contribute $\|x\|^2$. Each Gaussian feature has Lipschitz constant $1/(3\sqrt e)$ and vanishes at zero. Thus their squared contributions sum to at most $e^{-1}\|x\|^2$. The root of an unsquared ramp is only H\"older at its onset. The squared ramp gives the linear modulus used in this cover.

A smooth neural parameterization illustrates that the parametric theorem is not restricted to quadratic certificates. The following construction enforces positivity and the equilibrium conditions directly.

\begin{proposition}[Smooth neural classes]
\label{prop:neural-class}
Let $\psi_{\vartheta_V}:\Omega\to\mathbb R^k$ and $\varphi_{\vartheta_F}:\Omega\to\mathbb R^n$ be neural maps with parameters in fixed bounded sets. Assume the maps and the mixed parameter--state derivatives used below are uniformly bounded, with $\psi$ three times continuously differentiable in the state and $\varphi$ twice continuously differentiable. For a fixed $\alpha>0$, define
\[
V_{\vartheta_V}(x)=\alpha\|x\|^2+
\|\psi_{\vartheta_V}(x)-\psi_{\vartheta_V}(0)\|^2,
\qquad
F_{\vartheta_F}(x)=\varphi_{\vartheta_F}(x)-\varphi_{\vartheta_F}(0).
\]
Then these classes satisfy the origin, positivity, and regularity conditions of Assumption~\ref{ass:classes}. If $D_x\psi_{\vartheta_V}$ and $D_x\varphi_{\vartheta_F}$ are uniformly Lipschitz in their parameters, their normalized warnings have a uniform parameter modulus. Consequently their root episode losses satisfy the premise of Theorem~\ref{thm:stat}.
\end{proposition}
\begin{proof}
Write $a_{\vartheta_V}(x)=\psi_{\vartheta_V}(x)-\psi_{\vartheta_V}(0)$ and suppose $\|D_x\psi_{\vartheta_V}\|\le L_\psi$. Then $\|a_{\vartheta_V}(x)\|\le L_\psi\|x\|$, so
\[
\alpha\|x\|^2\le V_{\vartheta_V}(x)\le(\alpha+L_\psi^2)\|x\|^2.
\]
Moreover $V_{\vartheta_V}(0)=0$ and $\nabla V_{\vartheta_V}(0)=0$. Bounded third state derivatives give a uniformly Lipschitz Hessian. The anchored predictor vanishes at zero, and its bounded first and second state derivatives give the required predictor regularity.

Let $M_\psi$ and $M_\varphi$ be parameter-Lipschitz constants for $D_x\psi_{\vartheta_V}$ and $D_x\varphi_{\vartheta_F}$, let $L_\varphi$ uniformly bound $\|D_x\varphi_{\vartheta_F}\|$, and write $r=\|x\|$. Integration on the line segment from zero to $x$ gives
\[
\|a_{\vartheta_V}(x)-a_{\vartheta_V'}(x)\|\le M_\psi r\|\vartheta_V-\vartheta_V'\|,
\qquad
\|F_{\vartheta_F}(x)-F_{\vartheta_F'}(x)\|\le M_\varphi r\|\vartheta_F-\vartheta_F'\|.
\]
Using $\nabla V_{\vartheta_V}=2\alpha x+2(D_x\psi_{\vartheta_V})^\top a_{\vartheta_V}$ yields
\begin{align*}
|V_{\vartheta_V}(x)-V_{\vartheta_V'}(x)|&\le2L_\psi M_\psi r^2\|\vartheta_V-\vartheta_V'\|,\\
\|\nabla V_{\vartheta_V}(x)-\nabla V_{\vartheta_V'}(x)\|&\le4L_\psi M_\psi r\|\vartheta_V-\vartheta_V'\|.
\end{align*}
Since $\|F_E(x)\|\le L_Er$ and $\|f_\star(x)-F_{\vartheta_F}(x)\|\le(L_f+L_\varphi)r$, these inequalities give uniform parameter moduli for both $q_E$ and $d_h$ after division by $r^2$. For the predictor-parameter contribution use $\|\nabla V_{\vartheta_V}(x)\|\le2(\alpha+L_\psi^2)r$ and the bound on $F_{\vartheta_F}-F_{\vartheta_F'}$. The positive parts preserve these moduli, and Lemma~\ref{lem:modulus} transfers them to the root loss. The prescribed origin value is common to all parameters, so it causes no additional difference.
\end{proof}

Fixed-size networks with bounded parameters and sufficiently smooth activations satisfy these derivative conditions on compact state and parameter domains. The proposition does not cover an arbitrary nonsmooth ReLU certificate under the classical derivative assumptions used here. It provides a concrete admissible smooth architecture, while the statistical theorem remains independent of how its empirical optimization is performed.

The sharper nested report \eqref{eq:root-report} can also be inverted exactly. Fix $\epsilon\in(0,1)$, let $r=\epsilon\nuenc\in(0,1)$, and use $c=\log(K_\eta/\delta)/N>0$. If $\sqrt r\le\eta$, no empirical loss can pass. Otherwise set $r'=(\sqrt r-\eta)^2$. If $c> -\log(1-r')$, no empirical loss makes \eqref{eq:root-report} at most $r$. In the remaining case, let $t\in[0,r')$ be the unique solution of $\kl(t\|r')=c$. There is a passing empirical loss only if $t\ge\eta^2$, in which case the exact threshold is
$\Hhat_{\hhat}\le q_\eta$, where $q_\eta=(\sqrt t-\eta)^2$.
This follows by successively undoing the outer square, $U$, and the inner square in \eqref{eq:J-definition}. It gives the same passing-probability argument as for a finite library, with $q_\eta$ in place of its threshold. The simpler main-text report \eqref{eq:parametric} has the explicit threshold in Theorem~\ref{thm:useful}(b) below; the two thresholds belong to different valid reports.

A resolution fixed as a function of $N$ needs no extra confidence allocation. To choose among resolutions after fitting, assign fixed weights $p_j$ with $\sum_jp_j\le1$ and use $c_j=\log(K_j/(\delta p_j))/N$. The simultaneous union bound then permits taking the smallest report.

\subsection{The scenario learner}

The report based on a cover of the root loss applies to broad classes. For a predictor affine in finitely many coefficients, convex optimization gives a sharper alternative by controlling the actual optimizer without covering every coefficient vector. This uses the scenario approach to uncertain control design of \citet{calafiore2006scenario}, with the binomial feasibility bound of \citet{campi2008exact}. An entire independent episode is one sampled constraint; dependence among its records does not affect this application.

We use Theorem~1 of \citet{campi2008exact}. For a convex scenario program in $z\in\mathbb R^d$ with i.i.d.\ constraints, a linear objective, feasible finite instances with nonempty interior, and attained optima, it bounds the optimizer's probability of violating a fresh constraint by
\begin{equation}
\Prob_S\{v(z_N)>\varepsilon\}
\le\beta_{N,d}(\varepsilon),
\qquad
\beta_{N,d}(\varepsilon)=\sum_{j=0}^{d-1}\binom Nj\varepsilon^j(1-\varepsilon)^{N-j}.
\label{eq:scenario-source}
\end{equation}
Section~2.1, point~5, of that paper permits the minimum-Euclidean-norm tie break. The inequality applies to general convex scenario programs under the stated conditions. Here those conditions can be checked directly for each library certificate.

\begin{proof}[Proof of Theorem~\ref{thm:scenario}]
Fix a certificate $V_k$ from the predeclared library. For a record with exact drift label $y$, the directional error
$d_{k,W}(x)=\nabla V_k(x)^\top(y-F_W(x))/\|x\|^2$
is affine in $W$. Therefore $W\mapsto\haz_{k,W}(x)=b_{V_k}(x)+[d_{k,W}(x)]_+$ is convex and continuous, as is
$G_k(W;E)=\max_{x_j\in E}\haz_{k,W}(x_j)$.
An empty episode can be assigned $G_k=0$. The decision $z=(W,\sigma)$ has $p+1$ coordinates, with deterministic domain $\|W\|_F\le R_F$, $\sigma\ge0$ and episode constraint $G_k(W;E_i)\le a+\sigma$.

Assume $R_F>0$. Every finite instance has a strictly feasible point: choose $W=0$ and $\sigma>0$ large enough to make every episode inequality strict. Continuity gives a feasible neighborhood. The norm ball is compact; restricting $\sigma$ below the value of any feasible point gives a compact set containing an optimum. Hence the minimum slack $\sigma_k$ is attained. Among first-stage minimizers, the feasible set of $W$ is compact and convex, so the minimum-norm $W_k$ is unique. Since every first-stage minimizer has the same $\sigma_k$, this is precisely the minimum-norm tie break on $z$ permitted by the source theorem. The constraints are Borel in the records and continuous in the decision, and the selected optimizer is measurable.

Apply \eqref{eq:scenario-source} with $d=p+1$ and
$v_k=\Prob_E\{G_k(W_k;E)>a+\sigma_k\}$.
For $N\ge p+1$, let $q_N$ solve $\beta_{N,p+1}(q_N)=\delta/K$. A union over the $K$ fixed certificate problems gives, with probability at least $1-\delta$, $v_k\le q_N$ for every $k$. When $N\le p$, use $q_N=1$.

It remains to convert constraint violation into warning loss. Define $c_k=\clip(\sigma_k/(b-a),0,1)^2$. An episode satisfying its constraint has every warning at most $a+\sigma_k$, so its loss is at most $c_k$. On every other episode the loss is at most one. Pointwise,
\[
H_{(V_k,F_{W_k})}(E)
\le c_k+(1-c_k)\ind\{G_k(W_k;E)>a+\sigma_k\}.
\]
Taking expectations proves $L_{(V_k,F_{W_k})}\le c_k+(1-c_k)q_N$ on the simultaneous event. It is valid for any subsequent choice of $k$ using the same batch. Theorem~\ref{thm:bridge} completes the deployment report.

For the rate, put $L=\log(K/\delta)$. If $p>0$ and $2(p+L)<N$, set $\varepsilon=2(p+L)/N$ and $q'=p/N$. The binomial Chernoff bound and $\kl(q'\|\varepsilon)\ge\varepsilon-q'-q'\log(\varepsilon/q')$ give
\begin{align*}
N\kl(q'\|\varepsilon)
&\ge p+2L-p\log2-p\log(1+L/p)\\
&\ge L+p(1-\log2)\ge L.
\end{align*}
Thus $\beta_{N,p+1}(\varepsilon)\le\delta/K$ and $q_N\le2(p+L)/N$. When $2(p+L)\ge N$ this follows from $q_N\le1$; for $p=0$ use the exact formula $q_N=1-e^{-L/N}\le L/N$.
\end{proof}

The bound applies to the exact optimizer selected by the two-stage program. Lemma~\ref{lem:optgap} transfers it to numerical coefficients using a certified bound on their distance from this optimizer, including when the optimal slack is positive.

\subsection{Passing probability and useful certification}
\label{app:pass}

The algorithm returns a learned pair, its feedback law, and a report on every batch; \PASS\ is the additional event that the report meets a requested risk tolerance. Thus a lower bound on the probability of \PASS\ is a usefulness guarantee, not a condition for returning a controller. Throughout this subsection, fix $\epsilon,\delta\in(0,1)$, a valid $\nuenc\in(0,1]$, and write $r=\epsilon\nuenc\in(0,1)$. A comparator is fixed independently of the batch. Its loss $\ell$ measures approximation within the declared class; $\tau\ge0$ is an empirical optimization tolerance.

\begin{theorem}[Passing probability]
\label{thm:useful}
Assume the standing regularity and encounter-coverage premises. Part (a) expresses the comparator loss in terms of the harmful drift error. Parts (b) through (d) give the passing condition for each fitting procedure.
\begin{enumerate}[label=\textup{(\alph*)},leftmargin=1.6em,itemsep=5pt]
\item \emph{Comparator loss.} If an admissible witness $V_\star$ obeys the expert-margin inequality at every nonzero logged state almost surely, then for any admissible $F_c$,
\[
L_{(V_\star,F_c)}
=\Ex_E\max_j\min\!\left\{1,\frac{[d_{(V_\star,F_c)}(x_j)-a]_+^2}{(b-a)^2}\right\}.
\]
In particular, this loss vanishes if $d_{(V_\star,F_c)}(x_j)\le a$ at every logged state almost surely.

\item \emph{Parametric report.} Use the report of Theorem~\ref{thm:stat}, and suppose
$\Hhat_{\hhat}\le\Hhat_{h_c}+\tau$ almost surely for a fixed comparator $h_c$ with $L_{h_c}=\ell$. If $\Gamma_N>r$, then \PASS\ is impossible for this report. If $\Gamma_N\le r$, define
\begin{equation}
 t_N^{\rm par}=(\sqrt r-\sqrt{\Gamma_N})^2.
 \label{eq:parametric-pass-threshold}
\end{equation}
Then $\PASS$ holds exactly when $\Hhat_{\hhat}\le t_N^{\rm par}$. Whenever $t_N^{\rm par}-\tau>\ell$,
\begin{equation}
 \Prob_S\{\PASS\}\ge
 1-\exp\!\left[-N\kl(t_N^{\rm par}-\tau\|\ell)\right].
 \label{eq:parametric-pass-probability}
\end{equation}
If $\ell=0$ and $\tau\le t_N^{\rm par}$, the report passes almost surely, including the endpoint $t_N^{\rm par}=\tau=0$. In particular, at $\ell=\tau=0$, the exact condition for this report to pass is
\begin{equation}
 N\epsilon\nuenc\ge
 8+4q\log(1+B\sqrt N)+4\log(1/\delta).
 \label{eq:parametric-zero-pass}
\end{equation}

\item \emph{Fixed list of pairs.} For the report of Theorem~\ref{thm:finite}, assume the same comparator inequality and put $c=\log(M/\delta)/N$. If $c> -\log(1-r)$, \PASS\ is impossible. Otherwise define $t_N^{\rm fin}\in[0,r)$ by $\kl(t_N^{\rm fin}\|r)=c$. The report passes exactly when $\Hhat_{\hhat}\le t_N^{\rm fin}$, and
\[
 \Prob_S\{\PASS\}\ge1-\exp[-N\kl(t_N^{\rm fin}-\tau\|\ell)]
 \quad\text{if }t_N^{\rm fin}-\tau>\ell.
\]
If $\ell=0$ and $\tau\le t_N^{\rm fin}$, it passes almost surely. For $\ell=\tau=0$, the exact sample condition is
\[
 N\ge\frac{\log(M/\delta)}{-\log(1-\epsilon\nuenc)}.
\]

\item \emph{Scenario report.} Fix the training onset $\atr\in[0,a]$. Suppose a fixed admissible certificate $k_c$ and predictor $W_c$ satisfy $G_{k_c}(W_c;E)\le a+s_c$ almost surely for some $s_c\ge0$. Then the smallest scenario report obeys, almost surely,
\[
 Q_N\le\frac{c_c+(1-c_c)q_N}{\nuenc}\wedge1,
 \qquad c_c=\clip(s_c/(b-a),0,1)^2.
\]
If $c_c<r$, this guarantees $\Prob_S\{\PASS\}=1$ whenever
\begin{equation}
 q_N\le\frac{r-c_c}{1-c_c}.
 \label{eq:scenario-pass-slack}
\end{equation}
In particular, a population comparator with $s_c=0$ guarantees \PASS\ almost surely exactly when $q_N\le r$, equivalently, for $N>p$,
\begin{equation}
 K\sum_{j=0}^{p}\binom Nj r^j(1-r)^{N-j}\le\delta.
 \label{eq:scenario-pass-budget}
\end{equation}
A simpler sufficient budget is
\begin{equation}
 N\ge\frac{2[p+\log(K/\delta)]}{\epsilon\nuenc}.
 \label{eq:scenario-pass-sufficient}
\end{equation}
These zero-effective-slack statements concern exact outputs.

For numerical outputs, suppose the comparator certificate $k_c$ is retained with a verified optimizer-transfer report from Lemma~\ref{lem:optgap}, the algorithm minimizes the available valid source reports, and, almost surely over batches,
$\bar\sigma_{k_c}+\zeta_{k_c}\le\sigma_{k_c}^\star+\bar\zeta$
for a deterministic $\bar\zeta\ge0$. Here $\sigma_{k_c}^\star$ is the exact optimal slack, $\bar\sigma_{k_c}$ is its certified upper bound, and $\zeta_{k_c}$ bounds the numerical warning perturbation. Then the same sufficient passing condition \eqref{eq:scenario-pass-slack} holds with
$c_c^{\rm num}=\clip((s_c+\bar\zeta)/(b-a),0,1)^2$
in place of $c_c$. Other candidates may use the trivial source report one. A zero-effective-slack comparator alone does not ensure the exact zero-floor budget for an approximate implementation: the numerical correction and availability of its verified report must also be controlled.
\end{enumerate}
For either empirical-risk report, the stated passing-probability lower bound is zero when its threshold minus $\tau$ is at most $\ell$, apart from the zero-loss endpoint above. This value describes the bound supplied by this argument; the actual passing probability can be larger. If $\Prob_S\{\PASS\}\ge1-\beta$, then soundness additionally gives
\begin{equation}
 \Prob_S\{\PASS\ \text{and}\ \err(\hhat)\le\epsilon\}
 \ge \max\{0,1-\delta-\beta\}.
 \label{eq:pass-and-sound}
\end{equation}
\end{theorem}

\begin{proof}
For (a), the witness inequality gives $b_{V_\star}=0$ at every nonzero logged state almost surely. The score at the origin is zero by convention. Hence $\haz=[d]_+$ there. Since $a\ge0$, substituting into the squared ramp gives the displayed equality and the sufficient zero-loss condition. The same argument applies with a weighted sum instead of the maximum.

For (b), because $\epsilon<1$ and $r<1$, the two caps in the report do not change its passing event:
\[
 Q_N\le\epsilon
 \quad\Longleftrightarrow\quad
 (\sqrt{\Hhat_{\hhat}}+\sqrt{\Gamma_N})^2\le r.
\]
The smallest left side is $\Gamma_N$. Thus $\Gamma_N>r$ excludes passing, whereas for $\Gamma_N\le r$ taking square roots gives \eqref{eq:parametric-pass-threshold}, including equality at zero. Failure to pass then implies
$\Hhat_{h_c}\ge\Hhat_{\hhat}-\tau>t_N^{\rm par}-\tau$.
If $t_N^{\rm par}-\tau>\ell$, this threshold lies in $(\ell,1)$, and the fixed-comparator upper tail in Lemma~\ref{lem:kl} proves \eqref{eq:parametric-pass-probability}. When $\ell=0$, bounded nonnegativity instead implies $H_{h_c}=0$ almost surely, so $\Hhat_{\hhat}\le\tau$ almost surely. In particular, for $\tau=0$ the empirical loss is zero and passing is equivalent to $\Gamma_N\le r$, which is \eqref{eq:parametric-zero-pass}.

For (c), $c>0$ and monotonicity of $U$ show that $U(q,c)\le r$ exactly when $q\le t_N^{\rm fin}$, provided $c\le-\log(1-r)$. At equality the threshold is zero. If $c>-\log(1-r)$, even $U(0,c)=1-e^{-c}>r$, so this report cannot pass. Applying the comparator argument from (b) with $t_N^{\rm fin}$ gives the probability bound and the zero-loss endpoint. At $\ell=\tau=0$, inversion of $1-e^{-\log(M/\delta)/N}\le r$ yields the exact budget.

For (d), the comparator $(W_c,a+s_c-\atr)$ is feasible on every sampled episode outside a null event. Thus $\sigma_{k_c}\le a+s_c-\atr$, so its effective slack is at most $s_c$ and $c_{k_c}\le c_c$. The report for $k_c$ obeys the asserted pathwise upper bound. Selecting the smallest report can only improve it. If $c_c<r$, solving $c_c+(1-c_c)q_N\le r$ gives \eqref{eq:scenario-pass-slack}. If $c_c\ge r$, this comparator bound alone gives no finite-sample passing guarantee; a better fitted certificate may still pass.

At $s_c=0$, the selected effective slack is zero almost surely and
\[
Q_N=\min\{1,q_N/\nuenc\}.
\]
Its passing event is therefore the deterministic inequality $q_N\le r$. For $N>p$, the binomial tail is decreasing in its probability argument, so this inequality is equivalent to \eqref{eq:scenario-pass-budget}. For $N\le p$, the report uses $q_N=1$ and cannot pass. The bound $q_N\le2[p+\log(K/\delta)]/N$ proved above gives \eqref{eq:scenario-pass-sufficient}.

The same equality for $Q_N$ holds on any realized batch with zero selected effective slack. A population comparator with $s_c=0$ establishes this behavior with probability one over batches.

For the numerical extension in (d), comparator feasibility gives $\sigma_{k_c}^\star\le a+s_c-\atr$ almost surely. The stipulated correction therefore gives $\bar\sigma_{k_c}+\zeta_{k_c}+\atr-a\le s_c+\bar\zeta$. Monotonicity of the clipped ramp bounds the comparator certificate's reported source value by $c_c^{\rm num}+(1-c_c^{\rm num})q_N$, and minimizing valid reports can only improve it. This comparison of reported values holds for each batch. The scenario confidence event supplies their statistical soundness. If that comparator fit has no verified nontrivial report, the preceding argument does not apply.

Finally, $\{\PASS,\err(\hhat)>\epsilon\}$ is contained in the soundness failure event. Subtracting its probability, at most $\delta$, from the lower bound for $\Prob_S\{\PASS\}$ proves \eqref{eq:pass-and-sound}.
\end{proof}

\paragraph{How sample size and coverage affect passing.}
For fixed class parameters, confidence, comparator and optimization tolerance, $\Gamma_N$ decreases to zero with $N$. Hence $t_N^{\rm par}$ increases to $\epsilon\nuenc$ once it is defined. When $\ell+\tau<\epsilon\nuenc$, the lower bound in \eqref{eq:parametric-pass-probability} eventually increases to one. A larger \emph{valid} coverage lower bound enlarges the same threshold and improves the guarantee. The coefficient must satisfy its population inequality independently of the requested passing tolerance.

At zero comparator loss, \eqref{eq:parametric-zero-pass} gives the parametric budget directly, while \eqref{eq:scenario-pass-sufficient} exposes the $1/(\epsilon\nuenc)$ scenario scaling. These statements concern fixed problem and learning specifications. They do not assert that observed reports or passing decisions are monotone when adaptive fitted pairs, classes, or optimization errors change with $N$.

To verify the asserted monotonicity, treat $N>0$ as continuous and write $z=B\sqrt N$. The derivative of $N\mapsto\Gamma_N$ has numerator
$2qz/(1+z)-8-4q\log(1+z)-4\log(1/\delta)<0$,
using $\log(1+z)\ge z/(1+z)$ for $z\ge0$. Also $\kl(t\|\ell)$ is increasing in $t>\ell$ for $0<\ell<1$, so increasing both $N$ and $t_N^{\rm par}-\tau$ decreases the exponential failure bound. The zero-loss case follows directly from the threshold condition.

The scenario comparator condition is stronger than small mean loss. If instead $\Prob\{G_{k_c}(W_c;E)>a+s_c\}=p_c>0$, the same feasibility argument only guarantees \PASS\ on the event that all $N$ episodes satisfy the comparator constraint. Under \eqref{eq:scenario-pass-slack} this yields the lower bound $(1-p_c)^N$, which need not improve with $N$. Empirical-risk fitting and maximum-constraint fitting therefore have different useful-comparator requirements.

These passing-probability bounds do not establish encounter coverage. They quantify how often the \emph{reported} value meets the target; its interpretation as a deployment-risk guarantee additionally uses the coverage premise and the $1-\delta$ statistical event. In particular, \eqref{eq:pass-and-sound} is an unconditional joint statement over batches, not a claim that $\Prob\{\err(\hhat)\le\epsilon\mid\PASS\}\ge1-\delta$.

\subsection{Numerical optimization error}
\label{app:optgap}

The numerical report transfers the exact scenario guarantee through a certified bound on the warning perturbation. Throughout this subsection, fix $\atr\in[0,a]$ before sampling and use the episode constraints $G_k(W;E_i)\le\atr+\sigma$. A certified exact first-stage optimum, a feasible minimum-norm QP, and a primal--dual gap provide a distance bound to the optimizer. A first-stage slack gap alone does not determine that distance.

\begin{lemma}[Optimizer transfer]
\label{lem:optgap}
Fix a certificate $V_k$ and let $(W_\star,\sigma_\star)$ be its exact lexicographic scenario optimizer at the fixed training onset $\atr$. Assume the returned coefficients $\widetilde W$ are admissible. Suppose certified bounds $d_W\ge0$, $\bar\sigma\ge0$ satisfy
$\|\widetilde W-W_\star\|\le d_W$ and $\sigma_\star\le\bar\sigma$.
Let $L_W$ be a uniform parameter modulus for its warning, as in Lemma~\ref{lem:modulus}, and set
\begin{equation}
 \zeta=L_Wd_W,\qquad
 c_\zeta=\clip\!\left(\frac{\bar\sigma+\zeta+\atr-a}{b-a},0,1\right)^2.
 \label{eq:optimizer-correction}
\end{equation}
On the corresponding simultaneous scenario confidence event,
\begin{equation}
 L_{(V_k,F_{\widetilde W})}\le c_\zeta+(1-c_\zeta)q_N.
 \label{eq:optimizer-report}
\end{equation}
The deterministic certificates may depend on the batch and require no further statistical confidence allocation.

One computable certificate is available when the exact optimal first-stage value $\sigma_\star$ has been established. Suppose $b_{V_k}\le\atr+\sigma_\star$ at every record, and write the remaining affine record constraints as
$\mathcal C_\star=\{W:AW\ge\mathbf r_\star\}$,
where coefficients are vectorized and $\mathbf r_\star$ uses the fixed onset and exact optimal slack. For any verified $\widetilde W\in\mathcal C_\star$ with $\|\widetilde W\|\le R_F$ and any componentwise nonnegative multiplier $\eta$, define
\[
 g(\eta)=\mathbf r_\star^\top\eta-\tfrac12\|A^\top\eta\|^2,
 \qquad
 \Delta=\tfrac12\|\widetilde W\|^2-g(\eta).
\]
Then $\tfrac12\|\widetilde W-W_\star\|^2\le\Delta$. Thus a certified upper bound $\overline\Delta\ge\Delta$ permits
$d_W=\sqrt{2\overline\Delta}$ and $\bar\sigma=\sigma_\star$
in \eqref{eq:optimizer-correction}, at either zero or positive optimal slack.
\end{lemma}
\begin{proof}
On any fresh episode satisfying $G_k(W_\star;E)\le\atr+\sigma_\star$, the modulus gives
\[
 \haz_{(V_k,F_{\widetilde W})}(x_j)
 \le\atr+\sigma_\star+\zeta
 \le\atr+\bar\sigma+\zeta
\]
at every record. Its low-ramp loss is consequently at most $c_\zeta$; every other episode has loss at most one. Hence, pointwise,
\[
 H_{(V_k,F_{\widetilde W})}(E)
 \le c_\zeta+(1-c_\zeta)
 \ind\{G_k(W_\star;E)>\atr+\sigma_\star\}.
\]
Taking expectations and applying the scenario event at the same training onset proves \eqref{eq:optimizer-report}. The pointwise argument is valid for every realized batch, including its deterministic numerical certificates. Simultaneous validity for all $K$ exact optimizer references therefore permits selecting any certified numerical candidate on the same event.

For the computable certificate, let $W_0$ minimize $\tfrac12\|W\|^2$ over $\mathcal C_\star$ without the norm cap. The set is nonempty, closed and convex; coercivity and strict convexity give a unique minimizer. Since $\widetilde W\in\mathcal C_\star$ and $\|\widetilde W\|\le R_F$, we have $\|W_0\|\le\|\widetilde W\|\le R_F$. Thus $W_0$ is also the capped minimum-norm optimizer at the certified exact slack, so $W_0=W_\star$.

The Lagrangian is $\tfrac12\|W\|^2+\eta^\top(\mathbf r_\star-AW)$. Its minimum over $W$ occurs at $A^\top\eta$ and has value $g(\eta)$. Weak duality gives $g(\eta)\le\tfrac12\|W_\star\|^2$. First-order optimality over $\mathcal C_\star$ gives $W_\star^\top(\widetilde W-W_\star)\ge0$, and therefore
\[
 \tfrac12\|\widetilde W-W_\star\|^2
 \le\tfrac12\|\widetilde W\|^2-\tfrac12\|W_\star\|^2
 \le\Delta.
\]
This proves the distance certificate without requiring an exact dual optimum or an inactive norm cap.
\end{proof}

A verified feasible pair at the deterministic lower bound
$\max\{0,\max_{i,j}(b_{k,ij}-\atr)\}$ establishes the exact optimal slack; the inner maximum is zero when there are no records. More generally, exact first-stage certification or an independently proved enclosure of the exact optimizer is needed. Solving the minimum-norm problem at a slightly enlarged slack only certifies distance to that different problem's optimizer. For example, with $|W|\le1$ and constraint $\sigma\ge s_0+\gamma(1-W)$, where $s_0,\gamma>0$, the exact lexicographic optimizer is $(W_\star,\sigma_\star)=(1,s_0)$. At the relaxed slack $s_0+\gamma$, the exact minimum-norm solution is $\widetilde W=0$. Its first-stage error is only $\gamma$, and its second-stage error is zero. Its distance to $W_\star$ is nevertheless one for arbitrarily small $\gamma$.

If no valid transfer certificate is available, the safe source report is $U_k=1$; numerical solver success or small KKT residuals alone do not justify substituting the fitted slack into the exact scenario formula. A separately proved uniform source-loss bound can instead be applied to the actual candidate. Selecting among different reports requires the corresponding confidence allocation.

For quadratic $V=x^\top Px$ and linear coordinates augmented by $M$ anchored Gaussians with bandwidth $s$ and normalization $1/\sqrt M$, each Gaussian is $1/(s\sqrt{Me})$-Lipschitz. Hence one may take $L_W=2\tr(P)\sqrt{1+e^{-1}/s^2}$. The paired study uses $s=1$ for pendulum and $s=7/16$ for cart-pole. When $\bar\sigma=0$, the correction is $c_\zeta=\clip((\zeta+\atr-a)/(b-a),0,1)^2$. In particular, $\bar\sigma+\zeta\le a-\atr$ gives zero correction, including cases with positive raw fit slack. At positive slack, the same report uses the optimizer certificates specified above. This correction bounds the returned predictor's source loss; deployment transfer additionally uses the population coverage premise.

\paragraph{Numerical predictors.}
For a numerical predictor $\widetilde W_k$ computed at the fixed onset $\atr$, let $\overline\sigma_k$ bound the exact first-stage optimum at that onset and let $\zeta_k$ certify a uniform warning difference from its exact minimum-norm predictor. Lemma~\ref{lem:optgap} gives the source report
\begin{equation}
\widetilde c_k=\clip\!\left(\frac{\overline\sigma_k+\zeta_k+\atr-a}{b-a},0,1\right)^2,
 \qquad \widetilde U_k=\widetilde c_k+(1-\widetilde c_k)q_N.
 \label{eq:numerical-scenario-report}
\end{equation}
The returned coefficients must be admissible, and solver termination alone does not certify $\zeta_k$. Uncertified candidates receive $U_k=1$; if all solves fail, return the prescribed admissible pair $(V_1,F_0)$, where $F_0$ has zero coefficients. One may select the smallest verified report, or first select by slack and coefficient norm and then apply the numerical bound to that output, as in the experiments. Tail inversion and reporting require outward upper bounds. General parametric/RKHS learners instead minimize empirical warning loss and use their simultaneous source bound; their optimization error affects usefulness.

\rev{\paragraph{Screening the library.}
The $K$ programs use the same episodes and can be solved separately. Certificate $k$ can be skipped without solving its program when the lower bound $\sigma_k^{\rm lb}=[\max_{i,j}b_{k,ij}-\atr]_+$ on its slack, with $\max\varnothing=0$, exceeds the slack of a feasible incumbent; tied certificates remain candidates, and the confidence level uses the declared $K$. For exact scenario fitting and $r=\epsilon\nuenc$, passing requires $q_N\le r$ and is equivalent to $[\sigma_{k_\star}+\atr-a]_+\le(b-a)\sqrt{(r-q_N)/(1-q_N)}$ (Theorem~\ref{thm:useful}).}

\section{RKHS classes}
\label{app:rkhs}

For a reproducing kernel Hilbert space (RKHS), a norm bound controls statistical complexity even when the feature space is infinite-dimensional. We bound the complexity of the square root of the episode loss. Squaring it then gives a smooth loss to which a generalization theorem applies.

The main-text loss is an episode maximum. Its full-RKHS result below requires a deterministic upper bound on the number of records per episode. We also give a weighted-average alternative whose statistical bound has no such factor. Deploying that alternative requires encounter coverage for its own weighted source loss; coverage for the maximum source loss alone does not imply it.

\subsection{Normalized features}

Let $\mathcal H_V$ and $\mathcal H_F$ be separable Hilbert spaces, and let $\mathcal H_F^n$ denote the product space for the $n$ predictor components. Restrict attention to certificate--predictor pairs satisfying the standing admissibility conditions and
$\|V\|_{\mathcal H_V}\le B_V$ and $\|F\|_{\mathcal H_F^n}\le B_F$.
The report applies to the intersection of these balls with the positivity and origin constraints. A fixed positive base function can be included through an augmented feature representation, with its norm and feature bounds included in the constants below.

For $r=\|x\|>0$, assume normalized representers $A_j(x),\mathcal B(x)\in\mathcal H_V$ and $C(x)\in\mathcal H_F$ satisfy
\begin{align}
\frac{\partial_jV(x)}r&=\langle V,A_j(x)\rangle,
&\frac{V(x)}{r^2}&=\langle V,\mathcal B(x)\rangle,
&\frac{F_j(x)}r&=\langle F_j,C(x)\rangle,\label{eq:rkhs-representers}\\
\sum_{j=1}^n\|A_j(x)\|^2&\le\kappa_A^2,
&\|\mathcal B(x)\|&\le\kappa_B,
&\|C(x)\|&\le\kappa_C.
\label{eq:rkhs-feature-bounds}
\end{align}
The bounds are uniform on the modeling domain. They encode precisely the regularity needed by the normalized warning score near the equilibrium.

The origin constraints explain why the normalized features stay bounded as the state approaches zero. Let $\Phi_V$ be a $C^3$ Hilbert-valued feature map with $\sup_x\|D^2\Phi_V(x)\|\le J_{V,2}$. Let $P_0$ be the orthogonal projection onto the closed subspace satisfying $V(0)=0$ and $\nabla V(0)=0$. On that subspace, Taylor's integral formula gives the derivative and value representers
\[
\frac{P_0(\partial_j\Phi_V(x)-\partial_j\Phi_V(0))}{r},
\qquad
\frac{P_0(\Phi_V(x)-\Phi_V(0)-D\Phi_V(0)x)}{r^2}.
\]
Their norms are bounded by $J_{V,2}$ and $J_{V,2}/2$, respectively, so one may use $\kappa_A\le\sqrt nJ_{V,2}$ and $\kappa_B\le J_{V,2}/2$. Similarly, a $C^2$ predictor feature map with $\sup_x\|D\Phi_F(x)\|\le J_{F,1}$ gives $\kappa_C\le J_{F,1}$ after imposing $F(0)=0$. The higher smoothness also gives the local regularity required by the controller, on a compact domain.

Group the feature and norm factors into
\begin{equation}
\kappa_b=L_E\kappa_A+\lambda\kappa_B,
\qquad
D_0=B_V\kappa_A(L_f+B_F\kappa_C),
\qquad
W_+=B_V\kappa_b+D_0.
\label{eq:rkhs-capacity}
\end{equation}
The first term controls the expert-margin score; the second controls the directional error, including its bilinear dependence on $V$ and $F$. These constants enter statistical complexity. They are distinct from the encounter coefficient that transfers source warnings to deployment.

\subsection{Root-loss complexity}

Write $w=b-a>0$ and $\ell_0(s)=\clip((s-a)/w,0,1)$. For the weighted loss,
$H_h(E)=\sum_jw_j\ell_0(\haz_h(x_j))^2$ and $r_h(E)=\sqrt{H_h(E)}$.
The nonnegative weights sum to one and are fixed by the episode-local recording rule. Let
$c(E)=\ell_0(m)\sqrt{\sum_{j:x_j\ne0}w_j}$.
This is the root loss at $V=F=0$ in a larger class defined by the Hilbert balls, with the declared zero-score convention at the origin. It is used only to center the complexity class, not as a selectable certificate.

For any real-valued function class $\mathcal A$ on episodes,
\[
\mathfrak R_N(\mathcal A)
=\sup_{E_1,\ldots,E_N}
\Ex_{\varepsilon}\sup_{a\in\mathcal A}
\left|\frac1N\sum_{i=1}^N\varepsilon_i a(E_i)\right|,
\]
where the $\varepsilon_i$ are independent signs taking values $-1$ and $1$ with equal probability. This is the worst-case absolute convention in \citet{srebro2010smoothness}.

\begin{lemma}[Complexity of the root loss]
\label{lem:rkhs-root}
For the centered weighted root class $\mathcal R=\{E\mapsto r_h(E)-c(E)\}$, its worst-case absolute Rademacher complexity satisfies
\[
\mathfrak R_N(\mathcal R)\le\frac{C_r}{\sqrt N},
\qquad C_r=\frac{4W_+}{b-a}.
\]
For the maximum loss, if every episode contains at most a fixed deterministic number $J$ of records, the same claim holds with $C_r^{\max}=4W_+\sqrt J/(b-a)$. In that case $c(E)=\ell_0(m)$ if an episode contains a nonzero state and $c(E)=0$ otherwise.
\end{lemma}
\begin{proof}
Condition on complete episodes. The expert score is linear in $V$, with feature
\[
\sum_j\frac{F_{E,j}(x)}r A_j(x)+\lambda\mathcal B(x)
\]
of norm at most $\kappa_b$, because $\|F_E(x)\|\le L_Er$. The part of the directional error containing the true drift has feature norm at most $L_f\kappa_A$.

For the remaining term, write
\[
\frac{\nabla V(x)^\top F(x)}{r^2}
=\sum_j\langle V,A_j(x)\rangle\langle F_j,C(x)\rangle.
\]
It is linear in the tensor parameter $V\otimes F$, of norm at most $B_VB_F$, against a tensor feature of norm at most $\kappa_A\kappa_C$. Enlarging the parameter set to the containing tensor ball can only increase its complexity. Thus the sum of the linear and tensor complexity constants for $d_h$ is $D_0$.

For each episode form the coordinates $\sqrt{w_j}\qE(V,x_j)$ and $\sqrt{w_j}d_h(x_j)$. Mapping these coordinates to the weighted vector of clipped ramps is $\sqrt2/w$-Lipschitz: the positive-part maps are nonexpansive, adding the two components costs $\sqrt2$, and the ramp contributes $1/w$. Taking the Euclidean norm preserves this modulus. For records at the origin, the coordinate map is the constant zero function, in accordance with the origin convention.

The vector-contraction inequality of \citet[Corollary~4]{maurer2016vector} contributes a further factor $\sqrt2$. For the resulting independent Rademacher coordinates, the Hilbert norm calculation uses
$\sum_{i=1}^N\sum_jw_{ij}\le N$.
For example, the second moment of the feature sum for the expert score is at most $N\kappa_b^2$; the directional terms are bounded in the same way. Hence the one-sided complexity of the root class is at most $2W_+/(w\sqrt N)$. The containing balls include zero after centering. By sign symmetry, the expected absolute supremum is at most twice the one-sided supremum, giving $C_r=4W_+/w$.

For the episode maximum, $r_h(E)=\max_j\ell_0(\haz_h(x_j))$. This map has the same $\sqrt2/w$ modulus in the unweighted coordinates, but their total number is at most $NJ$. The feature second-moment bound is therefore multiplied by $J$. Repeating the argument gives $C_r^{\max}=C_r\sqrt J$.
\end{proof}

The independent sampling units are whole episodes. For the maximum loss, the argument pays a factor $\sqrt J$ using a record limit that holds for every possible episode. For the weighted loss, the weights in each episode sum to at most one.

\subsection{An optimistic report}

Squaring the root loss recovers the warning loss. For independent identically distributed examples and a nonnegative loss with $H$-Lipschitz prediction derivative and loss values bounded by $B_0$ on the prediction and label domains, Theorem~1 of \citet{srebro2010smoothness} gives, with probability at least $1-\delta$, simultaneously for every predictor,
\begin{align*}
L(h)\le\widehat L(h)+C_*\bigg[&\sqrt{\widehat L(h)}
\left(\sqrt H\log^{3/2}N\,\mathfrak R_N+
\sqrt{\frac{B_0\log(1/\delta)}N}\right)\\
&+H\log^3N\,\mathfrak R_N^2+
\frac{B_0\log(1/\delta)}N\bigg],
\end{align*}
where the source states a numerical constant $C_*<10^5$. Its complexity convention is the worst-case absolute convention used in Lemma~\ref{lem:rkhs-root}.

\begin{proposition}[RKHS report]
\label{prop:rkhs}
Under \eqref{eq:rkhs-representers}--\eqref{eq:rkhs-feature-bounds}, let $C_r$ be the root-complexity constant from Lemma~\ref{lem:rkhs-root} for the chosen episode loss. For $N\ge2$ and $q\in[0,1]$, define
\begin{align}
\Lambda_N&=\frac{2C_r^2\log^3(eN)+4\log(1/\delta)}N,
\label{eq:rkhs-Lambda}\\
S_N(q)&=\min\{1,q+10^5[\sqrt{2q\Lambda_N}+\Lambda_N]\}.
\label{eq:rkhs-report}
\end{align}
With probability at least $1-\delta$, simultaneously over the full admissible class, $L_h\le S_N(\Hhat_h)$. If encounter coverage holds for that source loss, then $Q_N=\min\{1,S_N(\Hhat_{\hhat})/\nuenc\}$ is a sound same-batch deployment report.
\end{proposition}
\begin{proof}
Let $u_h(E)=r_h(E)-c(E)$ and use the scalar loss $\phi(u,y)=(u+y)^2$ with label $y=c(E)$. This loss is nonnegative and $2$-smooth in its prediction argument. Since $u_h\in[-1,1]$ and $c\in[0,1]$, the loss is bounded by four over all prediction--label combinations. At an actual episode it equals $H_h(E)$ exactly.

Apply Theorem~1 of \citet{srebro2010smoothness} with $H=2$, $B_0=4$ and $\mathfrak R_N\le C_r/\sqrt N$. Replacing $\log N$ by $\log(eN)$ only enlarges the bound. The sum of the two square-root complexity terms is at most $\sqrt{2\Lambda_N}$ by Cauchy--Schwarz. Using $C_*\le10^5$ gives \eqref{eq:rkhs-report}. Capping at one preserves validity because $H_h\le1$. The deployment report follows from Theorem~\ref{thm:bridge}, using coverage for the same source loss.
\end{proof}

The explicit constant gives an evaluable report. The comparator bound below also describes its approximation-sensitive asymptotic rate. For a fixed comparator $h_c$ of loss $\ell$, suppose $\Hhat_{\hhat}\le\Hhat_{h_c}+\tau$ with $\tau\ge0$. For $\beta\in(0,1)$, Lemma~\ref{lem:kl} gives, with probability at least $1-\beta$,
\[
Q_N\le\frac{S_N(\min\{1,V_+(\ell,\log(1/\beta)/N)+\tau\})}{\nuenc}\wedge1.
\]
Consequently, after collecting universal constants,
\[
Q_N\le\frac1{\nuenc}\left[\ell+\tau+
O\!\left(\sqrt{(\ell+\tau)\Lambda'_N}+\Lambda'_N\right)\right]\wedge1,
\quad
\Lambda'_N=\frac{C_r^2\log^3(eN)+\log(1/(\delta\beta))}{N}.
\]
This is a bound on the report's value with confidence $1-\beta$; combining it with soundness gives confidence $1-\delta-\beta$. It is an optimistic, approximation-sensitive upper rate for the full smooth-RKHS class. The finite-dimensional lower bound in Appendix~\ref{app:lower} does not establish minimax optimality for general RKHS feature spectra or all of these constants.

A simpler report is useful for comparison. For the weighted-average loss, scalar contraction gives one-sided loss complexity at most $2W_+/((b-a)\sqrt N)$. To obtain this bound, draw one record from each episode according to its fixed weights. Move the supremum outside that additional expectation and apply scalar contraction to the resulting single-record scores. This is only a proof device; the algorithm continues to use all weighted records. The ordinary expected-Rademacher generalization bound therefore gives
\begin{equation}
L_h\le\Hhat_h+\frac{4W_+}{(b-a)\sqrt N}
+\sqrt{\frac{\log(1/\delta)}{2N}}
\quad\text{simultaneously over }h.
\label{eq:rkhs-basic}
\end{equation}
Predetermined confidence allocation permits taking the minimum of this bound, the optimistic report, and any applicable finite-rank cover report. This preserves the distinction between a faster low-loss exponent and the numerical size of a particular certificate.

\section{Minimax lower bound}
\label{app:lower}

The upper bounds grow as informative expert records become rarer relative to the states at which the replacement controller can violate decrease. We now show that this dependence occurs in an admissible control problem. For fixed $T$, $n$, and $d$, the construction keeps the geometry and smoothness bounds fixed while varying the probability of informative episodes. One terminal expert action can reveal which of two states requires stronger control. A learner that sees neither probe still has to choose one predictor for both regions.

\subsection{A family with known coverage}

Fix $T>0$, $d\ge1$, $n\ge2d+1$, and $\eta\in(0,1]$. Write $e_k$ for the $k$th standard basis vector of $\mathbb R^n$ and $S^{n-1}=\{x:\|x\|=1\}$ for the unit sphere. The encounter coefficient will be $\nu_0=\eta/(1+\eta)$. Choose
$0<\varepsilon<\min\{1/32,(1-e^{-T})/4\}$.
Let $A_j$ and $B_j$ be the radius-$\varepsilon$ balls centered at $e_{2j-1}$ and $e_{2j}$, respectively, for $j=1,\ldots,d$. Let $C_0$ be the same-radius ball centered at $e_{2d+1}$. These are the target and common components of the initial distribution.

Choose smooth angular cutoffs $\psi_{A_j},\psi_{B_j}:S^{n-1}\to[0,1]$, equal to one on neighborhoods containing the directions of their target balls, with mutually disjoint supports of angular radius less than $1/4$. Let $\kappa:[0,\infty)\to[0,1]$ be a smooth radial cutoff equal to one on $[1-\varepsilon,1+\varepsilon]$ and compactly supported in $(e^{-T},e^T)$. Set
\[
\chi_{A_j}(x)=\kappa(\|x\|)\psi_{A_j}(x/\|x\|),
\qquad
\chi_{B_j}(x)=\kappa(\|x\|)\psi_{B_j}(x/\|x\|),
\]
with value zero near the origin. The bump functions are one throughout their corresponding target balls. Their geometry and derivative bounds do not depend on $\eta$, the sample size, or the probabilities defined below.

Define probe components $P_{A_j}=e^{2T}A_j$ and $P_{B_j}=e^{2T}B_j$. These lie at radii beyond the bump support. Under the expert contraction $x_E(t)=e^{-2t}\xi$, each probe component maps exactly to its target component at time $T$, while the terminal image of a target component lies below the bump support. The choice of $\varepsilon$ ensures these separations.

For a hidden vector $\sigma\in\{0,1\}^d$, define
\begin{align}
f_\sigma(x)&=\left[-2+3\sum_{j=1}^d\{
\sigma_j\chi_{A_j}(x)+(1-\sigma_j)\chi_{B_j}(x)\}\right]x,
\label{eq:lb-plant}\\
g(x)&=I_n,
\qquad
u_{E,\sigma}(x)=-2x-f_\sigma(x).
\label{eq:lb-expert}
\end{align}
Every expert closed loop is exactly $\dot x=-2x$. Thus its state trajectory and state derivative carry no information about $\sigma$.

For $0<w<1/[2d(1+\eta)]$, let $D_{w,\eta}$ assign mass $w$ uniformly to each target ball, mass $\eta w$ uniformly to each probe ball, and the remaining mass $1-2d(1+\eta)w$ to $C_0$. This law is the same in every hidden world $\sigma$. The recording rule returns the initial state and one exact terminal record,
\begin{equation}
E=\big(\xi,x_E(T),u_{E,\sigma}(x_E(T)),\dot x_E(T)\big).
\label{eq:lb-record}
\end{equation}
Receiving the whole state path as additional information would leave the argument unchanged because that path is independent of $\sigma$. Additional expert actions need not have this property.

The declared learned classes are
\begin{align}
V_\vartheta(x)&=\tfrac\vartheta2\|x\|^2,
&&1\le\vartheta\le2,\label{eq:lb-V}\\
F_\gamma(x)&=\left[-2+3\sum_{j=1}^d\{
\gamma_j\chi_{A_j}(x)+(1-\gamma_j)\chi_{B_j}(x)\}\right]x,
&&\gamma\in[0,1]^d.
\label{eq:lb-F}
\end{align}
Every true drift belongs to this $d$-parameter affine predictor class. The learner must return one of these pairs and use the prescribed QP. Set $\lambda=m=1$, $C_j=3$, $U_j=3R$, and $\rho=36n$, where $R>e^{3T}(1+\varepsilon)$ is the radius of the modeling domain.

Before counting these missing observations, we check that the whole family has the required regularity, expert margin and encounter coverage. The same coefficient must work for every candidate the learner may return.

\begin{lemma}[Admissibility and coverage]
\label{lem:lb-admissible}
The family \eqref{eq:lb-plant}--\eqref{eq:lb-F} satisfies Assumptions~\ref{ass:reg}, \ref{ass:classes}, \ref{ass:design}, and~\ref{ass:witness}, with geometry and regularity bounds independent of $w$, $\eta$, and $N$. The encounter-coverage condition holds uniformly over all $\vartheta$, $\gamma$, and $\sigma$ with coefficient $\nu_0=\eta/(1+\eta)$. The largest coefficient that holds uniformly is at most $\eta$.
\end{lemma}
\begin{proof}
All bumps are smooth and vanish near the origin. The drift and predictor classes therefore satisfy uniform smoothness and origin conditions on the compact domain. The certificates satisfy $\alpha=1/2$, $\bar\alpha=1$, and $\|D^2V_\vartheta\|\le2$. The expert obeys the declared input bounds and, at every nonzero state,
\[
q_E(V_\vartheta,x)
=\frac{\nabla V_\vartheta(x)^\top(-2x)+V_\vartheta(x)}{\|x\|^2}
=-\tfrac32\vartheta\le-1.
\]
Hence it is a strict witness for every certificate in the class. Also $C=3\sqrt n$ and $C/\sqrt\rho=1/2<m$.

To check deployment containment, let
\[
h_\gamma(x)=\vartheta\left[-\tfrac32+3\sum_j\{
\gamma_j\chi_{A_j}(x)+(1-\gamma_j)\chi_{B_j}(x)\}\right]+1.
\]
Solving the normalized QP with $A_u=\vartheta x/\|x\|$ gives
\begin{equation}
\pi_{\vartheta,\gamma}(x)=-k_{\vartheta,\gamma}(x)x,
\qquad
k_{\vartheta,\gamma}(x)=\frac{\rho\vartheta[h_\gamma(x)]_+}{1+\rho\vartheta^2}.
\label{eq:lb-feedback}
\end{equation}
Indeed the unconstrained penalized solution lies in the negative $A_u$ direction, and $0\le k\le3/2+1/\vartheta\le5/2<3$, so all coordinate and absolute input caps are inactive on $\Omega$. Thus \eqref{eq:lb-feedback} is the actual constrained QP solution.

Both true and modeled fields are radial. Every deployed path preserves its initial direction and its radial growth satisfies $\dot r\le r$, since the plant coefficient is at most one and the feedback coefficient $k$ is nonnegative. The largest initial radius is $e^{2T}(1+\varepsilon)$. Choose $R_0$ strictly between this value and $Re^{-T}$; then the initial support lies in the open ball $B_{R_0}$. Therefore $r(t)\le R_0e^T<R$ on $[0,T]$, proving the required containment uniformly over the family.

It remains to calculate coverage. The expert deficit is zero, so the warning on pair $j$ is
\[
\haz_{\vartheta,\gamma}(x)
=\big[3\vartheta(\sigma_j-\gamma_j)
(\chi_{A_j}(x)-\chi_{B_j}(x))\big]_+.
\]
Denote its values on the two target plateaus by $c_{A_j}$ and $c_{B_j}$. Along a trajectory from a target or probe component, its angular factor remains constant and its radial factor stays in $[0,1]$. The warning is therefore at most the corresponding plateau value. Common-component trajectories have no warning.

Let $\psi:[0,\infty)\to[0,1]$ be any nondecreasing function with $\psi(0)=0$. Only probe episodes log a target plateau. Thus the source loss and deployment encounter loss satisfy
\begin{align}
L_{\log}&=\eta w\sum_{j=1}^d[\psi(c_{A_j})+\psi(c_{B_j})],\label{eq:lb-source}\\
\Ex_{\xi\sim D_{w,\eta}}\sup_{t\le T}\psi(\haz(\phi_t(\xi)))
&\le(1+\eta)w\sum_{j=1}^d[\psi(c_{A_j})+\psi(c_{B_j})]
=\nu_0^{-1}L_{\log}.
\label{eq:lb-coverage}
\end{align}
Taking $\psi=\psilo$ and using $\psihi\le\psilo$ proves the encounter-coverage condition for every candidate.

For the reverse comparison, choose a binary candidate that is wrong on exactly one pair. Its positive plateau warning is $3\vartheta\ge3$, above the detection threshold $\theta=15/16$, so both ramps equal one there. The target component contributes deployment encounter mass at least $w$, whereas the source warning mass is $\eta w$. No coefficient exceeding $\eta$ can hold uniformly.
\end{proof}

The bump geometry and regularity remain fixed. Coverage decreases when the expert records that reveal a target's drift become rarer relative to deployment starts on that target. We next turn this observation into a risk lower bound.

\subsection{Learning risk}

Fix $w$ and $\eta$ for the moment. Let $\mathfrak A$ be the set of all randomized learners that take the allowed data \eqref{eq:lb-record} and return a pair from \eqref{eq:lb-V}--\eqref{eq:lb-F} through the QP. For this fixed initial law, define
\[
\mathcal R_N(w,\eta)
=\inf_{\mathcal A\in\mathfrak A}\sup_{\sigma\in\{0,1\}^d}
\Ex_{S,\mathcal A}\,\operatorname{err}_{D_{w,\eta},T}(\mathcal A(S)).
\]

\begin{proposition}[Risk for a fixed reset law]
\label{prop:lb-fixed}
For every admissible $w$, the minimax expected deployment risk satisfies
\begin{equation}
\frac{dw}{2}(1-2\eta w)^N
\le\mathcal R_N(w,\eta)
\le\frac{(1+\eta)dw}{2}(1-2\eta w)^N.
\label{eq:lb-fixed-risk}
\end{equation}
A single learner that does not need to know $w$ has risk at most the upper bound.
\end{proposition}
\begin{proof}
\emph{Information in an episode.}
For a target or common initial component, the terminal state lies outside the bump supports and its record is independent of $\sigma$. A probe episode for pair $j$ terminates on its target plateau; the action there is either $-3x$ or zero and reveals precisely $\sigma_j$. Thus one episode reveals bit $j$ with probability $2\eta w$. Let $Z_j$ be the event that no probe for pair $j$ occurs in the batch. Then
$\Prob(Z_j)=(1-2\eta w)^N$.
Under an independent uniform prior on the bits, conditional on $Z_j$, all observed data are independent of $\sigma_j$.

\emph{A control incompatibility.}
At the $A_j$ plateau in world $\sigma_j=1$ and the $B_j$ plateau in world $\sigma_j=0$, the true drift is $+x$. For a fixed returned pair, the two modeled QP scalars are
\[
h_A=\vartheta(-3/2+3\gamma_j)+1,
\qquad
h_B=\vartheta(3/2-3\gamma_j)+1.
\]
Their sum is two, so at least one is at most one. At that target the feedback coefficient satisfies
$k\le\rho\vartheta/(1+\rho\vartheta^2)<1/\vartheta\le1$,
while the true normalized residual equals $\vartheta(3/2-k)>0$. Therefore at least one hidden bit value produces a violation throughout a target ball of initial mass $w$. The violation occurs at time zero and, by continuity, persists for a positive time interval.

\emph{Averaging hidden bits.}
Conditional on $Z_j$, the learner, including its randomization, cannot distinguish the two bit values. Its expected risk contribution from pair $j$ is consequently at least $w/2$. Because the target components are disjoint,
\[
\Ex_{\sigma,S,\mathcal A}\operatorname{err}_{D_{w,\eta},T}
\ge\frac{dw}{2}(1-2\eta w)^N.
\]
The worst hidden world has risk at least this prior average. Since the argument holds for every learner, it proves the lower bound.

\emph{An achieving selector.}
Recover every bit revealed by a probe. Guess each unrevealed bit independently and uniformly, set $\gamma$ to the resulting binary vector, and use $\vartheta=1$. For a correctly set bit, the predictor equals the true drift throughout both target directions, and the witness comparison gives certificate decrease. For an incorrectly set bit, only the true high-drift direction can fail. Its target and probe components have total mass $(1+\eta)w$. The other direction has true drift $-2x$ and inward feedback, so it decreases strictly, as does the common component.

The number of incorrectly guessed unrevealed bits has expectation $\tfrac d2(1-2\eta w)^N$ for every fixed world. Multiplying by $(1+\eta)w$ proves the upper bound. This selector uses only the allowed records, has zero empirical warning loss, and does not use $w$.
\end{proof}

The lower and upper bounds differ by at most a factor of two. They give the claimed minimax scaling after allowing the component probability $w$ to range over its fixed admissible interval.

\begin{proof}[Proof of Theorem~\ref{thm:lower}]
For the prescribed $\nu_0\in(0,1/2]$, set $\eta=\nu_0/(1-\nu_0)\in(0,1]$. Define the family
\[
\mathfrak P=\{P_{\sigma,w}:\sigma\in\{0,1\}^d,
\ 0<w<1/[2d(1+\eta)]\},
\]
with all geometry, classes, controllers, and logging rules fixed as above. This family is independent of $N$. Its probability component $w$ ranges over a fixed interval, just as the hidden drift ranges over a fixed class.

When $N+1>d/\nu_0$, the choice $w_N=1/[2\eta(N+1)]$ lies in that interval. Proposition~\ref{prop:lb-fixed} and $(1-1/(N+1))^N\ge e^{-1}$ give
\begin{align*}
\inf_{\mathcal A}\sup_{P\in\mathfrak P}\Ex\,\err(\mathcal A(S))
&\ge\frac{d}{4e\eta(N+1)}\\
&=\frac{d(1-\nu_0)}{4e\nu_0(N+1)}
\ge\frac{d}{8e\nu_0(N+1)}.
\end{align*}
Here choosing $w_N$ only selects a worst-case member of the already fixed family.

For the upper bound, the selector of Proposition~\ref{prop:lb-fixed} is the same for every $w$. Elementary differentiation shows that $w(1-2\eta w)^N$ is maximized over $0<w<1/(2\eta)$ at $w_N$, and is at most $1/[2\eta(N+1)]$. Hence, uniformly over $\mathfrak P$,
\[
\Ex\,\err(\mathcal A(S))
\le\frac{(1+\eta)d}{4\eta(N+1)}
=\frac{d}{4\nu_0(N+1)}.
\]
Thus the theorem holds with $c_1=1/(8e)$ and $c_2=1/4$. Lemma~\ref{lem:lb-admissible} supplies the system assumptions and uniform coverage. The assertion about uniform drift-estimation error follows from the next corollary.
\end{proof}

The randomized selector proves the minimax expected-risk upper bound for the declared family. Proposition~\ref{prop:alg1} computes the coefficients chosen by Algorithm~\ref{alg:main} on the same family and shows that its deterministic fit also attains the orders in $N$, $d$, and $1/\nu_0$.

\subsection{Drift uncertainty and confidence}

The deployment risk can decrease even though the drift remains uncertain on an unobserved target. This makes the distinction between learning a useful directional predictor and uniformly identifying the plant precise.

\begin{corollary}[Drift ambiguity]
\label{cor:lb-drift}
For every full-drift estimator and every admissible $w$, the worst-world expected uniform error is at least $\tfrac32(1-2\eta w)^N$. Consequently, when $N+1>d/\nu_0$,
\[
\inf_{\widehat f}\sup_{P\in\mathfrak P}
\Ex\|\widehat f-f_P\|_{\infty,\Omega}\ge\frac{3}{2e}.
\]
\end{corollary}
\begin{proof}
Fix one pair $j$. At its target center the two possible drift values differ by three. Conditional on $Z_j$, the data laws under these choices agree. For every estimated value, the sum of its distances to the two possibilities is at least three by the triangle inequality. The conditional Bayes expected error is therefore at least $3/2$. Multiplying by $\Prob(Z_j)$ and passing from prior average to worst-world risk gives the first assertion. Choosing $w=w_N$ as above gives the second.
\end{proof}

The two bounds concern the same records. A single unobserved target suffices for a large uniform drift error. Its contribution to deployment risk is weighted by the probability of starting in its target and probe components.

A two-world version also identifies the confidence scale needed for a sound and useful report.

\begin{proposition}[Confidence and passing]
\label{prop:lb-confidence}
For $d=1$ and fixed admissible $w$, any learner in the declared classes satisfies
\[
\max_{\sigma\in\{0,1\}}
\Prob_{S,\mathcal A}\{\err(\mathcal A(S))\ge w\}
\ge\tfrac12(1-2\eta w)^N.
\]
Suppose a report is sound with failure probability $\delta$ and passes at tolerance $\epsilon<w$ with probability at least $1-\beta$ in both worlds. Then
\[
\delta+\beta\ge\tfrac12(1-2\eta w)^N.
\]
If $\delta+\beta<1/2$, this requires
\[
N\ge\frac{\log(1/[2(\delta+\beta)])}{-\log(1-2\eta w)}.
\]
\end{proposition}
\begin{proof}
On the no-probe event, the two worlds give the same data law. The control incompatibility in Proposition~\ref{prop:lb-fixed} means that, for each returned pair, at least one of them has risk at least $w$. Averaging the two worlds gives the first inequality.

In either world, if the report passes and has risk at least $w>\epsilon$, its soundness event has failed. Thus the probability of risk at least $w$ is at most $\delta+\beta$. Combining with the first inequality and taking logarithms proves the rest.
\end{proof}

For $w$ a fixed constant times a small tolerance $\epsilon$, this gives the necessary order $\log(1/(\delta+\beta))/(\nu_0\epsilon)$ as $\delta+\beta\to0$. The bound applies to simultaneous report soundness and passing probability in the two-world family of the proposition. The information restriction is the terminal logging rule in Appendix~\ref{app:lower}. The synthesis restriction is the declared class and CLF-QP in Theorem~\ref{thm:lower}. Under unrestricted feedback, $u=-3x$ stabilizes all members of the family.

\section{Experimental details and additional results}
\label{app:exp}

The independent pendulum study measures the logged warning loss and the deployment event on separate test sets. We first specify the plant, expert and function classes, all fixed before data generation. The paired controller comparison in Appendix~\ref{app:aws-campaign} then puts directional fitting, system identification and cloning on the same data.

\subsection{Independent pendulum study}
\paragraph{Plant and expert.}
Write $x=(\varphi,\omega)$ for angle and angular velocity. The pendulum uses the parameters of \citet[Appendix~B]{chang2019neural}. Its dynamics are $\dot\varphi=\omega$ and $\dot\omega=19.62\sin\varphi-\tfrac83\omega+\tfrac{80}{3}u$. We use their feedback $\uE=\clip(-23.1717\,\varphi-6.7996\,\omega,-50,50)$. This feedback is unclipped on the radius-$2$ logging disk.

\paragraph{Design.}
We choose $\lambda=0.1$, $m=0.02$, $C=\|(23.1717,6.7996)\|$, and $U_1=50$. Then $\rho=(2C/m)^2$ and $\theta=m-C^2/(4\rho m)=0.01875$. We set $a=\theta/4$ and $b=\theta/2$. Damping gives finite-horizon containment in $B_{400}$. The certificate library contains a certificate with an expert margin of at least $0.53$ on the logging disk. Take $P_{22}=(0.001)(250)^{1/13}$, $P_{11}=1-P_{22}$ and $P_{12}=P_{21}=0.025\sqrt{P_{11}P_{22}}$. For this library member, the largest eigenvalue of $A_E^\top P+PA_E+0.1P$ is below $-0.53$ at both endpoints of $\sin\varphi/\varphi\in[\sin(2)/2,1]$, where $A_E$ is the expert closed-loop matrix with that sine ratio held fixed. Affinity in the ratio gives the margin throughout the disk.

\paragraph{Classes.}
The library contains $224$ quadratic certificates $V(x)=x^\top Px$. Each $P$ is symmetric with $\tr P=1$ and $\lambda_{\min}(P)\ge5\cdot10^{-4}$. The predictor is $F_W(x)=W\phi(x)$ with $W\in\R^{2\times11}$ and $\|W\|_F\le50$, so $p=22$. The feature vector contains the two linear coordinates and nine origin-anchored Gaussians. The Gaussian at $c_\ell\in\{-1.5,0,1.5\}^2$ has feature $(e^{-\|x-c_\ell\|^2/2}-e^{-\|c_\ell\|^2/2})/3$.

\subsection{Loss-comparison study}
\label{app:development-ablation}
To examine the choice of training loss, we compare fits on eight batches at each $N\in\{2,4,8,16,32,64,128,256\}$. For each record $i$, let $b_i$ denote the expert deficit and $d_i$ the signed normalized directional drift error. The two-sided fit minimizes the mean of $(b_i+2|d_i|)^2$ with a $10^{-6}$ ridge penalty. All $64$ fitted pairs have zero warning loss on their own logs. For $N\ge32$, none has a detected violation in $1{,}024$ paired tests per fit. Refits using the one-sided objective have no positive residuals on the $2{,}048$ pooled records and pooled warning loss at most $3.3\cdot10^{-3}$.

\subsection{Independent scenario evaluation}
\label{app:fresh-scenario}
Eight independent batches at each $N\in\{16,32,64,128,256\}$ provide $40$ fitted pairs. Each episode logs one uniform reset from the radius-$2$ disk. The thresholds, function class and tie-breaking rule are fixed before sampling. The solver minimizes $(\sigma_k,\|W_k\|_F^2,k)$ lexicographically. Each selected fit has certified zero optimal slack. We apply the directed-rounding correction of Lemma~\ref{lem:optgap} to the selected predictor before deployment. The largest loss correction is $1.501\cdot10^{-8}$. The exact-optimizer bound is simultaneous over the $224$ candidates at confidence $0.95$ per batch. This calculation treats each represented action and derivative as the label for its reset. The corrected selected predictor has source bound $U=c_\zeta+(1-c_\zeta)q_N$ for that record law.

Each fit uses $16{,}384$ independent resets to estimate $L_h$ and $2{,}048$ separate starts for deployment tests. We integrate with the fourth-order Runge--Kutta method (RK4) to $T=0.5$\,s at step $10^{-3}$\,s. The detector flags positive normalized residuals above $10^{-8}$ at grid points. Halving the step for the first batch at each $N$ preserves all five sets of labels. At $N=128$ and $256$ all fits have $0/2{,}048$ detected events. The two-sided, per-fit $95\%$ Clopper--Pearson upper endpoint for this numerical event is $0.180\%$. At $N=256$ the mean vector relative root mean squared error (RMSE) is $99.8\%$, with harmful directional RMS error $8.61\cdot10^{-4}$.

\begin{figure}[htbp]
\centering
\includegraphics[width=\linewidth]{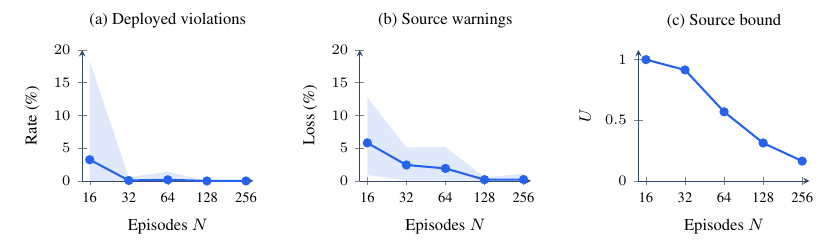}
\caption{Independent pendulum study. The figure compares the numerical violation rate, independently evaluated source warning loss, and $95\%$ per-fit scenario source bound $U$, including certified optimizer correction. Curves and shading show the mean and range over eight batches. The source bound applies to the population warning loss on expert episodes.}
\label{fig:bench}
\end{figure}

\subsection{Optimization and loss checks on pooled records}
\label{app:development-scenario}
For the pooled loss-comparison batch of $N=2{,}048$, a directed-rounding correction certifies a primal--dual gap below $1.72\cdot10^{-14}$. It bounds the source-loss correction by $8.57\cdot10^{-9}$. The corrected pair shows zero detected events in each of two independent tests with $20{,}000$ starts. Figure~\ref{fig:bench} shows the per-fit source confidence bounds on independent batches.

The envelope-normalized square of $b_V+2|d_h|$ gives a transfer multiplier of about $5.63\cdot10^9$ on this benchmark. This follows from an envelope $Z\gtrsim1406$ and $\theta=0.01875$, even for unit occupation coverage and the most favorable temporal factor. For a fixed pair at zero empirical loss, the single-candidate bound $\min\{1,(5.63\cdot10^9)(1-0.05^{1/N})\}$ reaches $0.1$ at about $1.69\cdot10^{11}$ samples. The bounded-warning loss avoids the envelope factor. Occupation coverage still pays the dwell-time factor of Corollary~\ref{cor:occ}.

\subsection{Checking encounter coverage}
\label{app:coverage-audit}
Among the $224$ scenario fits to the pooled loss-comparison records, four have estimated $L_h/\Ex S_h<1/4$. Two have zero fit slack (indices 143 and 159). Independent reevaluation uses $10^6$ resets and $20{,}000$ deployment starts per pair. It gives ratio estimates below $0.07$ for both and event counts $56$ and $152$. For any bounded score $Y\in[0,1]$, an independent uniform $Z$ makes $\ind\{Z\le Y\}$ Bernoulli with mean $\Ex Y$. Clopper--Pearson inversion \citep{clopper1934use} and a union bound over seven one-sided statements give joint $95\%$ upper bounds $0.07330$ and $0.08284$ on the two source-loss/grid-encounter ratios. These bounds exclude $1/4$ for the numerical evaluator. Step refinement preserves both pairs' event labels. A Radau cross-check shifts the index-159 mean encounter score by less than $4\cdot10^{-13}$.

These ratios diagnose the transfer gap for the evaluated pairs. A $10\%$ report with a hypothetical valid coefficient of $0.07$ to $0.08$ requires $U\le0.007$ to $0.008$. The independent study's $N=256$ source bound of about $0.1635$ would still give $Q_N=1$ at either coefficient. With $p=22$, $K=224$ and zero effective slack, the exact scenario tail at $95\%$ confidence first gives a $10\%$ report at $5{,}452$ episodes for a certified coefficient of $0.08$ and $6{,}232$ for $0.07$.

For both pairs, states with substantial reset warnings concentrate near the origin, within a radius of about $0.17$. The normalized residual can retain a directional linearization error near zero. Deployed paths can therefore encounter warnings later even if few logged resets fall in that region.

\subsection{Benchmark scope}
In the independent pendulum study, $38$ of the $40$ fits select the same certificate. The selected certificates have condition numbers between $278.8$ and $999.7$. The repeatedly selected certificate's derivative weights the unknown acceleration lightly. The decay requirement is $\lambda T=0.05$. The paired controller comparison in Appendix~\ref{app:aws-campaign} uses tighter conditioning and longer horizons.

\subsection{Paired controller comparison}
\label{app:aws-campaign}

\paragraph{Shared data and test starts.}
For each plant and seed ($100$, $101$, $102$), we draw one batch of $1024$ independent expert episodes. The $N=128$ fits use the first $128$ episodes. All methods use the same expert records and $128$ independently drawn evaluation starts per seed. Pooled counts summarize three fitted controllers.

The pendulum reset law is uniform on the radius-$2$ disk. The cart-pole state is $x=(p,\varphi,\dot p,\dot\varphi)$ and its reset law is uniform in the ellipsoid $\|S^{-1}x\|\le1$, $S=\operatorname{diag}(0.5,0.25,0.5,0.5)$. Cart-pole records include the reset and $50$ subsequent states at $0.04$\,s intervals, with action and derivative labels computed from the benchmark equations and stored in binary64. Both plants supply their kinematic equations and known input map to every model-based method. Each drift fit estimates only the acceleration rows. The cart-pole uses $m_c=1$, $m_p=0.1$, $l=0.5$, and gravity $g_0=9.81$. With $\Delta=m_c+m_p\sin^2\varphi$, the equations are
\[
\begin{aligned}
\ddot p&=\frac{-m_pl\dot\varphi^2\sin\varphi+m_pg_0\sin\varphi\cos\varphi+u}{\Delta},\\
\ddot\varphi&=\frac{-m_pl\dot\varphi^2\sin\varphi\cos\varphi+(m_c+m_p)g_0\sin\varphi+u\cos\varphi}{l\Delta}.
\end{aligned}
\]
Its clipped linear expert is $u_E=\clip(-K_Ex,-30,30)$, where
\[
\begin{aligned}
K_{E,1:2}&=(-1.9999999999999991,\ 36.97418363409105),\\
K_{E,3:4}&=(-3.8309424073558507,\ 8.316579204179954).
\end{aligned}
\]
These decimals specify the gain after rounding to nearest binary64. The evaluator uses these equations to compute the labels and test the controllers. The fit receives the records, kinematic equations and input map. The cart-pole certificate library uses nominal linearizations chosen before sampling. The construction varies cart mass in $[0.8,1.4]$, pole mass in $[0.07,0.16]$ and pole length in $[0.4,0.7]$. For each linearization, a linear-quadratic regulator uses state weight $qS^{-2}$ with $q\in\{0.3,1,3\}$ and input weight $r\in\{0.1,1,10,100\}$. Its value matrix and the positive Lyapunov solutions for nominal decay rates in $\{0.25,0.5,1,2\}$ generate candidates. We use eight nominal linearizations, one at the parameter-box center and seven at fixed uniform draws. The nominal Riccati and Lyapunov equations share the input matrix of the last nominal draw. The library also includes $32$ fixed random matrices. Appendix~\ref{app:q1-audit} verifies the expert decrease margins against the simulator equations.

\begin{table}[htbp]
\caption{Paired controller comparison. The predictor includes exact known kinematics plus learned acceleration rows. All fits use the coefficient norm cap $R_F=100$. The doubled-margin variant keeps the cart-pole records, function classes and deployment horizon fixed.}
\label{tab:aws-design}
\centering\small
\begin{tabular}{@{}l r r r r r r r@{}}
\toprule
Plant & records/episode & $\lambda$ & $m$ & $T$ (s) & $K$ & $p$ & $U_1$\\
\midrule
Pendulum &1&3.2&0.05&10&641&11&50\\
Cart-pole &51&0.46&0.0043&20&320&24&30\\
Cart-pole, $2m$ &51&0.46&0.0086&20&320&24&30\\
\bottomrule
\end{tabular}
\end{table}

The dictionary begins with the state coordinates. Each of its $M$ remaining entries has the form
\[
\phi_c(x)=\frac{\exp(-\|x-c\|^2/(2s^2))-\exp(-\|c\|^2/(2s^2))}{\sqrt M}.
\]
The pendulum uses all nine centers in $\{-1.5,0,1.5\}^2$ and bandwidth $s=1$. The cart-pole uses $s=7/16$ and the eight centers in Table~\ref{tab:cartpole-rbf-centres}. All finite-library matrices have maximum eigenvalue approximately one and condition number at most $100$ up to construction roundoff. The synthesis caps are $\min\{C\|x\|,U_1\}$, with $C=24.148752370464194$ for pendulum and $38.1435691145357$ for cart-pole. The margin variants use $\rho=(2C/m)^2$ and $(a,b)=(15m/64,15m/32)$, interpreted with their stored constants.

\begin{table}[htbp]
\centering\small
\caption{Cart-pole Gaussian centers in state order. Divide each entry by $2^{32}$ to obtain its exact coordinate.}
\label{tab:cartpole-rbf-centres}
\begin{tabular}{rrrr}
\toprule
$p$ & $\varphi$ & $\dot p$ & $\dot\varphi$ \\
\midrule
510628602 & 774011133 & 3104475744 & 1260343116 \\
-403501182 & -663992832 & -1948791852 & -660132390 \\
-2033157054 & 1035889149 & 189237780 & 2823927444 \\
2127356346 & -1146054912 & -1249784928 & -2217105774 \\
3175484382 & 1377081063 & -3129249012 & -3048763374 \\
-3080891610 & -1261017066 & 1873687848 & 2039460372 \\
-1476773658 & 33064935 & -12683928 & -1485493926 \\
1583507358 & -149767914 & 1376007756 & 482162892 \\
\bottomrule
\end{tabular}
\end{table}

\paragraph{Methods and training inputs.}
OURS-scenario fits Algorithm~\ref{alg:main} with $\atr=a$. OURS-ERM uses the one-sided warning objective in Appendix~\ref{app:rev-onset}. Both use the same certificate and predictor classes. MSE-ID+QP fits the same predictor by squared error and chooses its own certificate by logged warnings. BC-ridge fits expert actions and uses a same-batch certificate to diagnose decrease. BC-ridge+V keeps the ridge controller and fits a neural certificate. OURS-neural refines a pretrained drift and a neural certificate jointly. MSE-neural+QP holds the pretrained drift fixed while fitting its certificate. NLC-on-model initializes the controller from the fitted neural model's linearization and trains its controller and certificate using synthetic states from that model.

The networks have width $32$ and depth $2$. Drift pretraining lasts $600$ steps, followed by $1{,}000$ steps of certificate or joint policy training. NLC-on-model uses $300$ additional initialization steps. The neural drift and certificate fits use learning rate $0.002$ and minibatches of $32$ episodes.

\paragraph{Deployment tests and step refinement.}
We integrate by double-precision RK4 at $0.005$\,s, recomputing the feedback at each stage, and check every start again at half the step. The normalized residual tolerance is $10^{-8}$ with refinement band $10^{-6}$. Ten flagged fits receive a further refinement to steps $0.0025$ and $0.00125$\,s. A start settles if $\|S^{-1}x(t)\|/r_0$ stays at most $0.05$ at every test-grid point over the final $20\%$ of the horizon, where $S=I$, $r_0=2$ for pendulum and $S$ is the cart-pole reset scale with $r_0=1$. We measure control effort by the trapezoidal sum for $\int_0^T\|u(t)\|^2\,\dd t$.

\ifkeeptableone\else
\begin{table}[htbp]
\caption{Detected decrease violations in the paired study, totaled over three fitted pairs and $128$ starts per pair. Repeated executions on the same expert batches and evaluation starts are not pooled.}
\label{tab:aws-core}
\centering\small
\begin{tabular}{@{}l r r r r@{}}
\toprule
&\multicolumn{2}{c}{Pendulum}&\multicolumn{2}{c}{Cart-pole}\\
\cmidrule(lr){2-3}\cmidrule(lr){4-5}
Method&$N=128$&$N=1024$&$N=128$&$N=1024$\\
\midrule
OURS-scenario&$13/384$&$0/384$&$144/384$&$0/384$\\
OURS-ERM&$0/384$&$0/384$&$21/384$&$0/384$\\
MSE-ID+QP&$194/384$&$185/384$&$115/384$&$117/384$\\
BC-ridge&$0/384$&$0/384$&$0/384$&$0/384$\\
\bottomrule
\end{tabular}

\end{table}
\fi

\paragraph{Directional error at $N=1024$.}
The harmful directional root-mean-square errors of OURS-scenario are $9.71\cdot10^{-4}$ on pendulum and $6.14\cdot10^{-5}$ on cart-pole, compared with $2.14\cdot10^{-2}$ and $3.62\cdot10^{-3}$ for MSE-ID+QP. OURS-scenario has the larger full-vector drift error on both plants.

\paragraph{Neural and cloning baselines.}
At cart-pole $N=1024$, BC-ridge+V and NLC-on-model each show zero detected violations over $384$ starts. OURS-neural shows $5/384$. All three MSE-neural+QP fits trigger refinement flags, with $384/384$ detected violations. The doubled-margin cart-pole variant gives $0/384$ for OURS-scenario and $50/384$ for MSE-ID+QP, with one unresolved baseline trajectory. For the $N=128$ cart-pole fit at seed 101, refinement moves the MSE-ID+QP count from $27$ to $30$ of $128$.

For unflagged pendulum fits at $N=1024$, the mean over seeds of the median control effort is $0.200$ for OURS-scenario and $1.430$ for BC-ridge. Their median settling times average $1.637$ and $0.999$ seconds, respectively. On cart-pole, the corresponding control efforts are $1.726$ and $0.766$, with settling times $5.716$ and $4.027$ seconds. Cloning uses less effort and settles faster on that plant.

\paragraph{Interpreting the reported bounds.}
At $N=1024$, numerical evaluations of the general source-loss bounds give $0.1787$ on pendulum and $0.3747$ on cart-pole. Section~\ref{sec:exp} states the information used to obtain the corresponding deployment reports. Appendix~\ref{app:aws-physical} verifies optimizer transfer for the three returned pendulum fits and three cart-pole fits computed on reconstructed records. It also checks the learned pendulum feedback directly on the specified equations.

\subsection{All-time verification of the learned pendulum controllers}
\label{app:aws-physical}

We use the pendulum equations after fitting to verify the three scenario controllers trained on independent batches of $N=1024$ episodes (seeds $100$, $101$ and $102$). The proof treats the binary64 (double-precision) coefficient of each returned controller as an exact real number. Directed interval hulls enclose the benchmark constants and their binary64 implementations. We first prove all-time decrease under continuous feedback throughout the reset disk. We then examine what the warning-based report certifies for the same pairs.

\begin{proposition}[Verified pendulum controllers]
\label{prop:aws-physical}
For each of these three fitted pairs, the full radius-$2$ reset disk lies in the compact forward-invariant set $K=\{x:x^\top Px\le401/100\}$. Every reset state has a unique all-time trajectory satisfying
\[
V(x(t))\le e^{-3.2t}V(x(0)),\qquad t\ge0.
\]
Thus $\operatorname{err}_{D,\infty}(\pi,V)=0$ for each pair on the specified pendulum.
\end{proposition}

\begin{proof}
All three outputs select the same exactly symmetric binary64 matrix
\[
P=\begin{pmatrix}
0.9976305218056838&0.04823183667251617\\
0.04823183667251617&0.018218410118927317
\end{pmatrix}.
\]
Its condition number is approximately $63.10$. Interval leading-principal-minor tests prove $0\prec P\prec(401/400)I$, so $\|x\|\le2$ implies $V(x)<401/100$. Writing $\Delta=\det P$ and $\ell=401/100$, the sublevel coordinate bounds are $|\varphi|\le\sqrt{\ell P_{22}/\Delta}<2.146978<9/4$ and $|\omega|\le\sqrt{\ell P_{11}/\Delta}<15.887555<16$. It remains to verify the residual on the enclosing rectangle $\mathcal R=[-9/4,9/4]\times[-16,16]$.

Four sectors cover $\mathcal R$ via $x=rd$, with $0\le r\le1$, $-1\le z\le1$, and
\[
d=(9/4,16z),\quad(9z/4,16),\quad(-9/4,-16z),\quad(-9z/4,-16).
\]
Here $n_2=\|d\|^2\le4177/16$. For a Gaussian center $c$, let $a_c=c^\top d-rn_2/2$. The identity
\[
\frac{e^{-\|rd-c\|^2/2}-e^{-\|c\|^2/2}}{3r}
=\frac{e^{-\|c\|^2/2}}3a_c\operatorname{exprel}(ra_c),
\qquad \operatorname{exprel}(z)=\int_0^1e^{tz}\,\dd t,
\]
extends continuously to $r=0$. Monotonicity of $\operatorname{exprel}$ gives endpoint enclosures. Likewise, $\sin(rd_1)/r=d_1\operatorname{sinc}(rd_1)$ is enclosed using the evenness and monotonic decrease of sinc on $[0,9/4]\subset[0,\pi]$. Thus the boxes touching zero certify all directional limits as well as positive radii.

Put $B=2(Pd)_2g_2$, $h=2(Pd)^\top F(rd)/r+\lambda d^\top Pd+mn_2$, and $q_0=2(Pd)^\top\fstar(rd)/r+\lambda d^\top Pd$, with $g_2=80/3$, $\lambda=16/5$, $m=1/20$ and the prescribed $C,\rho$. The scalar QP yields
\[
\frac{R_h(rd)}{r^2}
=q_0-\min\left\{|B|C\sqrt{n_2},\frac{50|B|}{r},
\frac{\rho B^2[h]_+}{n_2+\rho B^2}\right\}.
\]
For the unsaturated term, set $k=\rho B^2/(n_2+\rho B^2)$. The identity $q_0-k[h]_+=\min\{q_0,q_0-h+(1-k)h\}$ avoids cancellation; exact known kinematics give $q_0-h=2(Pd)_2(\fstar{}_2(rd)-F_2(rd))/r-mn_2$. The overall residual is the maximum of the two capped residuals and this unsaturated residual. Outward interval arithmetic therefore gives a conservative upper bound through every clipping branch. On boxes touching $r=0$, the absolute-cap reduction is bounded below using the box's largest radius.

Every accepted box has residual upper bound strictly below an outward lower endpoint for $-1/1000$. Exhaustive dyadic subdivisions accept $586$, $460$, and $546$ boxes for seeds $100$, $101$ and $102$, respectively. These subdivisions cover all four sectors. Since $n_2\le4177/16$, the verified inequalities imply
\[
R_h(x)\le-\frac{\|x\|^2}{261063}\quad(x\in\mathcal R\setminus\{0\}),
\qquad R_h(0)=0.
\]
For the origin-anchored smooth predictor, the unsaturated action is locally Lipschitz at zero. With $b_u=\nabla V^\top g=O(\|x\|)$ and $H=\nabla V^\top F+\lambda V+m\|x\|^2=O(\|x\|^2)$, the action is $-\rho b_u[H]_+/(\|x\|^2+\rho b_u^2)$. Its derivative is bounded on punctured neighborhoods because the numerator and its derivative have orders three and two, while the denominator is at least $\|x\|^2$. Its zero extension and clipping to $\pm\min\{50,C\|x\|\}$ remain locally Lipschitz. On $V=\ell$, the verified residual gives $\dot V=R_h-\lambda\ell<0$. Hence $K$ is invariant, compactness gives all-time continuation, and integrating $\dot V+3.2V\le0$ proves the claim.
\end{proof}

All interval calculations above use $50$ decimal digits and the exact integer ratios of the binary64 coefficients. Table~\ref{tab:pend-fits-weights} specifies each controller. In state order $(\varphi,\omega)$, its predictor is $F(x)=(\omega,\sum_j w_j\phi_j(x))$ with the features defined in Appendix~\ref{app:aws-campaign}. The controller uses the common matrix $P$ above, $\rho=933059.5856800001$ and the pendulum caps in Table~\ref{tab:aws-design}.

\begin{table}[htbp]
\centering\small
\caption{Acceleration coefficients for the three verified pendulum controllers. Each displayed decimal specifies the nearest binary64 value. The first two features are linear. The remaining labels give Gaussian centers.}
\label{tab:pend-fits-weights}
\begin{tabular}{@{}lrrr@{}}
\toprule
Feature & Seed $100$ & Seed $101$ & Seed $102$ \\
\midrule
$\varphi$ & $18.284859689727703$ & $18.30748888242043$ & $18.266943190574384$ \\
$\omega$ & $-2.4127365880700467$ & $-2.2818392680515664$ & $-2.3187339662251856$ \\
$\phi_{(-1.5,\,-1.5)}$ & $-0.815540722730853$ & $-0.8033858753501779$ & $-0.861885938029537$ \\
$\phi_{(-1.5,\,0)}$ & $-3.0177068252247374$ & $-2.922072430157371$ & $-3.0427038059084968$ \\
$\phi_{(-1.5,\,1.5)}$ & $-1.1661108420441955$ & $-1.124326280710239$ & $-1.1630692568117231$ \\
$\phi_{(0,\,-1.5)}$ & $0.4247050675287357$ & $0.3235530313659289$ & $0.4279487755086071$ \\
$\phi_{(0,\,0)}$ & $0.2053517786354866$ & $-0.011726028756894501$ & $0.3694718983868462$ \\
$\phi_{(0,\,1.5)}$ & $-0.34968406139576586$ & $-0.4053771593657163$ & $-0.3122325016121202$ \\
$\phi_{(1.5,\,-1.5)}$ & $1.0189086964180534$ & $1.0504965445255583$ & $1.0122078334062459$ \\
$\phi_{(1.5,\,0)}$ & $2.9098254739953178$ & $3.0068915877776607$ & $2.868242179674145$ \\
$\phi_{(1.5,\,1.5)}$ & $0.8543863976426629$ & $0.8828098614415671$ & $0.8175250319487523$ \\
\bottomrule
\end{tabular}
\end{table}

\paragraph{Warning-sublevel verification.}
\label{app:pendulum-warning-check}
For the same three fitted pairs, take $Y=K$ from Proposition~\ref{prop:aws-physical} and $b=3/128$. We verify forward invariance of the restricted warning sublevel $\{x\in Y:\haz_h(x)\le b\}$. The reset disk is contained in $Y$. The pendulum episodes include the reset state, so Proposition~\ref{prop:warning-barrier-transfer}(i) gives a fixed-pair encounter coefficient of one.

Use the three defining functions $B_{i,b}$ of Appendix~\ref{app:warning-barrier} and the four sector parametrizations $x=rd$ above. For $r>0$, an interval box can be discarded if it lies outside $Y$ or if a lower bound on any $B_{i,b}(rd)/r^2$ is positive. On the remaining boxes, a face is potentially active when the interval upper bound on $B_{i,b}(rd)/r^2$ is nonnegative. The verifier encloses $\nabla B_{i,b}(rd)^\top\dot x/r^2$ for every such face. This interval contains each adjacent derivative for the clipped expert, including at its clipping threshold. The interval for $\dot x$ uses the actual clipped QP action at $rd$.

The subdivisions contain $2048$, $1708$ and $2327$ accepted or discarded leaves for the three seeds. The verified upper endpoints on potentially active faces are below $-0.0018$ after division by $r^2$. The calculation uses directional limits on boxes meeting $r=0$. The origin itself is an equilibrium. The boundary of $Y$ already satisfies the inward condition by Proposition~\ref{prop:aws-physical}. Thus the strict active-face criterion of Appendix~\ref{app:warning-barrier} gives invariance of the warning sublevel.

Invariance links the source loss to deployment. The verified transfer gives $Q_N=U$ for each fixed pair. Evaluating the empirical warning loss and the general source-bound expression at $95\%$ confidence in floating-point arithmetic gives $U\approx0.1786958707$ and $Q_N\approx0.1787$ per fit. The separate decay verification gives zero continuous-time risk on the specified model. Both proofs use the benchmark equations after fitting. Using just the passive records gives $Q_N=1$, since these records supply no positive lower bound on encounter coverage.

\paragraph{Optimizer transfer for recorded labels.}
\label{app:physical-optimizer-transfer}
The scenario bound gives a sharper source bound when the computed predictor is sufficiently close to the exact optimizer (Lemma~\ref{lem:optgap}). At $N=1024$ and $\atr=a$, the three pendulum fits (seeds $100$--$102$) select certificate $514$. The interval calculation uses exactly the state, action and derivative values used to fit each returned pendulum controller. For cart-pole, it uses three independently reconstructed batches for the same seeds and their corresponding fitted predictors (certificate $175$). They yield the same deployment counts as the initial fits on the paired starts (Appendix~\ref{app:rev-saved}).

We interpret each represented record as an exact rational and enclose the features and input map in 256-bit ball arithmetic. For each fit, every record satisfies $b_{V_k}\le a$. Solving the active KKT system gives positive multipliers, strict feasibility on the remaining rows, and an optimizer inside the coefficient cap. The respective active-set sizes are $(2,2,3)$ and $(14,13,13)$, with every multiplier above $2.37$. This proves $\sigma_\star=0$. With decimal bounds rounded outwards, the distance from the stored coefficients to the exact optimizer satisfies $d_W<2.6\cdot10^{-12}$ for pendulum and $d_W<7.2\cdot10^{-11}$ for cart-pole. Both the optimizer and the returned predictor have norm below $20$ on every batch, within the cap $100$.

For anchored Gaussian features of bandwidth $s$, the gradient of each unscaled Gaussian has norm at most $e^{-1/2}/s$. The linear coordinates and $M$ Gaussians scaled by $1/\sqrt M$ therefore give $\|\phi(x)\|/\|x\|\le\sqrt{1+1/(es^2)}$. We use $L_W=2\tr(P)\sqrt{1+1/(es^2)}$ in Lemma~\ref{lem:optgap}, with $s=1$ on pendulum and $s=7/16$ on cart-pole. Both moduli are below $4$. Thus $c_\zeta<10^{-13}$ for all six fits. Exact rational binomial tails give $q_N\le0.0287323$ on pendulum and $q_N\le0.0454933$ on cart-pole. Including the positive correction $c_\zeta+(1-c_\zeta)q_N$ gives $\widetilde U<0.02874$ and $\widetilde U<0.04550$, respectively, at $95\%$ confidence per fit.

\paragraph{Exact labels at the pendulum resets.}
\label{app:pendulum-exact-labels}
We also check the analytical expert actions and derivatives at the stored pendulum reset coordinates, interpreting the public binary64 problem constants as exact reals. The widened KKT certificates enclose the exact labels except for $7$, $6$ and $4$ derivative records in the respective batches. Every exceptional row is inactive. Directed interval evaluation of its exact label at the returned predictor gives warning below $a-2\cdot10^{-6}$. For each batch, first use the exact labels on enclosed rows and the stored values on exceptional rows. The widened certificate applies to this mixed batch and bounds the warning change between the returned and exact optimizing coefficients by less than $1.1\cdot10^{-6}$. Replacing the remaining labels therefore preserves strict feasibility on the exceptional rows. The active equations and their positive multipliers remain the same, so the KKT conditions give the same optimizer and zero optimal slack for the exact labels at all stored coordinates. The widened bounds give $\widetilde U<0.02874$ per fit.

For independent draws from the law of the binary64 reset coordinates, the unit encounter coefficient and this source bound give a model-assisted $95\%$ deployment report $Q_N<0.02874$ per pendulum fit. Proposition~\ref{prop:aws-physical} separately proves decay from every point in the continuous reset disk. On cart-pole, the optimizer calculation concerns the rebuilt records as stored. Its bound applies to the logged loss, and the deployment report remains $Q_N=1$.

\paragraph{Cart-pole warning and decrease checks.}
\label{app:cartpole-screen}
On $4{,}096$ deployment starts for each rebuilt fit, RK4 at $0.005$\,s detects $10$, $35$ and $21$ violations. Every violating start has reset warning at most $a$. In the three batches, $14$, $56$ and $34$ starts with warning at most $b$ reach a grid point with warning above $\theta$. All $4{,}096$ reset warnings per fit were at most $b$. \ifredesigned\ Figure~\ref{fig:cartpole-path-events} shows the counts by fit.\fi These trajectories show why the initial cart-pole warning alone cannot certify decrease at later times.

\ifredesigned
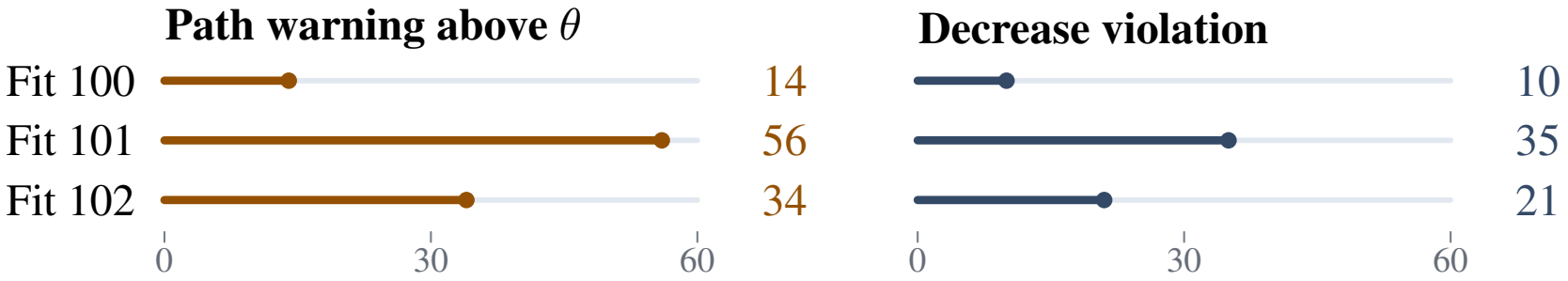
\begin{figure}[htbp]
\centering
\begin{tikzpicture}[x=1cm,y=1cm,font=\footnotesize,
   every node/.style={inner sep=0pt},line cap=round]
\node[anchor=west] at (2.650,0.37) {\textbf{Path warning above $\theta$}};
\node[anchor=east] at (2.450,-0.000) {Fit 100};
\draw[slatelight,line width=1.1pt] (2.650,-0.000)--(6.400,-0.000);
\draw[accentorange!68!black,line width=1.65pt] (2.650,-0.000)--(3.5250,-0.000);
\fill[accentorange!68!black] (3.5250,-0.000) circle[radius=1.65pt];
\node[anchor=east,text=accentorange!68!black] at (7.180,-0.000) {14};
\node[anchor=east] at (2.450,-0.420) {Fit 101};
\draw[slatelight,line width=1.1pt] (2.650,-0.420)--(6.400,-0.420);
\draw[accentorange!68!black,line width=1.65pt] (2.650,-0.420)--(6.1500,-0.420);
\fill[accentorange!68!black] (6.1500,-0.420) circle[radius=1.65pt];
\node[anchor=east,text=accentorange!68!black] at (7.180,-0.420) {56};
\node[anchor=east] at (2.450,-0.840) {Fit 102};
\draw[slatelight,line width=1.1pt] (2.650,-0.840)--(6.400,-0.840);
\draw[accentorange!68!black,line width=1.65pt] (2.650,-0.840)--(4.7750,-0.840);
\fill[accentorange!68!black] (4.7750,-0.840) circle[radius=1.65pt];
\node[anchor=east,text=accentorange!68!black] at (7.180,-0.840) {34};
\draw[softgrey,line width=.4pt] (2.650,-1.065)--(2.650,-1.135);
\node[anchor=north,text=softgrey!85!black,font=\scriptsize] at (2.650,-1.170) {0};
\draw[softgrey,line width=.4pt] (4.525,-1.065)--(4.525,-1.135);
\node[anchor=north,text=softgrey!85!black,font=\scriptsize] at (4.525,-1.170) {30};
\draw[softgrey,line width=.4pt] (6.400,-1.065)--(6.400,-1.135);
\node[anchor=north,text=softgrey!85!black,font=\scriptsize] at (6.400,-1.170) {60};
\node[anchor=west] at (7.950,0.37) {\textbf{Decrease violation}};
\draw[slatelight,line width=1.1pt] (7.950,-0.000)--(11.700,-0.000);
\draw[slate,line width=1.65pt] (7.950,-0.000)--(8.5750,-0.000);
\fill[slate] (8.5750,-0.000) circle[radius=1.65pt];
\node[anchor=east,text=slate] at (12.480,-0.000) {10};
\draw[slatelight,line width=1.1pt] (7.950,-0.420)--(11.700,-0.420);
\draw[slate,line width=1.65pt] (7.950,-0.420)--(10.1375,-0.420);
\fill[slate] (10.1375,-0.420) circle[radius=1.65pt];
\node[anchor=east,text=slate] at (12.480,-0.420) {35};
\draw[slatelight,line width=1.1pt] (7.950,-0.840)--(11.700,-0.840);
\draw[slate,line width=1.65pt] (7.950,-0.840)--(9.2625,-0.840);
\fill[slate] (9.2625,-0.840) circle[radius=1.65pt];
\node[anchor=east,text=slate] at (12.480,-0.840) {21};
\draw[softgrey,line width=.4pt] (7.950,-1.065)--(7.950,-1.135);
\node[anchor=north,text=softgrey!85!black,font=\scriptsize] at (7.950,-1.170) {0};
\draw[softgrey,line width=.4pt] (9.825,-1.065)--(9.825,-1.135);
\node[anchor=north,text=softgrey!85!black,font=\scriptsize] at (9.825,-1.170) {30};
\draw[softgrey,line width=.4pt] (11.700,-1.065)--(11.700,-1.135);
\node[anchor=north,text=softgrey!85!black,font=\scriptsize] at (11.700,-1.170) {60};
\end{tikzpicture}
\caption{Events along the deployed cart-pole trajectories for three rebuilt fits. Each fit uses $N=1024$ expert episodes and $4{,}096$ test starts. Every reset warning was at most $b<\theta$. The left column counts paths with a warning above $\theta$ at a test-grid point. The right column counts detected decrease violations. A threshold crossing can occur without a decrease violation.}
\label{fig:cartpole-path-events}
\end{figure}
\fi

A separate check examines the zero-onset fit from the logging and expert comparison with enlarged logging, seed $300$ and certificate index $182$. On $10^6$ sampled interior states and $2\cdot10^5$ sampled boundary states of the smallest certificate sublevel containing the resets, the normalized decrease residual stays below $-0.00373$. Local ascent returns a maximum of $-0.0037300$. The warning exceeds $\theta$ on $3.42\%$ of interior samples and $7.37\%$ of boundary samples. A warning can thus coexist with decrease. These pointwise measurements leave the cart-pole deployment report at $1$.

\paragraph{Interval proof of decrease for the cart-pole fits under enlarged logging.}
\label{app:cartpole-interval}
An interval branch-and-bound extends this sampled check to a proof, for all $12$ zero-onset cart-pole fits of the logging and expert comparison with enlarged logging at $N=1024$. The check was specified before its runs. Each fit is rebuilt from its random streams; all $12$ rebuilds select the original certificate, and their coefficient norms agree within $3.4\cdot10^{-15}$ relative. For a fit with certificate $V(x)=x^\top Px$, let $\bar\ell=(1+10^{-6})\max_{x\in D}V(x)$, with the inclusion of $D$ in $\{V\le\bar\ell\}$ checked in exact rational arithmetic. The search covers $\{V\le\bar\ell\}$ by boxes in a chart of the set and bounds the normalized decrease residual of the QP feedback on each box in outward-rounded binary64 interval arithmetic, with the elementary functions widened by $10^{-13}$ relative. It accepts a box when the bound is at most $-10^{-4}$ and splits it otherwise. This threshold is the acceptance level of the search.

All $12$ fits are verified, with $15.9$ to $49.7$ million accepted boxes per fit and $17.2$ CPU-hours in total. The same program verifies the three pendulum fits above and returns a counterexample for the rebuilt cart-pole fit with $10$ detected violations above. The residual is computed with the gradient formula $2Px$ of the controller code. For five fits the stored matrix is symmetric only up to $2.8\cdot10^{-17}$ in spectral norm. On each set, $\|x\|^2\le\bar\ell/\lambda_{\min}(P)\le8.7$ and the feedback satisfies $|u|\le38.2\|x\|$, so the closed-loop field is at most $111\|x\|$ and the exact gradient changes the residual by less than $10^{-14}$. Hence, for each of the $12$ fits, $V$ decreases at the prescribed rate along every model trajectory that starts in $D$, for all time, and the measured count of $0$ detections in $49{,}152$ starts becomes a proof on the model. Like Proposition~\ref{prop:aws-physical}, this is a verification with the plant model after fitting. The proof concerns the exact QP formula and the stated plant constants, and the passive report is unchanged.

\subsection{Terminal-record coverage in a radial oscillator}
\label{app:oscillator}

To certify coverage before deployment, we use a class of Stuart--Landau oscillators with drift
\[
f_\star(x)=(\kappa-\gamma\|x\|^2)x+\omega Jx,
\]
where $J$ rotates by $90$ degrees. The input map is the identity and the expert is $u_E=-x$. The learner knows the parameter bounds $\kappa\in[0.4,0.5]$ and $\gamma\in[0.1,0.2]$. We use $V(x)=\|x\|^2$ and $F_c(x)=cx$ for $c\in[-0.5,0.5]$. Set $T=1$, $\lambda=0.82$, $m=0.1$, $\rho=800$, $C_j=1$ and $U_j=3$. Each expert episode logs its terminal state, action and derivative at $T$. The detector threshold is $\theta=0.09375$, with training onset $a=0.0234375$ and upper cutoff $b=0.046875$.

The expert and the QP apply different feedback to the same plant. For this class the QP feedback on the radius-three ball is $-k(c)x$ with $k(c)=2\rho[2c+\lambda+m]_+/(1+4\rho)$. The gain is below one, so the input caps are satisfied. At the radius-three boundary both fields point inward. For radius $r>0$ the expert satisfies $\dot r=(\kappa-\gamma r^2-1)r$ and its replacement satisfies $\dot r=(\kappa-\gamma r^2-k(c))r$. The rotation term is orthogonal to $x$. Since $k(c)<1$, comparison of the two scalar equations puts the contracting expert radius below the replacement radius at every matching time. Thus its terminal radius is no larger than any replacement radius through $T$. The expert deficit is zero. The warning $[2(\kappa-\gamma\|x\|^2-c)]_+$ increases as the nonzero radius decreases. The terminal expert record therefore dominates the replacement path score from the same start.

\begin{figure}[htbp]
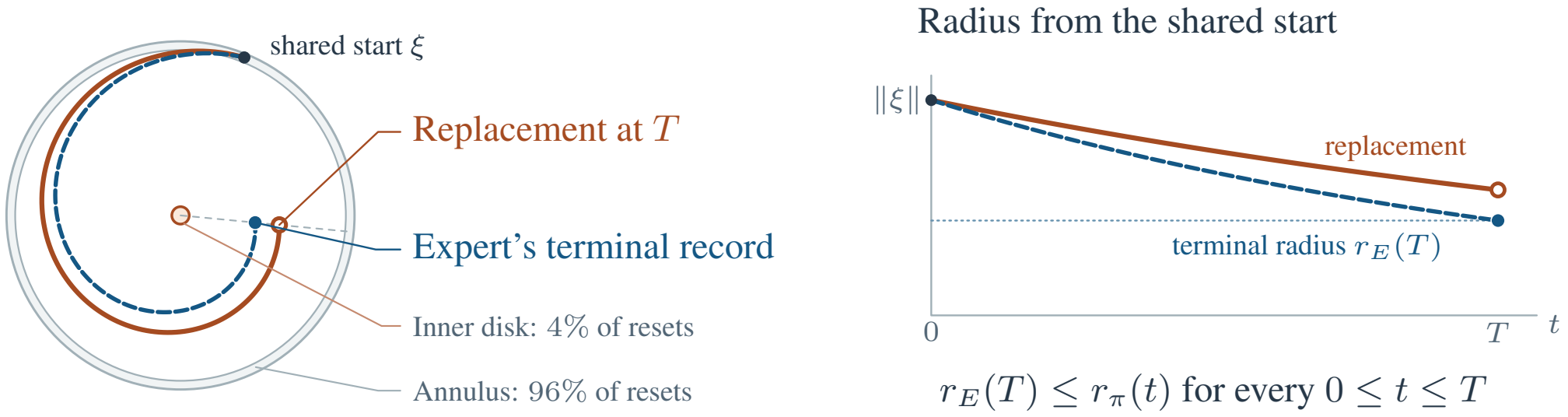

\revfigure\revcolor
\begin{minipage}[b]{.52\linewidth}
\centering
\begin{tikzpicture}[x=1cm,y=1cm,font=\footnotesize,line cap=round,line join=round,
 >={Stealth[length=1.55mm,width=1mm]}]
\input{figures/concept_palette}
\path[use as bounding box] (0,0) rectangle (7.06,3.75);
\begin{scope}[shift={(1.81,1.78)}]
\filldraw[draw=cfline,fill=cffog,line width=.55pt] (0,0) circle[radius=1.48];
\filldraw[draw=cfline,fill=white,line width=.42pt] (0,0) circle[radius=1.406];
\filldraw[draw=cforange,fill=cforangefill,line width=.65pt] (0,0) circle[radius=.074];
\coordinate (start) at (68:1.448);
\coordinate (E) at (354.5:{1.448*exp(-.82)});
\coordinate (R) at (354.5:{1.448*exp(-.54)});
\draw[cfline,line width=.4pt,dash pattern=on 1.5pt off 1.5pt] (0,0) -- (354.5:1.42);
\draw[cforange,line width=1.18pt,samples=72,domain=0:1,smooth,variable=\t]
 plot ({1.448*exp(-.54*\t)*cos(68+286.5*\t)},{1.448*exp(-.54*\t)*sin(68+286.5*\t)});
\draw[cfblue,line width=1.02pt,dash pattern=on 3pt off 1.25pt,samples=72,domain=0:1,smooth,variable=\t]
 plot ({1.448*exp(-.82*\t)*cos(68+286.5*\t)},{1.448*exp(-.82*\t)*sin(68+286.5*\t)});
\fill[cfink] (start) circle[radius=.052];
\filldraw[draw=white,fill=cfblue,line width=.3pt] (E) circle[radius=.060];
\draw[cforange,fill=white,line width=.95pt] (R) circle[radius=.057];
\end{scope}
\node[text=cfink,anchor=west,inner sep=1pt,font=\scriptsize] at (2.53,3.21) {shared start $\xi$};
\draw[cforange,line width=.45pt] (R) -- (3.49,2.49) -- (3.68,2.49);
\node[anchor=west,text=cforange,inner sep=0pt] at (3.78,2.49) {Replacement at $T$};
\draw[cfblue,line width=.45pt] (E) -- (3.47,1.49) -- (3.68,1.49);
\node[anchor=west,text=cfblue,inner sep=0pt] at (3.78,1.49) {Expert's terminal record};
\draw[cforange!65,line width=.4pt] (1.84,1.71) -- (3.52,.84) -- (3.68,.84);
\node[anchor=west,text=cfmuted,inner sep=0pt,font=\scriptsize] at (3.78,.84) {Inner disk: $4\%$ of resets};
\draw[cfline,line width=.4pt] (2.45,.49) -- (3.49,.29) -- (3.68,.29);
\node[anchor=west,text=cfmuted,inner sep=0pt,font=\scriptsize] at (3.78,.29) {Annulus: $96\%$ of resets};
\end{tikzpicture}%
\\[1pt]
{\footnotesize (a) State plane}
\end{minipage}\hfill
\begin{minipage}[b]{.46\linewidth}
\centering
\begin{tikzpicture}[x=1cm,y=1cm,font=\footnotesize,line cap=round,line join=round,
 >={Stealth[length=1.55mm,width=1mm]}]
\input{figures/concept_palette}
\path[use as bounding box] (0,0) rectangle (6.32,3.75);
\node[anchor=west,text=cfink,inner sep=0pt] at (.58,3.44) {Radius from the shared start};
\draw[cfline,line width=.45pt] (.70,2.97) -- (.70,.93) -- (5.85,.93);
\node[text=cfmuted,anchor=east,inner sep=2pt,font=\scriptsize] at (.70,2.76) {$\|\xi\|$};
\node[text=cfmuted,anchor=north,inner sep=1.5pt,font=\scriptsize] at (.70,.93) {$0$};
\node[text=cfmuted,anchor=north,inner sep=1.5pt,font=\scriptsize] at (5.52,.93) {$T$};
\node[text=cfmuted,anchor=north,inner sep=1.5pt,font=\scriptsize] at (6.00,.99) {$t$};
\coordinate (E) at (5.52,{.93+1.83*exp(-.82)});
\coordinate (R) at (5.52,{.93+1.83*exp(-.54)});
\draw[cfblue!65,line width=.45pt,densely dotted] (.70,{.93+1.83*exp(-.82)}) -- (E);
\draw[cforange,line width=1.18pt,samples=42,domain=0:1,variable=\t]
 plot ({.70+4.82*\t},{.93+1.83*exp(-.54*\t)});
\draw[cfblue,line width=1.02pt,dash pattern=on 3pt off 1.25pt,samples=42,domain=0:1,variable=\t]
 plot ({.70+4.82*\t},{.93+1.83*exp(-.82*\t)});
\fill[cfink] (.70,2.76) circle[radius=.050];
\filldraw[cfblue,draw=white,line width=.3pt] (E) circle[radius=.059];
\draw[cforange,fill=white,line width=.9pt] (R) circle[radius=.056];
\node[text=cforange,anchor=south,inner sep=1.5pt,font=\scriptsize] at (4.65,2.18) {replacement};
\node[text=cfblue,anchor=north,inner sep=1.5pt,font=\scriptsize] at (3.90,1.69) {terminal radius $r_E(T)$};
\node[text=cfink,anchor=south,inner sep=0pt] at (3.10,.11)
 {$r_E(T)\le r_{\pi}(t)$ for every $0\le t\le T$};
\end{tikzpicture}%
\\[1pt]
{\footnotesize (b) Radius from a shared start}
\end{minipage}
\caption{The coverage argument of Appendix~\ref{app:oscillator}, schematic and not to scale.
(a)~The deployment law $D$ puts $4\%$ of its mass on a small inner disk, where the fitted controller violates decrease at the reset, and the rest on an annulus.
A logged episode starts from $D$ with probability $\eta$ and from the annulus otherwise, and records its terminal state, action and derivative.
From a shared start, the expert and the replacement controller rotate at the same rate, and the expert contracts faster.
(b)~The expert's terminal radius lies below the replacement radius at every time up to $T$.
The warning increases as the radius decreases, so the terminal record shows a warning at least as large as any warning on the replacement path.
Matching the starts with probability $\eta$ then gives $\nuenc=\eta$.}
\label{fig:oscillatorCoverage}
\end{figure}

Let $D$ put mass $0.04$ uniformly on the disk of radius $0.05$ and the rest uniformly on the annulus with radii $0.95$ and $1$. Let $D_{\rm out}$ be the annulus law. Independently for each expert start, sample from $D$ with probability $\eta$ and from $D_{\rm out}$ otherwise. Nonnegativity of the annulus loss and the radius comparison give
\[
L_{\eta,h}\ge\eta L_{D,h}\ge\eta\Ex_D S_h.
\]
Theorem~\ref{thm:scenario} uses the expert mixture law. Detection and risk still use $D$. The coverage proof requires the structural prior and the logging rule. The fit uses the terminal records. The parameter bounds and radial comparison give coverage before any post-fit evaluation of the plant (Figure~\ref{fig:oscillatorCoverage}).

\paragraph{Numerical source report.}
With zero expert deficit and training onset $a$, the exact zero-slack solution is
\[
c_*=\max\{0,\max_i(\kappa-\gamma\|x_i\|^2-a/2)\}.
\]
Here $\kappa-\gamma\|x_i\|^2$ is $\langle x_i,\dot x_i-u_i\rangle/\|x_i\|^2$ at the terminal expert record. We enclose the radial drift projection at each terminal state by outward rounding and return the upper endpoint for $c_*$ within the declared coefficient interval. Raising $c$ decreases the warning pointwise. Consequently the exact optimizer's source bound also covers the rounded fit. The reported tail is checked with $p=K=1$ in \eqref{eq:binomial}.

\paragraph{Logging-law comparison.}
One batch of $32$ episodes at each endpoint ($\eta=1$ and $0$) was evaluated using common random draws. Neither batch contains an inner reset. The two sets of terminal records and the coefficient fitted by Algorithm~\ref{alg:main} ($c=0.43406$ rounded here) are identical. The source upper bound is $U=0.139849460275$ at $95\%$ confidence per fit. The reports are $U$ at $\eta=1$ and $1$ at $\eta=0$.

\begin{figure}[htbp]
\centering
\begingroup
\definecolor{riskouter}{HTML}{246882}
\definecolor{riskinner}{HTML}{833F34}
\definecolor{riskboundary}{HTML}{B89060}
\definecolor{riskink}{HTML}{34434C}
\begin{tikzpicture}[
    x={(2.35cm,-.58cm)},y={(1.26cm,.93cm)},z={(0cm,3.12cm)},
    font=\small, text=riskink, line cap=round, line join=round,
    outer trace/.style={draw=riskouter,line width=1.2pt},
    inner trace/.style={draw=riskinner,line width=1.2pt,dash pattern=on 2.6pt off 1.4pt}]
  \input{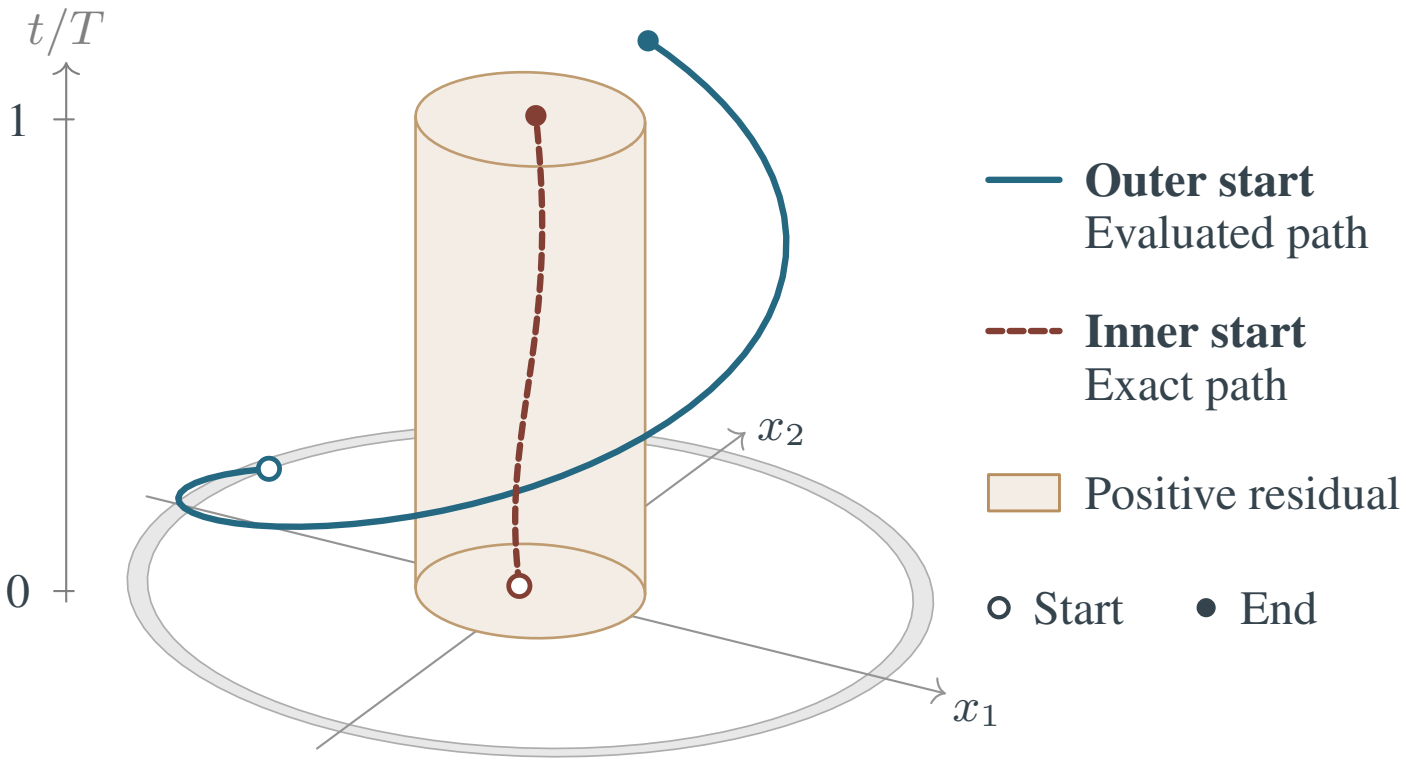}
  \path[even odd rule,fill=black!9]
    plot[domain=0:360,samples=81,variable=\a] ({cos(\a)},{sin(\a)},0) -- cycle
    plot[domain=0:360,samples=81,variable=\a] ({.95*cos(\a)},{.95*sin(\a)},0) -- cycle;
  \foreach \r in {.95,1} {
    \draw[black!32,line width=.32pt]
      plot[domain=0:360,samples=81,variable=\a] ({\r*cos(\a)},{\r*sin(\a)},0);
  }
  \draw[black!42,->,thin] (-1.08,0,0)--(1.17,0,0) node[text=riskink,below right,inner sep=1pt] {$x_1$};
  \draw[black!42,->,thin] (0,-1.12,0)--(0,1.13,0) node[text=riskink,right,inner sep=2pt] {$x_2$};
  \pgfmathsetmacro{\sideangle}{atan2(1.26,2.35)}
  \path[fill=riskboundary!16]
    plot[domain=\sideangle:{\sideangle+180},samples=40,variable=\a]
      ({\riskradius*cos(\a)},{\riskradius*sin(\a)},1)
    -- plot[domain={\sideangle+180}:{\sideangle+360},samples=40,variable=\a]
      ({\riskradius*cos(\a)},{\riskradius*sin(\a)},0) -- cycle;
  \foreach \zlevel in {0,1} {
    \draw[riskboundary!90,line width=.5pt]
      plot[domain=0:360,samples=65,variable=\a]
        ({\riskradius*cos(\a)},{\riskradius*sin(\a)},\zlevel);
  }
  \foreach \offset in {0,180} {
    \draw[riskboundary!90,line width=.5pt]
      ({\riskradius*cos(\sideangle+\offset)},{\riskradius*sin(\sideangle+\offset)},0)
        -- ({\riskradius*cos(\sideangle+\offset)},{\riskradius*sin(\sideangle+\offset)},1);
  }
  \outerrisktrace
  \innerrisktrace
  \foreach \name/\col in {outer/riskouter,inner/riskinner} {
    \fill[white] (\name start) circle[radius=2.25pt];
    \draw[\col,line width=.9pt] (\name start) circle[radius=2pt];
    \fill[\col] (\name end) circle[radius=2pt];
  }
  \begin{scope}[x=1cm,y=1cm]
    \draw[black!50,thin,->] (-3.07,-.07) -- (-3.07,3.50)
      node[above,inner sep=1pt] {$t/T$};
    \foreach \h/\v in {0/0,3.12/1}
      \draw[black!50,thin] (-3.15,\h) -- (-3.02,\h)
        node[pos=0,left=1pt,text=riskink] {\v};
    \draw[outer trace] (3.03,2.72)--(3.50,2.72);
    \node[anchor=west,font=\small\bfseries,inner sep=0pt] at (3.66,2.72) {Outer start};
    \node[anchor=west,inner sep=0pt] at (3.66,2.34) {Evaluated path};
    \draw[inner trace] (3.03,1.72)--(3.50,1.72);
    \node[anchor=west,font=\small\bfseries,inner sep=0pt] at (3.66,1.72) {Inner start};
    \node[anchor=west,inner sep=0pt] at (3.66,1.34) {Exact path};
    \filldraw[fill=riskboundary!16,draw=riskboundary,line width=.55pt]
      (3.03,.53) rectangle (3.50,.77);
    \node[anchor=west,inner sep=0pt] at (3.66,.65) {Positive residual};
    \draw[riskink,line width=.8pt] (3.10,-.11) circle[radius=1.8pt];
    \node[anchor=west,inner sep=0pt] at (3.32,-.11) {Start};
    \fill[riskink] (4.47,-.11) circle[radius=1.8pt];
    \node[anchor=west,inner sep=0pt] at (4.69,-.11) {End};
  \end{scope}
\end{tikzpicture}
\endgroup
\caption{Decrease violations on the nominal oscillator. The cylinder has radius
$r_{\mathrm{crit}}=\sqrt{(1+\lambda-2k(c))/0.4}\simeq0.285$.
The normalized decrease residual is positive exactly when $0<\|x\|<r_{\mathrm{crit}}$.
The solid trajectory starts in the outer annulus (gray ring) and stays outside the cylinder.
The dashed trajectory is the exact solution from an illustrative inner start with
$\|x(0)\|=0.04$. It violates decrease at the start. Under the stated reset law
the inner disk has probability $0.04$, which gives the exact continuous-time risk.}
\label{fig:oscillatorRiskVolume}
\end{figure}

To evaluate the fitted controller independently, the simulator uses the nominal parameters $(\kappa,\gamma,\omega)=(0.5,0.2,5)$. At the fitted gain $k(c)\approx0.89378$, the normalized residual is $1+\lambda-2k(c)-0.4\|x\|^2$. It is positive at each nonzero inner reset. An outer trajectory starts at radius at most one and contracts. There $\dot r/r=0.5-k(c)-0.2r^2\ge-0.6$, hence $r(t)\ge0.95 e^{-0.6}$ through $T$. Throughout this range the residual is negative. The resulting continuous-time risk is the inner mass $0.04$. Figure~\ref{fig:oscillatorRiskVolume} shows the violating radii and a trajectory from each component of the reset law.

The $32$ shared test starts are all in the annulus. The fits of Algorithm~\ref{alg:main}, least squares and linear cloning each give zero numerical detections on those starts. The shared test sample misses the violating disk under both logging laws. The known logging law determines whether the common source bound gives an informative deployment report.

\subsection{Estimating coverage from reset frequency}
\label{app:reset-experiment}

The reset-frequency study tests the reset-based coefficient from Appendix~\ref{app:reset-excitation} on the oscillator in Appendix~\ref{app:oscillator}. We keep the plant family, expert, certificate, scalar predictor class, QP and fixed deployment law $D$ of that example. The time-zero logging law is $(1-\gamma_{\log})D_{\rm out}+\gamma_{\log}D_{\rm in}$, where $D_{\rm in}$ is uniform on the disk of radius $0.05$. Each episode draws independently from this mixture and records its state, action and derivative at time zero.

\paragraph{Coverage supplied by the reset design.}
Every deployed radius is at most $e^{1/2}$ through $T=1$ because $\kappa\le1/2$ and the feedback gain is nonnegative. A radius-$1.70$ ball around any reachable state therefore contains the full probe disk. The warning away from zero is $[2(\kappa-\gamma\|x\|^2-c)]_+$, with $\gamma$ the cubic drift coefficient. For any reachable $y$ and almost every probe $z$, the probe warning satisfies
\[
\haz_h(z)\ge \haz_h(y)-0.001 .
\]
For $\|y\|\ge0.05$ this follows from radial monotonicity. Within the disk it follows from $2\gamma(0.05)^2\le0.001$ and the Lipschitz property of the positive part. Thus the reset bound of Appendix~\ref{app:reset-excitation} applies with $q_r=1$ and warning variation $0.001$ on the probe disk. It gives
\[
\nuenc
=
\gamma_{\log}\psilo(b-0.001)
=
\gamma_{\log}\left(1-\frac{0.001}{b-a}\right)^2
\approx 0.916487\,\gamma_{\log}.
\]
The proof uses the declared radial structure and reset supports. It applies across the predictor class and uses no fitted trajectories or true parameter values.

\paragraph{Coverage inferred from the same logs.}
A scalar reset feature equals one on the disk and zero on the annulus. Its squared value is a Bernoulli variable with mean $\gamma_{\log}$. The empirical scalar Gram matrix is the probe fraction, and the one-sided Hoeffding formula in Appendix~\ref{app:reset-excitation} supplies a lower bound on that mean. We also consider the exact lower binomial bound on the same fraction. If $k$ of $N$ resets land in the disk, the Hoeffding lower limit is $[k/N-\sqrt{\log(1/\alpha)/(2N)}]_+$. The exact lower binomial limit is zero at $k=0$ and otherwise the $\alpha$-quantile of $\operatorname{Beta}(k,N-k+1)$. Multiplying either lower limit by $\psilo(b-0.001)$ gives the coefficient used in $Q_N$. Each estimated-mixture report allocates $0.025$ failure probability to the source bound and $0.025$ to its mixture bound ($\alpha=0.025$), giving $95\%$ confidence for that report. All reports share the same source bound.

\paragraph{Nominal deployment risk.}
The analytic reference uses $(\kappa,\gamma,\omega)=(0.5,0.2,5)$. With onset $a$, the exact zero-slack fit is
\[
c_*=\max\{0,\max_i(\kappa-\gamma\|x_i\|^2-a/2)\}.
\]
The exact record gives the radial drift term as in Appendix~\ref{app:oscillator}. In this simulation the data generator encloses that radial projection at each represented reset and supplies the upper endpoint to the fit. Increasing the radial predictor coefficient can only reduce its warning. If all logged resets lie in the annulus, the gain lies between $0.7480$ and $0.7676$. The radius satisfies $\dot r/r=0.5-0.2r^2-k(c_*)\le-0.2480$ for $r>0$. Since starts have radius at most one, by $T=1$ every deployed trajectory has radius below $0.781$, whereas the residual is positive at nonzero radii below $\sqrt{(0.91-k(c_*))/0.2}>0.843$. All nonzero trajectories therefore violate. If the batch contains a disk reset, the gain exceeds $0.947$, and the residual is nonpositive everywhere. The nominal risk of the fitted pair is thus one or zero according to whether the batch misses the disk. Its expectation over training batches is $(1-\gamma_{\log})^N$.

\paragraph{Design and episode budget.}
We compare $\gamma_{\log}\in\{0.025,0.10,0.25,0.50\}$ and $N\in\{128,256,512,1024\}$, with $100$ independent batches per combination and the deployment law fixed. For each batch we measure its probe fraction and compute its source bound, the two inferred coverage coefficients, the three deployment reports and its nominal violation risk. For example, at $\gamma_{\log}=0.25$ and $N=256$, binomial inversion with $p=K=1$ gives $U\approx0.02157$. The declared mixture gives $Q_N\approx0.09415$. Appendix~\ref{app:rev-discussion} compares these analytic predictions with reports obtained by estimating coverage from the same batch.

\revcolor
\section{Proofs and benchmark analysis}
\label{app:revision}

The expert records support two distinct questions. We can test decrease at the recorded states, or we can ask what those records imply about the learned controller's own trajectories. The first results below show where the two questions diverge. We then examine how training margins, the choice of certificate class and the logging design affect the guarantees and the benchmark results.

\subsection{Logged-state guarantees}
\label{app:rev-logged}

The warning bounds violations at recorded expert states for a learned certificate and predictor. A fixed controller admits a second check on independent, held-out expert episodes.

\begin{proof}[Proof of Proposition~\ref{prop:logged}]
\emph{(a)} Fix an admissible pair $h$ and an episode with records $x_j$. By Assumption~\ref{ass:design} the expert trajectory stays in $\Omega$, so every record lies in the modeling domain. If $R_h(x_j)>0$ for some $j$, then $x_j\ne0$, because the residual vanishes at the origin, and Lemma~\ref{lem:detect} gives $\haz_h(x_j)>\theta>b$. Hence $\psilo(\haz_h(x_j))=1$ and $H_h(E)=1$. Therefore
$\ind\{\exists j:R_h(x_j)>0\}\le H_h(E)$ pointwise, and taking expectations over the episode gives the claim. An average over records in the episode is at most their maximum, which gives the record-law inequality \eqref{eq:source-spatial-mass}.

\emph{(b)} At a record, $\dot x=\fstar(x)+g(x)\uE(x)$, so $\fstar(x)+g(x)\pi(x)=\dot x+g(x)(\pi(x)-\uE(x))$ and $R^\pi_V$, as defined in Section~\ref{sec:setup}, is the true decrease residual of the feedback $\pi$ with the certificate $V$. Conditional on $(V,\pi)$, the indicators $I_i=\ind\{\exists j:R^\pi_V(x_{ij})>0\}$ of the $M$ held-out episodes are independent Bernoulli variables with mean $\varrho=\Prob_E\{\exists j:R^\pi_V(x_j)>0\}$. Let $\bar p(k,M,\delta)$ be the solution $p$ of $\sum_{i=0}^{k}\binom Mi p^i(1-p)^{M-i}=\delta$, and $\bar p(M,M,\delta)=1$. The one-sided Clopper--Pearson argument \citep{clopper1934use} gives $\Prob\{\varrho>\bar p(\sum_iI_i,M,\delta)\}\le\delta$. For $k=0$, $\bar p=1-\delta^{1/M}\le\log(1/\delta)/M$.
\end{proof}

\paragraph{Using the two logged-state bounds.}
Part (b) applies to a fixed controller and certificate on fresh expert episodes. Part (a), combined with a source-loss bound, applies to a pair fitted on the full batch. The warning gives convex scenario constraints for a fixed certificate and affine predictor, and supplies the loss used in Theorem~\ref{thm:bridge}.

\subsection{Coverage is not identifiable from the batch}
\label{app:rev-nonid}

An exact expert record reveals the drift at the logged state. Two plants can nevertheless agree on every record and require different control actions elsewhere. We construct two such plants by omitting the informative probes from the minimax family.

\paragraph{The two instances.}
Take the construction of Appendix~\ref{app:lower} with $d=1$ and \emph{no probe components}. Fix $T>0$, $n\ge3$, the radius $\varepsilon$, the balls $A_1$, $B_1$, $C_0$ and the bump functions from that construction. For $w\in(0,\tfrac12)$ let $D_w$ put mass $w$ uniformly on each of the target balls $A_1$ and $B_1$ and mass $1-2w$ on $C_0$. Index the two instances by $\sigma\in\{0,1\}$. Use $f_\sigma$ from \eqref{eq:lb-plant} as the drift, the input map and expert from \eqref{eq:lb-expert}, the recording rule from \eqref{eq:lb-record}, and the classes from \eqref{eq:lb-V}--\eqref{eq:lb-F} with $d=1$, with the same constants $\lambda=m=1$, $C_j=3$, $U_j=3R$ and $\rho=36n$. The proof of Lemma~\ref{lem:lb-admissible} verifies Assumptions~\ref{ass:reg}, \ref{ass:classes}, \ref{ass:design} and~\ref{ass:witness} using only the target balls and the common component. Both instances therefore satisfy these assumptions.

\begin{proof}[Proof of Proposition~\ref{prop:nonid}]
\emph{1. Identical batch laws.}
Every episode starts in $A_1\cup B_1\cup C_0$, and the expert closed loop is $\dot x=-2x$ in both worlds, so $x_E(T)=e^{-2T}\xi$. As noted after the definition of the probe components in Appendix~\ref{app:lower}, the terminal image of a target ball lies below the support of the radial cutoff, and the direction of a state started in $C_0$ lies outside every angular support. All bumps therefore vanish at $x_E(T)$, which gives $f_\sigma(x_E(T))=-2x_E(T)$, $u_{E,\sigma}(x_E(T))=0$ and $\dot x_E(T)=-2x_E(T)$ for $\sigma\in\{0,1\}$. The record \eqref{eq:lb-record} is the same function of $\xi$ in both worlds, and $D_w$ does not depend on $\sigma$.

\emph{2. Zero logged loss.}
Let $h=(V_\vartheta,F_\gamma)$ be any pair in the class. At a terminal record, $\qE(V_\vartheta,x)=-\tfrac32\vartheta\le-\tfrac32<-m$, so $b_{V_\vartheta}(x)=0$. Also $f_\sigma(x)=F_\gamma(x)=-2x$, so $d_h(x)=0$. Hence $\haz_h=0$ at every record, $H_h(E)=0$ almost surely, and $L_h=0$ in both worlds.

\emph{3. A violating instance for each pair.}
For $h=(V_\vartheta,F_\gamma)$ the modeled QP scalars on the two target plateaus are
\[
h_A=\vartheta(-\tfrac32+3\gamma)+1,
\qquad
h_B=\vartheta(\tfrac32-3\gamma)+1.
\]
Their sum is two, so at least one is at most one. If both equal one, choose the plateau of $A_1$. On the chosen plateau the feedback coefficient in \eqref{eq:lb-feedback} satisfies
\[
k\le\frac{\rho\vartheta}{1+\rho\vartheta^2}<\frac1\vartheta\le1.
\]
Let $\sigma_{\rm bad}(h)$ be the world in which the true drift on that plateau is $+x$, namely $\sigma=1$ for the plateau of $A_1$ and $\sigma=0$ for that of $B_1$. In this world the normalized residual equals $\vartheta(\tfrac32-k)>0$ at time zero at every state of the corresponding target ball. Consequently $\err(h)\ge w$.

Lemma~\ref{lem:detect} gives $\haz_h(\xi)>\theta$ on that ball, so $S_h(\xi)=1$ there. Hence
\[
\Ex_{\xi\sim D_w}S_h(\xi)\ge w>0=L_h.
\]
No positive coefficient satisfies \eqref{eq:ec} for $h$ in the world $\sigma_{\rm bad}(h)$.

\emph{4. Probability over the common batch law.}
The learner, coefficient estimate, and risk report use only the expert batch and their own randomness. By Step~1 the joint law of $(S,\hhat(S),\widehat\nu(S),Q(S))$ is the same in both worlds. Write $\Prob$ for it. The events $B_\sigma=\{\sigma_{\rm bad}(\hhat(S))=\sigma\}$, $\sigma\in\{0,1\}$, partition the sample space. On $\{\widehat\nu(S)>0\}\cap B_\sigma$ the coefficient estimate is invalid in world $\sigma$, by Step~3. Hence
\[
\Prob\{\widehat\nu(S)>0\}=\sum_{\sigma\in\{0,1\}}\Prob\big(\{\widehat\nu(S)>0\}\cap B_\sigma\big)
\le\sum_{\sigma\in\{0,1\}}\Prob_\sigma\{\widehat\nu\text{ not valid}\}\le2\delta .
\]
In the same way, on $\{Q(S)<w\}\cap B_\sigma$ the risk in world $\sigma$ is at least $w>Q(S)$, so the report is unsound there, and $\Prob\{Q(S)<w\}\le2\delta$.
\end{proof}

The result applies to the declared classes and QP. Proposition~\ref{prop:nonid-traj} establishes the same obstruction with action logs along whole trajectories.

\subsection{Training onset}
\label{app:rev-onset}

The training constraint can begin below the onset of the reporting loss. The gap absorbs some fitted slack before it contributes to the report.

\begin{rprop}[A training margin]
\label{prop:onset}
Fix $\atr\in[0,a]$ before sampling. Let $(W_k,\sigma_k)$ be the exact solutions of \eqref{eq:scenario} with the episode constraints $G_k(W;E_i)\le\atr+\sigma$. Define $q_N$ by \eqref{eq:binomial} and
\[
c_k=\clip\!\left(\frac{\sigma_k+\atr-a}{b-a},0,1\right)^2 .
\]
With probability at least $1-\delta$, all $K$ fitted pairs satisfy
\[
\Prob_E\big\{G_k(W_k;E)>\atr+\sigma_k\big\}\le q_N
\qquad\text{and}\qquad
L_{(V_k,F_{W_k})}\le c_k+(1-c_k)\,q_N .
\]
In particular $\sigma_k\le a-\atr$ gives $L_{(V_k,F_{W_k})}\le q_N$. A fixed comparator with $G_k(W;E)\le a$ almost surely ensures $\sigma_k\le a-\atr$.
\end{rprop}
\begin{proof}
The proof of Theorem~\ref{thm:scenario} in Appendix~\ref{app:stat} uses the constant $a$ in two places. The first is the verification of the scenario conditions, including convexity and continuity of $W\mapsto G_k(W;E)$, strict feasibility of $W=0$ with a large slack, compactness, attainment of the first-stage optimum, and uniqueness of the minimum-norm second-stage optimizer. None of these depends on the constant on the right-hand side of the episode constraint. Hence \eqref{eq:scenario-source} applies with $d=p+1$ to
$v_k=\Prob_E\{G_k(W_k;E)>\atr+\sigma_k\}$, and the union over the $K$ certificates gives $v_k\le q_N$ for every $k$ on an event of probability at least $1-\delta$. The second is the conversion from the constraint to warning loss. An episode that satisfies its constraint has every warning at most $\atr+\sigma_k$, so its loss is at most $\psilo(\atr+\sigma_k)=c_k$. Every other episode has loss at most one. Thus
\[
H_{(V_k,F_{W_k})}(E)\le c_k+(1-c_k)\ind\{G_k(W_k;E)>\atr+\sigma_k\}.
\]
Taking expectations proves the bound. For the comparator, $W$ is feasible with slack $a-\atr$, so the minimal slack is at most $a-\atr$.
\end{proof}

The sufficient conditions of Theorem~\ref{thm:useful} use the effective slack $[\sigma-(a-\atr)]_+$. Lemma~\ref{lem:optgap} gives the numerical report at the same fixed onset from the warning bound $\haz_{(V_k,F_{\widetilde W})}(x_j)\le\atr+\bar\sigma+\zeta$.

\paragraph{Effect of the training margin.}
For $\atr=a$, the largest training warning equals $a$ to ten digits in all twelve fits from the paired controller comparison. The warning exceeds $a$ in $7.1\%$ to $9.5\%$ of fresh cart-pole episodes at $N=128$ and in $0.8\%$ to $1.3\%$ at $N=1024$. For $\atr=0$, those frequencies are $0.35\%$ to $1.87\%$ and zero.

\paragraph{Equivalence to OURS-ERM at zero objective.}
OURS-ERM minimizes $N^{-1}\sum_i\max_j(\haz_{k,W}(x_{ij})/a)^2$. At optimal value zero, its minimizers satisfy $\haz_{k,W}(x_{ij})=0$ for every training record because the summands are nonnegative. This is the zero-slack feasible set for $\atr=0$. The same norm and index tie-breaks select the same pair. We observe this in all $12$ fits from the paired controller comparison and $192$ fits from the logging and expert comparison, with coefficient differences below $10^{-12}$. The transfer in Lemma~\ref{lem:optgap} is required for numerical scenario reports.

\subsection{Algorithm~\ref{alg:main} on the lower-bound family}
\label{app:rev-alg1}

Theorem~\ref{thm:lower} gives a lower bound for all learners in the stated architecture. On the same family, Algorithm~\ref{alg:main} uses one fixed certificate. Its remaining risk comes from coordinates for which the necessary probe was absent.

\begin{rprop}[Attainment on the minimax family]
\label{prop:alg1}
Consider the family of Appendix~\ref{app:lower} with $d\ge1$, $\eta\in(0,1]$, any admissible $w$ and any hidden $\sigma\in\{0,1\}^d$. Here $\theta=\tfrac{15}{16}$. Run Algorithm~\ref{alg:main} with the one-element library $\{V_1\}$, $V_1(x)=\tfrac12\|x\|^2$, the predictors $F_\gamma$ of \eqref{eq:lb-F} with coefficient vector $\gamma$ and $\|\gamma\|\le R_F$ for some $R_F\ge\sqrt d$, thresholds $0\le a<b<\theta$, and any onset $\atr\in[0,a]$. The fit satisfies the following bounds.
\begin{enumerate}[leftmargin=1.7em,itemsep=3pt,topsep=4pt]
\item The exact optimizer has slack zero and $\widehat\gamma_j=(1-\atr/3)\,\ind\{\sigma_j=1\text{ and the batch contains a probe on }A_j\}$. In particular $\widehat\gamma\in[0,1]^d$, so the output lies in the declared class.
\item $\err(\hhat)\le(1+\eta)\,w\cdot\#\{j:\sigma_j=1,\ \text{no probe on }A_j\}$.
\item $\Ex_S\,\err(\hhat)\le d\,(1+\eta)\,w\,(1-\eta w)^N\le d/(\nu_0(N+1))$, with $\nu_0=\eta/(1+\eta)$.
\item For $N>d$, with probability at least $1-\delta$, $\err(\hhat)\le Q_N=\min\{1,q_N/\nu_0\}$, where $q_N$ solves \eqref{eq:binomial} with $p=d$ and $K=1$. In particular $\err(\hhat)\le2(d+\log(1/\delta))/(\nu_0N)$.
\end{enumerate}
\end{rprop}
\begin{proof}
\emph{The constraints.}
A non-probe episode ends outside the bump supports and has warning zero. A probe on $A_j$ ends on the plateau of $\chi_{A_j}$, where $y=(-2+3\sigma_j)x$ and $F_\gamma(x)=(-2+3\gamma_j)x$. For $V_1$, the expert deficit vanishes because $\qE(V_1,x)+m=-\tfrac12$, and $d_h=3(\sigma_j-\gamma_j)$. The episode constraints for the two probe types are
\[
\begin{aligned}
3(\sigma_j-\gamma_j)&\le\atr+\sigma &&\text{for a probe on }A_j,\\
3(\gamma_j-\sigma_j)&\le\atr+\sigma &&\text{for a probe on }B_j.
\end{aligned}
\]
The choice $\gamma=\sigma$ is feasible with slack zero, so the first stage returns zero.

The zero-slack feasible set is a product of intervals intersected with the norm ball. Ignoring the norm ball, the minimum-norm point of the product is found coordinate by coordinate as
\[
\widehat\gamma_j=
\begin{cases}
[\sigma_j-\atr/3]_+ & \text{if } A_j \text{ was probed},\\
0 & \text{otherwise}.
\end{cases}
\]
A constraint from $B_j$, namely $\gamma_j\le\sigma_j+\atr/3$, is satisfied by this point. Its norm is at most $\sqrt d\le R_F$, so it is also the optimizer under the norm cap. This is item~1.

\emph{Deployment.}
By the proof of Lemma~\ref{lem:lb-admissible}, the warning on pair $j$ is $[3(\sigma_j-\widehat\gamma_j)(\chi_{A_j}-\chi_{B_j})]_+$. If $\sigma_j=0$ then $\widehat\gamma_j=0$ and the warning vanishes. If $\sigma_j=1$ and $A_j$ was probed, the warning is at most $\atr\le a<\theta$. In both cases Lemma~\ref{lem:detect} excludes a violation. If $\sigma_j=1$ and $A_j$ was not probed, the warning is $3\chi_{A_j}$, which is positive only on trajectories whose direction lies in the angular support of $A_j$. Such trajectories start in the target ball $A_j$, of mass $w$, or in its probe ball, of mass $\eta w$. Trajectories from $C_0$ have zero warning. This is item~2.

\emph{Expectation.}
An episode is a probe on $A_j$ with probability $\eta w$, so $A_j$ is unprobed with probability $(1-\eta w)^N$. Summing over $j$ gives the first inequality of item~3. The map $w\mapsto w(1-\eta w)^N$ is maximal at $w=1/(\eta(N+1))$, where it is at most $1/(\eta(N+1))$. This gives the second inequality.

\emph{High probability.}
The program has $d$ coefficients, one slack and one certificate, and its slack is zero. Proposition~\ref{prop:onset} gives $L_{\hhat}\le q_N$ with probability at least $1-\delta$. Lemma~\ref{lem:lb-admissible} proves coverage with coefficient $\nu_0$ for every pair with $\gamma\in[0,1]^d$, and Theorem~\ref{thm:bridge} gives $\err(\hhat)\le L_{\hhat}/\nu_0$. The last bound uses $q_N\le2(p+\log(K/\delta))/N$ from the proof of Theorem~\ref{thm:scenario}.
\end{proof}

\begin{figure}[htbp]
\revfigure\revcolor
\centering
\newcommand{\figwidth}{8.4cm}%
\newcommand{\figheight}{5.6cm}%
\begin{tikzpicture}
\begin{axis}[
 width=\figwidth,height=\figheight,
 xmode=log,ymode=log,
 xmin=80,xmax=2100,ymin=1e-3,ymax=1,
 axis lines=left,axis line style={draw=slate},
 xtick={100,400,1600},xticklabels={$100$,$400$,$1600$},
 ytick={1e-3,1e-2,1e-1,1},
 xminorticks=false,yminorticks=false,
 tick label style={font=\footnotesize},label style={font=\footnotesize},
 xlabel={episodes $N$},ylabel={risk},
 xlabel style={yshift=2pt},
 ylabel style={at={(axis description cs:0,1.03)},anchor=south west,rotate=-90},
 legend style={at={(1.04,1.0)},anchor=north west,draw=none,fill=none,font=\scriptsize,row sep=-1.5pt,inner sep=0pt},
 legend cell align=left,
 clip=false]
\addlegendimage{only marks,mark=o,mark size=1.9pt,slate}\addlegendentry{$d=4$, $\nu_0=0.5$}
\addlegendimage{only marks,mark=square,mark size=1.7pt,slate}\addlegendentry{$d=4$, $\nu_0=0.2$}
\addlegendimage{only marks,mark=triangle,mark size=2.2pt,slate}\addlegendentry{$d=8$, $\nu_0=0.5$}
\addplot[accentorange,line width=.6pt,forget plot] coordinates {(80,0.0365597) (100,0.0292841) (150,0.0195551) (200,0.0146785) (300,0.0097938) (400,0.00734841) (600,0.00490098) (800,0.0036765) (1100,0.00267427) (1600,0.00183882) (2100,0.00140111)};
\addplot[accentorange,line width=.6pt,forget plot] coordinates {(80,0.0913992) (100,0.0732101) (150,0.0488877) (200,0.0366962) (300,0.0244845) (400,0.018371) (600,0.0122524) (800,0.00919124) (1100,0.00668568) (1600,0.00459706) (2100,0.00350278)};
\addplot[accentorange,line width=.6pt,forget plot] coordinates {(80,0.0731194) (100,0.0585681) (150,0.0391102) (200,0.029357) (300,0.0195876) (400,0.0146968) (600,0.00980195) (800,0.00735299) (1100,0.00534854) (1600,0.00367765) (2100,0.00280222)};
\addplot[only marks,mark=*,mark size=1.9pt,accentorange,forget plot] coordinates {(100,0.02937) (400,0.00732) (1600,0.00185)};
\addplot[only marks,mark=square*,mark size=1.7pt,accentorange,forget plot] coordinates {(100,0.07325) (400,0.01841) (1600,0.00460)};
\addplot[only marks,mark=triangle*,mark size=2.2pt,accentorange,forget plot] coordinates {(100,0.05886) (400,0.01473) (1600,0.00367)};
\addplot[accentblue,line width=.6pt,mark=o,mark size=1.9pt,forget plot] coordinates {(100,0.17839) (400,0.04547) (1600,0.01142)};
\addplot[accentblue,line width=.6pt,mark=square,mark size=1.7pt,forget plot] coordinates {(100,0.44598) (400,0.11368) (1600,0.02856)};
\addplot[accentblue,line width=.6pt,mark=triangle,mark size=2.2pt,forget plot] coordinates {(100,0.27943) (400,0.07159) (1600,0.01801)};
\node[text=accentblue,font=\scriptsize,anchor=south west,inner sep=1.5pt] at (axis cs:520,0.115) {report $Q_N$};
\node[text=accentorange!78!black,font=\scriptsize,anchor=north east,inner sep=1.5pt] at (axis cs:330,0.0058) {mean / bound};
\end{axis}
\end{tikzpicture}
\caption{Algorithm~\ref{alg:main} on the family of Appendix~\ref{app:lower} with known coverage coefficient $\nu_0$.
Filled markers give the measured mean risk over $20{,}000$ batches per cell. Orange curves show the analytical upper bound on expected risk from Proposition~\ref{prop:alg1}, part~3.
Open markers are the report $Q_N=q_N/\nu_0$, which no batch exceeded.
The curves show the $1/N$ dependence.}
\label{fig:rate}
\end{figure}
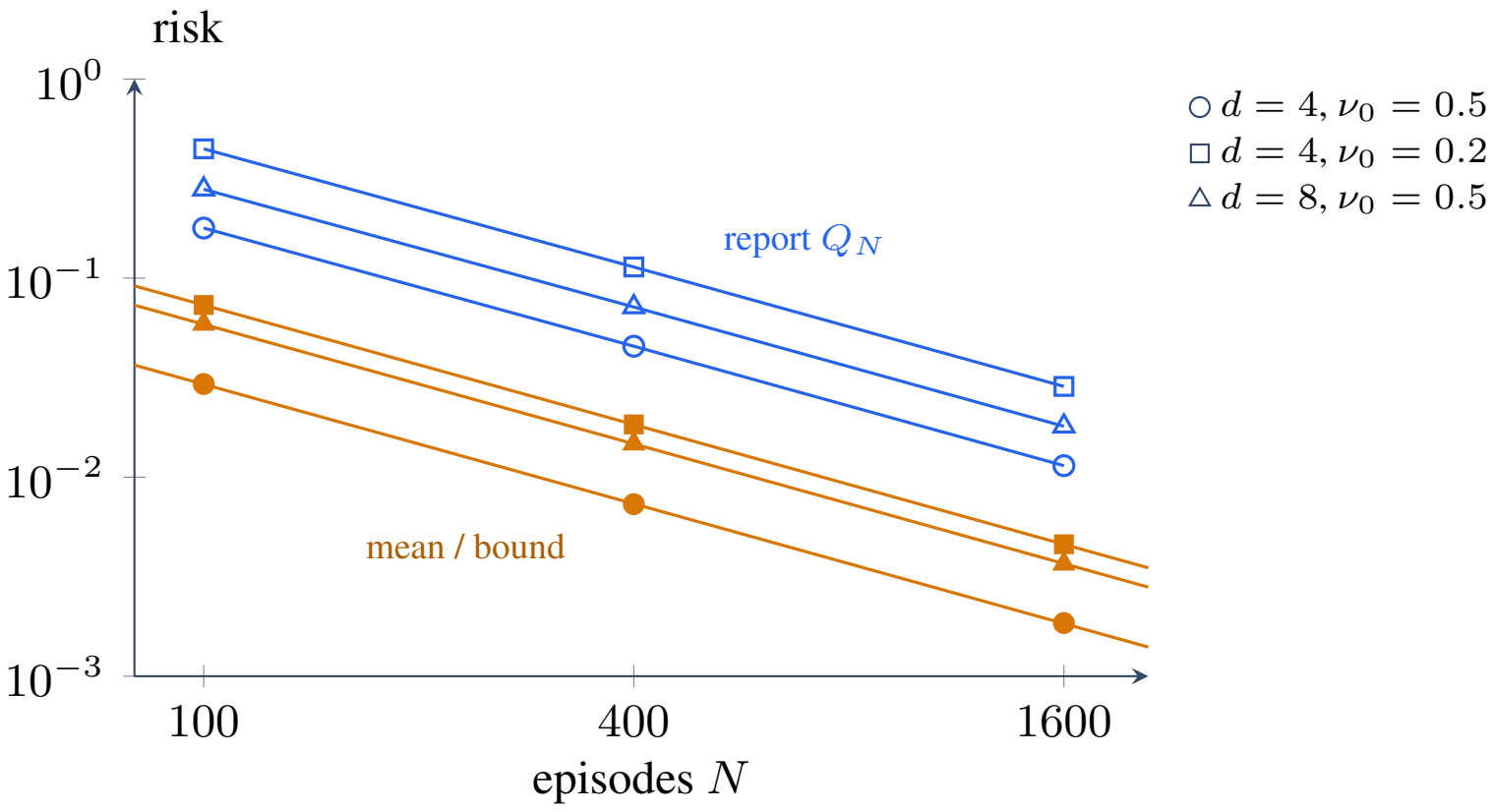

The selector in Proposition~\ref{prop:lb-fixed} uses probes on both $A_j$ and $B_j$. Algorithm~\ref{alg:main} uses only the $A_j$ probes and gives the same rate with a larger constant. Figure~\ref{fig:rate} shows results for $20{,}000$ batches per case, the analytical expected-risk upper bound in Proposition~\ref{prop:alg1}, and the computed report. The cases use the all-one world and $w=1/(\eta(N+1))$.

\subsection{Logged and deployed events in the paired controller comparison}
\label{app:rev-saved}

To compare expert and replacement trajectories for the same controller, we evaluate the fits from Appendix~\ref{app:aws-campaign} by fourth-order Runge--Kutta (RK4) integration with step $0.005$\,s and normalized residual tolerance $10^{-8}$. Across the original $128$ test starts per fit, this fixed-step count agrees with the refined count for $43$ of $48$ fits. For the other five, the counts differ by at most four starts.

In two $N=128$ cart-pole scenario fits, the event rate across $16{,}384$ fresh expert episodes is about $0.5\%$. The rates across the $128$ deployment starts are $45\%$ and $59\%$. For the three $N=128$ cart-pole scenario fits, the ratio of the mean logged warning loss to the mean deployment encounter score ranges from $0.050$ to $0.136$. For one OURS-ERM fit it is $0.017$. These sample ratios describe the observed mismatch between expert and replacement trajectories. At $N=1024$, a larger test finds $10$, $35$ and $21$ detected events out of $4{,}096$ starts for the three scenario fits. The OURS-ERM controller at seed $101$ gives zero empirical warning loss on those $16{,}384$ fresh episodes and $25/4{,}096$ detected deployment events. Roughly half of cart-pole paths leave the logging reset ellipsoid and paths reach $2.6$ times its scaled radius. The corresponding pendulum tests yield zero detections across $20{,}000$ starts per fit.

On each of three $N=128$ cart-pole batches, $43$ to $46$ certificates achieve zero slack. Refitting these candidates and evaluating from the same $128$ starts gives counts ranging from $1$ to $128$. Ties in the fitted slack can therefore conceal large deployment differences. Across $15{,}335{,}424$ fresh records evaluated using QP-based fits, all $39{,}619$ positive residuals have warnings above $\theta$, as in Lemma~\ref{lem:detect}.

\paragraph{Which assumptions hold on the benchmarks?}
Table~\ref{tab:assumption-status} describes the assumptions for the paired controller comparison and the logging and expert comparison. Appendix~\ref{app:q1-audit} gives the mathematical checks.

\begin{table}[htbp]
\revtable\revcolor
\caption{Assumptions for the paired controller comparison and the logging and expert comparison. The containment and witness checks use the plant equations (Appendix~\ref{app:q1-audit}).}
\label{tab:assumption-status}
\centering
\begin{tabular}{@{}p{0.2\linewidth}p{0.37\linewidth}p{0.37\linewidth}@{}}
\toprule
Assumption & Pendulum instances & Cart-pole\\
\midrule
\ref{ass:reg} Dynamics, expert caps & Regular on bounded balls. Absolute caps hold. The exact relative caps follow from the expert laws & Regular on bounded balls. The absolute cap holds. The exact relative cap is $\|K_E\|$. For both linear experts, Appendix~\ref{app:q1-audit} accounts for a rounding gap below $10^{-14}$ in the relative cap\\
\ref{ass:classes} Classes & Quadratic certificates have design condition number at most $100$. The predictors use linear and anchored Gaussian features with $\|W\|\le100$ & Same bounds. Nominal parameter boxes determine the candidate library before sampling\\
\ref{ass:design} QP design & $C/\sqrt\rho<m$ by design & Same, including the doubled-margin variant\\
\ref{ass:design} Containment & Every capped trajectory from the reset disk stays in $B_{5200}$ through $T=10$, including both expert types & Every capped trajectory from the uniform or enlarged reset ellipsoid stays in $B_{60000}$ through $T=20$, for every pair in the class\\
\ref{ass:ec} Encounter coverage & Passive $Q_N=1$. For three $N=1024$ fits, a model check gives $\nuenc=1$ and $Q_N<0.02874$ per fit for independent resets from the represented reset law (Appendix~\ref{app:aws-physical}) & Passive $Q_N=1$. For three $N=1024$ refits, the bound on logged loss for their numerical records is $\widetilde U<0.04550$. Test paths leave the warning sublevel\\
\ref{ass:witness} Expert witness & Verified on the reset disk for the linear, slow and fast experts with margins at least $0.20$, $0.229$, and $0.223$, respectively & Verified with margin $0.011$ along the exact expert flow from the uniform and enlarged reset ellipsoids, using library indices $254$ and $2$, respectively. Both checks cover the two declared $m$ values\\
\bottomrule
\end{tabular}
\end{table}

\subsection{Logging and expert comparison}
\label{app:rev-p1}

This comparison varies the expert and the logging law. Within each benchmark the deployment law stays fixed. The expert types, reset laws, sample sizes and evaluation were specified before data generation. We draw $12$ training batches of $1{,}024$ expert episodes per benchmark and reset law. Each $N=128$ fit uses the first $128$ episodes of its batch. The near-origin pendulum law draws a uniform reset from the radius-$2$ disk. With probability one half, it retains the direction and replaces the radius by $2R$, where $\log R$ is uniform on $[\log(10^{-3}),0]$. The enlarged cart-pole law multiplies a uniform reset by $2.5$ with probability one half. All deployment starts follow the original law $D$.

The pendulum feedback-linearizing expert applies
$\uE=\clip\big(\tfrac{3}{80}[-19.62\sin\varphi+\tfrac83\omega-k_1\varphi-k_2\omega],-50,50\big)$.
Its closed-loop equation in the tested domain is $\ddot\varphi=-k_1\varphi-k_2\omega$. The slow case has $(k_1,k_2)=(2,3)$ and $(\lambda,m)=(0.99,0.057)$. The fast case uses $(6,5)$ and $(1.9,0.055)$. Both use $T=10$ and the design rule $\rho=(2C/m)^2$, $(a,b)=(\theta/4,\theta/2)$, with gain caps from Appendix~\ref{app:q1-audit}.

All methods are tested on the same RK4 grid. A step of $0.005$\,s and tolerance $10^{-8}$ define the numerical evaluation. Within each batch, all fits share $1{,}024$ test starts at $N=128$ and $4{,}096$ at $N=1024$. Starts are drawn separately across batches. Each fit is also checked on $4{,}096$ fresh expert episodes under the uniform logging law. This comparison measures terminal settling by a scaled state norm of at most $0.05$ at time $T$. The neural cloner uses width $32$, depth $2$, and $1{,}000$ training steps. All $384$ scenario fits reach numerical zero slack.

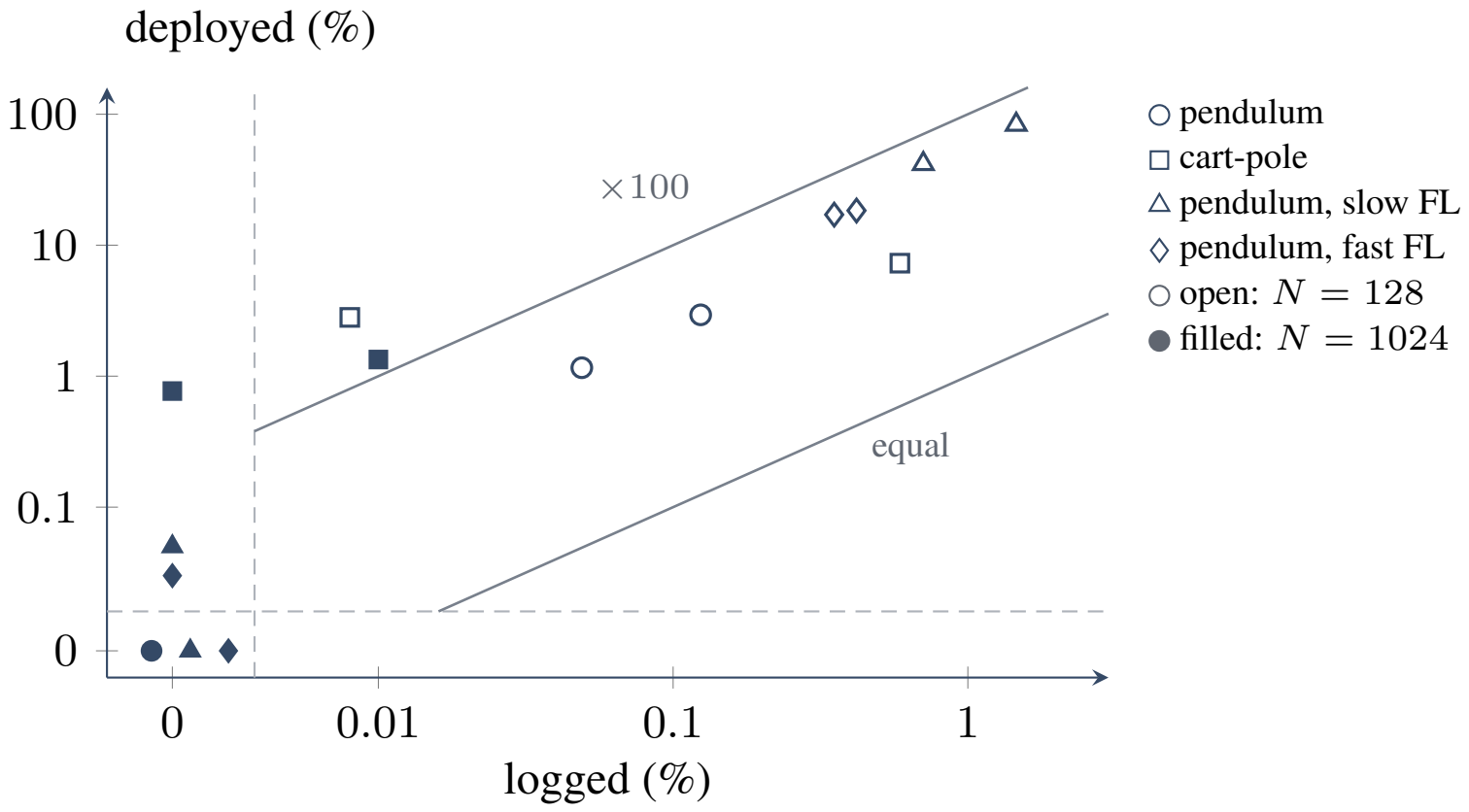
\begin{figure}[htbp]
\revfigure\revcolor
\centering
\newcommand{\figwidth}{8.4cm}%
\newcommand{\figheight}{5.6cm}%
\begin{tikzpicture}
\begin{axis}[
 width=\figwidth,height=\figheight,
 xmode=log,ymode=log,
 xmin=0.0012,xmax=3,ymin=0.005,ymax=160,
 axis lines=left,axis line style={draw=slate},
 xtick={0.002,0.01,0.1,1},xticklabels={$0$,$0.01$,$0.1$,$1$},
 ytick={0.008,0.1,1,10,100},yticklabels={$0$,$0.1$,$1$,$10$,$100$},
 xminorticks=false,yminorticks=false,
 tick label style={font=\footnotesize},label style={font=\footnotesize},
 xlabel={logged (\%)},ylabel={deployed (\%)},
 xlabel style={yshift=2pt},
 ylabel style={at={(axis description cs:0,1.03)},anchor=south west,rotate=-90},
 legend style={at={(1.04,1.0)},anchor=north west,draw=none,fill=none,font=\scriptsize,row sep=-1.5pt,inner sep=0pt},
 legend cell align=left,
 clip=false]
\addplot[softgrey!60,densely dashed,forget plot] coordinates {(0.0038,0.005) (0.0038,160)};
\addplot[softgrey!60,densely dashed,forget plot] coordinates {(0.0012,0.016) (3,0.016)};
\addplot[softgrey,line width=.5pt,forget plot,domain=0.016:3,samples=2] {x};
\addplot[softgrey,line width=.5pt,forget plot,domain=0.0038:1.6,samples=2] {100*x};
\node[text=softgrey!80!black,font=\scriptsize,anchor=north west,inner sep=1pt] at (axis cs:0.45,0.42) {equal};
\node[text=softgrey!80!black,font=\scriptsize,anchor=south east,inner sep=1pt] at (axis cs:0.12,19) {$\times100$};
\addlegendimage{only marks,mark=o,mark size=1.9pt,slate}\addlegendentry{pendulum}
\addlegendimage{only marks,mark=square,mark size=1.7pt,slate}\addlegendentry{cart-pole}
\addlegendimage{only marks,mark=triangle,mark size=2.2pt,slate}\addlegendentry{pendulum, slow FL}
\addlegendimage{only marks,mark=diamond,mark size=2.2pt,slate}\addlegendentry{pendulum, fast FL}
\addlegendimage{only marks,mark=o,mark size=1.9pt,softgrey!80!black}\addlegendentry{open: $N=128$}
\addlegendimage{only marks,mark=*,mark size=1.9pt,softgrey!80!black}\addlegendentry{filled: $N=1024$}
\addplot[only marks,mark=o,mark size=1.9pt,slate,line width=.6pt,forget plot] coordinates {(0.124,2.94) (0.049,1.16)};
\addplot[only marks,mark=square,mark size=1.7pt,slate,line width=.6pt,forget plot] coordinates {(0.588,7.29) (0.008,2.81)};
\addplot[only marks,mark=triangle,mark size=2.2pt,slate,line width=.6pt,forget plot] coordinates {(1.459,83.33) (0.706,41.77)};
\addplot[only marks,mark=diamond,mark size=2.2pt,slate,line width=.6pt,forget plot] coordinates {(0.419,18.39) (0.352,17.11)};
\addplot[only marks,mark=*,mark size=1.9pt,slate,forget plot] coordinates {(0.0017,0.008)};%
\addplot[only marks,mark=square*,mark size=1.7pt,slate,forget plot] coordinates {(0.010,1.34) (0.002,0.77)};
\addplot[only marks,mark=triangle*,mark size=2.2pt,slate,forget plot] coordinates {(0.002,0.05) (0.0023,0.008)};
\addplot[only marks,mark=diamond*,mark size=2.2pt,slate,forget plot] coordinates {(0.002,0.03) (0.0031,0.008)};
\end{axis}
\end{tikzpicture}
\caption{Decrease violations at logged states and in deployment in the logging and expert comparison with uniform resets. Each marker represents one benchmark, sample size and training onset.
Zeros lie beyond the dashed axis breaks. Four $N=1024$ cells have zero detections on both axes. Their three benchmark symbols are offset horizontally for visibility, with both onsets for the linear pendulum sharing one marker.
Where both frequencies are positive, the deployed one is $12$ to $350$ times the logged one; in three cells the logs show no violation and deployment does.}
\label{fig:gap}
\end{figure}

\paragraph{Additional numerical diagnostics.}
With uniform cart-pole resets at $N=1024$, lowering the onset from $a$ to zero changes the pooled count from $658$ to $377$ detections in $49{,}152$ starts. Six of the twelve batches have fewer detections and six have more. At onset $a$, the smallest ratio of empirical logged loss to empirical mean encounter score is $0.014$. At onset zero, ten fits have zero measured logged loss and a positive mean encounter score. With the designed laws at $N=1024$, every onset-zero fit has a maximum observed path warning below $0.1\theta$.

For the slow pendulum expert at $N=1024$, BC-ridge settles from every start. Its diagnostic certificate's decrease condition is violated on every test path. Its positive-residual frequency is $5\%$ to $6\%$ on fresh expert episodes. BC-MLP violations for this expert occur away from the settling ball. For the linear pendulum expert, BC-MLP detections at $N=1024$ occur after $7$\,s at radii below $10^{-14}$.

\paragraph{Reset laws that differ from $D$.}
The statements of Section~\ref{sec:theory} are written for episodes that start from $D$. If the logged episodes start from $D_{\log}=\tfrac12D+\tfrac12D_0$, apply them with $D_{\log}$ in place of $D$. Since $D\le2D_{\log}$ as measures, $\err(h)\le2\operatorname{err}_{D_{\log},T}(h)$ for every pair, so the report under $D$ is at most a factor two larger than the report proved under the designed law. Containment in Assumption~\ref{ass:design} must then hold from the support of $D_{\log}$.

For any fixed cell with zero detections in twelve independent batch-and-test repetitions, the one-sided $95\%$ upper limit on the probability that a fresh repetition detects at least one event is $1-0.05^{1/12}=22.1\%$. For a single fixed controller, the interval over starts instead concerns its per-start detection probability.

\subsection{Label noise and input-map error}
\label{app:rev-noise}

The guarantees assume exact derivative records and a known input map. Derivative error changes the warning measured on the training records. Error in the input map also changes the feedback applied at deployment. We treat these effects separately. Recall that $\|\nabla V(x)\|\le H\|x\|$ for every certificate of the class.

\begin{rprop}[Derivative error]
\label{prop:noise}
Suppose each recorded derivative is $\tilde{\dot x}=\dot x+\varepsilon$, while states and actions are exact, and noisy episodes are independent and identically distributed. Let $\tilde\haz_h$ be the warning computed from the noisy record. At every nonzero record,
\[
\haz_h(x)\le\tilde\haz_h(x)+\frac{2H\|\varepsilon\|}{\|x\|}.
\]
Consequently, if $\|\varepsilon\|\le\varepsilon_{\rm rel}\|x\|$ at every record of a population episode almost surely and Algorithm~\ref{alg:main} is run on the noisy records with a fixed onset $\atr\in[0,a]$, then with probability at least $1-\delta$ over the noisy training batch the exact fitted pairs satisfy $L_{(V_k,F_{W_k})}\le c_k+(1-c_k)q_N$ simultaneously for all $k$, with
\[
c_k=\clip\left(\frac{\sigma_k+\atr+2H\varepsilon_{\rm rel}-a}{b-a},0,1\right)^2.
\]
\end{rprop}
\begin{proof}
The same $\varepsilon$ enters the recorded derivative and the label $\tilde y=\tilde{\dot x}-g\uE=\fstar+\varepsilon$. Hence
\[
\tilde q_E=\qE+\frac{\nabla V^\top\varepsilon}{\|x\|^2},
\qquad
\tilde d_h=d_h+\frac{\nabla V^\top\varepsilon}{\|x\|^2},
\]
with $|\nabla V^\top\varepsilon|/\|x\|^2\le H\|\varepsilon\|/\|x\|$. Positive parts are $1$-Lipschitz, which gives the display.

The noisy constraint functions are convex in $W$, so the scenario argument gives
\[
\Prob\{\max_j\tilde\haz_{k,W_k}(x_j)>\atr+\sigma_k\}\le q_N
\]
for a fresh noisy episode. On the complementary event the true warnings of that episode are at most $\atr+\sigma_k+2H\varepsilon_{\rm rel}$, so its true loss is at most the stated $c_k$.
\end{proof}

When the fitted slack is zero, the correction vanishes for $2H\varepsilon_{\rm rel}\le a-\atr$. At larger perturbations the same formula gives the positive or saturated loss floor. With $\atr=0$ and $H\approx2$, this allows errors up to $0.29\%$ of $\|x\|$ for the pendulum in the paired controller comparison and $0.025\%$ for cart-pole. For sign-symmetric errors, Proposition~\ref{prop:noise-sym} in Appendix~\ref{app:rev-discussion} removes the dependence on the error radius.

Under a fixed absolute error bound $\bar\varepsilon$, the allowance $2H\bar\varepsilon/\|x\|$ grows near zero. In particular, it alone exceeds $a$ when $\|x\|<2H\bar\varepsilon/a$.

\begin{rprop}[Input-map error]
\label{prop:gmap}
Let the true input map be $g=\hat g+\Delta$ with $\sup_x\|\Delta(x)\|\le\bar g$, and let the learner use $\hat g$ both in the labels $\tilde y=\dot x-\hat g\uE$ and in the QP. Put $\tilde d_h=\nabla V^\top(\tilde y-F)/\|x\|^2$ and $\tilde\haz_h=b_V+[\tilde d_h]_+$. If $m'=m-2H\bar gC>e_{\mathrm{qp}}$, then for every admissible pair and every nonzero state of the modeling domain
\[
R_h(x)>0\quad\Longrightarrow\quad\tilde\haz_h(x)>\theta'=m'-\frac{e_{\mathrm{qp}}^2}{m'} .
\]
\end{rprop}
\begin{proof}
As a function, $\tilde y=\fstar+\Delta\uE$. The expert score uses the recorded derivative only, so $\qE$ and $b_V$ are unchanged. Let $\hat A_u=\hat g^\top\nabla V/r$ and let $(v^\star,t^\star)$ solve the QP built with $\hat g$, so that $\hat A_u^\top v^\star+h_F\le t^\star$ and $\pi_h=rv^\star$. Since $\nabla V^\top\fstar=\nabla V^\top\tilde y-\nabla V^\top\Delta\uE$,
\begin{align*}
\frac{R_h}{r^2}
&=h_F-m+\tilde d_h+\hat A_u^\top v^\star+\frac{\nabla V^\top\Delta(\pi_h-\uE)}{r^2}\\
&\le t^\star+\tilde d_h-m+2H\bar gC=t^\star+\tilde d_h-m' ,
\end{align*}
because $\|\pi_h(x)\|$ and $\|\uE(x)\|$ are at most $C\|x\|$. The comparison \eqref{eq:kkt-general} holds for the QP built with $\hat g$ and the box-feasible input $v_E=\uE/r$, and $h_F+\hat A_u^\top v_E=\qE+m-\tilde d_h$, because $F+\hat g\uE=F_E-(\tilde y-F)$. Hence $t^\star(t^\star-b_V+\tilde d_h)\le e_{\mathrm{qp}}^2$. Now repeat the proof of Lemma~\ref{lem:detect} with $m'$ in place of $m$ in \eqref{eq:residual-slack}: if $R_h>0$ and $b_V+[\tilde d_h]_+\le\theta'<m'$, then $t^\star>m'-\tilde d_h\ge m'-[\tilde d_h]_+>0$, $t^\star-b_V+\tilde d_h>m'-b_V>0$, and
\begin{align*}
e_{\mathrm{qp}}^2
&\ge t^\star(t^\star-b_V+\tilde d_h)\\
&>(m'-[\tilde d_h]_+)(m'-b_V)\\
&\ge m'^2-m'\theta'=e_{\mathrm{qp}}^2,
\end{align*}
a contradiction.
\end{proof}

The episode-loss bounds apply to $\tilde\haz_h$ with thresholds $a<b<\theta'$ under their respective sampling, class, and optimization hypotheses. The deployment report also requires well-posed, contained trajectories of the feedback synthesized with $\hat g$ and encounter coverage for its path score and logged loss. With the paired controller comparison's design $e_{\mathrm{qp}}=m/4$, the condition reads $\bar g<3m/(8HC)$, which is $3.9\cdot10^{-4}$ for the pendulum, where $\|g\|=80/3$. For fixed $e_{\mathrm{qp}}$, increasing $m$ raises the allowed input-map error and strengthens the witness premise.

\paragraph{Other measurement errors and process disturbances.}
With exact state and derivative records, an action measurement error $\varepsilon_u$ changes the reconstructed drift by $-g(x)\varepsilon_u$. At a nonzero state, the resulting warning error is at most $HG\|\varepsilon_u\|/\|x\|$ by the Lipschitz property of the positive part. With state observation error, the warning terms are also evaluated at a different state. A process disturbance $w$ adds $\nabla V(x)^\top w$ to the residual of a fixed controller at $x$. If $\|w\|\le \epsilon_{\rm dyn}\|x\|$, the change in normalized residual is at most $H\epsilon_{\rm dyn}$. A deployment report for this setting needs a comparison with the resulting disturbed trajectories.

\subsection{Dimension and the fixed certificate library}
\label{app:rev-dim}

\paragraph{Where the state dimension enters.}
State dimension can affect the number of predictor coefficients $p$, the library size $K$, and the encounter coefficient. The spatial guarantees also carry the explicit radius exponent $1/n$ (Proposition~\ref{prop:radius}). In the construction for Theorem~\ref{thm:lower}, each hidden choice occupies a pair of separated directions. The sphere admits exponentially many such directions as the state dimension grows. Appendix~\ref{app:rev-discussion} reports the benchmark comparison on a six-state quadrotor.

\begin{rcor}[Packing hidden choices]
\label{cor:dim}
Let $M_n$ be the largest number of unit vectors in $\R^n$ with pairwise angles larger than $\tfrac12$. For every $n\ge2$ and every $d$ with $2d+1\le M_n$, the construction of Appendix~\ref{app:lower} can be carried out in dimension $n$ with these vectors in place of $e_1,\ldots,e_{2d+1}$, with the same cutoff profiles and regularity bounds, and Theorem~\ref{thm:lower} holds for that pair $(n,d)$. Moreover
\[
M_n\ \ge\ \frac1{\varsigma_n(\tfrac12)}\ \ge\ e^{\,n\cos^2(1/2)/2}\ \ge\ 1.46^{\,n},
\]
where $\varsigma_n(\psi)$ is the normalized measure of a spherical cap of angular radius $\psi$ on $S^{n-1}$.
\end{rcor}
\begin{proof}
Appendix~\ref{app:lower} uses three properties of the directions $e_1,\ldots,e_{2d+1}$. The angular cutoffs have disjoint supports of angular radius below $\tfrac14$. Each cutoff equals one on the directions of its target ball, and the directions of the common component lie outside all supports. Unit vectors with pairwise angles above $\tfrac12$ give the same three facts, because a ball of radius $\varepsilon<\tfrac1{32}$ around a unit vector subtends an angle below $\tfrac1{16}$. Supports are disjoint, so at every state at most one bump is active and no derivative bound depends on $d$. The proofs of Lemma~\ref{lem:lb-admissible}, Proposition~\ref{prop:lb-fixed} and Theorem~\ref{thm:lower} use nothing else. To bound the number of directions, note that a maximal set with pairwise angles above $\tfrac12$ is a $\tfrac12$-net, so the caps of angular radius $\tfrac12$ around its points cover the sphere. For completeness, the first coordinate $Z$ of a uniform point on $S^{n-1}$ has zero odd moments and $\Ex Z^{2k}=(2k-1)!!/[n(n+2)\cdots(n+2k-2)]\le(2k-1)!!/n^k$. Expanding the exponential gives $\Ex e^{tZ}\le e^{t^2/(2n)}$. Applying Markov's inequality with $t=n\cos\psi$ yields $\varsigma_n(\psi)=\Prob\{Z\ge\cos\psi\}\le e^{-n\cos^2\psi/2}$ for $0\le\psi\le\pi/2$.
\end{proof}

The admissible number $d$ of hidden choices can therefore grow exponentially with the state dimension. The resulting factor enters the minimax sample requirement through $d$.

\paragraph{A library-free convex fit.}
Convexity also holds when a quadratic certificate is fitted jointly with the predictor. Let $V_P(x)=x^\top Px$ with $\alpha I\preceq P\preceq\bar\alpha I$ and $F_W=W\varphi$. The QP \eqref{eq:qp} and the warning \eqref{eq:hazard} depend on the pair only through $V$ and $\nabla V^\top F=2x^\top PW\varphi(x)$. With $M=PW$, at a record with label $y$,
\begin{align*}
\|x\|^2\,(\qE+m)&=2x^\top P\dot x+\lambda\,x^\top Px+m\|x\|^2,\\
\|x\|^2\,d_h&=2x^\top Py-2x^\top M\varphi(x).
\end{align*}
Both are affine in $(P,M)$, so the warning and the episode maximum are convex in $(P,M)$. For $P\succ0$, the map $(P,W)\mapsto(P,PW)$ is a bijection onto pairs of the declared form. The cap $\|M\|_F\le R_M$ defines the lifted class and implies $\|W\|_F\le R_M/\alpha$ after recovering $W=P^{-1}M$. A separately prescribed cap on $W$ generally defines a different feasible set. The program that minimizes the common slack and then the Euclidean norm of $(P,M)$, subject to $G(P,M;E_i)\le\atr+\sigma$, the eigenvalue bounds and $\|M\|_F\le R_M$, is a convex scenario program with $d_{\rm tot}=\tfrac{n(n+1)}2+np_\varphi+1$ decision variables, to which the argument of Proposition~\ref{prop:onset} applies with $K=1$ and $p+1$ replaced by $d_{\rm tot}$.

The lifted fit treats all $np_\varphi$ entries of $M$ as free coefficients. For the dictionaries in the paired controller comparison this doubles the number of free drift coefficients. At $N=1024$ the resulting tail values are $0.0339$ for pendulum ($d_{\rm tot}=26$) and $0.0700$ for cart-pole ($d_{\rm tot}=59$), compared with $0.0287$ and $0.0455$ for the fixed-library designs. This calculation compares the two statistical bounds. The benchmark comparisons use the fixed libraries.

\subsection{Coverage is not identifiable when whole trajectories are logged}
\label{app:rev-nonid-traj}

Proposition~\ref{prop:nonid} uses one terminal record per episode and gives a worst-case risk of at least $w<\tfrac12$. Here two plants agree on every state, action and derivative along the complete expert trajectories. The expert cancels the angular drift, so each demonstration stays on a single ray. The replacement feedback leaves this angular motion in place. For each fixed certificate and predictor in the class, at least one of the two plants violates the prescribed decrease from every start in the support of $D$.

\paragraph{The two instances.}
Let $n=m_u=2$ and fix $T>0$. Write $\operatorname{ang}(x)$ for the polar angle of $x\ne0$, taken modulo $2\pi$, and $J=\begin{psmallmatrix}0&-1\\1&0\end{psmallmatrix}$ for the generator of rotations, so that $x^\top Jx=0$. Put $\varepsilon=\tfrac1{64}$, $\varpi=(\pi+1)/T$, $r_{\rm lo}=(1-\varepsilon)e^{-9T/2}$ and $r_{\rm hi}=(1+\varepsilon)e^{T}$, and take a modeling radius $R>2r_{\rm hi}$.

Let $\varkappa:[0,\infty)\to[0,1]$ be smooth, equal to one on $[r_{\rm lo},r_{\rm hi}]$ and to zero outside $[r_{\rm lo}/2,2r_{\rm hi}]$. Let $\zeta_A$ be a smooth $2\pi$-periodic function with values in $[0,1]$ that equals one at angles within $\tfrac1{16}$ of $\tfrac\pi2$ and zero at angles farther than $\tfrac18$ from $\tfrac\pi2$. Let $\zeta_B$ be the same function centered at the angle $\pi$. 

The two bumps are $\chi_A(x)=\varkappa(\|x\|)\,\zeta_A(\operatorname{ang}(x))$ and $\chi_B(x)=\varkappa(\|x\|)\,\zeta_B(\operatorname{ang}(x))$. Both vanish near the origin. For a hidden world $\sigma\in\{0,1\}$ let
\begin{equation}
\label{eq:traj-plant}
f_\sigma(x)=\big(-2+3[\sigma\chi_A(x)+(1-\sigma)\chi_B(x)]\big)x+\varpi Jx,
\qquad g\equiv I,\qquad
u_{E,\sigma}(x)=-2x-f_\sigma(x),
\end{equation}
so that the expert closed loop is $\dot x=-2x$ in both worlds. The initial law $D$ is uniform on the closed ball of radius $\varepsilon$ around $e_1=(1,0)$. An episode records $(x,\uE,\dot x)$ at any fixed finite set of times along the expert trajectory in $[0,T]$. The learned classes are
\begin{equation}
\label{eq:traj-classes}
\begin{aligned}
V_\vartheta(x)&=\tfrac\vartheta2\|x\|^2,&&1\le\vartheta\le2,\\
F_\gamma(x)&=\big(-2+3[\gamma\chi_A(x)+(1-\gamma)\chi_B(x)]\big)x+\varpi Jx,&&0\le\gamma\le1 .
\end{aligned}
\end{equation}
The true drift is $F_\sigma$, so the predictor class is realizable. The QP constants are $\lambda=m=1$, $C_j=3+\varpi$, $U_j=C_jR$ and $\rho=8(3+\varpi)^2$. Then $C=\sqrt2\,(3+\varpi)$, $C/\sqrt\rho=\tfrac12<m$ and $\theta=\tfrac{15}{16}$.

\begin{rprop}[Identical expert trajectories]
\label{prop:nonid-traj}
For every $T>0$ the two instances above satisfy Assumptions~\ref{ass:reg}--\ref{ass:design} and~\ref{ass:witness}. Their complete expert paths $(x_E(t),u_E(x_E(t)),\dot x_E(t))_{0\le t\le T}$ have the same distribution. Thus the batch laws agree for every $N$ and every recording rule of the kind above. Every pair $h=(V_\vartheta,F_\gamma)$ has $L_h=0$ in both instances and $\err(h)=1$ in at least one of them. For the output $\hhat(S)$ of any learner in these classes, including a randomized learner, the following conclusions hold.
\begin{enumerate}[label=\textup{(\alph*)},leftmargin=1.7em,itemsep=3pt,topsep=4pt]
\item A coefficient estimate $\widehat\nu(S)$ from the expert batch that is valid, in the sense of Proposition~\ref{prop:nonid}, with probability at least $1-\delta$ in each instance satisfies $\Prob\{\widehat\nu(S)>0\}\le2\delta$.
\item A report that satisfies $\Prob\{\err(\hhat(S))>Q(S)\}\le\delta$ in each instance satisfies $\Prob\{Q(S)<1\}\le2\delta$.
\item The worst-case expected deployment risk satisfies $\max_{\sigma\in\{0,1\}}\Ex_S\,\err(\hhat(S))\ge\tfrac12$ for every $N$.
\end{enumerate}
\end{rprop}
\begin{proof}
\emph{1. Regularity, containment and witness.}
The bumps are smooth and vanish for $\|x\|\le r_{\rm lo}/2$, so $f_\sigma$ and every $F_\gamma$ are smooth on $\Omega=B_R$ with bounded derivatives and vanish at the origin. The expert field is $F_E(x)=-2x$, and $g=I$. From \eqref{eq:traj-plant}, $u_{E,\sigma}(x)=-3[\sigma\chi_A(x)+(1-\sigma)\chi_B(x)]x-\varpi Jx$, so $|u_{E,j}(x)|\le(3+\varpi)\|x\|=C_j\|x\|\le U_j$ on $\Omega$. This is Assumption~\ref{ass:reg}. The certificates have $\alpha=\tfrac12$, $\bar\alpha=1$ and a constant Hessian, which gives Assumption~\ref{ass:classes}. The design inequality $C/\sqrt\rho<m$ holds. Expert trajectories shrink, and Step~4 proves containment for the replacement trajectories, giving Assumption~\ref{ass:design}. Finally, at every nonzero state,
$\qE(V_\vartheta,x)=\big(\vartheta x^\top(-2x)+\tfrac\vartheta2\|x\|^2\big)/\|x\|^2=-\tfrac32\vartheta\le-\tfrac32<-m$,
so every $V_\vartheta$ is a witness for Assumption~\ref{ass:witness}.

\emph{2. Identical expert paths.}
The expert trajectory from $\xi$ is $x_E(t)=e^{-2t}\xi$. Its polar angle is constant and, because $\|\xi-e_1\|\le\varepsilon$, it lies within $\arcsin\varepsilon<\tfrac1{16}$ of zero. Both angular cutoffs vanish at such angles. Hence, at every state of every expert trajectory and in both worlds, $f_\sigma(x)=-2x+\varpi Jx$, $u_{E,\sigma}(x)=-\varpi Jx$ and $\dot x=-2x$. Every record is the same function of $\xi$ in both worlds, and $D$ does not depend on $\sigma$.

\emph{3. Zero logged loss.}
Let $h=(V_\vartheta,F_\gamma)$. At a logged state, $b_{V_\vartheta}=[-\tfrac32\vartheta+1]_+=0$ by Step~1. The rotation term cancels in $f_\sigma-F_\gamma=3(\sigma-\gamma)(\chi_A-\chi_B)\,x$, and both bumps vanish on the expert trajectories by Step~2, so $d_h=0$ there. Thus $\haz_h=0$ at every record and $L_h=0$ in both worlds.

\emph{4. The replacement trajectories.}
For $V_\vartheta$ we have $\nabla V_\vartheta(x)=\vartheta x$, and $x^\top Jx=0$ removes the rotation from the constraint of \eqref{eq:qp}, which reads
\[
\frac{\vartheta\,x^\top u}{r^2}+h_F(x)\le t,
\qquad
h_F(x)=\vartheta\big(-\tfrac32+3[\gamma\chi_A(x)+(1-\gamma)\chi_B(x)]\big)+1 .
\]
For a given value of $x^\top u$, the cost $\|u\|^2$ is smallest when $u$ is parallel to $x$. Without the box constraint, the minimizer is $u=-k(x)\,x$, where $k$ minimizes $\tfrac12k^2+\tfrac\rho2[h_F-\vartheta k]_+^2$. This gives
\begin{equation}
\label{eq:traj-gain}
\pi_h(x)=-k(x)\,x,\qquad k(x)=\frac{\rho\,\vartheta\,[h_F(x)]_+}{1+\rho\,\vartheta^2}.
\end{equation}
If $h_F\le0$, then $k=0$. If $h_F>0$, the bound $h_F\le\tfrac32\vartheta+1$ gives $k<h_F/\vartheta\le\tfrac32+1/\vartheta\le\tfrac52<C_j$. Thus $0\le k<\tfrac52<C_j$ in both cases, so the box is inactive and \eqref{eq:traj-gain} is the solution of the QP. In world $\sigma$ the replacement system is
$\dot x=(c_\sigma(x)-k(x))\,x+\varpi Jx$ with $c_\sigma=-2+3[\sigma\chi_A+(1-\sigma)\chi_B]\in[-2,1]$.
In polar coordinates the radius obeys $\dot r=(c_\sigma-k)\,r$ and the angle grows at the constant rate $\varpi$. Because $-\tfrac92\le c_\sigma-k\le1$, every replacement trajectory from $\operatorname{supp}(D)$ has $r(t)\in[r_{\rm lo},r_{\rm hi}]$ on $[0,T]$. Hence $\varkappa=1$ along it, and it stays in the interior of $\Omega$. Its angle runs from $\operatorname{ang}(\xi)$, which is within $\tfrac1{16}$ of zero, to $\operatorname{ang}(\xi)+\pi+1$. Before time $T$ it therefore passes through the plateau of $\zeta_A$, around $\tfrac\pi2$, and through the plateau of $\zeta_B$, around $\pi$.

\emph{5. A violating plateau for every start.}
On the plateau of $\chi_A$ the scalar of Step~4 is $h_A=\vartheta(3\gamma-\tfrac32)+1$. On the plateau of $\chi_B$ it is $h_B=\vartheta(\tfrac32-3\gamma)+1$. Their sum is two, so at least one is at most one. Call the corresponding plateau bad, and choose that of $\chi_A$ if both equal one. On the bad plateau \eqref{eq:traj-gain} gives $k\le\rho\vartheta/(1+\rho\vartheta^2)<1/\vartheta\le1$. Let $\sigma_{\rm bad}(h)$ be the world in which the true drift coefficient on the bad plateau is $c_\sigma=1$: $\sigma=1$ if the bad plateau is that of $\chi_A$, and $\sigma=0$ otherwise. In that world the true normalized residual on the bad plateau is
\[
\frac{R_h(x)}{\|x\|^2}=\vartheta(1-k)+\frac\vartheta2=\vartheta\big(\tfrac32-k\big)>\frac\vartheta2>0 .
\]
By Step~4 every replacement trajectory from $\operatorname{supp}(D)$ is on the bad plateau at some time in $[0,T]$. Hence $\err(h)=1$ in the world $\sigma_{\rm bad}(h)$. Lemma~\ref{lem:detect} then gives $S_h(\xi)=1$ for every start, so $\Ex_{\xi\sim D}S_h(\xi)=1>0=L_h$, and no positive coefficient satisfies \eqref{eq:ec} for $h$ in that world.

\emph{6. Probability over the common batch law.}
By Step~2 the joint law of $(S,\hhat(S),\widehat\nu(S),Q(S))$ is the same in both worlds. The events $B_\sigma=\{\sigma_{\rm bad}(\hhat(S))=\sigma\}$ partition the sample space. On $\{\widehat\nu(S)>0\}\cap B_\sigma$ the coefficient estimate is invalid in world $\sigma$, and on $\{Q(S)<1\}\cap B_\sigma$ the report is unsound in world $\sigma$, by Step~5. Summing over $\sigma$ as in Step~4 of the proof of Proposition~\ref{prop:nonid} gives (a) and (b). For (c), Step~5 shows that the risks of any fixed pair in the two worlds sum to at least one, and $\hhat(S)$ has the same law in both worlds, so the two expected risks sum to at least one.
\end{proof}

\paragraph{Scope.}
The statement concerns the declared classes and the prescribed QP, as Proposition~\ref{prop:nonid} and Theorem~\ref{thm:lower} do. The feedback $u=-3x$ is safe in both worlds. So is the cloned expert. On the logged rays $\uE(x)=-\varpi Jx$ in both worlds, and the linear policy $u=-\varpi Jx$ makes the closed loop radial, so its trajectories never leave the logged rays. A predictor class with one free coefficient for each bump contains a safe pair.

The obstruction arises under Assumptions~\ref{ass:reg}--\ref{ass:design} and~\ref{ass:witness}, even with a stable expert, an in-class witness with margin, a realizable one-parameter drift class, an initial law with a density, and complete trajectory records. Part (b) bounds how often a sound report based on the batch can improve on $Q_N=1$.

On this family Algorithm~\ref{alg:main} attains zero slack with every $\gamma$ and selects the minimum-norm value $\gamma=0$, which produces a decrease violation in the world $\sigma=1$. In this construction the QP action is radial, along $\nabla V$. The rotation canceled by the expert remains in the replacement flow, so replacement trajectories sweep through angles that no expert trajectory visits.

\subsection{Exceptional radii with exponent \texorpdfstring{$1/n$}{1/n}}
\label{app:rev-radius}

Propositions~\ref{prop:risk-geometry} and~\ref{prop:source-geometry} bound the residual near a state through the global Lipschitz constant $L_R$ of \eqref{eq:geometry-LR}, which is proportional to the modeling radius. The residual vanishes quadratically near the equilibrium. The two-point estimate below retains dependence on the distance to the origin. The global estimate gives exponent $1/(2n)$. The two-point estimate gives $1/n$. It uses the constants $A$, $H$ and $L_{\mathrm{cl}}$ of Appendix~\ref{app:geometry} and no new assumption.

\begin{rprop}[The $1/n$ radius bound]
\label{prop:radius}
Fix an admissible pair $h$ and $\eta_g\in(0,1)$, and put
\begin{gather*}
C_R=\tfrac H2\,(A+L_{\mathrm{cl}}+\lambda),\qquad
s=\eta_g\lambda\alpha,\qquad
a_g=(1-\eta_g)\lambda,\\
c_g=\frac{C_R+\sqrt{C_R^2+s\,C_R}}{s},\qquad
b_g=C_R+\frac{C_R^2}{s}.
\end{gather*}
Then, for all $x,y\in\Omega$,
\begin{equation}
\label{eq:radius-twopoint}
|R_h(x)-R_h(y)|\le C_R\,(\|x\|+\|y\|)\,\|x-y\| .
\end{equation}
\emph{(a)} Under the hypotheses of Proposition~\ref{prop:risk-geometry} with $0<Q<1$, let $d_Q=G_T\varrho_Q$. For every $\xi\in X^{\ominus\varrho_Q}$ and $0\le t\le T$, with $x=\phi_t^h(\xi)$,
\[
R_h(x)\le C_R\,(2\|x\|+d_Q)\,d_Q,
\qquad
V(x)\le e^{-a_gt}V(\xi)+\frac{b_g}{a_g}\,d_Q^2\,(1-e^{-a_gt}),
\]
and $\frac{\mathrm d}{\mathrm dt}V(\phi_t^h(\xi))\le-(1-\eta_g)\lambda V(\phi_t^h(\xi))$ whenever $\|\phi_t^h(\xi)\|\ge c_g\,d_Q$.

\emph{(b)} Under the hypotheses of the first part of Proposition~\ref{prop:source-geometry} with $0<U<1$, every $x\in Y^{\ominus\varrho_U}$ satisfies $R_h(x)\le C_R\,(2\|x\|+\varrho_U)\,\varrho_U$. If a compact full sublevel $K_c$ of \eqref{eq:source-sublevel} is contained in $Y^{\ominus\varrho_U}$ and $c>b_g\varrho_U^2/a_g$, then $K_c$ is forward invariant, every solution from $K_c$ exists for all $t\ge0$ and satisfies
$V(\phi_t^h(\xi))\le e^{-a_gt}V(\xi)+(b_g/a_g)\,\varrho_U^2\,(1-e^{-a_gt})$,
and certificate decrease at rate $(1-\eta_g)\lambda$ holds on $K_c$ outside the ball of radius $c_g\,\varrho_U$.

With fixed geometry and regularity constants, the two exceptional radii are $c_gG_T\varrho_Q=O(Q^{1/n})$ and $c_g\varrho_U=O(U^{1/n})$.
\end{rprop}
\begin{proof}
\emph{The two-point estimate.}
Write $P=\nabla V$ and $F=F_{\mathrm{cl},h}$. Appendix~\ref{app:geometry} gives $\|P(x)\|\le H\|x\|$, $\|F(x)\|\le A\|x\|$, and the Lipschitz constants $H$ of $P$ and $L_{\mathrm{cl}}$ of $F$ on the convex ball $\Omega$. From the identity
\begin{align*}
P(x)^\top F(x)-P(y)^\top F(y)
&=\tfrac12\,(P(x)-P(y))^\top(F(x)+F(y))\\
&\quad+\tfrac12\,(P(x)+P(y))^\top(F(x)-F(y))
\end{align*}
we get $|P(x)^\top F(x)-P(y)^\top F(y)|\le\tfrac H2(A+L_{\mathrm{cl}})(\|x\|+\|y\|)\|x-y\|$. Integrating $\nabla V$ along the segment from $y$ to $x$ gives $|V(x)-V(y)|\le\tfrac H2(\|x\|+\|y\|)\|x-y\|$. Adding the two bounds, the second multiplied by $\lambda$, proves \eqref{eq:radius-twopoint}.

\emph{Part (a).}
As in the proof of Proposition~\ref{prop:risk-geometry}, the ball $\overline B(\xi,\varrho_Q)$ contains an initial state $\xi'$ whose trajectory has nonpositive residual on $[0,T]$. Put $x=\phi_t^h(\xi)$ and $y=\phi_t^h(\xi')$. Then $\|x-y\|\le d_Q$ by \eqref{eq:geometry-sensitivity}, so $\|y\|\le\|x\|+d_Q$, and \eqref{eq:radius-twopoint} gives
\[
R_h(x)\le R_h(y)+C_R(2\|x\|+d_Q)d_Q\le C_R(2\|x\|+d_Q)d_Q.
\]
With $z=\|x\|/d_Q$, the inequality $C_R(2z+1)\le s\,z^2$ holds for $z\ge c_g$, and $s\|x\|^2\le\eta_g\lambda V(x)$. Hence $R_h(x)\le\eta_g\lambda V(x)$ when $\|x\|\ge c_gd_Q$, which is the decrease statement because $\dot V=R_h-\lambda V$.

For the envelope, Young's inequality gives $2C_R\|x\|d_Q\le s\|x\|^2+(C_R^2/s)\,d_Q^2$. Thus $R_h(x)\le\eta_g\lambda V(x)+b_gd_Q^2$ at every time. Integrating $\dot V\le-a_gV+b_gd_Q^2$ proves the bound.

\emph{Part (b).}
Let $x\in Y^{\ominus\varrho_U}$ and suppose $R_h(x)>C_R(2\|x\|+\varrho_U)\varrho_U$. Every $y\in\overline B(x,\varrho_U)$ has $\|y\|\le\|x\|+\varrho_U$, so \eqref{eq:radius-twopoint} gives $R_h(y)\ge R_h(x)-C_R(2\|x\|+\varrho_U)\varrho_U>0$. The ball lies in $Y$ and has $\muE$-mass at least $(1+\kappa)U>U$ by \eqref{eq:source-density}, which contradicts \eqref{eq:source-spatial-mass}. This proves the residual bound. As in part (a) it implies $R_h(x)\le\eta_g\lambda V(x)+b_g\varrho_U^2$ on $Y^{\ominus\varrho_U}$, and $R_h(x)\le\eta_g\lambda V(x)$ when also $\|x\|\ge c_g\varrho_U$. On the boundary of $K_c$ inside $\Omega$ we have $V=c$ and $\dot V=R_h-\lambda V\le-a_gc+b_g\varrho_U^2<0$. The invariance and continuation argument in the proof of Proposition~\ref{prop:source-geometry} then applies without change. Integrating $\dot V\le-a_gV+b_g\varrho_U^2$ along solutions in $K_c$ gives the envelope.
\end{proof}

The exponent $1/n$ follows from converting spatial mass to distance and applying the two-point bound \eqref{eq:radius-twopoint}. A ball of violating states can have mass proportional to its radius to the power $n$, so a mass bound alone cannot remove this exponent. In part (a), sensitivity $G_T$ also enters the distance on the deployed flow. Both parts give an envelope at the relaxed decay rate $(1-\eta_g)\lambda$.

\paragraph{Sample size for a target exceptional radius.}
At zero selected slack, $U=q_N\le2[p+\log(K/\delta)]/N$. The radius in part (b) is at most $\zeta$ whenever
\[
N\ge\frac{2(1+\kappa)[p+\log(K/\delta)]}{c_\mu v_n}
   \Bigl(\frac{c_g}{\zeta}\Bigr)^n.
\]
For a uniform record law $\muE$ on a ball of radius $R_{\log}$, $c_\mu v_n=R_{\log}^{-n}$. Halving $\zeta$ multiplies this sufficient sample size by $2^n$. The regularity factor $c_g$ can also depend on the state dimension through the class and dynamics constants. Since $V(x)\le H\|x\|^2/2$, one has $\alpha\le H/2$ and $C_R/s>1/\eta_g$. This gives $c_g>2/\eta_g$. Thus an exceptional radius below $R_{\log}$ requires $(1+\kappa)U<c_g^{-n}$.

\paragraph{Comparison with the fixed-flow spatial guarantee.}
\citet[Theorem~5.1]{boffi2021learning} use an incrementally stable fixed flow to obtain a radius of order $\sqrt{\beta(r(\varepsilon),0)}$, where $r(\varepsilon)=(\varepsilon\operatorname{vol}_n(X)/v_n)^{1/n}$ for a uniform initial law and $\beta$ is their incremental-stability comparison function. When that function is linear in its first argument the exponent is $1/(2n)$. Proposition~\ref{prop:radius} uses the quadratic vanishing of the decrease residual near equilibrium and the two-point bound \eqref{eq:radius-twopoint} to reach $1/n$ at a relaxed decay rate.

\begin{figure}[htbp]
\revfigure\revcolor
\begin{minipage}[b]{.56\linewidth}
\centering
\begin{tikzpicture}[x=1cm,y=1cm,font=\footnotesize,line cap=round,line join=round]
\input{figures/concept_palette}
\path[use as bounding box] (0,0) rectangle (7.55,4.15);
\node[text=cfink,anchor=west,inner sep=0pt] at (.03,3.92) {State plane ($n=2$)};
\node[text=cfmuted,inner sep=0pt] at (5.02,3.92) {Episodes};
\node[text=cfmuted,inner sep=0pt] at (6.64,3.92) {Radius bound};
\foreach \level/\rad/\budget/\radius in {
   .73/.80/{N}/{r},1.94/.40/{4N}/{r/2},3.15/.20/{16N}/{r/4}}{
  \begin{scope}[shift={(2.32,\level)}]
  \draw[draw=cfblue,line width=.7pt,fill=cfbluefill]
    plot[smooth cycle,tension=.85] coordinates
    {(-1.80,.07) (-1.10,.39) (.43,.36) (1.53,.21) (1.64,-.12)
     (.77,-.36) (-.64,-.35) (-1.68,-.20)};
  \filldraw[draw=cforange,fill=cforangefill,line width=.85pt]
    (0,0) ellipse[x radius=\rad cm,y radius={.30*\rad*1cm}];
  \draw[cforange,line width=.6pt] (0,0) -- (\rad,0);
  \fill[cfink] (0,0) circle[radius=.026];
  \end{scope}
  \draw[cfline!78,line width=.38pt] (4.11,\level) -- (4.56,\level);
  \node[inner sep=0pt,text=cfink] at (5.02,\level) {$\budget$};
  \node[inner sep=0pt,text=cforange] at (6.64,\level) {$\radius$};
}
\draw[cfmuted,dash pattern=on 1.1pt off 1.55pt,line width=.4pt]
  (2.32,1.13) -- (2.32,1.54) (2.32,2.34) -- (2.32,2.75);
\filldraw[fill=cfbluefill,draw=cfblue,line width=.7pt]
  (.25,.025) rectangle (.57,.145);
\node[anchor=west,inner sep=0pt,text=cfink] at (.69,.085) {Decrease guaranteed in $K_c$};
\filldraw[fill=cforangefill,draw=cforange,line width=.7pt]
  (4.16,.025) rectangle (4.48,.145);
\node[anchor=west,inner sep=0pt,text=cfink] at (4.60,.085) {Exceptional ball};
\end{tikzpicture}%
\\[1pt]
{\footnotesize \ifredesigned (a) One invariant sublevel at three budgets\else (a) The statement of Proposition~\ref{prop:radius}(b)\fi}
\end{minipage}\hfill
\begin{minipage}[b]{.42\linewidth}
\centering
\newcommand{\figwidth}{5.4cm}%
\newcommand{\figheight}{4.0cm}%
\begin{tikzpicture}[x=1cm,y=1cm,font=\footnotesize,line cap=round,line join=round]
\input{figures/concept_palette}
\path[use as bounding box] (0,0) rectangle (5.50,4.15);
\node[anchor=west,inner sep=0pt,text=cfink] at (.01,3.92) {Cost to halve the radius bound};
\node[anchor=west,inner sep=0pt,text=cfmuted] at (.01,3.30) {Dimension};
\node[anchor=east,inner sep=0pt,text=cfmuted] at (5.39,3.30) {Episode budget};
\foreach \y/\dim/\factor in {2.68/2/4,1.85/4/16,1.02/8/256}{
 \node[anchor=west,inner sep=0pt,text=cfink] at (.02,\y) {$n=\dim$};
 \foreach \j in {1,...,\dim}{
   \filldraw[draw=cfblue!88,fill=cfbluefill,line width=.55pt,rounded corners=.7pt]
      ({1.30+.344*(\j-1)},{\y-.12}) rectangle
      ({1.30+.344*(\j-1)+.279},{\y+.12});
 }
 \node[anchor=east,inner sep=0pt,text=cfink] at (5.34,\y) {$\factor\!\times$};
}
\filldraw[draw=cfblue!88,fill=cfbluefill,line width=.55pt,rounded corners=.7pt]
 (.02,.16) rectangle (.299,.40);
\node[anchor=west,inner sep=0pt,text=cfmuted] at (.43,.28) {One doubling of the sufficient budget};
\end{tikzpicture}%
\\[1pt]
{\footnotesize \ifredesigned (b) Dependence on state dimension\else (b) Volume radius and dimension\fi}
\end{minipage}
\ifredesigned
\caption{The exceptional radius from Proposition~\ref{prop:radius}(b).
At zero effective warning slack, substituting the $1/N$ upper bound on logged warning loss gives a sufficient radius proportional to $N^{-1/n}$ at fixed geometric and class constants.
(a) Each layer shows the same planar sublevel $K_c$, assumed to satisfy the containment and boundary conditions at every budget. The dot marks the equilibrium. In the blue region outside the orange disk, $V$ decreases at rate $(1-\eta_g)\lambda$. Increasing the budget fourfold halves the radius bound in dimension two.
(b) Halving the target radius multiplies the sufficient episode budget by $2^n$.}
\else
\caption{The exceptional ball and its dependence on the state dimension $n$.
(a)~Schematic, not to scale.
(b)~For uniform logging on a ball of radius $R_{\log}$, the normalized volume radius is $\varrho_U/R_{\log}=((1+\kappa)U)^{1/n}$. The exceptional ball fits strictly inside the logging ball when $\varrho_U/R_{\log}<1/c_g$. Since $c_g>2$, this requires a value below the dashed half-radius line.
Propositions~\ref{prop:risk-geometry} and~\ref{prop:source-geometry} have, in dimension $n$, the slope drawn here for dimension $2n$.}
\fi
\label{fig:ball}
\end{figure}

\subsection{Independent logging replication}
\label{app:rev-repl}

To measure variation across training batches, we repeat the logging and expert comparison on $12$ fresh batches for the linear-expert pendulum and cart-pole, using both reset laws and both onsets. On matched inputs, the two numerical evaluators agree on the pooled violation count in $14$ of $16$ conditions and differ by one start in the other two.

At $N=1024$, the designed law with $\atr=0$ yields zero detections on both instances. For each plant, the logging and expert comparison and its independent replication each record zero detections in $12$ batch-level tests. Let $p_1$ and $p_2$ be the respective probabilities that a test detects at least one violation. Under independent repetitions, the probability of zero detections is $(1-p_1)^{12}(1-p_2)^{12}\le[1-(p_1+p_2)/2]^{24}$. The one-sided $95\%$ upper confidence limit for their mean detection probability is therefore $1-0.05^{1/24}\approx11.7\%$. With uniform cart-pole resets, $\atr=0$ lowers the total from $395$ to $162$ at $N=1024$. At $N=128$ it raises the total from $498$ to $670$.

\subsection{Inputs and their sources}
\label{app:rev-constants}

Table~\ref{tab:constants} records the source of each quantity used in the report. Algorithm~\ref{alg:main} fits the pair and computes its logged-loss bound from the declared inputs. Its deployment reporting step uses the separately supplied coverage lower bound.

\begin{table}[!htbp]
\revtable\revcolor
\caption{Parameters used to fit the controller and compute its report.}
\label{tab:constants}
\centering
\begin{tabular}{@{}p{0.2\linewidth}p{0.3\linewidth}p{0.44\linewidth}@{}}
\toprule
Constant & Role & Source\\
\midrule
$\lambda$, $m$, $\rho$, $T$, $a$, $b$, $\atr$, $\delta$, $\epsilon$ & Design of the QP, loss and report & Fixed before sampling. The scenario tail $q_N$ then uses $N,p,K,\delta$\\
$C_j$, $U_j$ & Expert action limits and QP input box & Expert gain bounds supplied in advance. The benchmarks compute them from the expert feedback law\\
$\theta$, $e_{\mathrm{qp}}$ & Detection threshold & Computed from $m$, $\rho$ and $C$\\
$g$ & Input map & Supplied to the learner. Proposition~\ref{prop:gmap} treats a bounded error\\
$\{V_k\}$, $K$, features, $p$, $R_F$ & Learned classes & Chosen before sampling. The benchmark libraries are built from nominal parameter boxes, which is prior information about the plant family\\
$\sigma_k$, $c_k$, $U$ & Fit and source-loss bound & Logged episodes and the declared design\\
$\alpha$, $\bar\alpha$, $H$, $L_F$ & Regularity of the classes & Follow from the declared classes\\
$L_f$, $L_E$, $G$, $L_g$, $A$, $R$ & Plant and expert bounds for containment and Propositions~\ref{prop:risk-geometry}, \ref{prop:source-geometry} and~\ref{prop:radius} & Prior bounds on the plant and expert fields. Appendix~\ref{app:q1-audit} derives containment bounds for the physical benchmarks\\
$c_\mu$ & Density of logged states in Proposition~\ref{prop:source-geometry} & For an episode maximum with the reset recorded, take $\muE$ as the reset law and use its density on $Y$\\
$\nuenc$ & Transfer to replacement trajectories & Supplied with a population coverage justification as in Section~\ref{sec:method}\\
\bottomrule
\end{tabular}
\end{table}

\subsection{Function classes and source-loss bounds}
\label{app:rev-classes}

The transfer and detection statements use the regularity in Assumption~\ref{ass:classes}. The source-loss bound also depends on how the class is specified and fitted. The rows below list the alternatives.

\begin{table}[!htbp]
\revtable\revcolor
\caption{Function classes covered, with their source-loss bounds at confidence $1-\delta$ and their orders at zero empirical loss or zero effective slack. The first three bounds hold simultaneously over the stated class. The fourth holds simultaneously for its $K$ fitted candidates. $U(\cdot,\cdot)$ is the inversion \eqref{eq:kl-upper}, $\Gamma_N$ is defined in Theorem~\ref{thm:stat}, $S_N$ in \eqref{eq:rkhs-report}, and $q_N$ in \eqref{eq:binomial}.}
\label{tab:classes}
\centering\footnotesize
\begin{tabular}{@{}p{0.33\linewidth}p{0.21\linewidth}p{0.2\linewidth}p{0.17\linewidth}@{}}
\toprule
Class of pairs, and what it must satisfy & Bound on $L_h$ & Order at zero loss & Statement\\
\midrule
1. A finite set of $M$ pairs, fixed before sampling & $U(\Hhat_h,\log(M/\delta)/N)$ & $\log(M/\delta)/N$ & Theorem~\ref{thm:finite}\\
2. A parametric class with $q$ parameters of norm at most $R_H$, whose root episode loss is $A_H$-Lipschitz in the parameter. Examples include a quadratic certificate with a predictor linear in features (Lemma~\ref{lem:modulus}) and the smooth neural classes $V=\alpha\|x\|^2+\|\psi(x)-\psi(0)\|^2$, $F=\varphi(x)-\varphi(0)$ (Proposition~\ref{prop:neural-class}), including bounded sum-of-squares certificates with $\psi(x)=Lz(x)$ and a fixed monomial vector $z$ & $(\sqrt{\Hhat_h}+\sqrt{\Gamma_N})^2$ & \mbox{$q\log(1+B\sqrt N)/N$} & Theorem~\ref{thm:stat}\\
3. Balls of two reproducing-kernel Hilbert spaces with bounded normalized representers \eqref{eq:rkhs-feature-bounds} and at most $J$ records per episode for the episode maximum, or the weighted-average loss & $S_N(\Hhat_h)$ & $C_r^2\log^3(eN)/N$ & Proposition~\ref{prop:rkhs}\\
4. A library of $K$ certificates and a predictor that is affine in $p$ coefficients, fitted by the convex program \eqref{eq:scenario} with any training onset & $c_k+(1-c_k)q_N$ & \mbox{$(p+\log(K/\delta))/N$} & Theorem~\ref{thm:scenario}, Proposition~\ref{prop:onset} and Lemma~\ref{lem:optgap} for numerical fits\\
\bottomrule
\end{tabular}
\end{table}

The first three rows therefore permit nonconvex training. The last row requires the declared convex optimizer or a verified transfer to its numerical solution. Smooth activations and sum-of-squares features can satisfy the regularity bounds in the second row.

\subsection{Analytic checks of the benchmark assumptions}
\label{app:q1-audit}

The paired controller comparison and the logging and expert comparison use the physical benchmarks in Section~\ref{sec:exp}. Here we check finite-horizon containment and expert decrease for the continuous-time benchmarks using their equations and input caps. These model checks take place outside the fit.

\paragraph{Finite-horizon containment.}
For the pendulum, write the state as $(\varphi,\omega)$ with $\dot\varphi=\omega$. Under the torque cap $|u|\le50$, the forcing in $\dot\omega+(8/3)\omega$ has magnitude at most $19.62+(80/3)50$. From the reset disk, $|\omega(0)|\le2$, so
\[
|\omega(t)|\le 2e^{-8t/3}+
  \frac{19.62+(80/3)50}{8/3}(1-e^{-8t/3})<508 .
\]
It follows that $|\varphi(t)|\le 2+508t$. For $T=10$ these bounds give $\|x(t)\|<5200$ for every admissible input, for both the uniform and near-origin reset laws. The independent shorter-horizon scenario study uses the bound in Appendix~\ref{app:exp}.

For the cart-pole, put $M=m_c+m_p$ and write the kinetic energy and the nonnegative total energy as
\[
2\mathcal K=M\dot p^2-2m_pl\cos\varphi\,\dot p\,\dot\varphi+
           m_p l^2\dot\varphi^2,\qquad
\mathcal E=\mathcal K+m_p g_0 l(1+\cos\varphi).
\]
The equations in Appendix~\ref{app:aws-campaign} give $\dot{\mathcal E}=u\dot p$.
Completing the square gives
\[
2\mathcal K=(m_c+m_p\sin^2\varphi)\dot p^2+
 m_p(l\dot\varphi-\cos\varphi\,\dot p)^2 .
\]
With $m_c=1$ and $|u|\le30$, integration of the inequality for $\sqrt{2\mathcal E+\varepsilon}$, followed by $\varepsilon\downarrow0$, gives
\[
|\dot p(t)|\le\sqrt{2\mathcal E(t)}\le\sqrt{2\mathcal E(0)}+30t,\qquad
|\dot\varphi(t)|\le 2(1+\sqrt{10})\sqrt{2\mathcal E(t)} .
\]
The enlarged reset ellipsoid bounds $|\dot p(0)|$ and $|\dot\varphi(0)|$ by $1.25$,
$|p(0)|$ by $1.25$, and $|\varphi(0)|$ by $0.625$. On this ellipsoid
$2\mathcal E(0)\le1.225(1.25)^2+1.962<4$. With $2(1+\sqrt{10})<8.4$,
integration over $[0,20]$ gives absolute coordinate bounds
$(6041.25,50736.625,602,5056.8)$. Their Euclidean norm is below $60000$.
The equations are smooth on finite balls since $\Delta\ge1$. Local well-posedness of the expert and quadratic-program feedback, together with the state bounds, extends the solutions to the entire horizon. These balls lie inside the domains assumed for the fields. An excursion threshold used to monitor a simulation does not enter the containment proof.

\paragraph{Expert witness for the pendulum.}
For the linear expert, absolute clipping is inactive on the radius-$2$ disk. The estimate
$\sin\varphi/\varphi\in[0.45,1]$ makes the expert residual a quadratic form with a matrix affine in $\sin\varphi/\varphi$. For the certificate at grid index $578$, the upper triangle of $P$ in state order $(\varphi,\omega)$ is $(0.9976164397027375,\,0.0485184844631325,\,0.012383560297262543)$, rounded to nearest binary64. At both sector endpoints, $A_E^\top P+PA_E+3.2P\preceq-0.20I$, certifying the margin throughout the disk.
For the two feedback-linearizing experts, the proportional bound in the exact design is
\[
C=\frac{3}{80}\sqrt{(19.62+k_1)^2+(8/3-k_2)^2}.
\]
Since $2C<50$, clipping is inactive on the logged reset disk, which also contains the near-origin resets. On this disk the expert dynamics have matrix
$A_E=\left[\begin{smallmatrix}0&1\\-k_1&-k_2\end{smallmatrix}\right]$.
The library uses condition-number levels $100^{i/10}$ and angles $j\pi/64$. For the slow expert use grid indices $(i,j)=(6,7)$ and for the fast expert use $(7,4)$, corresponding to zero-based library indices $328$ and $389$. Each matrix $P$ satisfies
\[
A_E^\top P+P A_E+\lambda P\preceq -\mu I
\]
with $\mu=0.229$ for the slow expert and $\mu=0.223$ for the fast expert. These inequalities verify Assumption~\ref{ass:witness} at the reported $m$ values. The checks enclose the exact grid entries by rational trigonometric bounds and test the corners of that entry enclosure.

\paragraph{Expert witness for the uniform cart-pole logging law.}
Let $S=\operatorname{diag}(0.5,0.25,0.5,0.5)$ be the scale of the uniform reset ellipsoid. Consider
$E_Z=\{x:x^\top Z^{-1}x\le1\}$ with
\[
Z=\begin{pmatrix}
20.068599&0.022882&-8.597963&0.413162\\
0.022882&0.117775&0.305233&-0.049831\\
-8.597963&0.305233&9.686843&1.750542\\
0.413162&-0.049831&1.750542&1.718488
\end{pmatrix}.
\]
We have $Z\succ S^2$, so $E_Z$ contains all resets under this law. The diagonal bounds give
$|\varphi|<0.35$ and $|\dot\varphi|<1.32$ on $E_Z$. The expert gain of Appendix~\ref{app:aws-campaign} satisfies
$K_E Z K_E^\top<12^2$, so its force is unclipped there.

For $x=(p,\varphi,\dot p,\dot\varphi)$, set
$c=\cos\varphi$, $s=\sin\varphi/\varphi$ with $s(0)=1$, and $v=\dot\varphi^2$.
The expert field on $E_Z$ is $F_E(x)=A x/\Delta$, with
\[
A=
\begin{pmatrix}
0&0&\Delta&0\\
0&0&0&\Delta\\
0&(0.981c-0.05v)s&0&0\\
0&(21.582-0.1vc)s&0&0
\end{pmatrix}
-\begin{pmatrix}0\\0\\1\\2c\end{pmatrix}K_E.
\]
The four scalars $(c,s,v,\Delta)$ lie in the intervals
$[1-0.35^2/2,1]$, $[1-0.35^2/6,1]$, $[0,1.32^2]$, and $[1,1+0.1(0.35)^2]$.
Both of the following matrices are affine in each scalar with the others fixed:
\[
AZ+ZA^\top,\qquad
PA+A^\top P+\Delta(0.46P+0.011I).
\]
For the uniform-law matrix in Table~\ref{tab:cartpole-witnesses}, exact elimination on the negatives of these matrices gives positive pivots at all $16$ vertices. The smallest pivots across vertices exceed $0.0696$ and $0.00313$, respectively. Convex interpolation
gives both negative-definiteness conditions throughout the box. The first condition makes
$E_Z$ forward invariant under the expert. The second proves
$\dot V_E+0.46 V\le-0.011\|x\|^2$ there, where $\dot V_E$ is the derivative of $V=x^\top Px$
along the expert. Thus every expert record under the uniform cart-pole reset law satisfies
the witness inequality for both $m=0.0043$ and $m=0.0086$.

\begin{table}[htbp]
\centering\small
\caption{Exact cart-pole expert certificates $V(x)=x^\top Px$. Each column lists $2^{58}P_{ij}$ in state order $(p,\varphi,\dot p,\dot\varphi)$. Symmetry supplies the lower triangle. The matrix for uniform logging is the symmetric part of the represented quadratic form.}
\label{tab:cartpole-witnesses}
\begin{tabular}{lrr}
\toprule
Entry & Uniform logging (index 254) & Enlarged logging (index 2) \\
\midrule
$(1,1)$ & $18305649861454800$ & $16222748638249200$ \\
$(1,2)$ & $-41464474119416848$ & $-38476196323788728$ \\
$(1,3)$ & $12633178854473145$ & $10404408779216760$ \\
$(1,4)$ & $-10448618706937939$ & $-8847009467699803$ \\
$(2,2)$ & $254192289702241216$ & $259835154674058592$ \\
$(2,3)$ & $-56130523661460724$ & $-50668629262132912$ \\
$(2,4)$ & $59502282653870156$ & $56105987931546128$ \\
$(3,3)$ & $16744080095142570$ & $13920908222514136$ \\
$(3,4)$ & $-13537924230149256$ & $-11229230076340604$ \\
$(4,4)$ & $17016983934720844$ & $15159327179024608$ \\
\bottomrule
\end{tabular}
\end{table}

\paragraph{Expert witness for the enlarged cart-pole logging law.}
The enlarged law draws its resets from $\{x:\|S^{-1}x\|\le2.5\}$. Let $P$ be the library matrix of zero-based index $2$ in Table~\ref{tab:cartpole-witnesses} (nominal parameters, weights $0.3$ and $0.1$, decay rate $0.5$), and let $E_W=\{x:x^\top Wx\le1\}$ with
\[
W=\begin{pmatrix}
0.02814710&-0.07708724&0.03288326&-0.03014041\\
-0.07708724&2.41124408&-0.14927488&0.17311098\\
0.03288326&-0.14927488&0.10731230&-0.09992165\\
-0.03014041&0.17311098&-0.09992165&0.16994164
\end{pmatrix}.
\]
The proof first checks that every reset lies in the ellipsoid and the expert force stays within its cap. It then proves invariance and the expert decrease inequality. All four checks use rational arithmetic on the displayed $W$, the exact matrix $P$ in Table~\ref{tab:cartpole-witnesses} and the gain $K_E$ in Appendix~\ref{app:aws-campaign}.
First, $\operatorname{diag}(0.64,2.56,0.64,0.64)-W\succ0$, so $E_W$ contains every enlarged reset.
Second, $K_EW^{-1}K_E^\top<839.3<30^2$, so the expert force is not clipped on $E_W$ and $F_E(x)=Ax/\Delta$ there, with $A$ as above.

Third, $x^\top(WA+A^\top W+10^{-3}W)x\le0$ on $E_W$. Hence $x^\top Wx$ decreases along the expert whenever $x\ne0$, and $E_W$ is forward invariant.
Fourth, $x^\top[PA+A^\top P+\Delta(0.46P+0.011I)]x\le0$ on $E_W$, which gives $\dot V_E+0.46V\le-0.011\|x\|^2$ there for $V=x^\top Px$.
Consequently the continuous expert trajectories from both reset laws satisfy the witness inequality for both $m=0.0043$ and $m=0.0086$.

The third and fourth facts are proved on rectangles in $(\varphi,\dot\varphi)$. Central reflection $x\mapsto-x$ preserves $E_W$, all four scalars $c,s,v,\Delta$, and both quadratic forms, so it suffices to take $\varphi\ge0$ and both signs of $\dot\varphi$. The projection of $E_W$ onto $(\varphi,\dot\varphi)$ lies in $|\varphi|<0.685$, $|\dot\varphi|<3.62$. We tile $[0,0.69]\times[-3.63,3.63]$ exactly by $1{,}146$ rectangles, and an exact test places $199$ of them outside the projection. On each of the other $947$, $c$ and $s$ decrease and $\Delta$ increases in $\varphi$, so the four scalars lie in a box with rational bounds. For fixed $x$, both quadratic forms are affine in each scalar, so their value anywhere in the box is a convex combination of their values at its $16$ vertices. At a vertex, the maximum of the quadratic form over $(p,\dot p)\in\mathbb R^2$ is $y^\top\Sigma y$, where $y=(\varphi,\dot\varphi)$ and $\Sigma$ is the Schur complement of the $(p,\dot p)$ block, which is negative definite there. 

An explicit bound on $y^\top\Sigma y$ over the rectangle proves the vertex inequality. For the fourth fact we add $\tau(1-x^\top Wx)$, with a multiplier $\tau\ge0$ chosen for each rectangle and vertex, so that the inequality is required only on $E_W$. Both tests pass at all $947\times16$ cell vertices. Some vertices satisfy a global negative-semidefinite test. On vertices requiring a rectangle bound, the smallest recorded slacks exceed $3.2\cdot10^{-3}$ and $8.2\cdot10^{-6}$, respectively. To reproduce the rectangle test, write a rectangle as $|y_i-y_{0,i}|\le h_i$. Direct expansion gives the upper bound
\[
y_0^\top\Sigma y_0+2\sum_i h_i|(\Sigma y_0)_i|+\sum_{i,j}h_i h_j|\Sigma_{ij}|.
\]
For the decrease test, use the Schur complement of the matrix shifted by $-\tau W$ and add $\tau$ to this bound. Test $\tau=0$ and $\tau=k10^j$ for $k\in\{1,2,5\}$, $-3\le j\le3$. Start with $16\times48$ equal rectangles and bisect both coordinates of a rectangle when a vertex test is inconclusive. The rational interval bounds on $\cos\varphi$ and $\sin\varphi/\varphi$ use consecutive partial sums with seven and eight terms of their alternating Taylor series. The projection and vertex checks cover the full tile partition above.

\paragraph{Finite-precision cap rounding.}
The exact linear-expert design uses $C=\|K_E\|$. The stored binary64 relative caps in the
paired controller comparison fall below the norm of the stated expert gain by less than $10^{-14}$
when interpreted as exact real numbers. The absolute caps used above hold directly.
The stored quadratic-program design inequality $C/\sqrt\rho<m$ also holds.
For the logged-state detector one can compare with the expert action clipped to the actual
quadratic-program cap. The change in action is at most $10^{-14}\|x\|$.
If $G$ bounds $\|g\|$ and $H$ bounds $\|\nabla V(x)\|/\|x\|$, clipping changes the warning
by at most $HG\,10^{-14}$. The pointwise comparison therefore yields
$s_h(x)>\theta-HG\,10^{-14}$ at a strict violation. The stored ramp cutoff $b$ is below
this corrected threshold for $G\le27$ and $H\le3$, which cover the input maps and the
unit-normalized quadratic libraries. Hence the logged ramp still equals one at a logged
violation. For the three pendulum fits in Appendix~\ref{app:aws-physical}, the same bound also preserves fixed-pair transfer. A violating path must leave the sublevel $s_h\le b$. Its verified invariance therefore implies $s_h(x_0)>b$, and the logged reset incurs unit loss. This argument uses the stored cap directly.

\subsection{Derivative noise and reset frequency}
\label{app:rev-discussion}

How much derivative error can the training margin absorb? Proposition~\ref{prop:noise} gives a sufficient tolerance on the expert records. We compare it with the observed behavior of the fitted feedback, then examine how estimating reset frequency changes a deployment bound and how the share of designed resets changes detections on the physical benchmarks and on a six-state quadrotor.

\paragraph{Derivative-noise study.}
Each record has an exact state, action and kinematic derivative. We perturb only the acceleration coordinates, one for pendulum and two for cart-pole. In those $d$ coordinates the error is
\[
\varepsilon=\varepsilon_{\rm rel}\|x\|\,Z^{1/d}v,
\]
where $Z$ is uniform on $[0,1]$ and $v$ is an independent uniform unit vector. The error is uniform in a ball of radius $\varepsilon_{\rm rel}\|x\|$ and has mean zero given $x$. At each prescribed noise level, we train on $12$ independent batches of $N=1024$ episodes from the near-origin pendulum law or the enlarged cart-pole law of Appendix~\ref{app:rev-p1}. Both methods use identical data and deployment starts. Within a batch, each noise level scales the same perturbations and uses the same $4{,}096$ starts. Training batches, perturbations and starts are drawn independently across repetitions. To measure clean logged loss under the training law, we evaluate every fit on a common set of $4{,}096$ independent, unperturbed expert episodes.

\paragraph{Training margin and deployment outcomes.}
For $\atr=0$, the sufficient zero-slack tolerance $a/(2H)$ is $0.00293$ for pendulum and $0.000252$ for cart-pole. At the two positive test levels below each tolerance, every fit satisfies $\sigma+2H\varepsilon_{\rm rel}\le a$. The empirical clean logged loss is below $q_N$ in every such fit. At every larger test level $2H\varepsilon_{\rm rel}\ge b$, so Proposition~\ref{prop:noise} gives $c_k=1$. Applying its scenario bound to a numerical predictor also requires the optimizer comparison in Lemma~\ref{lem:optgap}.

Algorithm~\ref{alg:main} with $\atr=0$ has no detected violation at any level, including $\varepsilon_{\rm rel}=100$ on pendulum (median noise-to-signal $12.6\%$) and $0.3$ on cart-pole ($16.6\%$). Every trajectory tested for this method ends with scaled state norm at most $0.05$. Positive fitted slack first appears at $\varepsilon_{\rm rel}=3$ on pendulum and $0.3$ on cart-pole. MSE-ID+QP has a detected decrease violation on $46.4\%$ to $100\%$ of starts across levels (Table~\ref{tab:p4}).

\paragraph{Interpreting zero detections.}
Fix one plant and one noise level. A trial trains one controller and tests it from $4{,}096$ starts. Its outcome is one if any tested trajectory shows a decrease violation. Zero detections in $12$ independent trials give a one-sided $95\%$ binomial upper limit of $1-0.05^{1/12}\approx22.1\%$ on the probability of detection in a fresh trial. The $4{,}096$ starts within a trial share the fitted controller. The limit applies to each plant and noise level separately. Reusing perturbations and test starts pairs the measurements across levels.

\paragraph{Directional fit under noisy labels.}
When $\atr=\sigma=0$, the training constraints imply $\nabla V^\top F\ge\nabla V^\top\tilde y$ at every record. The fitted drift can therefore accommodate a noisy label by increasing its component along $\nabla V$. On pendulum the median coefficient norm grows from $19.2$ at zero noise to $99.99$ at $\varepsilon_{\rm rel}=3$ and comes within $6\cdot10^{-6}$ of the cap of $100$ at levels $10$ and above. On cart-pole the empirical clean logged loss is at most $1.4\cdot10^{-5}$ at zero noise and equals zero at $\varepsilon_{\rm rel}=0.03$ and $0.1$. These outcomes concern the stated random derivative errors. Appendix~\ref{app:rev-noise} treats a bounded error in the input map and explains how state errors and process disturbances enter the residual.

\begin{table}[htbp]
\revtable\revcolor
\caption{Derivative-noise study. Noise affects the acceleration labels. Each level has $12$ batches at $N=1024$ and $49{,}152$ deployment starts per arm. Noise-to-signal is the median over records of $\|\varepsilon\|$ divided by the norm of the learned derivative rows, then the median over batches. For each fit, $c_k$ bounds the loss on an episode satisfying its noisy constraint. The column gives the maximum computed $c_k$ over the $12$ numerical fits, using the numerical library value $H=2\max_j\lambda_{\max}(P_j)\approx2$.}
\label{tab:p4}
\centering\footnotesize
\setlength{\tabcolsep}{3pt}
\begin{tabular}{@{}l r r r r r r r r@{}}
\toprule
&&&\multicolumn{4}{c}{Algorithm~\ref{alg:main}, $\atr=0$}&\multicolumn{2}{c}{MSE-ID+QP, \%}\\
\cmidrule(lr){4-7}\cmidrule(l){8-9}
Benchmark & $\varepsilon_{\rm rel}$ & \shortstack{Noise/\\signal, \%} & Violations & \shortstack{Fits with\\$\sigma>0$} & Max $\sigma$ & Max $c_k$ & Violations & \shortstack{Outside ball\\at $T$}\\
\midrule
Pendulum & $0$ & $0$ & $0$ & $0$ & $0$ & $0$ & $46.4$ & $0.0$\\
 & $0.001$ & $0.00013$ & $0$ & $0$ & $0$ & $0$ & $46.4$ & $0.0$\\
 & $0.0025$ & $0.00032$ & $0$ & $0$ & $0$ & $0$ & $46.4$ & $0.0$\\
 & $0.1$ & $0.013$ & $0$ & $0$ & $0$ & $1$ & $46.5$ & $0.0$\\
 & $1$ & $0.13$ & $0$ & $0$ & $0$ & $1$ & $47.0$ & $0.0$\\
 & $3$ & $0.38$ & $0$ & $7$ & $0.0015$ & $1$ & $50.9$ & $0.0$\\
 & $10$ & $1.26$ & $0$ & $12$ & $0.022$ & $1$ & $59.0$ & $0.0$\\
 & $30$ & $3.78$ & $0$ & $12$ & $0.24$ & $1$ & $83.8$ & $0.0$\\
 & $100$ & $12.6$ & $0$ & $12$ & $2.9$ & $1$ & $100.0$ & $2.3$\\
\midrule
Cart-pole & $0$ & $0$ & $0$ & $0$ & $0$ & $0$ & $98.0$ & $0.0$\\
 & $0.0001$ & $0.0055$ & $0$ & $0$ & $0$ & $0$ & $98.0$ & $0.0$\\
 & $0.00025$ & $0.014$ & $0$ & $0$ & $0$ & $0$ & $98.0$ & $0.0$\\
 & $0.001$ & $0.055$ & $0$ & $0$ & $0$ & $1$ & $98.0$ & $0.0$\\
 & $0.01$ & $0.55$ & $0$ & $0$ & $0$ & $1$ & $98.5$ & $0.0$\\
 & $0.03$ & $1.66$ & $0$ & $0$ & $0$ & $1$ & $98.0$ & $0.0$\\
 & $0.1$ & $5.55$ & $0$ & $0$ & $0$ & $1$ & $96.4$ & $0.0$\\
 & $0.3$ & $16.6$ & $0$ & $12$ & $0.0072$ & $1$ & $96.6$ & $32.3$\\
\bottomrule
\end{tabular}
\end{table}

\paragraph{Sign-symmetric error of any size.}
Proposition~\ref{prop:noise} charges the whole error radius against the training margin. An error that is as likely to raise a recorded warning as to lower it costs much less.

\begin{rprop}[Sign-symmetric derivative error]
\label{prop:noise-sym}
In the setting of Proposition~\ref{prop:noise}, write $\varepsilon=\xi+\beta$ and suppose that, at every record $x_j$ of a population episode,
\begin{enumerate}[leftmargin=1.8em,itemsep=1pt,topsep=2pt]
\item[(i)] conditionally on $\beta$ and on the states and actions recorded up to and including $x_j$, the errors $\xi_j$ and $-\xi_j$ have the same law;
\item[(ii)] $\nabla V(x_j)^\top\beta_j\ge-\eta\|x_j\|^2$ for every certificate of the class, with a constant $\eta\ge0$.
\end{enumerate}
Run Algorithm~\ref{alg:main} on the noisy records with a fixed onset $\atr\in[0,a]$. Then with probability at least $1-\delta$ over the noisy training batch the exact fitted pairs satisfy, simultaneously for all $k$,
\[
L_{(V_k,F_{W_k})}\le c'_k+(1-c'_k)\min\{1,2q_N\},
\qquad
c'_k=\clip\left(\frac{\sigma_k+\atr+2\eta-a}{b-a},0,1\right)^2 .
\]
The size of $\xi$ is not restricted. If $\|\beta\|\le\beta_{\rm rel}\|x\|$ at every record, then (ii) holds with $\eta=H\beta_{\rm rel}$.
\end{rprop}
\begin{proof}
Put $s=\nabla V^\top\varepsilon/\|x\|^2$. By the proof of Proposition~\ref{prop:noise}, $\tilde q_E=\qE+s$ and $\tilde d_h=d_h+s$, so
\[
\tilde\haz_h=[\qE+m+s]_++[d_h+s]_+
\]
is nondecreasing and $2$-Lipschitz in $s$, and equals $\haz_h$ at $s=0$. Split $s=s_\xi+s_\beta$ along $\varepsilon=\xi+\beta$. Condition (ii) gives $s_\beta\ge-\eta$, hence $\tilde\haz_h\ge\haz_h-2\eta$ at every record with $s_\xi\ge0$.

Fix the training batch and $k$, and write $t=\atr+\sigma_k$. In a fresh episode, let $J$ be the index of the first record whose true warning exceeds $t+2\eta$, if there is one. The event $\{J=j\}$ is determined by the states and actions up to $x_j$. By (i), $s_{\xi}$ at $x_j$ is nonnegative with conditional probability at least one half, and on that event the noisy warning at $x_j$ exceeds $t$. Summing over $j$,
\[
\Prob\{\max_j\haz_{k,W_k}(x_j)>t+2\eta\}\le2\,\Prob\{\max_j\tilde\haz_{k,W_k}(x_j)>t\}.
\]
As in Proposition~\ref{prop:noise}, the scenario argument bounds the right-hand probability by $q_N$ for all $k$ on an event of probability at least $1-\delta$. An episode whose true warnings are all at most $t+2\eta$ has loss at most $\psilo(t+2\eta)=c'_k$, and every other episode has loss at most one.
\end{proof}

A sign-symmetric error therefore enters the bound only through the slack $\sigma_k$ of the fit, which the learner observes, and through the factor two. Only the part of an error that lowers recorded warnings consumes margin, through the condition $2\eta\le a-\atr$. With $\xi=0$ the conditional probability in the proof is one, and the statement becomes Proposition~\ref{prop:noise} with $2\eta$ in place of $2H\varepsilon_{\rm rel}$. The errors of this study are sign-symmetric given the state, so $\eta=0$. Every fit has $\sigma\le a$ up to $\varepsilon_{\rm rel}=3$ on pendulum and $0.1$ on cart-pole, radii $1{,}024$ and $397$ times the tolerance $a/(2H)$. At these levels the bound on mean logged warning loss is $2q_N$, that is $0.0575$ and $0.0910$, with the same optimizer comparison for a numerical predictor.

\paragraph{Where zero-mean error produces detections.}
The \emph{extended derivative-noise study} continues on the same batches and perturbations, up to $\varepsilon_{\rm rel}=10^5$ on pendulum and $300$ on cart-pole. Algorithm~\ref{alg:main} with $\atr=0$ again has no detection up to the levels of Table~\ref{tab:p4}. At the next level it has detections from all $49{,}152$ pendulum starts ($\varepsilon_{\rm rel}=300$, median noise-to-signal $37.8\%$) and from $49{,}034$ cart-pole starts ($\varepsilon_{\rm rel}=1$, $55.5\%$) (Figure~\ref{fig:noiseSweep}). The fit reports the error before that level\ifnewfigures\ (Figure~\ref{fig:slackSignal})\fi. All $12$ fits have slack above $b$, hence $c'_k=1$, at $\varepsilon_{\rm rel}=30$ and $100$ on pendulum and at $0.3$ on cart-pole, where no violation is detected. Twelve fresh batches, drawn with new seeds, reproduce both levels. Algorithm~\ref{alg:main} has no detection at $\varepsilon_{\rm rel}=30$ and $100$ on pendulum or at $0.1$ and $0.3$ on cart-pole. It has detections from all $49{,}152$ starts at $300$ (noise-to-signal $38.2\%$) and from $48{,}599$ at $1$ ($54.9\%$), again after the slack of every fit has passed $b$. MSE-ID+QP has detections on $32.7\%$ to $100\%$ of starts in every cell of the extended study.

\paragraph{Direction of the error.}
The training constraints are one-sided, so an error that lowers the recorded warnings is the harmful one. The \emph{reflected-error study} tests this case on the same batches. For a fixed certificate $V_c$, it reflects each perturbation of the extended study across the hyperplane orthogonal to $\nabla V_c$ whenever $\nabla V_c^\top\varepsilon>0$. The reflection keeps $\|\varepsilon\|$, so the premise of Proposition~\ref{prop:noise} still holds, and every error now lowers the recorded warning of $V_c$. We take $V_c$ to be the expert's witness certificate, or the certificate that Algorithm~\ref{alg:main} selects on the clean batch. The learner is given neither.

With either choice the slack is zero in all $12$ fits at every level, so the fit does not report the error. On pendulum, no fit has a detection up to $\varepsilon_{\rm rel}=10$, which is $3{,}413$ times the tolerance $a/(2H)$. At $\varepsilon_{\rm rel}=30$, $9$ of $12$ fits have detections on $4.4\%$ of starts for the fitted certificate, one decade below the zero-mean level. On cart-pole, no fit has a detection up to $\varepsilon_{\rm rel}=0.001$, which is $4$ times the tolerance. For the fitted certificate, one start violates at $0.01$ and $21$ at $0.03$, and $10$ of $12$ fits have detections at $0.1$ ($0.95\%$ of starts), again one decade below the zero-mean level. These detections concern the prescribed rate. Every trajectory of a reflected fit ends in the settling ball up to $\varepsilon_{\rm rel}=300$ on pendulum and at every cart-pole level. Under the same reflected errors, the pendulum violation rate of MSE-ID+QP rises from $46.4\%$ to $72\%$ at $\varepsilon_{\rm rel}=1$ and above $93\%$ at $10$. A set of clean held-out expert episodes shows a positive exact residual for $137$ of the $140$ reflected fits with a detection. The three others are cart-pole fits with $1$, $4$ and $9$ violating starts.

The two studies agree with the two propositions. Zero-mean error is visible in the slack and is certified at $2q_N$ while $\sigma_k\le a-\atr$. A systematic error toward faster apparent decrease is invisible in the slack, and the guarantee then rests on the margin condition $2\eta\le a-\atr$ for a bound $\eta$ obtained outside the batch, such as a sensor calibration.

\paragraph{Specification and machines.}
The extended, fresh-batch, reflected-error, reset-share and six-state studies were specified before their data and ran on a different machine from the derivative-noise study above. The clean rows and error magnitudes of the reflected-error study equal those of the extended study in all $888$ rows. Against the $408$ rows of Table~\ref{tab:p4}, every certificate index, violation count and settling count of Algorithm~\ref{alg:main} is reproduced. MSE-ID+QP counts differ by $1$ to $15$ of $4{,}096$ starts in $22$ of its $204$ rows, and two mean path scores of Algorithm~\ref{alg:main} differ by at most $1.6\cdot10^{-5}$. Figure~\ref{fig:noiseSweep} and the three preceding paragraphs therefore use rows of the extended and reflected-error studies only, and Table~\ref{tab:p4} keeps the rows of the first study. The same check of the reset-share study against $48$ rows of Table~\ref{tab:p1-main} reproduces every count of Algorithm~\ref{alg:main} and differs in one MSE-ID+QP count, so the share study below is reported from its own rows. The fresh-batch study shows the same one-start differences in two MSE-ID+QP counts on the batch it shares with Table~\ref{tab:p4}, and is reported from its own rows as well.

\paragraph{Reset-frequency study.}
In the oscillator of Appendix~\ref{app:reset-experiment}, a logged reset lands in the informative inner disk with probability $\gamma_{\log}$. Its coverage lower bound is $\nuenc=\psilo(b-0.001)\gamma_{\log}\approx0.916487\,\gamma_{\log}$. To estimate this coefficient, multiply $\psilo(b-0.001)$ by a one-sided lower confidence limit for $\gamma_{\log}$ computed from the observed number of disk resets. For either estimated lower bound $\underline\nu$, the report is $Q_N=\min\{1,U/\underline\nu\}$, with $Q_N=1$ when $\underline\nu=0$. The source bound is common to the three reports. It is $0.0428$, $0.0216$, $0.0108$ and $0.00543$ for $N=128$, $256$, $512$ and $1024$, respectively.

Table~\ref{tab:reset-run} and Figure~\ref{fig:resetReports} compare $100$ independent batches per combination of reset frequency and sample size. At $N=1024$, the median Clopper--Pearson report is $0.0265$ against $0.0237$ with the declared coefficient at $\gamma_{\log}=0.25$, and $0.393$ against $0.237$ at $\gamma_{\log}=0.025$. The Hoeffding estimate gives a median report of one in the six cells with $N\gamma_{\log}\le25.6$.

The nominal risk under the specified plant equals one if all $N$ resets miss the disk and zero otherwise. When a batch misses the disk, both estimated coefficients are zero and their reports equal one. The declared-frequency report can be exceeded only on such a batch. In every cell where that report is below one, the miss probability $(1-\gamma_{\log})^N$ is at most $0.0016$. The nominal risk exceeded none of the three reports in the $1{,}600$ observed batches.

\begin{table}[htbp]
\revtable\revcolor
\caption{Reset-frequency study of Appendix~\ref{app:reset-experiment}, $100$ batches per cell. The third column is the probability that a batch contains no disk reset, and the fourth counts such batches. The estimated reports are medians over the $100$ batches. No report was exceeded in any cell.}
\label{tab:reset-run}
\centering\footnotesize
\begin{tabular}{@{}r r r r r r r@{}}
\toprule
&&&&\multicolumn{3}{c}{Deployment report $Q_N$}\\
\cmidrule(l){5-7}
$\gamma_{\log}$ & $N$ & $(1-\gamma_{\log})^N$ & Batches without a disk reset & Declared & Clopper--Pearson & Hoeffding\\
\midrule
$0.025$ & $128$ & $3.9\cdot10^{-2}$ & $4$ & $1$ & $1$ & $1$\\
 & $256$ & $1.5\cdot10^{-3}$ & $0$ & $0.941$ & $1$ & $1$\\
 & $512$ & $2.3\cdot10^{-6}$ & $0$ & $0.473$ & $0.870$ & $1$\\
 & $1024$ & $5.5\cdot10^{-12}$ & $0$ & $0.237$ & $0.393$ & $1$\\
$0.10$ & $128$ & $1.4\cdot10^{-6}$ & $0$ & $0.467$ & $0.845$ & $1$\\
 & $256$ & $1.9\cdot10^{-12}$ & $0$ & $0.235$ & $0.367$ & $1$\\
 & $512$ & $3.7\cdot10^{-24}$ & $0$ & $0.118$ & $0.157$ & $0.299$\\
 & $1024$ & $1.4\cdot10^{-47}$ & $0$ & $0.0592$ & $0.0700$ & $0.0986$\\
$0.25$ & $128$ & $1.0\cdot10^{-16}$ & $0$ & $0.187$ & $0.268$ & $0.371$\\
 & $256$ & $1.0\cdot10^{-32}$ & $0$ & $0.0941$ & $0.121$ & $0.146$\\
 & $512$ & $1.1\cdot10^{-64}$ & $0$ & $0.0473$ & $0.0548$ & $0.0613$\\
 & $1024$ & $1.2\cdot10^{-128}$ & $0$ & $0.0237$ & $0.0265$ & $0.0285$\\
$0.50$ & $128$ & $2.9\cdot10^{-39}$ & $0$ & $0.0933$ & $0.114$ & $0.123$\\
 & $256$ & $8.6\cdot10^{-78}$ & $0$ & $0.0471$ & $0.0536$ & $0.0564$\\
 & $512$ & $7.5\cdot10^{-155}$ & $0$ & $0.0236$ & $0.0262$ & $0.0271$\\
 & $1024$ & $5.6\cdot10^{-309}$ & $0$ & $0.0118$ & $0.0126$ & $0.0129$\\
\bottomrule
\end{tabular}
\end{table}

\paragraph{Derivative error where the report is below one.}
\label{app:rev-osc-noise}
The oscillator of the reset-frequency study has a deployment report below one and a risk that is known in closed form. The \emph{oscillator error study} adds derivative error to its $16$ cells, with $200$ batches per cell, $\atr=0$ and $13$ radii from $\varepsilon_{\rm rel}=0.001$ to $1$. The error is zero-mean as above, or the same draw reflected so that it lowers every recorded warning of the single certificate $V=\|x\|^2$. The tolerance $a/(2H)$ of Proposition~\ref{prop:noise} is $0.00586$. Each report divides a bound on the logged loss by the declared coverage coefficient (Figure~\ref{fig:oscError}).

With the error term of Proposition~\ref{prop:noise}, the exact risk exceeds the report in at most one of the $200$ fits of any cell under either error, and the report equals one from $\varepsilon_{\rm rel}=0.01$. Under zero-mean error, the report of Proposition~\ref{prop:noise-sym} with $\eta=0$ is exceeded in no fit at any radius. It is below one in $87.5\%$ of the $3{,}200$ fits up to $\varepsilon_{\rm rel}=0.01$ and in $27.8\%$ at $0.02$. Without error, the report of Appendix~\ref{app:reset-experiment} is below one in $93.8\%$ of fits. The slack is already positive in $3{,}103$ fits at $\varepsilon_{\rm rel}=0.001$, and at most $16$ fits have positive risk at any radius. Under reflected error the slack is zero in every fit, and the number of fits with positive risk grows from $6$ without error to $589$ at $\varepsilon_{\rm rel}=1$. A report without an error term then stays below one in $93.8\%$ of fits and is exceeded in $5.5\%$, $14.5\%$ and $36.5\%$ of the fits of one cell at $\varepsilon_{\rm rel}=0.3$, $0.5$ and $1$, above the $2.5\%$ that its confidence level allows. MSE-ID+QP has risk one in at least $3{,}071$ of $3{,}200$ fits at every radius. These outcomes match the two propositions on a benchmark with known coverage and exact risk. The study was specified before its data, and its error-free fits reproduce the $1{,}600$ fits behind Table~\ref{tab:reset-run}. The report of Proposition~\ref{prop:noise-sym} was evaluated afterwards on the saved fits.

\paragraph{Share of designed resets on the physical benchmarks.}
\label{app:rev-share}
The designed laws of Appendix~\ref{app:rev-p1} draw each expert reset from a probe law with probability one half: the near-origin law for the pendulums and the enlarged law for cart-pole. The \emph{reset-share study} varies this probability $\gamma$ over $\{0,0.025,0.1,0.25,0.5,0.75,1\}$ on the four benchmarks of Table~\ref{tab:p1-main}, with $12$ new batches per cell, exact labels and deployment starts from $D$ (Figure~\ref{fig:designShare}). At $N=1024$, Algorithm~\ref{alg:main} with $\atr=0$ has $467$ and $112$ detections in $49{,}152$ cart-pole starts at $\gamma=0$ and $0.025$. It has none in $196{,}608$ starts across the four benchmarks at each share from $0.1$ to $1$. At $N=128$, detections vanish from $\gamma=0.25$ with the slow nonlinear expert and from $0.025$ with the fast one. On cart-pole at $N=128$ they are fewest at $\gamma=0.25$ and $0.5$ ($72$ and $65$ of $12{,}288$) and rise to $6{,}398$ at $\gamma=1$, where no reset comes from $D$. MSE-ID+QP has detections on $27.4\%$ to $100\%$ of starts in every cell. The extended derivative-noise study crosses the same seven shares with its zero-mean errors. The first level with detections from most starts is $\varepsilon_{\rm rel}=300$ on pendulum and $1$ on cart-pole at every share, and with shares from $0.1$ to $0.75$ Algorithm~\ref{alg:main} has no detection below that level on either plant.

These counts measure the effect of the design. They do not supply a coverage coefficient. Even with the Lipschitz terms of the expert and the predictor set to zero and the warning set kept half a reset semi-axis from the origin, the coefficient of Appendix~\ref{app:reset-excitation} is at most $5\cdot10^{-12}\gamma$ on the pendulums and $2.1\cdot10^{-27}\gamma$ on cart-pole, so the passive report remains one. Measured with simulator labels, the ratio of the logged loss under the probe law to the mean path score is as small as $0.0017$, and it lies below the oscillator's $0.916$ for $607$ of the $965$ fitted pairs with mean path score at least $0.01$. Every one of the $878$ fitted pairs with detections on at least $1\%$ of starts has a positive logged loss under the probe law. The probe law thus exposes each such controller in the logs, without a uniform multiplier.

\paragraph{A six-state quadrotor.}
\label{app:rev-quad}
The \emph{six-state study} repeats the logging and expert comparison on a planar quadrotor with state $(x,z,\theta,\dot x,\dot z,\dot\theta)$, two thrust inputs, the model constants of \citet{yang2024lyapunov} and an LQR expert. The learner fits the three acceleration rows with $p=42$ coefficients and uses a library of $K=73$ certificates, so $q_N$ is $0.472$, $0.0647$ and $0.0163$ at $N=128$, $1024$ and $4096$. Each cell has $12$ batches (Figure~\ref{fig:quad}).

Under the uniform reset law, every fit of Algorithm~\ref{alg:main} has zero slack. With $\atr=0$, its mean logged warning loss on fresh expert episodes is at most $0.084$, $0.0091$ and $0.0013$ at the three sample sizes, below $q_N$. Its detections fall from $1{,}749$ of $12{,}288$ deployment starts at $N=128$ to $115$ of $49{,}152$ at $N=1024$ and $3$ of $49{,}152$ at $N=4096$, in two of the $12$ batches. MSE-ID+QP has detections from $83.9\%$, $96.5\%$ and $93.6\%$ of starts, and ridge and neural cloning of the linear expert have none in any cell, $663{,}552$ deployments in all. Algorithm~\ref{alg:main} has detections in every cell. Every trajectory of every method ends in the settling ball, so the detections concern the prescribed rate.

Both probe constructions of Appendix~\ref{app:rev-p1}, near-origin rescaling and enlargement by $2.5$, were specified for this system. At share one half, the near-origin law gives $1{,}614$, $254$ and $22$ detections at the three sample sizes, and the enlarged law gives $6{,}232$, $31{,}504$ and $30{,}785$. Neither lowers the count at $N=1024$ or $4096$. Under the enlarged law the slack exceeds $b$ in all $12$ fits at $N=1024$ and $4096$. The fit thereby reports that the predictor class does not match the enlarged logs, and its source bound is one. The passive report is one. In line with Lemma~\ref{lem:detect}, no detected violation occurs without a path warning above $\theta$, and every fitted pair with detections on at least $1\%$ of its starts has a positive logged loss under the probe laws ($503$ of $503$ cases). The study covers one system above four states and does not measure how the counts change with dimension.

\paragraph{Least-squares identification at $N=128$.}
At $N=128$, the MSE-ID+QP violation rates under uniform and designed logging, respectively, are $48.6\%$ and $45.6\%$ on the pendulum, $28.4\%$ and $88.1\%$ on cart-pole, $100\%$ and $100\%$ with the slow feedback-linearizing expert, and $93.1\%$ and $98.6\%$ with the fast feedback-linearizing expert. Across all cells in this comparison, MSE-ID+QP therefore violates on $28.4\%$ to $100\%$ of starts.

\paragraph{Settling with the slow nonlinear expert.}
The settling outcomes complement the decrease counts in Table~\ref{tab:p1-main}. For the slow expert at $N=1024$, the MSE-ID+QP trajectory ends outside the scaled radius-$0.05$ settling ball for $21{,}334$ of $49{,}152$ starts ($43.4\%$) under uniform logging and for $6{,}709$ of $49{,}152$ ($13.6\%$) under near-origin logging. Algorithm~\ref{alg:main} with $\atr=0$ and both cloners finish inside the ball from every start under both laws.

\subsection{Effects of noise, reset frequency and training margin}
\label{app:rev-figures}

\begin{figure}[htbp]
\revfigure\revcolor
\begin{minipage}[b]{.53\linewidth}
\centering
\newcommand{\figwidth}{7.3cm}%
\newcommand{\figheight}{5.0cm}%
\begin{tikzpicture}
\begin{axis}[
 width=\figwidth,height=\figheight,
 xmode=log,ymode=log,xmin=0.0004,xmax=2500,ymin=0.00022,ymax=3000,
 axis lines=left,axis line style={draw=slate},
 xtick={1e-3,1e-2,1e-1,1,10,100,1000},xticklabels={$10^{-3}$,$10^{-2}$,$10^{-1}$,$1$,$10$,$10^{2}$,$10^{3}$},
 ytick={0.0004,0.01,0.1,1,10,100},yticklabels={$0$,$0.01$,$0.1$,$1$,$10$,$100$},
 xminorticks=false,yminorticks=false,major tick length=2pt,
 tick label style={font=\footnotesize},label style={font=\footnotesize},
 xlabel={error radius $\varepsilon_{\rm rel}$},ylabel={violations (\% of starts)},
 xlabel style={yshift=2pt},
 ylabel style={at={(axis description cs:0,1.03)},anchor=south west,rotate=-90},
 legend style={at={(0.015,0.66)},anchor=north west,draw=none,fill=white,fill opacity=.88,text opacity=1,font=\scriptsize,row sep=-2pt,inner sep=1pt},
 legend cell align=left,
 clip=false]
\fill[accentblue!10] (axis cs:0.0004,0.00022) rectangle (axis cs:0.00292969,3000);
\fill[accentorange!9] (axis cs:0.00292969,0.00022) rectangle (axis cs:3,3000);
\addplot[accentblue,line width=.5pt,forget plot] coordinates {(0.00292969,0.00022) (0.00292969,300)};
\addplot[softgrey!60,densely dashed,forget plot] coordinates {(0.0004,0.001) (2500,0.001)};
\node[text=accentblue,font=\scriptsize,anchor=north west,inner sep=1.5pt] at (axis cs:0.0004,2550) {Prop.~\ref{prop:noise}};
\node[text=accentorange!78!black,font=\scriptsize,anchor=north east,inner sep=1.5pt] at (axis cs:3,2550) {Prop.~\ref{prop:noise-sym}};
\addplot[softgrey!80!black,line width=.7pt,mark=square*,mark size=1.3pt] coordinates {(0.001,46.419) (0.0025,46.421) (0.1,46.507) (1,47.013) (3,50.916) (10,58.964) (30,83.813) (100,100) (300,100) (1000,100)};
\addlegendentry{MSE-ID+QP, zero-mean}
\addplot[accentorange,line width=.7pt,mark=*,mark size=1.6pt] coordinates {(0.001,0.0004) (0.0025,0.0004) (0.1,0.0004) (1,0.0004) (3,0.0004) (10,0.0004) (30,0.0004) (100,0.0004) (300,100) (1000,100)};
\addlegendentry{Algorithm~\ref{alg:main}, zero-mean}
\addplot[only marks,mark=*,mark size=1.6pt,accentorange,mark options={fill=white},forget plot] coordinates {(3,0.0004) (10,0.0004) (30,0.0004) (100,0.0004) (300,100) (1000,100)};
\addplot[accentred!55,line width=.7pt,mark=diamond*,mark size=1.7pt] coordinates {(0.00086,0.0004) (0.00215,0.0004) (0.086,0.0004) (0.86,0.0004) (2.58,0.0004) (8.6,0.0004) (25.8,1.7375) (86,39.655) (258,78.455) (860,88.934)};
\addlegendentry{reflected, expert certificate}
\addplot[accentred,line width=.7pt,mark=triangle*,mark size=1.7pt] coordinates {(0.00116,0.0004) (0.0029,0.0004) (0.116,0.0004) (1.16,0.0004) (3.48,0.0004) (11.6,0.0004) (34.8,4.3762) (116,63.521) (348,86.011) (1160,94.995)};
\addlegendentry{reflected, fitted certificate}
\end{axis}
\end{tikzpicture}\\[1pt]
{\footnotesize (a) Pendulum}
\end{minipage}\hfill
\begin{minipage}[b]{.45\linewidth}
\centering
\newcommand{\figwidth}{6.3cm}%
\newcommand{\figheight}{5.0cm}%
\begin{tikzpicture}
\begin{axis}[
 width=\figwidth,height=\figheight,
 xmode=log,ymode=log,xmin=4e-05,xmax=7.5,ymin=0.00022,ymax=3000,
 axis lines=left,axis line style={draw=slate},
 xtick={1e-4,1e-3,1e-2,1e-1,1},xticklabels={$10^{-4}$,$10^{-3}$,$10^{-2}$,$10^{-1}$,$1$},
 ytick={0.0004,0.01,0.1,1,10,100},yticklabels={},
 xminorticks=false,yminorticks=false,major tick length=2pt,
 tick label style={font=\footnotesize},label style={font=\footnotesize},
 xlabel={error radius $\varepsilon_{\rm rel}$},
 xlabel style={yshift=2pt},
 ylabel style={at={(axis description cs:0,1.03)},anchor=south west,rotate=-90},
 clip=false]
\fill[accentblue!10] (axis cs:4e-05,0.00022) rectangle (axis cs:0.000251953,3000);
\fill[accentorange!9] (axis cs:0.000251953,0.00022) rectangle (axis cs:0.1,3000);
\addplot[accentblue,line width=.5pt,forget plot] coordinates {(0.000251953,0.00022) (0.000251953,300)};
\addplot[softgrey!60,densely dashed,forget plot] coordinates {(4e-05,0.001) (7.5,0.001)};
\node[text=accentblue,font=\scriptsize,anchor=north west,inner sep=1.5pt] at (axis cs:4e-05,2550) {Prop.~\ref{prop:noise}};
\node[text=accentorange!78!black,font=\scriptsize,anchor=north east,inner sep=1.5pt] at (axis cs:0.1,2550) {Prop.~\ref{prop:noise-sym}};
\addplot[softgrey!80!black,line width=.7pt,mark=square*,mark size=1.3pt] coordinates {(0.0001,98.006) (0.00025,98.012) (0.001,98.008) (0.01,98.523) (0.03,97.994) (0.1,96.409) (0.3,96.649) (1,97.123) (3,98.102)};
\addplot[accentorange,line width=.7pt,mark=*,mark size=1.6pt] coordinates {(0.0001,0.0004) (0.00025,0.0004) (0.001,0.0004) (0.01,0.0004) (0.03,0.0004) (0.1,0.0004) (0.3,0.0004) (1,99.76) (3,100)};
\addplot[only marks,mark=*,mark size=1.6pt,accentorange,mark options={fill=white},forget plot] coordinates {(0.3,0.0004) (1,99.76) (3,100)};
\addplot[accentred!55,line width=.7pt,mark=diamond*,mark size=1.7pt] coordinates {(8.6e-05,0.0004) (0.000215,0.0004) (0.00086,0.0004) (0.0086,0.0004) (0.0258,0.018311) (0.086,1.9918) (0.258,24.432) (0.86,62.323)};
\addplot[accentred,line width=.7pt,mark=triangle*,mark size=1.7pt] coordinates {(0.000116,0.0004) (0.00029,0.0004) (0.00116,0.0004) (0.0116,0.0020345) (0.0348,0.042725) (0.116,0.95011) (0.348,10.205)};
\end{axis}
\end{tikzpicture}\\[1pt]
{\footnotesize (b) Cart-pole}
\end{minipage}
\caption{Effect of derivative error, by size and direction (Appendix~\ref{app:rev-discussion}).
Each marker pools $12$ batches at $N=1024$ and $49{,}152$ deployment starts. Zero counts lie below the dashed axis break, and reflected-error markers are offset horizontally.
Under zero-mean error, Algorithm~\ref{alg:main} with $\atr=0$ has no detected violation below $\varepsilon_{\rm rel}=300$ on pendulum and $1$ on cart-pole (median noise-to-signal $37.8\%$ and $55.5\%$); open markers show levels at which some of its fits have positive slack.
Under error reflected to lower the recorded warning of a fixed certificate (red, same algorithm), the slack is zero in every fit and detections begin one to two decades earlier.
The blue band marks radii up to the tolerance $a/(2H)$ of Proposition~\ref{prop:noise}, and the orange band the further radii at which Proposition~\ref{prop:noise-sym} gives the source bound $2q_N$ under zero-mean error.
Without error, MSE-ID+QP violates on $46.4\%$ and $98.0\%$ of starts, and Algorithm~\ref{alg:main} on none.}
\label{fig:noiseSweep}
\end{figure}
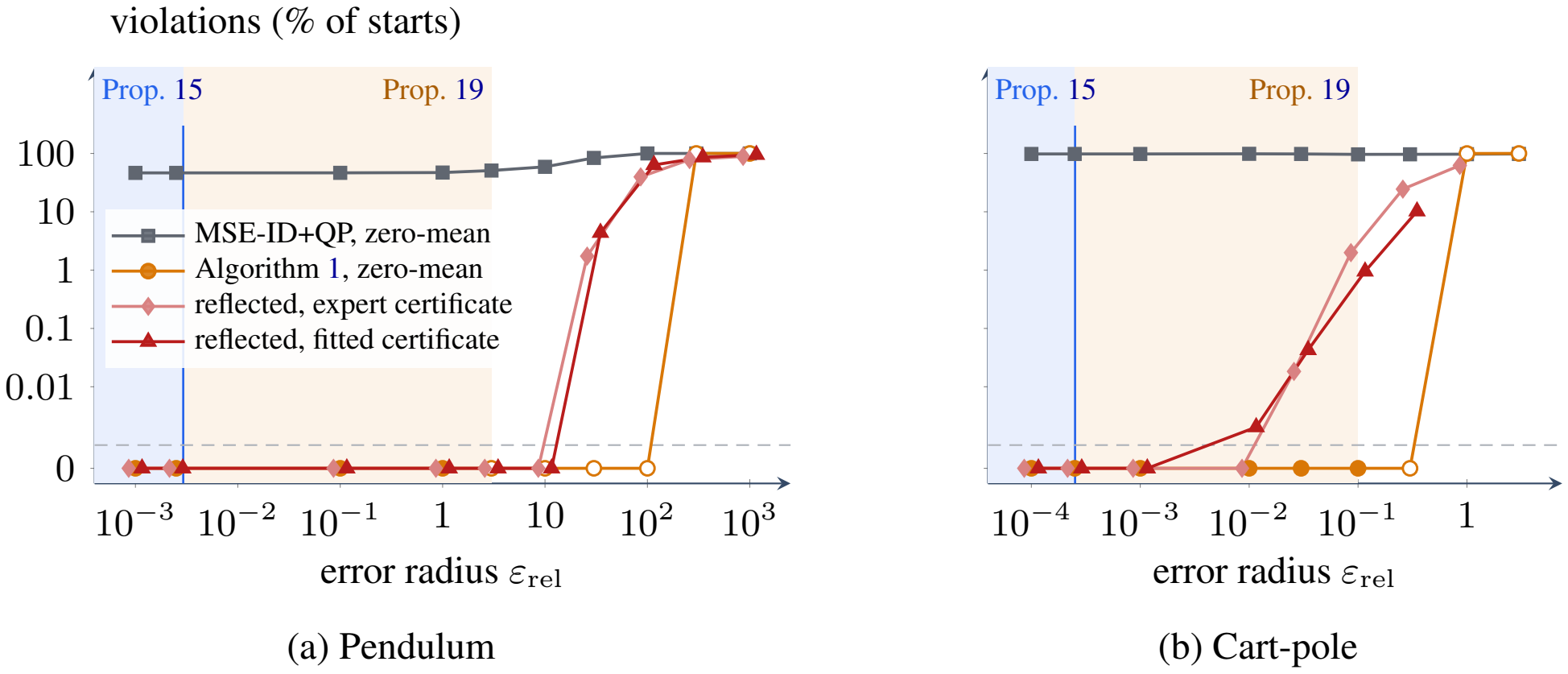

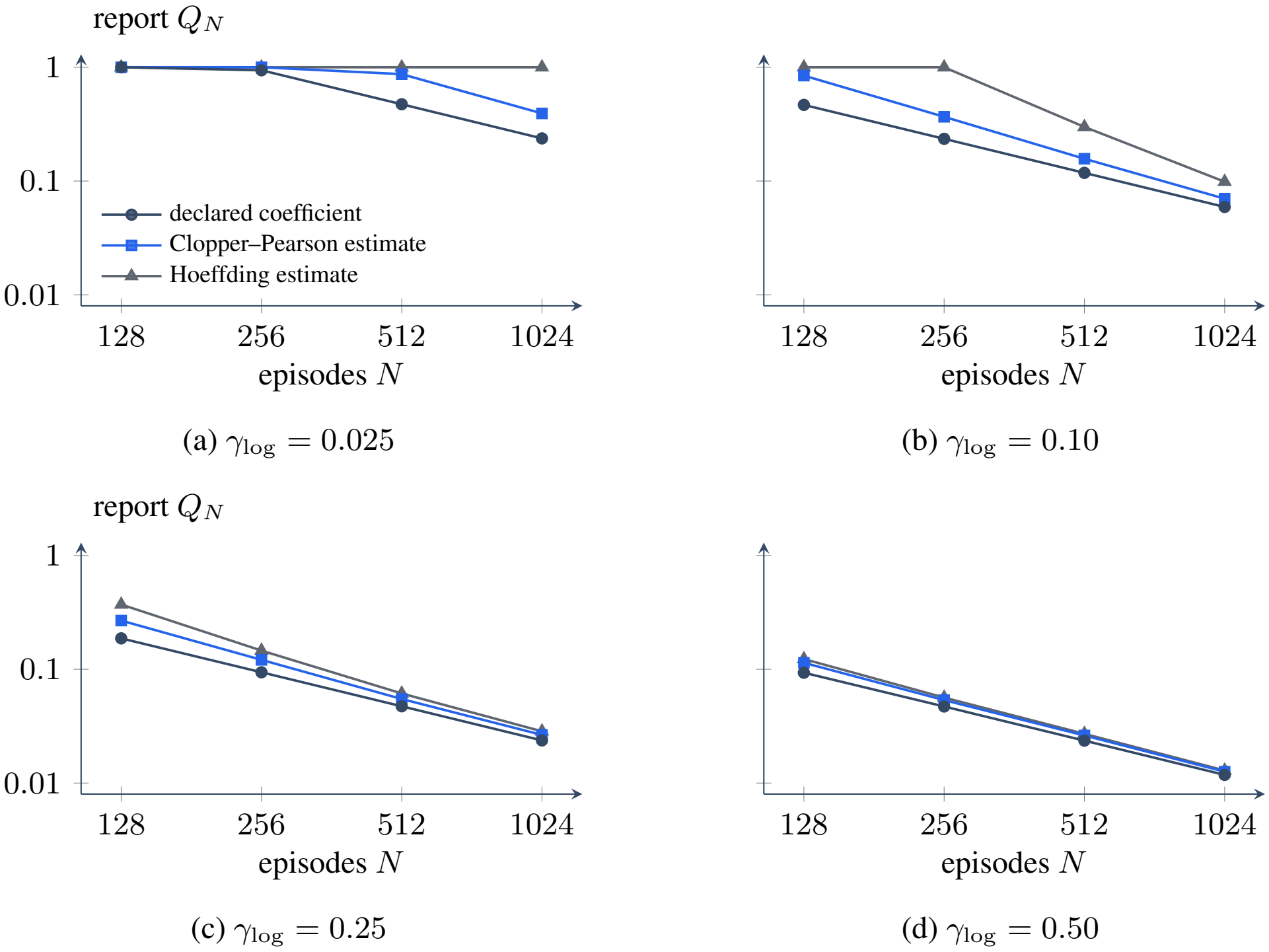
\begin{figure}[htbp]
\revfigure\revcolor
\centering
\begin{minipage}[b]{.49\linewidth}
\centering
\newcommand{\figwidth}{6.6cm}%
\newcommand{\figheight}{4.1cm}%
\begin{tikzpicture}
\begin{axis}[
 width=\figwidth,height=\figheight,
 xmode=log,log basis x=2,xmin=105,xmax=1250,
 ymode=log,ymin=0.008,ymax=1.3,
 axis lines=left,axis line style={draw=slate},
 xtick={128,256,512,1024},xticklabels={$128$,$256$,$512$,$1024$},
 ytick={0.01,0.1,1},yticklabels={$0.01$,$0.1$,$1$},ylabel={report $Q_N$},ylabel style={at={(axis description cs:0,1.03)},anchor=south west,rotate=-90},
 xminorticks=false,yminorticks=false,
 tick label style={font=\footnotesize},label style={font=\footnotesize},
 xlabel={episodes $N$},xlabel style={yshift=2pt},
 legend style={at={(0.03,0.03)},anchor=south west,draw=none,fill=white,fill opacity=.85,text opacity=1,font=\scriptsize,row sep=-1.5pt,inner sep=1pt},
 legend cell align=left,
 clip=false]
\addlegendimage{slate,line width=.7pt,mark=*,mark size=1.4pt}\addlegendentry{declared coefficient}
\addlegendimage{accentblue,line width=.7pt,mark=square*,mark size=1.3pt}\addlegendentry{Clopper--Pearson estimate}
\addlegendimage{softgrey!80!black,line width=.7pt,mark=triangle*,mark size=1.7pt}\addlegendentry{Hoeffding estimate}
\addplot[softgrey!80!black,line width=.7pt,mark=triangle*,mark size=1.7pt,forget plot] coordinates {(128,1) (256,1) (512,1) (1024,1)};
\addplot[accentblue,line width=.7pt,mark=square*,mark size=1.3pt,forget plot] coordinates {(128,1) (256,1) (512,0.87) (1024,0.393)};
\addplot[slate,line width=.7pt,mark=*,mark size=1.4pt,forget plot] coordinates {(128,1) (256,0.941) (512,0.473) (1024,0.237)};
\end{axis}
\end{tikzpicture}\\[1pt]
{\footnotesize (a) $\gamma_{\log}=0.025$}
\end{minipage}\hfill
\begin{minipage}[b]{.49\linewidth}
\centering
\newcommand{\figwidth}{6.6cm}%
\newcommand{\figheight}{4.1cm}%
\begin{tikzpicture}
\begin{axis}[
 width=\figwidth,height=\figheight,
 xmode=log,log basis x=2,xmin=105,xmax=1250,
 ymode=log,ymin=0.008,ymax=1.3,
 axis lines=left,axis line style={draw=slate},
 xtick={128,256,512,1024},xticklabels={$128$,$256$,$512$,$1024$},
 ytick={0.01,0.1,1},yticklabels={$0.01$,$0.1$,$1$},yticklabels={},
 xminorticks=false,yminorticks=false,
 tick label style={font=\footnotesize},label style={font=\footnotesize},
 xlabel={episodes $N$},xlabel style={yshift=2pt},
 legend style={at={(0.03,0.03)},anchor=south west,draw=none,fill=white,fill opacity=.85,text opacity=1,font=\scriptsize,row sep=-1.5pt,inner sep=1pt},
 legend cell align=left,
 clip=false]
\addplot[softgrey!80!black,line width=.7pt,mark=triangle*,mark size=1.7pt,forget plot] coordinates {(128,1) (256,1) (512,0.299) (1024,0.0986)};
\addplot[accentblue,line width=.7pt,mark=square*,mark size=1.3pt,forget plot] coordinates {(128,0.845) (256,0.367) (512,0.157) (1024,0.07)};
\addplot[slate,line width=.7pt,mark=*,mark size=1.4pt,forget plot] coordinates {(128,0.467) (256,0.235) (512,0.118) (1024,0.0592)};
\end{axis}
\end{tikzpicture}\\[1pt]
{\footnotesize (b) $\gamma_{\log}=0.10$}
\end{minipage}\\[6pt]
\begin{minipage}[b]{.49\linewidth}
\centering
\newcommand{\figwidth}{6.6cm}%
\newcommand{\figheight}{4.1cm}%
\begin{tikzpicture}
\begin{axis}[
 width=\figwidth,height=\figheight,
 xmode=log,log basis x=2,xmin=105,xmax=1250,
 ymode=log,ymin=0.008,ymax=1.3,
 axis lines=left,axis line style={draw=slate},
 xtick={128,256,512,1024},xticklabels={$128$,$256$,$512$,$1024$},
 ytick={0.01,0.1,1},yticklabels={$0.01$,$0.1$,$1$},ylabel={report $Q_N$},ylabel style={at={(axis description cs:0,1.03)},anchor=south west,rotate=-90},
 xminorticks=false,yminorticks=false,
 tick label style={font=\footnotesize},label style={font=\footnotesize},
 xlabel={episodes $N$},xlabel style={yshift=2pt},
 legend style={at={(0.03,0.03)},anchor=south west,draw=none,fill=white,fill opacity=.85,text opacity=1,font=\scriptsize,row sep=-1.5pt,inner sep=1pt},
 legend cell align=left,
 clip=false]
\addplot[softgrey!80!black,line width=.7pt,mark=triangle*,mark size=1.7pt,forget plot] coordinates {(128,0.371) (256,0.146) (512,0.0613) (1024,0.0285)};
\addplot[accentblue,line width=.7pt,mark=square*,mark size=1.3pt,forget plot] coordinates {(128,0.268) (256,0.121) (512,0.0548) (1024,0.0265)};
\addplot[slate,line width=.7pt,mark=*,mark size=1.4pt,forget plot] coordinates {(128,0.187) (256,0.0941) (512,0.0473) (1024,0.0237)};
\end{axis}
\end{tikzpicture}\\[1pt]
{\footnotesize (c) $\gamma_{\log}=0.25$}
\end{minipage}\hfill
\begin{minipage}[b]{.49\linewidth}
\centering
\newcommand{\figwidth}{6.6cm}%
\newcommand{\figheight}{4.1cm}%
\begin{tikzpicture}
\begin{axis}[
 width=\figwidth,height=\figheight,
 xmode=log,log basis x=2,xmin=105,xmax=1250,
 ymode=log,ymin=0.008,ymax=1.3,
 axis lines=left,axis line style={draw=slate},
 xtick={128,256,512,1024},xticklabels={$128$,$256$,$512$,$1024$},
 ytick={0.01,0.1,1},yticklabels={$0.01$,$0.1$,$1$},yticklabels={},
 xminorticks=false,yminorticks=false,
 tick label style={font=\footnotesize},label style={font=\footnotesize},
 xlabel={episodes $N$},xlabel style={yshift=2pt},
 legend style={at={(0.03,0.03)},anchor=south west,draw=none,fill=white,fill opacity=.85,text opacity=1,font=\scriptsize,row sep=-1.5pt,inner sep=1pt},
 legend cell align=left,
 clip=false]
\addplot[softgrey!80!black,line width=.7pt,mark=triangle*,mark size=1.7pt,forget plot] coordinates {(128,0.123) (256,0.0564) (512,0.0271) (1024,0.0129)};
\addplot[accentblue,line width=.7pt,mark=square*,mark size=1.3pt,forget plot] coordinates {(128,0.114) (256,0.0536) (512,0.0262) (1024,0.0126)};
\addplot[slate,line width=.7pt,mark=*,mark size=1.4pt,forget plot] coordinates {(128,0.0933) (256,0.0471) (512,0.0236) (1024,0.0118)};
\end{axis}
\end{tikzpicture}\\[1pt]
{\footnotesize (d) $\gamma_{\log}=0.50$}
\end{minipage}
\caption{Deployment reports in the reset-frequency study of Appendix~\ref{app:reset-experiment} (Table~\ref{tab:reset-run}).
Each marker is the median over $100$ batches, and $\gamma_{\log}$ is the probability that a logged reset falls in the inner disk.
The gap between the declared and an estimated coefficient is the price of estimating coverage from the recorded resets.
The estimated reports approach the declared one as $N$ or $\gamma_{\log}$ grows.
A report of one is the fallback.}
\label{fig:resetReports}
\end{figure}

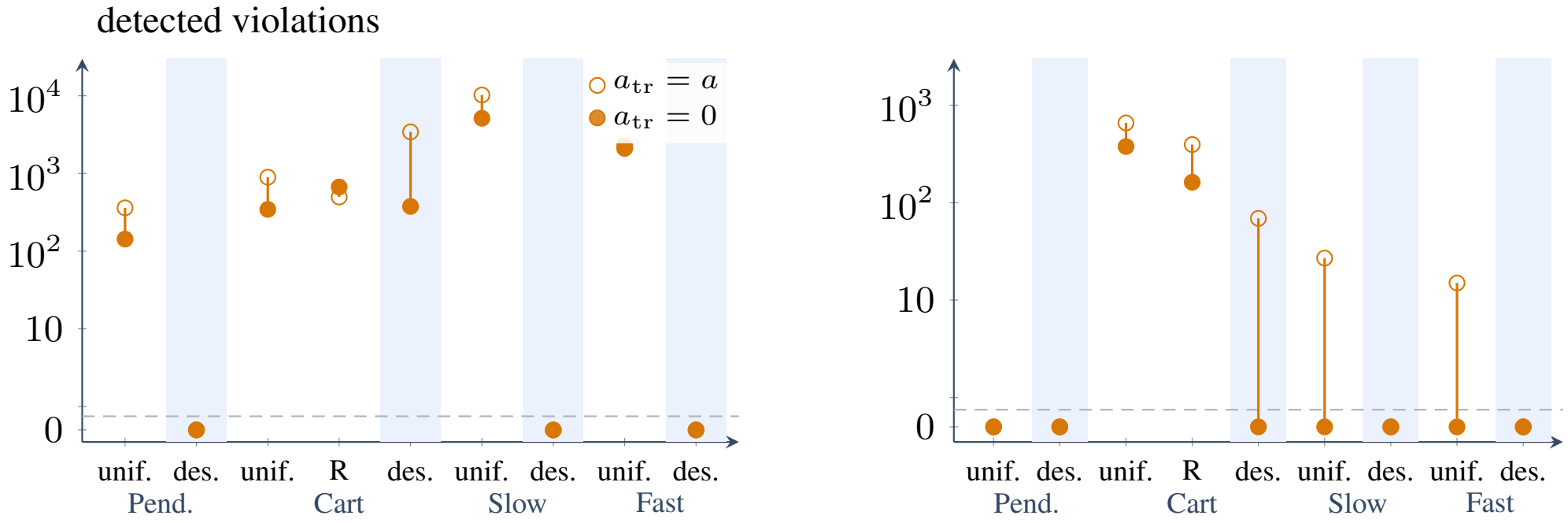
\begin{figure}[htbp]
\revfigure\revcolor
\begin{minipage}[b]{.51\linewidth}
\centering
\newcommand{\figwidth}{7.1cm}%
\newcommand{\figheight}{4.8cm}%
\begin{tikzpicture}
\begin{axis}[
 width=\figwidth,height=\figheight,
 xmin=0.4,xmax=9.6,ymode=log,ymin=0.35,ymax=30000,
 axis lines=left,axis line style={draw=slate},
 xtick={1,2,3,4,5,6,7,8,9},xticklabels={unif.,des.,unif.,R,des.,unif.,des.,unif.,des.},
 xticklabel style={font=\scriptsize},
 ytick={0.5,1,10,100,1000,10000},yticklabels={$0$,,$10$,$10^2$,$10^3$,$10^4$},
 yminorticks=false,major tick length=2pt,
 tick label style={font=\footnotesize},label style={font=\footnotesize},ylabel={detected violations},ylabel style={at={(axis description cs:0,1.03)},anchor=south west,rotate=-90},
 legend style={at={(0.99,0.99)},anchor=north east,draw=none,fill=white,fill opacity=.85,text opacity=1,font=\scriptsize,row sep=-1.5pt,inner sep=1pt},
 legend cell align=left,
 clip=false]
\fill[accentblue!9] (axis cs:1.58,0.35) rectangle (axis cs:2.42,30000);
\fill[accentblue!9] (axis cs:4.58,0.35) rectangle (axis cs:5.42,30000);
\fill[accentblue!9] (axis cs:6.58,0.35) rectangle (axis cs:7.42,30000);
\fill[accentblue!9] (axis cs:8.58,0.35) rectangle (axis cs:9.42,30000);
\addplot[softgrey!60,densely dashed,forget plot] coordinates {(0.4,0.75) (9.6,0.75)};
\addlegendimage{only marks,mark=o,mark size=1.8pt,accentorange,mark options={fill=white}}\addlegendentry{$a_{\rm tr}=a$}
\addlegendimage{only marks,mark=*,mark size=1.8pt,accentorange}\addlegendentry{$a_{\rm tr}=0$}
\addplot[accentorange,line width=.6pt,forget plot] coordinates {(1,361) (1,143)};
\addplot[accentorange,line width=.6pt,forget plot] coordinates {(3,896) (3,345)};
\addplot[accentorange,line width=.6pt,forget plot] coordinates {(4,498) (4,670)};
\addplot[accentorange,line width=.6pt,forget plot] coordinates {(5,3431) (5,377)};
\addplot[accentorange,line width=.6pt,forget plot] coordinates {(6,10240) (6,5133)};
\addplot[accentorange,line width=.6pt,forget plot] coordinates {(8,2260) (8,2103)};
\addplot[only marks,mark=o,mark size=1.8pt,accentorange,mark options={fill=white},forget plot] coordinates {(1,361) (2,0.5) (3,896) (4,498) (5,3431) (6,10240) (7,0.5) (8,2260) (9,0.5)};
\addplot[only marks,mark=*,mark size=1.8pt,accentorange,forget plot] coordinates {(1,143) (2,0.5) (3,345) (4,670) (5,377) (6,5133) (7,0.5) (8,2103) (9,0.5)};
\node[text=slate,font=\scriptsize,anchor=north,inner sep=1pt] at ([yshift=-11pt]axis cs:1.5,0.35) {Pend.};
\node[text=slate,font=\scriptsize,anchor=north,inner sep=1pt] at ([yshift=-11pt]axis cs:4,0.35) {Cart};
\node[text=slate,font=\scriptsize,anchor=north,inner sep=1pt] at ([yshift=-11pt]axis cs:6.5,0.35) {Slow};
\node[text=slate,font=\scriptsize,anchor=north,inner sep=1pt] at ([yshift=-11pt]axis cs:8.5,0.35) {Fast};
\end{axis}
\end{tikzpicture}\\[1pt]
{\footnotesize (a) $N=128$, out of $12{,}288$ tests}
\end{minipage}\hfill
\begin{minipage}[b]{.47\linewidth}
\centering
\newcommand{\figwidth}{6.7cm}%
\newcommand{\figheight}{4.8cm}%
\begin{tikzpicture}
\begin{axis}[
 width=\figwidth,height=\figheight,
 xmin=0.4,xmax=9.6,ymode=log,ymin=0.35,ymax=3000,
 axis lines=left,axis line style={draw=slate},
 xtick={1,2,3,4,5,6,7,8,9},xticklabels={unif.,des.,unif.,R,des.,unif.,des.,unif.,des.},
 xticklabel style={font=\scriptsize},
 ytick={0.5,1,10,100,1000},yticklabels={$0$,,$10$,$10^2$,$10^3$},
 yminorticks=false,major tick length=2pt,
 tick label style={font=\footnotesize},label style={font=\footnotesize},
 legend style={at={(0.99,0.99)},anchor=north east,draw=none,fill=white,fill opacity=.85,text opacity=1,font=\scriptsize,row sep=-1.5pt,inner sep=1pt},
 legend cell align=left,
 clip=false]
\fill[accentblue!9] (axis cs:1.58,0.35) rectangle (axis cs:2.42,3000);
\fill[accentblue!9] (axis cs:4.58,0.35) rectangle (axis cs:5.42,3000);
\fill[accentblue!9] (axis cs:6.58,0.35) rectangle (axis cs:7.42,3000);
\fill[accentblue!9] (axis cs:8.58,0.35) rectangle (axis cs:9.42,3000);
\addplot[softgrey!60,densely dashed,forget plot] coordinates {(0.4,0.75) (9.6,0.75)};
\addplot[accentorange,line width=.6pt,forget plot] coordinates {(3,658) (3,377)};
\addplot[accentorange,line width=.6pt,forget plot] coordinates {(4,395) (4,162)};
\addplot[accentorange,line width=.6pt,forget plot] coordinates {(5,69) (5,0.5)};
\addplot[accentorange,line width=.6pt,forget plot] coordinates {(6,27) (6,0.5)};
\addplot[accentorange,line width=.6pt,forget plot] coordinates {(8,15) (8,0.5)};
\addplot[only marks,mark=o,mark size=1.8pt,accentorange,mark options={fill=white},forget plot] coordinates {(1,0.5) (2,0.5) (3,658) (4,395) (5,69) (6,27) (7,0.5) (8,15) (9,0.5)};
\addplot[only marks,mark=*,mark size=1.8pt,accentorange,forget plot] coordinates {(1,0.5) (2,0.5) (3,377) (4,162) (5,0.5) (6,0.5) (7,0.5) (8,0.5) (9,0.5)};
\node[text=slate,font=\scriptsize,anchor=north,inner sep=1pt] at ([yshift=-11pt]axis cs:1.5,0.35) {Pend.};
\node[text=slate,font=\scriptsize,anchor=north,inner sep=1pt] at ([yshift=-11pt]axis cs:4,0.35) {Cart};
\node[text=slate,font=\scriptsize,anchor=north,inner sep=1pt] at ([yshift=-11pt]axis cs:6.5,0.35) {Slow};
\node[text=slate,font=\scriptsize,anchor=north,inner sep=1pt] at ([yshift=-11pt]axis cs:8.5,0.35) {Fast};
\end{axis}
\end{tikzpicture}\\[1pt]
{\footnotesize (b) $N=1024$, out of $49{,}152$ tests}
\end{minipage}
\caption{Detected decrease violations of Algorithm~\ref{alg:main} under the two training onsets and the two logging laws (Table~\ref{tab:p1-main}).
Pend.\ is the pendulum with the linear expert, and Slow and Fast are the pendulum with the two feedback-linearizing experts; unif.\ and des.\ are the uniform and designed logging laws.
Each column pools $12$ batches; column R uses the replication batches of Appendix~\ref{app:rev-repl}.
Shaded columns use the designed laws, coinciding markers mean that both onsets give the same count, and zeros are drawn below the dashed axis break.
At $N=1024$, onset zero lowers every nonzero count, and with onset zero the designed laws give none.
At $N=128$, the effect of the onset changes sign on the replication batches.}
\label{fig:onsetLogging}
\end{figure}

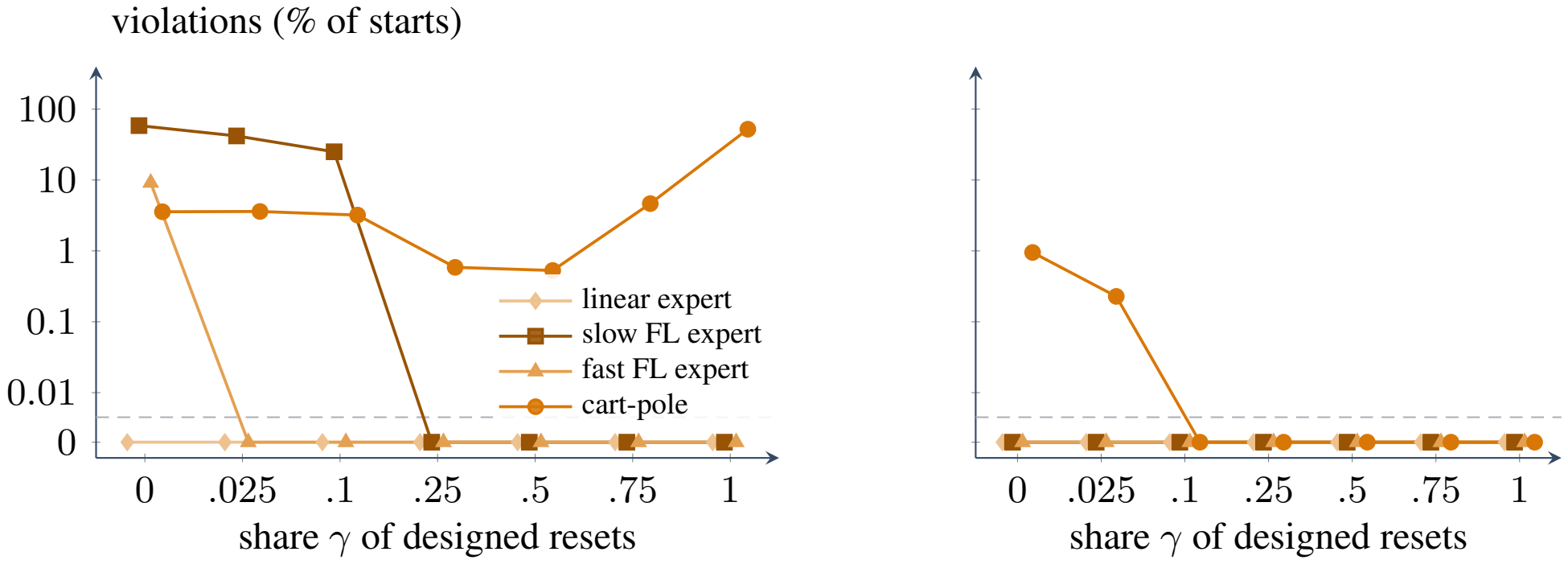
\begin{figure}[htbp]
\revfigure\revcolor
\begin{minipage}[b]{.52\linewidth}
\centering
\newcommand{\figwidth}{7.2cm}%
\newcommand{\figheight}{4.8cm}%
\begin{tikzpicture}
\begin{axis}[
 width=\figwidth,height=\figheight,
 xmin=0.5,xmax=7.5,ymode=log,ymin=1.2e-3,ymax=400,
 axis lines=left,axis line style={draw=slate},
 xtick={1,2,3,4,5,6,7},xticklabels={$0$,$.025$,$.1$,$.25$,$.5$,$.75$,$1$},
 ytick={0.002,0.01,0.1,1,10,100},yticklabels={$0$,$0.01$,$0.1$,$1$,$10$,$100$},
 yminorticks=false,major tick length=2pt,
 tick label style={font=\footnotesize},label style={font=\footnotesize},
 xlabel={share $\gamma$ of designed resets},ylabel={violations (\% of starts)},
 xlabel style={yshift=2pt},
 ylabel style={at={(axis description cs:0,1.03)},anchor=south west,rotate=-90},
 legend style={at={(0.995,0.47)},anchor=north east,draw=none,fill=white,fill opacity=.88,text opacity=1,font=\scriptsize,row sep=-2pt,inner sep=1pt},
 legend cell align=left,
 clip=false]
\addplot[softgrey!60,densely dashed,forget plot] coordinates {(0.5,0.0045) (7.5,0.0045)};
\addplot[accentorange!45,line width=.7pt,mark=diamond*,mark size=1.6pt] coordinates {(0.82,0.002) (1.82,0.002) (2.82,0.002) (3.82,0.002) (4.82,0.002) (5.82,0.002) (6.82,0.002)};
\addlegendentry{linear expert}
\addplot[accentorange!70!black,line width=.7pt,mark=square*,mark size=1.6pt] coordinates {(0.94,58.512) (1.94,41.846) (2.94,25) (3.94,0.002) (4.94,0.002) (5.94,0.002) (6.94,0.002)};
\addlegendentry{slow FL expert}
\addplot[accentorange!70,line width=.7pt,mark=triangle*,mark size=1.6pt] coordinates {(1.06,9.1309) (2.06,0.002) (3.06,0.002) (4.06,0.002) (5.06,0.002) (6.06,0.002) (7.06,0.002)};
\addlegendentry{fast FL expert}
\addplot[accentorange,line width=.7pt,mark=*,mark size=1.6pt] coordinates {(1.18,3.5645) (2.18,3.597) (3.18,3.1982) (4.18,0.58594) (5.18,0.52897) (6.18,4.6468) (7.18,52.067)};
\addlegendentry{cart-pole}
\end{axis}
\end{tikzpicture}\\[1pt]
{\footnotesize (a) $N=128$, out of $12{,}288$ tests}
\end{minipage}\hfill
\begin{minipage}[b]{.46\linewidth}
\centering
\newcommand{\figwidth}{6.4cm}%
\newcommand{\figheight}{4.8cm}%
\begin{tikzpicture}
\begin{axis}[
 width=\figwidth,height=\figheight,
 xmin=0.5,xmax=7.5,ymode=log,ymin=1.2e-3,ymax=400,
 axis lines=left,axis line style={draw=slate},
 xtick={1,2,3,4,5,6,7},xticklabels={$0$,$.025$,$.1$,$.25$,$.5$,$.75$,$1$},
 ytick={0.002,0.01,0.1,1,10,100},yticklabels={},
 yminorticks=false,major tick length=2pt,
 tick label style={font=\footnotesize},label style={font=\footnotesize},
 xlabel={share $\gamma$ of designed resets},
 xlabel style={yshift=2pt},
 ylabel style={at={(axis description cs:0,1.03)},anchor=south west,rotate=-90},
 clip=false]
\addplot[softgrey!60,densely dashed,forget plot] coordinates {(0.5,0.0045) (7.5,0.0045)};
\addplot[accentorange!45,line width=.7pt,mark=diamond*,mark size=1.6pt] coordinates {(0.82,0.002) (1.82,0.002) (2.82,0.002) (3.82,0.002) (4.82,0.002) (5.82,0.002) (6.82,0.002)};
\addplot[accentorange!70!black,line width=.7pt,mark=square*,mark size=1.6pt] coordinates {(0.94,0.002) (1.94,0.002) (2.94,0.002) (3.94,0.002) (4.94,0.002) (5.94,0.002) (6.94,0.002)};
\addplot[accentorange!70,line width=.7pt,mark=triangle*,mark size=1.6pt] coordinates {(1.06,0.002) (2.06,0.002) (3.06,0.002) (4.06,0.002) (5.06,0.002) (6.06,0.002) (7.06,0.002)};
\addplot[accentorange,line width=.7pt,mark=*,mark size=1.6pt] coordinates {(1.18,0.95011) (2.18,0.22786) (3.18,0.002) (4.18,0.002) (5.18,0.002) (6.18,0.002) (7.18,0.002)};
\end{axis}
\end{tikzpicture}\\[1pt]
{\footnotesize (b) $N=1024$, out of $49{,}152$ tests}
\end{minipage}
\caption{Share of designed resets (reset-share study of Appendix~\ref{app:rev-discussion}).
Detected decrease violations of Algorithm~\ref{alg:main} with $\atr=0$ against the probability $\gamma$ that an expert reset comes from the designed law of Appendix~\ref{app:rev-p1}.
Each marker pools $12$ batches. A zero count is drawn below the dashed axis break, and the four benchmark symbols are offset horizontally for visibility.
At $N=1024$, every share of at least $0.1$ gives no detection on any of the four benchmarks.
At $N=128$, the cart-pole count is lowest at intermediate shares.}
\label{fig:designShare}
\end{figure}

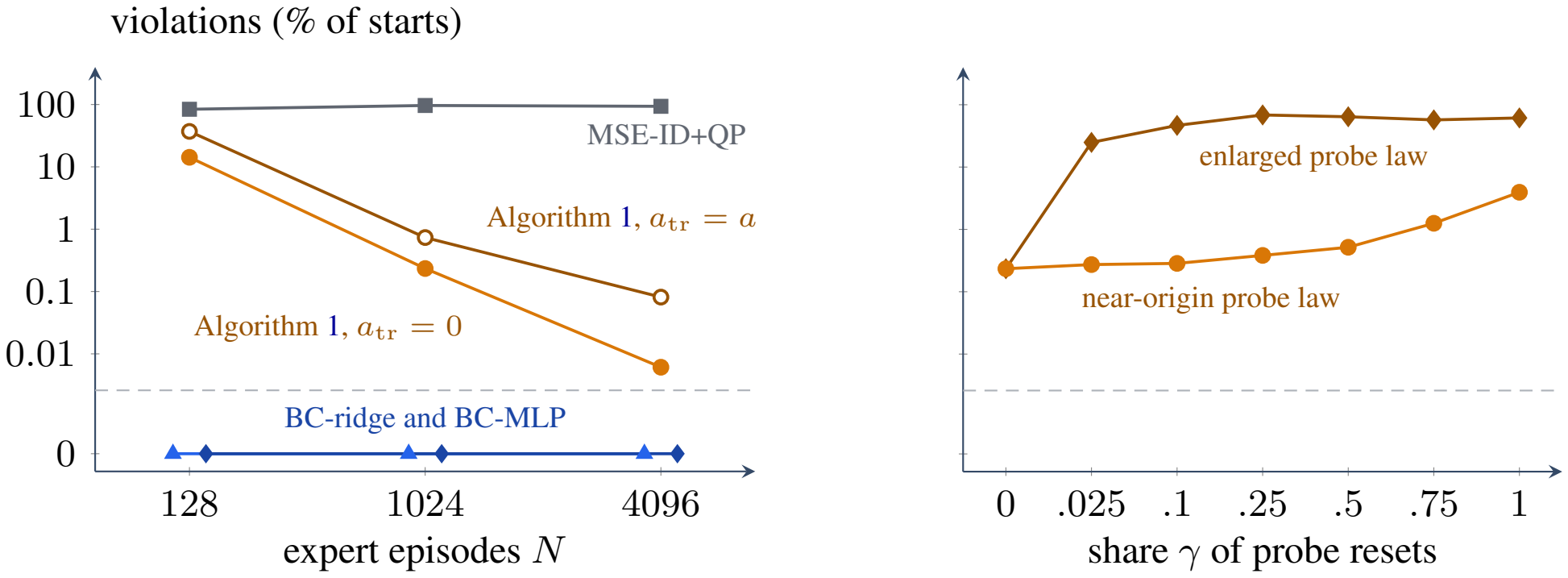
\begin{figure}[htbp]
\revfigure\revcolor
\begin{minipage}[b]{.51\linewidth}
\centering
\newcommand{\figwidth}{7.0cm}%
\newcommand{\figheight}{4.9cm}%
\begin{tikzpicture}
\begin{axis}[
 width=\figwidth,height=\figheight,
 xmin=0.6,xmax=3.4,ymode=log,ymin=0.00013,ymax=400,
 xtick={1,2,3},xticklabels={$128$,$1024$,$4096$},
 ytick={0.00025,0.01,0.1,1,10,100},yticklabels={$0$,$0.01$,$0.1$,$1$,$10$,$100$},
 axis lines=left,axis line style={draw=slate},
 yminorticks=false,major tick length=2pt,
 tick label style={font=\footnotesize},label style={font=\footnotesize},
 xlabel style={yshift=2pt},
 ylabel style={at={(axis description cs:0,1.03)},anchor=south west,rotate=-90},
 xlabel={expert episodes $N$},ylabel={violations (\% of starts)},
 clip=false]
\addplot[softgrey!60,densely dashed,forget plot] coordinates {(0.6,0.0026) (3.4,0.0026)};
\addplot[softgrey!80!black,line width=.7pt,mark=square*,mark size=1.4pt] coordinates {(1,83.944) (2,96.517) (3,93.612)};
\addplot[accentorange!70!black,line width=.7pt,mark=*,mark size=1.6pt,mark options={fill=white}] coordinates {(1,37.061) (2,0.73446) (3,0.08138)};
\addplot[accentorange,line width=.7pt,mark=*,mark size=1.6pt] coordinates {(1,14.233) (2,0.23397) (3,0.0061035)};
\addplot[accentblue,line width=.7pt,mark=triangle*,mark size=1.7pt] coordinates {(0.93,0.00025) (1.93,0.00025) (2.93,0.00025)};
\addplot[accentblue!70!black,line width=.7pt,mark=diamond*,mark size=1.7pt] coordinates {(1.07,0.00025) (2.07,0.00025) (3.07,0.00025)};
\node[text=softgrey!80!black,font=\scriptsize,anchor=north east,inner sep=2pt] at (axis cs:3.4,70) {MSE-ID+QP};
\node[text=accentorange!70!black,font=\scriptsize,anchor=south west,inner sep=2pt] at (axis cs:2.22,0.62) {Algorithm~\ref{alg:main}, $\atr=a$};
\node[text=accentorange!70!black,font=\scriptsize,anchor=north east,inner sep=2pt] at (axis cs:2.2,0.06) {Algorithm~\ref{alg:main}, $\atr=0$};
\node[text=accentblue!70!black,font=\scriptsize,anchor=center,inner sep=1pt] at (axis cs:2.0,0.00085) {BC-ridge and BC-MLP};
\end{axis}
\end{tikzpicture}\\[1pt]
{\footnotesize (a) Uniform reset law}
\end{minipage}\hfill
\begin{minipage}[b]{.47\linewidth}
\centering
\newcommand{\figwidth}{6.5cm}%
\newcommand{\figheight}{4.9cm}%
\begin{tikzpicture}
\begin{axis}[
 width=\figwidth,height=\figheight,
 xmin=0.5,xmax=7.5,ymode=log,ymin=0.00013,ymax=400,
 xtick={1,2,3,4,5,6,7},xticklabels={$0$,$.025$,$.1$,$.25$,$.5$,$.75$,$1$},
 ytick={0.00025,0.01,0.1,1,10,100},yticklabels={},
 axis lines=left,axis line style={draw=slate},
 yminorticks=false,major tick length=2pt,
 tick label style={font=\footnotesize},label style={font=\footnotesize},
 xlabel style={yshift=2pt},
 ylabel style={at={(axis description cs:0,1.03)},anchor=south west,rotate=-90},
 xlabel={share $\gamma$ of probe resets},
 clip=false]
\addplot[softgrey!60,densely dashed,forget plot] coordinates {(0.5,0.0026) (7.5,0.0026)};
\addplot[accentorange!70!black,line width=.7pt,mark=diamond*,mark size=1.9pt] coordinates {(1,0.23397) (2,24.862) (3,46.588) (4,68.522) (5,64.095) (6,57.113) (7,61.391)};
\addplot[accentorange,line width=.7pt,mark=*,mark size=1.6pt] coordinates {(1,0.23397) (2,0.27262) (3,0.28483) (4,0.38249) (5,0.51676) (6,1.2533) (7,3.9429)};
\node[text=accentorange!70!black,font=\scriptsize,anchor=north,inner sep=3pt] at (axis cs:4.6,38) {enlarged probe law};
\node[text=accentorange!70!black,font=\scriptsize,anchor=north,inner sep=3pt] at (axis cs:3.4,0.2) {near-origin probe law};
\end{axis}
\end{tikzpicture}\\[1pt]
{\footnotesize (b) $N=1024$, Algorithm~\ref{alg:main} with $\atr=0$}
\end{minipage}
\caption{Six-state quadrotor (six-state study of Appendix~\ref{app:rev-discussion}).
Detected decrease violations as a percentage of deployment starts, pooled over $12$ batches. A zero count is drawn below the dashed axis break.
(a) Under the uniform reset law, the detections of Algorithm~\ref{alg:main} fall with the number of expert episodes, to $3$ of $49{,}152$ starts at $N=4096$ with $\atr=0$. MSE-ID+QP stays above $83\%$, and both cloners of the linear expert have none.
(b) At $N=1024$, drawing a share $\gamma$ of the expert resets from either probe law does not lower the count. Under the enlarged law the slack exceeds $b$ in every fit from $\gamma=0.1$.}
\label{fig:quad}
\end{figure}

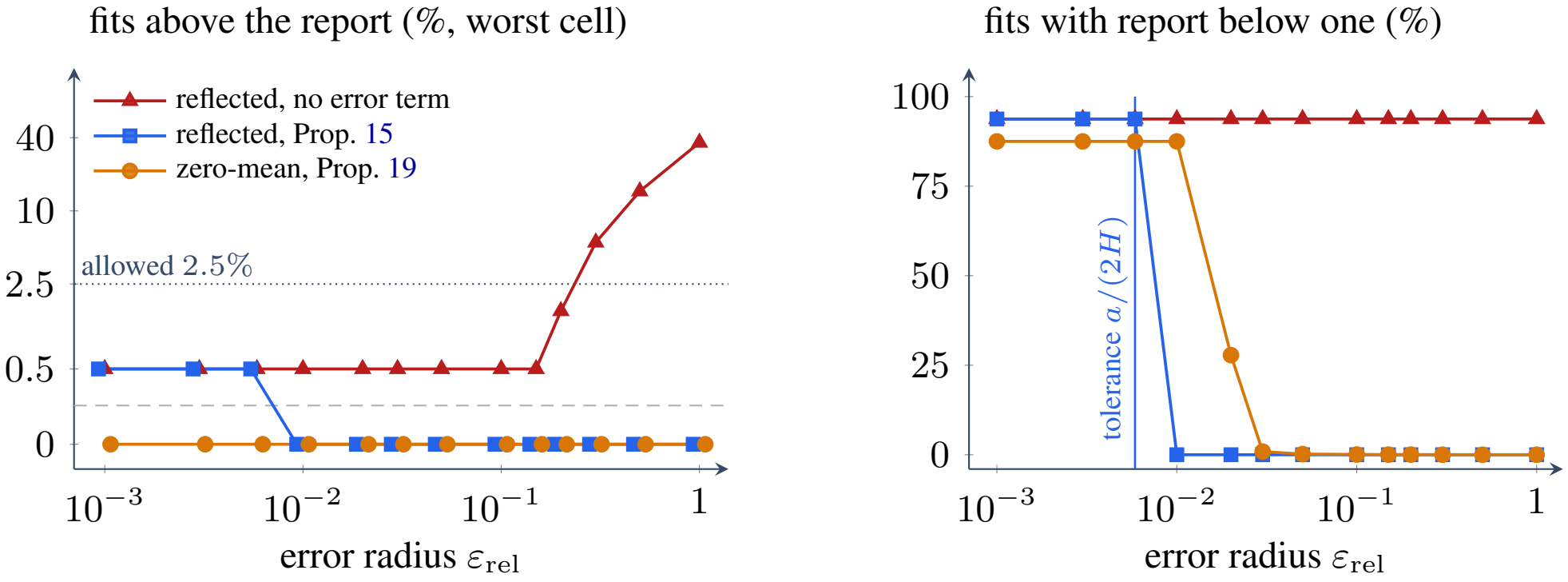
\begin{figure}[htbp]
\revfigure\revcolor
\begin{minipage}[b]{.51\linewidth}
\centering
\newcommand{\figwidth}{7.0cm}%
\newcommand{\figheight}{4.9cm}%
\begin{tikzpicture}
\begin{axis}[
 width=\figwidth,height=\figheight,
 ymode=log,ymin=0.075,ymax=150,
 xmode=log,xmin=7e-4,xmax=1.4,
 xtick={1e-3,1e-2,1e-1,1},xticklabels={$10^{-3}$,$10^{-2}$,$10^{-1}$,$1$},
 xminorticks=false,
 xlabel={error radius $\varepsilon_{\rm rel}$},
 ytick={0.12,0.5,2.5,10,40},yticklabels={$0$,$0.5$,$2.5$,$10$,$40$},
 axis lines=left,axis line style={draw=slate},
 yminorticks=false,major tick length=2pt,
 tick label style={font=\footnotesize},label style={font=\footnotesize},
 xlabel style={yshift=2pt},
 ylabel style={at={(axis description cs:0,1.03)},anchor=south west,rotate=-90},
 ylabel={fits above the report (\%, worst cell)},
 legend style={at={(0.02,0.985)},anchor=north west,draw=none,fill=white,fill opacity=.88,text opacity=1,font=\scriptsize,row sep=-2pt,inner sep=1pt},
 legend cell align=left,
 clip=false]
\addplot[softgrey!60,densely dashed,forget plot] coordinates {(7e-4,0.25) (1.4,0.25)};
\addplot[slate,line width=.4pt,densely dotted,forget plot] coordinates {(7e-4,2.5) (1.4,2.5)};
\node[text=slate,font=\scriptsize,anchor=south west,inner sep=1.5pt] at (axis cs:7e-4,2.5) {allowed $2.5\%$};
\addplot[accentred,line width=.7pt,mark=triangle*,mark size=1.7pt] coordinates {(0.001,0.5) (0.003,0.5) (0.00585938,0.5) (0.01,0.5) (0.02,0.5) (0.03,0.5) (0.05,0.5) (0.1,0.5) (0.15,0.5) (0.2,1.5) (0.3,5.5) (0.5,14.5) (1,36.5)};
\addlegendentry{reflected, no error term}
\addplot[accentblue,line width=.7pt,mark=square*,mark size=1.4pt] coordinates {(0.00093,0.5) (0.00279,0.5) (0.00544922,0.5) (0.0093,0.12) (0.0186,0.12) (0.0279,0.12) (0.0465,0.12) (0.093,0.12) (0.1395,0.12) (0.186,0.12) (0.279,0.12) (0.465,0.12) (0.93,0.12)};
\addlegendentry{reflected, Prop.~\ref{prop:noise}}
\addplot[accentorange,line width=.7pt,mark=*,mark size=1.6pt] coordinates {(0.00107,0.12) (0.00321,0.12) (0.00626953,0.12) (0.0107,0.12) (0.0214,0.12) (0.0321,0.12) (0.0535,0.12) (0.107,0.12) (0.1605,0.12) (0.214,0.12) (0.321,0.12) (0.535,0.12) (1.07,0.12)};
\addlegendentry{zero-mean, Prop.~\ref{prop:noise-sym}}
\end{axis}
\end{tikzpicture}\\[1pt]
{\footnotesize (a) Reports exceeded by the exact risk}
\end{minipage}\hfill
\begin{minipage}[b]{.47\linewidth}
\centering
\newcommand{\figwidth}{6.5cm}%
\newcommand{\figheight}{4.9cm}%
\begin{tikzpicture}
\begin{axis}[
 width=\figwidth,height=\figheight,
 ymin=-4,ymax=108,
 xmode=log,xmin=7e-4,xmax=1.4,
 xtick={1e-3,1e-2,1e-1,1},xticklabels={$10^{-3}$,$10^{-2}$,$10^{-1}$,$1$},
 xminorticks=false,
 xlabel={error radius $\varepsilon_{\rm rel}$},
 ytick={0,25,50,75,100},
 axis lines=left,axis line style={draw=slate},
 yminorticks=false,major tick length=2pt,
 tick label style={font=\footnotesize},label style={font=\footnotesize},
 xlabel style={yshift=2pt},
 ylabel style={at={(axis description cs:0,1.03)},anchor=south west,rotate=-90},
 ylabel={fits with report below one (\%)},
 clip=false]
\addplot[accentblue,line width=.5pt,forget plot] coordinates {(0.00585938,-4) (0.00585938,100)};
\node[text=accentblue,font=\scriptsize,anchor=south west,inner sep=1.5pt,rotate=90] at (axis cs:0.00585938,2) {tolerance $a/(2H)$};
\addplot[accentred,line width=.7pt,mark=triangle*,mark size=1.7pt] coordinates {(0.001,93.75) (0.003,93.75) (0.00585938,93.75) (0.01,93.75) (0.02,93.75) (0.03,93.75) (0.05,93.75) (0.1,93.75) (0.15,93.75) (0.2,93.75) (0.3,93.75) (0.5,93.75) (1,93.75)};
\addplot[accentblue,line width=.7pt,mark=square*,mark size=1.4pt] coordinates {(0.001,93.75) (0.003,93.75) (0.00585938,93.75) (0.01,0) (0.02,0) (0.03,0) (0.05,0) (0.1,0) (0.15,0) (0.2,0) (0.3,0) (0.5,0) (1,0)};
\addplot[accentorange,line width=.7pt,mark=*,mark size=1.6pt] coordinates {(0.001,87.5) (0.003,87.5) (0.00585938,87.5) (0.01,87.5) (0.02,27.812) (0.03,0.875) (0.05,0.1875) (0.1,0.0625) (0.15,0.03125) (0.2,0.03125) (0.3,0) (0.5,0) (1,0)};
\end{axis}
\end{tikzpicture}\\[1pt]
{\footnotesize (b) Reports below one}
\end{minipage}
\caption{Deployment reports under derivative error in the reset-frequency oscillator (oscillator error study of Appendix~\ref{app:rev-discussion}).
Algorithm~\ref{alg:main} with $\atr=0$, $16$ cells of $200$ batches, declared coverage coefficient, exact risk.
(a) Largest share, over the cells, of fits whose risk exceeds the report. Zero is drawn below the dashed axis break, and markers there are offset horizontally. The dotted line is the share that the confidence level allows.
(b) Share of the $3{,}200$ fits whose report is below one.
The report with the error term of Proposition~\ref{prop:noise} stays within the allowed share under reflected error and equals one beyond the tolerance. Under zero-mean error the report of Proposition~\ref{prop:noise-sym} is exceeded in no fit and is below one in $87.5\%$ of fits up to $\varepsilon_{\rm rel}=0.01$. A report without an error term stays below one under reflected error and exceeds the allowed share from $\varepsilon_{\rm rel}=0.3$.}
\label{fig:oscError}
\end{figure}

Figure~\ref{fig:noiseSweep} shows how detected violations depend on the size and the direction of the derivative error (Appendix~\ref{app:rev-discussion}). Figure~\ref{fig:resetReports} shows how the deployment report changes when the probability of an informative reset is known or estimated (Table~\ref{tab:reset-run}). Figure~\ref{fig:onsetLogging} compares the two training margins on identical deployment starts, including the independent cart-pole batches from Appendix~\ref{app:rev-repl} (Table~\ref{tab:p1-main}). Figure~\ref{fig:designShare} shows how the detections of Algorithm~\ref{alg:main} change with the share of designed resets. Figure~\ref{fig:quad} shows the six-state quadrotor study, and Figure~\ref{fig:oscError} the deployment reports of the oscillator under derivative error.\ifnewfigures\ Figure~\ref{fig:slackSignal} shows the fitted slack against the size of the error.\fi

\ifnewfigures%
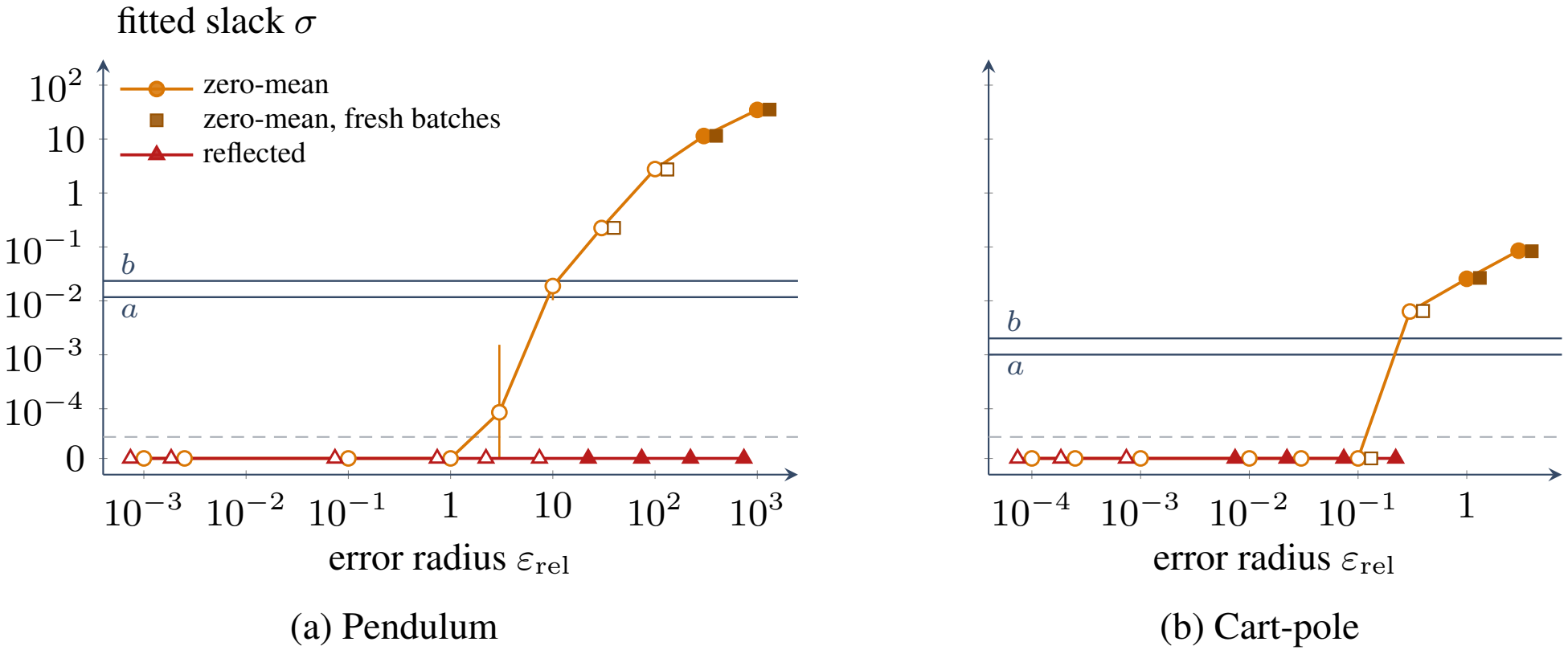
\begin{figure}[htbp]
\centering
\begin{minipage}[b]{0.52\linewidth}\centering
\footnotesize%
\newcommand{\figwidth}{7.3cm}%
\newcommand{\figheight}{5.0cm}%
\begin{tikzpicture}
\begin{axis}[
 width=\figwidth,height=\figheight,
 xmode=log,ymode=log,xmin=0.0004,xmax=2500,ymin=6e-06,ymax=300,
 axis lines=left,axis line style={draw=slate},
 xtick={1e-3,1e-2,1e-1,1,10,100,1000},xticklabels={$10^{-3}$,$10^{-2}$,$10^{-1}$,$1$,$10$,$10^{2}$,$10^{3}$},
 ytick={1.2e-05,1e-4,1e-3,1e-2,1e-1,1,10,100},yticklabels={$0$,$10^{-4}$,$10^{-3}$,$10^{-2}$,$10^{-1}$,$1$,$10$,$10^{2}$},
 xminorticks=false,yminorticks=false,major tick length=2pt,
 tick label style={font=\footnotesize},label style={font=\footnotesize},
 xlabel={error radius $\varepsilon_{\rm rel}$},ylabel={fitted slack $\sigma$},
 xlabel style={yshift=2pt},
 ylabel style={at={(axis description cs:0,1.03)},anchor=south west,rotate=-90},
 legend style={at={(0.015,0.985)},anchor=north west,draw=none,fill=white,fill opacity=.88,text opacity=1,font=\scriptsize,row sep=-2pt,inner sep=1pt},
 legend cell align=left,
 clip=false]
\addplot[softgrey!60,densely dashed,forget plot] coordinates {(0.0004,3e-05) (2500,3e-05)};
\addplot[slate,line width=.45pt,forget plot] coordinates {(0.0004,0.0117188) (2500,0.0117188)};
\node[text=slate,font=\scriptsize,anchor=north west,inner sep=1.5pt] at (axis cs:0.0005,0.0117188) {$a$};
\addplot[slate,line width=.45pt,forget plot] coordinates {(0.0004,0.0234375) (2500,0.0234375)};
\node[text=slate,font=\scriptsize,anchor=south west,inner sep=1.5pt] at (axis cs:0.0005,0.0234375) {$b$};
\addplot[accentorange,line width=.5pt,forget plot] coordinates {(3,1.2e-05) (3,0.0015337)};
\addplot[accentorange,line width=.5pt,forget plot] coordinates {(10,0.010309) (10,0.022237)};
\addplot[accentorange,line width=.5pt,forget plot] coordinates {(30,0.19798) (30,0.24371)};
\addplot[accentorange,line width=.5pt,forget plot] coordinates {(100,2.657) (100,2.8832)};
\addplot[accentorange,line width=.5pt,forget plot] coordinates {(300,11.095) (300,11.566)};
\addplot[accentorange,line width=.5pt,forget plot] coordinates {(1000,34.221) (1000,35.612)};
\addplot[accentorange!70!black,line width=.5pt,forget plot] coordinates {(39.6,0.20298) (39.6,0.2323)};
\addplot[accentorange!70!black,line width=.5pt,forget plot] coordinates {(132,2.6387) (132,2.855)};
\addplot[accentorange!70!black,line width=.5pt,forget plot] coordinates {(396,10.956) (396,11.606)};
\addplot[accentorange!70!black,line width=.5pt,forget plot] coordinates {(1320,33.568) (1320,35.814)};
\addplot[accentorange,line width=.7pt,mark=*,mark size=1.6pt] coordinates {(0.001,1.2e-05) (0.0025,1.2e-05) (0.1,1.2e-05) (1,1.2e-05) (3,8.5768e-05) (10,0.018821) (30,0.22437) (100,2.7789) (300,11.393) (1000,34.696)};
\addlegendentry{zero-mean}
\addplot[only marks,accentorange,mark=*,mark size=1.6pt,mark options={fill=white},forget plot] coordinates {(0.001,1.2e-05) (0.0025,1.2e-05) (0.1,1.2e-05) (1,1.2e-05) (3,8.5768e-05) (10,0.018821) (30,0.22437) (100,2.7789)};
\addplot[only marks,accentorange!70!black,mark=square*,mark size=1.4pt] coordinates {(39.6,0.22558) (132,2.7324) (396,11.471) (1320,35.233)};
\addlegendentry{zero-mean, fresh batches}
\addplot[only marks,accentorange!70!black,mark=square*,mark size=1.4pt,mark options={fill=white},forget plot] coordinates {(39.6,0.22558) (132,2.7324)};
\addplot[accentred,line width=.7pt,mark=triangle*,mark size=1.8pt] coordinates {(0.00074,1.2e-05) (0.00185,1.2e-05) (0.074,1.2e-05) (0.74,1.2e-05) (2.22,1.2e-05) (7.4,1.2e-05) (22.2,1.2e-05) (74,1.2e-05) (222,1.2e-05) (740,1.2e-05)};
\addlegendentry{reflected}
\addplot[only marks,accentred,mark=triangle*,mark size=1.8pt,mark options={fill=white},forget plot] coordinates {(0.00074,1.2e-05) (0.00185,1.2e-05) (0.074,1.2e-05) (0.74,1.2e-05) (2.22,1.2e-05) (7.4,1.2e-05)};
\end{axis}
\end{tikzpicture}\\[1pt]
{\footnotesize (a) Pendulum}
\end{minipage}\hfill
\begin{minipage}[b]{0.46\linewidth}\centering
\footnotesize%
\newcommand{\figwidth}{6.3cm}%
\newcommand{\figheight}{5.0cm}%
\begin{tikzpicture}
\begin{axis}[
 width=\figwidth,height=\figheight,
 xmode=log,ymode=log,xmin=4e-05,xmax=7.5,ymin=6e-06,ymax=300,
 axis lines=left,axis line style={draw=slate},
 xtick={1e-4,1e-3,1e-2,1e-1,1},xticklabels={$10^{-4}$,$10^{-3}$,$10^{-2}$,$10^{-1}$,$1$},
 ytick={1.2e-05,1e-4,1e-3,1e-2,1e-1,1,10,100},yticklabels={},
 xminorticks=false,yminorticks=false,major tick length=2pt,
 tick label style={font=\footnotesize},label style={font=\footnotesize},
 xlabel={error radius $\varepsilon_{\rm rel}$},
 xlabel style={yshift=2pt},
 ylabel style={at={(axis description cs:0,1.03)},anchor=south west,rotate=-90},
 clip=false]
\addplot[softgrey!60,densely dashed,forget plot] coordinates {(4e-05,3e-05) (7.5,3e-05)};
\addplot[slate,line width=.45pt,forget plot] coordinates {(4e-05,0.00100781) (7.5,0.00100781)};
\node[text=slate,font=\scriptsize,anchor=north west,inner sep=1.5pt] at (axis cs:5e-05,0.00100781) {$a$};
\addplot[slate,line width=.45pt,forget plot] coordinates {(4e-05,0.00201563) (7.5,0.00201563)};
\node[text=slate,font=\scriptsize,anchor=south west,inner sep=1.5pt] at (axis cs:5e-05,0.00201563) {$b$};
\addplot[accentorange,line width=.5pt,forget plot] coordinates {(0.3,0.0057292) (0.3,0.0071767)};
\addplot[accentorange,line width=.5pt,forget plot] coordinates {(1,0.022646) (1,0.027538)};
\addplot[accentorange,line width=.5pt,forget plot] coordinates {(3,0.076231) (3,0.088126)};
\addplot[accentorange!70!black,line width=.5pt,forget plot] coordinates {(0.396,0.0050039) (0.396,0.0068132)};
\addplot[accentorange!70!black,line width=.5pt,forget plot] coordinates {(1.32,0.023723) (1.32,0.028501)};
\addplot[accentorange!70!black,line width=.5pt,forget plot] coordinates {(3.96,0.07907) (3.96,0.087337)};
\addplot[accentorange,line width=.7pt,mark=*,mark size=1.6pt] coordinates {(0.0001,1.2e-05) (0.00025,1.2e-05) (0.001,1.2e-05) (0.01,1.2e-05) (0.03,1.2e-05) (0.1,1.2e-05) (0.3,0.0063533) (1,0.02565) (3,0.08523)};
\addplot[only marks,accentorange,mark=*,mark size=1.6pt,mark options={fill=white},forget plot] coordinates {(0.0001,1.2e-05) (0.00025,1.2e-05) (0.001,1.2e-05) (0.01,1.2e-05) (0.03,1.2e-05) (0.1,1.2e-05) (0.3,0.0063533)};
\addplot[only marks,accentorange!70!black,mark=square*,mark size=1.4pt] coordinates {(0.132,1.2e-05) (0.396,0.0064803) (1.32,0.026632) (3.96,0.083341)};
\addplot[only marks,accentorange!70!black,mark=square*,mark size=1.4pt,mark options={fill=white},forget plot] coordinates {(0.132,1.2e-05) (0.396,0.0064803)};
\addplot[accentred,line width=.7pt,mark=triangle*,mark size=1.8pt] coordinates {(7.4e-05,1.2e-05) (0.000185,1.2e-05) (0.00074,1.2e-05) (0.0074,1.2e-05) (0.0222,1.2e-05) (0.074,1.2e-05) (0.222,1.2e-05)};
\addplot[only marks,accentred,mark=triangle*,mark size=1.8pt,mark options={fill=white},forget plot] coordinates {(7.4e-05,1.2e-05) (0.000185,1.2e-05) (0.00074,1.2e-05)};
\end{axis}
\end{tikzpicture}\\[1pt]
{\footnotesize (b) Cart-pole}
\end{minipage}
\caption{Fitted slack of Algorithm~\ref{alg:main} ($\atr=0$, $N=1024$) against the size of the derivative error (Appendix~\ref{app:rev-discussion}).
Each marker is the median over the $12$ fits of one level, and the bar spans the smallest and the largest value.
A filled marker means that the level has a detected violation.
Under zero-mean error, the slack of every fit exceeds $b$ one level before the first detections.
Under reflected error, it is zero in every fit.}
\label{fig:slackSignal}
\end{figure}\fi

\end{document}